\documentclass{JASSS}
	
\title{Cooperation, Competition, and Social Dynamics in Voting on Stochastic Reforms}

\reviewcopy{false} 

\author[1]{Pavel Chebotarev}
\affil[1]{Technion--Israel Institute of Technology}

\author[2]{Anastasia Ivanova}
\affil[2]{Moscow Institute of Physics and Technology (State University)}

\email{pavel4e@gmail.com; pavel4e@technion.ac.il}

\usepackage{natbib}
	\setcitestyle{authoryear,round,aysep={}}

\usepackage{graphicx}
\RequirePackage{graphicx}

\usepackage{color}
\definecolor{ggreen}{rgb}{0,.47,0} 
\definecolor{gred}{rgb}{.8,0,0}
\definecolor{gblue}{rgb}{0,0,.7}
\definecolor{ForestGreen}{cmyk}{0.91,0,0.88,0.12} 
\definecolor{MyGray}{gray}{0.5}

\usepackage{amsmath,amssymb,amsfonts,bm} 
\usepackage{amsthm}
\usepackage{lscape}
\usepackage{floatfig,wrapfig,epsfig}
\usepackage{subfigure}
\usepackage{psboxit}
\usepackage{rotating}
\usepackage{curves}
\usepackage[mathscr]{eucal}
\RequirePackage{psfrag}
\usepackage{soul}           
\usepackage{pmboxdraw}
\usepackage{hyperref}
\usepackage{needspace}

\newcommand{\chose}[2]{\genfrac{(}{)}{0pt}{}{#1}{#2}}
\newcommand{\G}[1]{G#1}

\renewcommand{\arraystretch}{1.3}
\makeatletter
\newcommand*\rel@kern[1]{\kern#1\dimexpr\macc@kerna}
\newcommand*\widebar[1]{%
  \begingroup
  \def\mathaccent##1##2{%
    \rel@kern{1.2}
    \overline{\rel@kern{-1.25}\macc@nucleus\rel@kern{-0.1}}
    \rel@kern{0.1}%
  }%
  \macc@depth\@ne
  \let\math@bgroup\@empty \let\math@egroup\macc@set@skewchar
  \mathsurround\z@ \frozen@everymath{\mathgroup\macc@group\relax}%
  \macc@set@skewchar\relax
  \let\mathaccentV\macc@nested@a
  \macc@nested@a\relax111{#1}%
  \endgroup
}
\makeatother

\makeatletter
\@addtoreset{parano}{section} 
\makeatother

\newcommand{\eq}[2]{\begin{equation}\label{#1}#2\end{equation}}
\newcommand{\eqs}[1]{\begin{align*}#1\end{align*}}
\newcommand{\eqss}[1]{\begin{align}#1\end{align}}
\newcommand{\beq}[1]{\begin{equation}\label{#1}}
\newcommand{\eeq}{\end{equation}}
\newcommand{\beg}{\begin{gather*}}
\newcommand{\eeg}{\end{gather*}}
\newcommand{\beqq}{\begin{eqnarray}}
\newcommand{\eeqq}{\end{eqnarray}}
\newcommand{\x}[1]{} 
\newcommand{\E}{{\mathbb E}} 
\newcommand{\R}{\mathbb R} 
\newcommand{\cdc}{,\ldots,}
\def\N{{\mathbb N}}
\def\ECG{ECG}
\def\Pr{\mathbb P}
\def\tu#1{\textup{#1}}

\def\hE{0.265\textwidth} 
\def\wEe{0.23875\textwidth} 
\def\wE{0.30625\textwidth} 
\def\TDh{0.328\textwidth}
\def\hFH{0.3673\textwidth}
\def\wF{0.4375\textwidth} 
\def\wFH{0.46875\textwidth} 
\def\w3{0.329\textwidth} 
\def\xyz{\hspace*{.07em}}
\def\xy{\hspace*{.12em}}

\def\xz{\hspace*{-.07em}}
\def\xzz{\hspace*{-.10em}}
\def\lL{\ell}
\def\msg{\!\left(\xz\tfrac\mu{\sigma_{\xz1}}\xz\right)}

\def\zaz#1{{\mathop{^{}_{#1}}}}
\def\Eg#1{\E(d^\mathrm{\xy gr#1})} 
\def\Egg#1{\E(d^\mathrm{\xy gr#1}}

\def\Ei{\E(d^\mathrm{\xy ind})}  
\def\Eii{\E(d^\mathrm{\xy ind}}

\def\hF#1{\widehat F_{#1}}
\def\hN#1{\widehat N_{#1}}
\def\fOl{f^{\xyz0,1\xz}}
\def\Nmusi{N^{\mu,\sigma}}
\def\Fmusi{F^{\mu,\sigma}}
\def\Phii{{F}}
\def\NOl{N^{0,1}}
\def\NOlt{N^{0,12}}

\newcommand{\vAA}{\raisebox{-0.5ex}{\includegraphics[height=2ex]{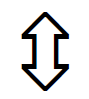}}} 
\newcommand{\hNN}{\raisebox{-0.5ex}{\includegraphics[height=2ex]{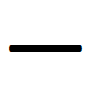}}} 
\newcommand{\vhDD}{\raisebox{-0.3ex}{\includegraphics[height=2ex]{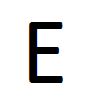}}} 

\newtheorem{theorem}{Theorem}{\bfseries}{\itshape}
\newtheorem{proposition}{Proposition}{\bfseries}{\itshape}
{\bfseries}{\itshape}
\newtheorem{lemma}{Lemma}{\bfseries}{\itshape}
\newtheorem{corollary}{Corollary}{\bfseries}{\itshape}
\theoremstyle{definition}
\newtheorem{example}{Example}
\theoremstyle{plain}
\allowdisplaybreaks[3]

\newcommand{\yyy}[1]{#1} 
\newcommand{\y}[1]{#1} 
\newcommand{\yy}[1]{#1} 
\newcommand{\hab}{\hspace*{30em}}
\newcommand{\aonly}{\scriptsize (a)}

\newcommand{\abc}{\scriptsize (a)\hspace*{21em} (b)\hspace*{21em} (c)} 
\newcommand{\deF}{\scriptsize (d)\hspace*{21em} (e)\hspace*{21em} (f)} 
\newcommand{\ab}{\scriptsize (a)\hab (b)} 
\newcommand{\bc}{\scriptsize (b)\hab (c)}
\newcommand{\cd}{\scriptsize (c)\hab (d)}
\newcommand{\ef}{\scriptsize (e)\hab (f)}
\newcommand{\Bi}{\operatorname{Bin}}  
\def\Up#1{\vspace*{-#1em}}

\begin{document}
\maketitle



\begin{abstract}
We investigate how voting rules and group membership affect expected gains
and institutional change in the Voting in a Stochastic Environment (ViSE)
model. Agents respond to random proposals as individualists or members of one
or two utilitarian groups. We derive expressions for expected capital gains
(ECG) for general gain generators and explicit formulas for Gaussian
proposals. For neutral symmetric environments, each agent's ECG is invariant
under complementary liberal and conservative voting thresholds. For single-group societies in neutral environments, two distinct power laws emerge: the group size maximising its members' ECG under simple majority scales as $n^{1/2}$,
whereas, for Gaussian proposals, the number of thresholds ensuring group advantage
irrespective of group size scales as $n^{2/3}$.
We then examine changes in group affiliation and voting thresholds,
distinguishing agents' incentives from admission and exit restrictions in
open, democratic and mafia groups. Combining structural and procedural
changes yields cycles and non-trivial patterns of reachability; an
unfavourable environment alters these patterns. With two competing groups,
we establish conditions for their relative performance. Under simple
majority, beneficial intergroup transfers increase group-size
imbalances, while democratic and mafia-type restrictions limit or prevent
such transfers. These findings show how collective influence, individual
incentives and institutional rules jointly shape cooperation, competition
and societal welfare.
\end{abstract}

\begin{keywords}
Voting in a Stochastic Environment (ViSE),
Expected capital gain,
Utilitarian groups,
Voting thresholds,
Cooperation,
Institutional dynamics
\end{keywords}

\parano{}












\section{Introduction}

Collective decision-making often involves proposals that arise outside the
voting body. A parliament may respond to external initiatives, a board may
assess proposals from management or potential partners, and an organisation
may face opportunities or constraints generated by its environment.

The Voting in a Stochastic Environment (ViSE) model represents this setting by a sequence of exogenous proposals with stochastic gains and losses, whose effects on individual agents are known when they vote. The stochastic description does not imply that proposals are devised at random. Even deliberately designed reforms are constrained by the economic environment, and proposals originating outside a voting body may appear stochastic to its members, who are not involved in their formulation. The choice is whether to adopt a reform or retain the status quo. The model takes the stochastic distribution of proposed gains as given and focuses on how voting rules and coordinated behaviour affect expected gains. This approach is related to the study of collective choice and agenda setting (see, e.g., \citet{Plott67,McKelvey76,McKelvey90game,Ordeshook97}), but differs from models in which proposals are strategically selected.

A basic tension arises between individual control and collective influence.
An individualist votes according to the effect of a proposal on her own capital, whereas members of a utilitarian group vote according to its total
effect on their group. A group member may therefore support a proposal that reduces her own capital. Nevertheless, coordinated voting may give
her a higher expected gain over a sequence of proposals than individualistic voting would. Thus group membership can be individually rational despite
occasional immediate losses. Its advantage depends on the voting threshold, the size and composition of the groups, and the stochastic environment.
These expected gains also affect incentives to change affiliations or voting rules.

The endogenous choice of voting rules has been studied by \citet{MessnerPolborn04}, who explain the emergence of supermajority requirements through age-related differences in the expected benefits of reforms, and by \citet{BarberaJackson04}, who investigate voting rules and constitutions that are stable under their own amendment procedures.
In the ViSE model, preferences over voting rules arise from the interplay between the stochastic environment and individual or coordinated voting strategies. Both the voting rule and the organisation of society may evolve.

\subsection*{The ViSE model}

A society consists of $n$ agents, each possessing a capital stock. At each
step, a proposal specifies an increment to every agent's capital. The
increments are random variables. In this work, they are independent, identically distributed, and generated by a common distribution with a finite first moment. An
\emph{individualist} (or \emph{1-agent}) votes for a proposal precisely when
her own increment is positive. Members of a \emph{utilitarian group} vote
as a bloc, supporting a proposal when the sum of its members' increments
is positive. A proposal is implemented if it receives more than $t$ votes,
where $t$ is the strict voting threshold. Simple majority corresponds to
$t=\lfloor n/2\rfloor$; the values $t=-1$ and $t=n$ give unconditional
acceptance and rejection, respectively.

The distribution generating individual increments is called the
\emph{gain generator}. Its mean $\mu$ defines a favourable ($\mu>0$), neutral
($\mu=0$), or unfavourable ($\mu<0$) environment. We assess performance by the \emph{expected one-step capital gain} (\ECG) of an agent. Throughout, the \ECG\ of a category means the \ECG\ of one of its agents; it is undefined for an empty category.
We also consider the \emph{societal \ECG}, defined as the average \ECG\ across all agents.
Because the proposal process is stationary and voting depends on proposed increments,
these one-step quantities provide a common basis for comparing strategies
and social configurations. For the connections between this model and other models of collective decision-making, see \citet{CheAfo26A}.

In this paper, we study societies with individualists and one or two disjoint utilitarian
groups, denoted by $I|G$, or $I|G1|G2$, respectively. In the latter case,
$\lL+g_1+g_2=n$. Beyond comparisons at a fixed configuration, we examine
\emph{structural transitions}, in which one agent changes affiliation,
and \emph{procedural transitions}, in which the voting threshold changes
by one unit. Agents evaluate such changes through their \ECG; procedural
changes are voted on under the current threshold.
A transition is called beneficial, neutral, or detrimental to an agent according as it increases, leaves unchanged, or decreases her \ECG.
Structural admissibility also depends on membership rights: an open group imposes no entry or exit restrictions, a democratic group controls entry, and a mafia group controls both entry and exit. These rules constrain the available transitions without changing the agents' voting strategies.

The ViSE approach has been developed in earlier work on decision-making in
stochastic environments, including \citet{Che06ARC}, \citet{CheLog10ARC},
\citet{CheMal18opt}, \citet{CheTsoLog18}, \citet{Malyshev21optimal}, and \citet{CheAfo26A}.

\subsection*{Scope and contributions}

We first derive expressions for the \ECG\ of individualists and members of one or two utilitarian groups for general gain generators, with explicit
expressions for Gaussian proposals. We establish threshold-reflection symmetry for continuous gain distributions symmetric about zero, regardless of the number and sizes of the groups. In single-group societies, group members' gains, individualists' gains, and societal ECG need not favour the
same configurations. Two power laws characterise different aspects of group advantage in neutral environments: under simple majority, the group size maximising its members' \ECG\ grows as $n^{1/2}$, whereas, for Gaussian proposals, the number of thresholds at which group members outperform individualists at every non-trivial group size grows as $n^{2/3}$.

We then examine how the incentives of a prospective mover differ from those of agents who retain their affiliations. Individualists may wish
to join a growing group even after its expansion has ceased to benefit its existing members, sustaining a snowball of cooperation. We compare
voluntary changes with transitions supported by stationary agents and show how open, democratic, and mafia-type membership rules restrict
entry and exit. Procedural changes are decided under the current threshold; despite the symmetry of \ECG, incentives to change the rule
may point either towards or away from simple majority.

Combining structural and procedural changes allows cycles that use both types of transition and creates larger regions of mutual reachability.
Along admissible cycles, societal \ECG\ need not vary monotonically. An unfavourable Gaussian environment also changes the geometry and reachability of transitions.

For societies with two groups, we derive conditions for the relative
advantage of competing groups and identify situations in which
individualists benefit from a balance between blocs. We examine transfers
between groups, showing that strictly beneficial intergroup moves under
simple majority reinforce the size imbalance, while admission restrictions
may limit or block this tendency. In particular, under simple majority, transfers from a mafia group
to a democratic or another mafia group are excluded unless the departing member is its sole member. Singleton mafia groups may nevertheless disappear through beneficial transfers. At other thresholds, transfers may be beneficial even to both mafia groups.

Most transition diagrams concern societies of 25 agents in a neutral
Gaussian environment, while several analytical results hold for more
general gain generators. For studies within the ViSE model involving
non-Gaussian generators, see \citet{CheTsoLog18},
\citet{Malyshev21optimal}, and \citet{CheAfo26A}.
The diagrams describe beneficial and admissible moves rather than uniquely specified
evolutionary paths. Neutral transitions may link a state to another from
which a beneficial move becomes possible, without requiring any
secondary\x{ altruistic} motive. 

\section{Notation} \label{s:Nota}

\noindent
{\it General notation of the ViSE model}\\
\begin{tabular}{ll} 
$g_1, g_2$       & sizes of Group~1 and  Group~2, respectively\\
$\lL$           & number of individualists\\
$n=g_1+g_2+\lL$ & total number of agents\\
$\bm d=(d_1\cdc d_n)$ & proposal\\
$t\in\{-1,0\cdc n\}$ & strict\x{ absolute} voting threshold\\
$\Ei$ 
                 & expected one-step capital gain (\ECG) of an individualist\\
$\Eg{1}$, 
$\Eg{2}$  
                 & \x{expected one-step capital gain}\ECG\ of a member of Group~1 and Group~2, respectively\\
\end{tabular} 

\medskip\noindent
{\it General probabilistic notation}\\ 
\x{%
$\E(\zeta)$ and $\sigma(\zeta)$ are, respectively, the expectation and the standard deviation of an arbitrary random variable $\zeta$ at hand.

Each $i$th individualist\x{ participant} votes for a proposal if and only if $d_i>0$.
The probability of this event is as follows:
\begin{gather}\label{p}
p=\Pr(d_i>0)=1-\Fmusi(0)=F\left(\frac{\mu}{\sigma}\right);
\end{gather}
the probability of voting against the proposal is
\begin{gather}\label{q}
q=1-p=\Pr(d_i<0)=\Fmusi(0)=1-F\left(\frac{\mu}{\sigma}\right)=F\left(-\frac{\mu}{\sigma}\right).
\end{gather}

According to the model, the probability that a participant abstains from voting is zero because the normal distribution is continuous.  Therefore, the voting of an individualist is the Bernoulli test with probability~$p$. Then, since the values $d_i$ are independent, the number of individualists voting for a proposal is distributed {\it binomially\/} with parameters $\lL$ (number of trials) and $p$ (success probability).  Therefore, the mean value and the variance of this distribution are, respectively, $p\lL$ and $pq\lL$.
}
\begin{tabular}{ll}
$\xi$                          &random variable with a finite first moment that generates capital gains\x{ and has a mean}\\
$\mu=\E(\xi)$                  &mean of $\xi$\\
$\sigma$                       &standard deviation of $\xi,$ where finite\\
$F(\cdot)\x{=\Fmusi(\cdot)}$   &cumulative distribution function (CDF) of $\xi$\\
$q=\Phii(0)$                    &$\Pr(\xi\le0)$\\
$p=1-q$                         &$\Pr(\xi  >0)$\\
$\mu^+=\E(\xi\ |\ \xi>0)$    &mean     positive value of $\xi,$ provided that $p>0$\\
$\mu^-=\E(\xi\ |\ \xi\le0)$  &mean non-positive value of $\xi,$ provided that $q>0$\\
$\hF{i}(\cdot)$                  &CDF of the average of $g_i>0$ independent variables with CDF $F(\cdot)$,\, $i\in\{1,2\}$\x{$k\in\N$}\\
\x{$\mathrm B(p\,|\,\alpha,\beta)$}
$\mathrm B_{\alpha,\beta}(\cdot)$ &CDF\x{ at $p$} of the Beta distribution with shape parameters $\alpha>0$ and $\beta>0$\\
$\Bi(\cdot\,|\,m,p)$      &CDF\x{ at $k$} of the binomial distribution with $m$ trials and success probability $p$\\
$\x{{m\choose i}}\chose m{i}$     &number of combinations from $m$ to $i$;\, $m\in\N$,\, $i\in\{0,\ldots,m\}$\\
\end{tabular}


\medskip\noindent
{\it Notation for the Gaussian gain generators $\Fmusi=\Nmusi,$ $\mu\in\R,$ $\sigma>0$}\\[.3ex]
\begin{tabular}{ll}
$N(\cdot)=\Nmusi(\cdot)$\hspace*{1.3em} & CDF of a normal variable with mean $\mu$ and 
                                  standard deviation $\sigma$\\
$\hN{i}(\cdot)$                  & CDF of the mean of $g_i$ independent variables 
                                  with distribution $\Nmusi,$ $i\in\{1,2\}$\\
$\fOl(\cdot)$                    & probability density function (PDF) of a normal 
                                  variable with $\mu=0$ and $\sigma=1$\\
$\tilde f=\fOl\!\left(\frac{\mu}{\sigma}\right)$ &\x{$\qquad$}auxiliary density constant\\
%
$\mu^-=\mu-\frac{\sigma\tilde f}q$&\x{$\qquad$}mean non-positive value for\x{ in the case of} $\Nmusi$\\ 
$\sigma_i=\frac\sigma{\sqrt{g_i}}$ &\x{$\qquad$}standard deviation of the average for Group $i,$ $\;i\in\{1,2\}$\\
$\mu_i=\frac\mu{\sigma_i}$        &\x{$\qquad$}``standardized'' mean for Group $i,$ $\;i\in\{1,2\}$ 
\end{tabular}
%

\section{Expected Capital Gains: General Results} 
\label{s:main}

\x{First, we introduce some additional notations for the theorems given below.}
The theorems presented below use the following notation: 
for $k\in\mathbb Z,$ $m\in\{0,1,2,\ldots\},$ and $p\in[0, 1],$\\
\eq{eq:Ppkm}{\hspace{-5.8em}
P_{k,m}^p=
\begin{cases}
                                                                                     1, & \phantom{-1\le }\;k<-1,\\
\sum_{i=k+1}^m\chose m{i}p^iq^{m-i} = 1-\Bi(k\,|\,m,p)\x{=
                                                             \mathrm B_{k+1,m-k}(p)},   &          -1\le  k<m,\\
                                                                                     0, & \phantom{-1\le }\;k\ge m.
\end{cases}
}

By a standard convention, the sum is equal to zero when the lower limit is greater than the upper one.

\subsection{The Voting Sample Lemma} \label{ss:lem}

\x{We now present the Voting Sample Lemma used in the proofs of the subsequent theorems.}
To facilitate the analysis, we introduce the following Voting Sample Lemma.
\x{ of Theorems~\ref{th:GenRes} and~\ref{th:GaussRes}} A special case of it\x{this lemma} was proved in \citet{Che06ARC}; a similar version is given by Theorem~3 in \citet{Malyshev21optimal}.

By a \emph{voting sample} of size $m>0$ with strict\x{ voting} threshold $k$ from a distribution $\Phii$ 
we mean a random vector\x{ of random variables}
\begin{gather}\label{eta}
\x{\symbfit}\bm{\eta}=(\eta_1,\ldots,\eta_m)=\left(\xi_1,\ldots,\xi_m\right)I({\bm\xi},k),
\end{gather}
where
${{\bm\xi}=(\xi_1,\ldots,\xi_m)}$ is a sample from the distribution $\Phii,$ 
\begin{gather}\label{vartheta}
I({\bm\xi},k)
=\left\{%
\begin{array}{ll}
    1, & \text{if\ } n^+({\bm\xi})>k,\\
    0, & \text{otherwise,}
\end{array}
\right.
\end{gather}
\begin{gather}\label{n^+}
n^+({\bm\xi})=\#\{i:\xi_i>0,\,i=1,\ldots,m\},
\end{gather}
and $\#X$ denotes the number of elements in a finite set~$X$.

The expectation $\E(\eta_i),\,$ $i=1,\ldots,m,$ will be called the \emph{mean value of the voting sample}~$\bm{\eta}$ and denoted by~$E^\Phii_{k,m}.$

\begin{lemma}\label{l1}
Let $\bm\eta$ 
be a voting sample of size $m$ with voting threshold $k$ from a distribution~$\Phii$ with $0<p<1$. 
Then
\begin{gather}\label{Mvot}
E^\Phii_{k,m}
=\mu^-P_{k,m}^p+(\mu-\mu^-)P_{k-1,m-1}^p,
\end{gather}
where $P_{k,m}^p$ is defined by~$\eqref{eq:Ppkm}$ and $p,\,\mu,$ and $\mu^-$ correspond to\x{ distribution} $\Phii.$

When $(k<m$ and $p=1)$ or $k<0,$ $E^\Phii_{k,m}=\mu$ holds, whereas $E^\Phii_{k,m}=0$ when $(k\ge0$ and $p=0)$ or $k\ge m$.
\end{lemma}

The proofs are given in Appendix A.

\subsection{General Expressions for the Expected Capital Gain}
\label{ss:GenRes}

\begin{theorem}\label{th:GenRes}
In the notation of Section {\ref{s:Nota}}, the Expected Capital Gain $($\ECG$)$ of an individualist in the\x{ three-component} $I|\G{1}|\G{2}$ society is
\eqss{
\notag
\Ei
&\;=\;E_{t,    \lL}^F           \hF{1}(0)            \hF{2}(0)
 + E_{t-g_1,\lL}^F    \bigl(1-\hF{1}(0)\bigr)       \hF{2}(0)\\
&\;+\;E_{t-g_2,\lL}^F           \hF{1}(0)     \bigl(1-\hF{2}(0)\bigr)
 + E_{t-g_1-g_2,\lL}^F\bigl(1-\hF{1}(0)\bigr)\bigl(1-\hF{2}(0)\bigr);
\label{e:ego}} 

the \ECG\ of a Group~1 member in this society is
\eqss{\notag
\Eg{1}
&\;=\;                     \mu\!\left(  \hF{2}(0)          P_{t,        \lL}^p
+                             \big(1-\hF{2}(0)\big)     P_{t-g_2,    \lL}^p\right)\\
&\;+\;E_{0,1}^{\hF{1}}\!\left(
                                     \hF{2}(0)     \big(P_{t-g_1,    \lL}^p-P_{t,    \lL}^p\big)
+                             \big(1-\hF{2}(0)\big)\big(P_{t-g_1-g_2,\lL}^p-P_{t-g_2,\lL}^p\big)\!\right)\!,\label{e:dgr1}
} 
where $p,\,\mu,$ and $\mu^-$ correspond to~$F,$ $P_{u,v}^p$ is defined by~$\eqref{eq:Ppkm},$ and $\hF{i}(0)=1$ whenever $g_i=0,$ $i\in\{1,2\}$. Each ECG formula applies when the corresponding category is non-empty.
\end{theorem}

The \ECG\ of a Group~2 member, $\Eg{2}$, is obtained from\x{ the expression} \eqref{e:dgr1} by interchanging the group indices 1 and~2.

\subsection{\x{Three-component Societies the}Expected Capital Gain in Gaussian Environments}\label{ss:GaussResf}

\begin{theorem}\label{th:GaussRes}
In the case of a Gaussian generator $\Nmusi,$
the \ECG\ of an individualist in the $I|\G{1}|\G{2}$ society is\x{is expressed as follows}
\eqss{\notag
\Ei
&\;=\;E_{t,    \lL}^N \NOl(-\mu\zaz{1})\NOl(-\mu\zaz{2})
 + E_{t-g_1,\lL}^N \NOl(\mu\zaz{1})\NOl(-\mu\zaz{2})\\
&\;+\;E_{t-g_2,\lL}^N \NOl(-\mu\zaz{1})\NOl(\mu\zaz{2})
 + E_{t-g_1-g_2,\lL}^N \NOl(\mu\zaz{1})\NOl(\mu\zaz{2}),
\label{e:egoN}
} 
where
\begin{gather}\label{e:vsN}
E_{k,\lL}^N
=\mu P_{k,\lL}^p+\frac{\sigma\tilde f}q\big(P_{k-1,\lL-1}^p-P_{k,\lL}^p\big),\quad k\in\mathbb Z,
\end{gather}
$\tilde f=\fOl\big(\frac{\mu}{\sigma}\big),$ $\mu_i={\frac\mu{\sigma_i}},$ $\sigma_i=\frac\sigma{\sqrt{g_i}},$ $i\in\{1,2\};\,$
$p,$ and $q$ correspond to 
$\Nmusi.$
\medskip

The \ECG\ of a Group~1 member in this society can be expressed as
\eqss{\notag
\!\!\!\Eg{1}
&=\mu\left(\NOl(-\mu\zaz{2})P_{t,\lL}^p+\NOl(\mu\zaz{2})P_{t-g_2,\lL}^p\right)
\\
\!&+\!\Big(\mu \NOl(\mu\zaz{1})\!+\!{\sigma_1}\fOl(\mu\zaz{1})\!\Big)\!
\left(
      \NOl(-\mu\zaz{2})\big(P_{t-g_1,    \lL}^p\!-\!P_{t,    \lL}^p\big)\!+\!
      \NOl( \mu\zaz{2})\big(P_{t-g_1-g_2,\lL}^p\!-\!P_{t-g_2,\lL}^p\big)\!\right)\!\xz.
\label{e:dgr1N}} 

The \ECG\ $\/ \Eg{2}$ of a Group~2 member results from \eqref{e:dgr1N} by interchanging the group indices $1$ and\/~$2.$
\end{theorem}

The proof of Theorem~\ref{th:GaussRes} reduces to the following Lemmas~\ref{l2} and~\ref{l3}. The quantities $\sigma_i$ and $\mu_i$ and Lemma~\ref{l3} apply only to non-empty groups. For an absent group, its vote must be omitted from the conditioning in \eqref{e:egoN} and \eqref{e:dgr1N}, while retaining---with a weight of 1---only the term corresponding to zero votes from that group.

\begin{lemma}\label{l2}
Let $\bm\eta$ be a voting sample of size $m$ with threshold $k$ from the distribution~$\Nmusi$. 
Then$,$ the mean value of the components of $\bm\eta$ is 
\begin{gather}\label{MvotN}
E_{k,m}^N
=\mu P_{k,m}^p+\frac{\sigma\tilde f}q\big(P_{k-1,m-1}^p-P_{k,m}^p\big),
\end{gather}
where $\tilde f=\fOl\!\left(\tfrac\mu\sigma\right)\!,$ while $p,$ and $q$ correspond to the distribution~$\Nmusi.$ 
\end{lemma}

\begin{lemma}\label{l3}
In the case of a Gaussian generator $\Fmusi=\Nmusi,$
it holds that
\eq{e:E01N}{
 E_{0,1}^{\hF{i}}=\mu \NOl(\mu_i)+\sigma_i\fOl(\mu_i),\quad i\in\{1,2\},
}
\eq{e:F01N}{
\hF{i}(0)=\hN{i}(0)=1-\NOl(\mu_i)=\NOl(-\mu_i),\quad i\in\{1,2\},
}
where $\tilde f=\fOl\big(\frac{\mu}{\sigma}\big),$ $\mu_i={\frac\mu{\sigma_i}},$ and $\sigma_i=\frac\sigma{\sqrt{g_i}},\,$ while $\NOl(\cdot)$ and $\fOl(\cdot)$ are the standard normal CDF and PDF$,$ respectively.
\end{lemma}

\subsection{Threshold-reflection Symmetry}

Voting thresholds also admit an institutional interpretation. Under a low threshold, a minority can secure
the adoption of a proposal without majority support. Such a rule favours initiative and changes to the
status quo; we call it \emph{liberal}. Under a high threshold, a minority can block a proposal even when
it is supported by a majority. Such a rule favours preservation of the status quo; we call it
\emph{conservative}. These terms refer to the balance between initiative and blocking power, rather
than to the political preferences of the agents. The distinction between the affirmative power of
minorities under submajority rules and their blocking power under supermajority rules is discussed,
in particular, by Vermeule (\citeyear{Vermeule004}).

In societies with coordinated groups, the two extreme non-degenerate thresholds admit interpretations beyond conventional voting procedures.
At $t=0$, each group or individualist can secure the acceptance of a proposal independently, whereas at $t=n-1$, each can veto it.
These rules thus model unilateral decision-making authority and mutual veto rights, respectively.
\begin{theorem}[Threshold-reflection symmetry]
\label{th:threshold-reflection}
Suppose that the gain generator $\xi$ has a continuous distribution symmetric about zero, and that society consists of individualists and disjoint utilitarian groups. For any fixed structure of society and any strict voting threshold $t\in\{-1,0,\ldots,n\},$ the ECG of every agent under threshold $t$ is equal to the agent's ECG under the reflected threshold\, $t'=n-1-t.$
\end{theorem}

Thus, the ECG of every category of agents, as well as the  societal ECG,
is symmetric as a function of $t$ with respect to $t=(n-1)/2.$
Moreover, the theorem reveals a quantitative counterpart of the duality between liberal and conservative voting rules.
Under the complementary thresholds $t$ and $n-1-t$, a coalition of $t+1$ agents has the power to secure
the adoption of a proposal in the former case and to block it in the latter. In a neutral symmetric
environment, the two rules yield identical ECGs for each category of agents, although their probabilities
of accepting a proposal sum to one. Thus, the opposite procedural orientations towards change and
preservation of the status quo are equivalent in terms of expected capital gains.

\textbf{Scale invariance of ECG comparisons.}
Multiplying all proposed capital increments by a positive constant leaves voting outcomes unchanged and multiplies all \ECG s by that
constant. Thus, for Gaussian gain generators, all \ECG\ comparisons depend on $\mu$ and $\sigma$ only through the ratio $\mu/\sigma$.
In particular, in a neutral Gaussian environment, these comparisons are independent of $\sigma>0$. The choice $\sigma=12$ in the figures for a neutral Gaussian environment therefore affects only the scale of capital gains, not the patterns of relative advantage or the incentives for transitions.

\textbf{ECG and pivotality.}
In a neutral Gaussian environment, consider a voting bloc of size $k$, meaning either a utilitarian group or, when $k=1$, an individualist. Let $P_k$ be the probability that the vote of this bloc is pivotal, i.e., that changing its vote changes the collective decision.

The total proposed gain $S_k$ of the bloc has distribution $N^{0,\sigma\sqrt{k}}$. When the bloc is pivotal, a proposal is accepted if $S_k>0$ and rejected otherwise. Hence the total realised gain of its members is\x{ $\max(S_k,0)$} $S_k\bm1_{\{S_k>0\}}$. Since pivotality is determined by the votes outside the bloc, it is independent of $S_k$. By symmetry among the bloc members and by \eqref{e:E01N} applied to the distribution $N^{0,\sigma/\sqrt{k}}$ of the average proposed gain $S_k/k$, the expected gain per member conditional on pivotality is
\eq{eq:pivot-member}{
\frac{\E[S_k\bm1_{\{S_k>0\}}]}{k}
=\frac{\sigma}{\sqrt{2\pi k}}.
}
When the bloc is not pivotal, the collective decision is independent of its members' proposed gains.
Since these gains have zero mean, this case contributes nothing to their \ECG. Thus, the \ECG\ of a bloc member is
\begin{equation}\label{eq:ECG-pivotality}
 e_k=\frac{\sigma P_k}{\sqrt{2\pi k}}.
\end{equation}
Thus, the performance of a bloc member depends on two factors: the bloc's probability of being pivotal, which is non-decreasing as it absorbs individualists, and the decreasing expected gain per member when the bloc determines the collective decision.

\section{Performance of\x{ Group and Individualists} Strategies in Single-Group Societies}\label{s:2compon}

\begin{figure}[!t]\centering 
\yy{\!%
\includegraphics[height=\wE]{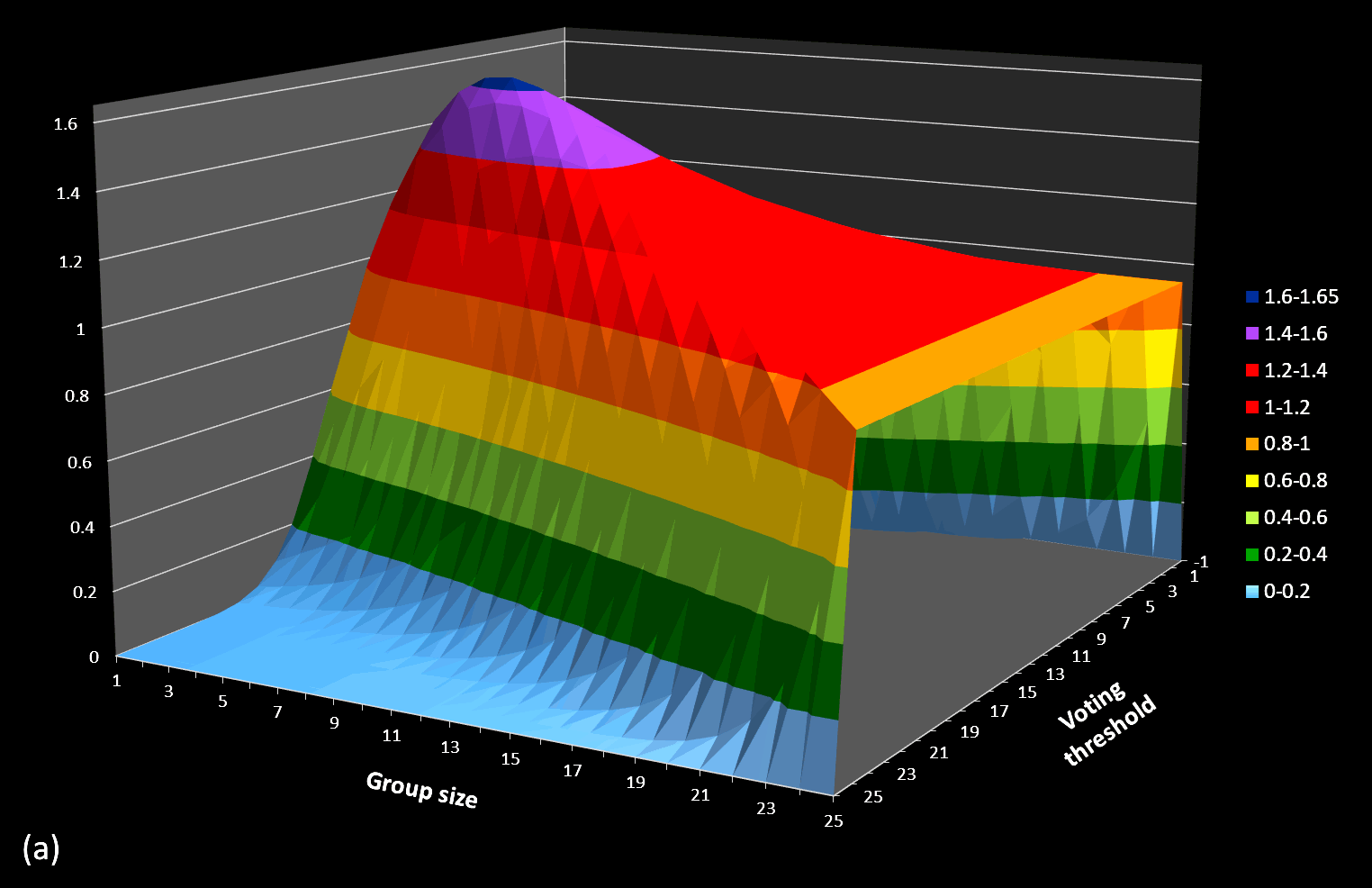}\xy\includegraphics[height=\wE]{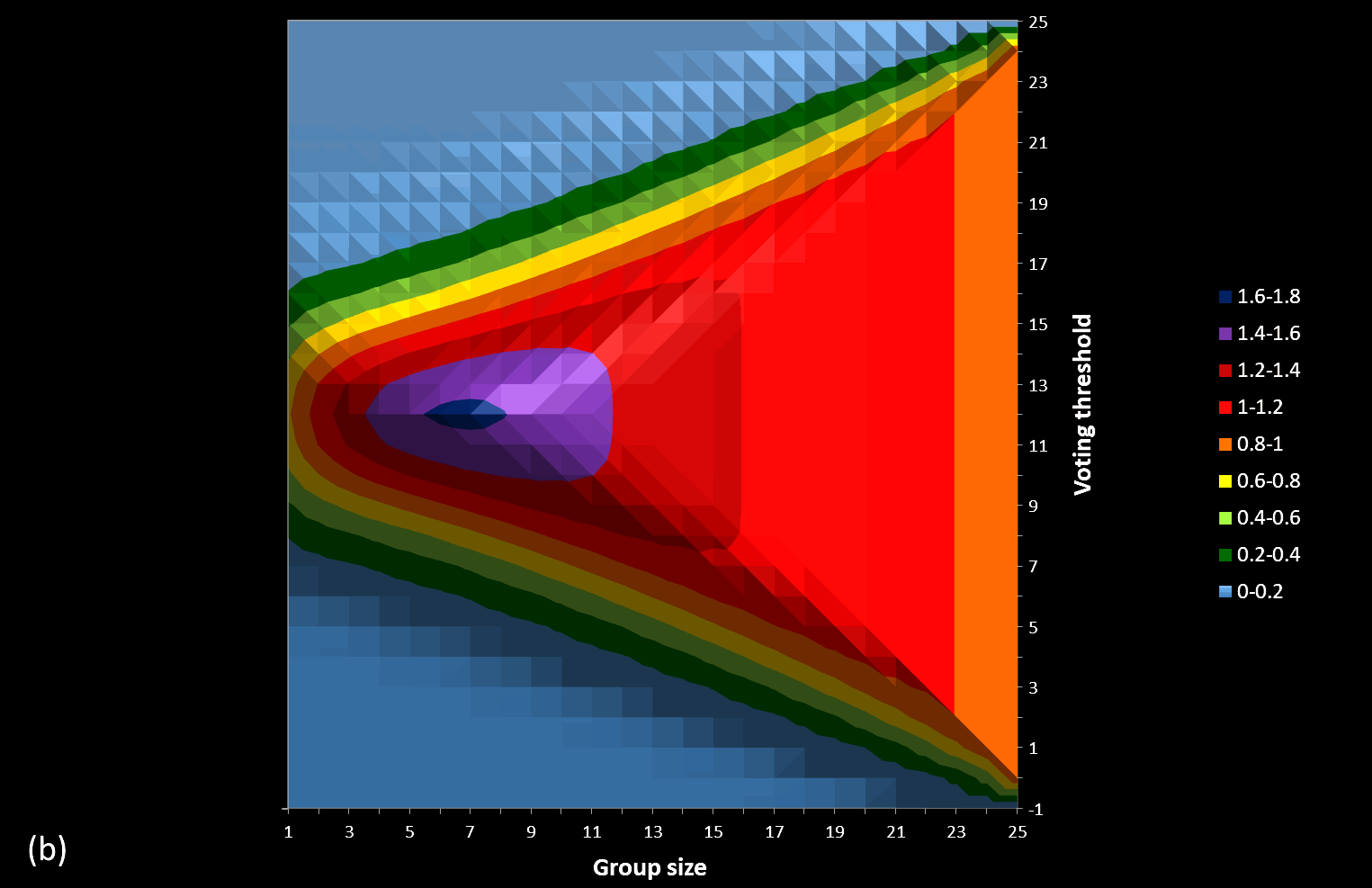}\\
\includegraphics[height=\wE]{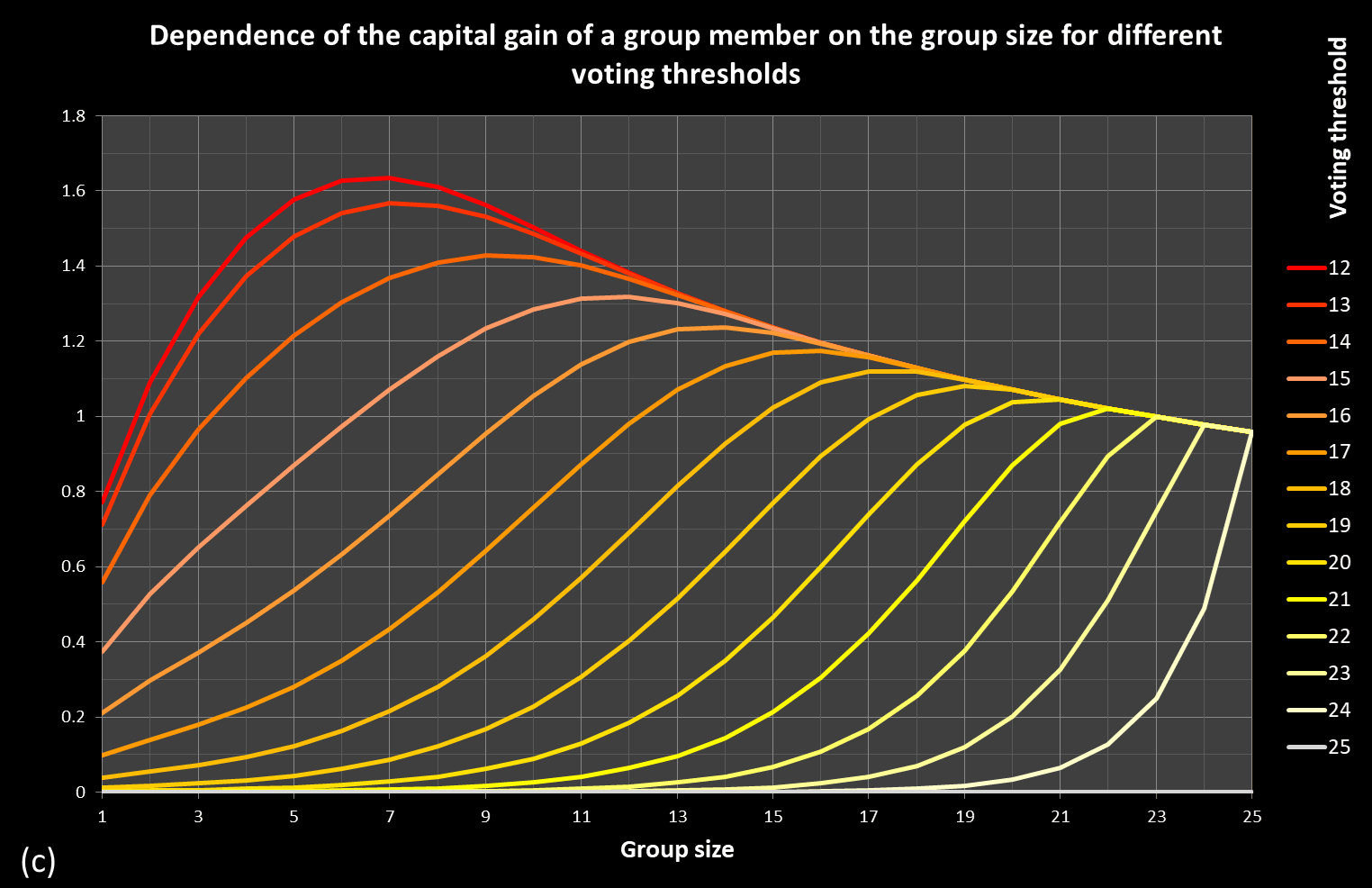}\xy\includegraphics[height=\wE]{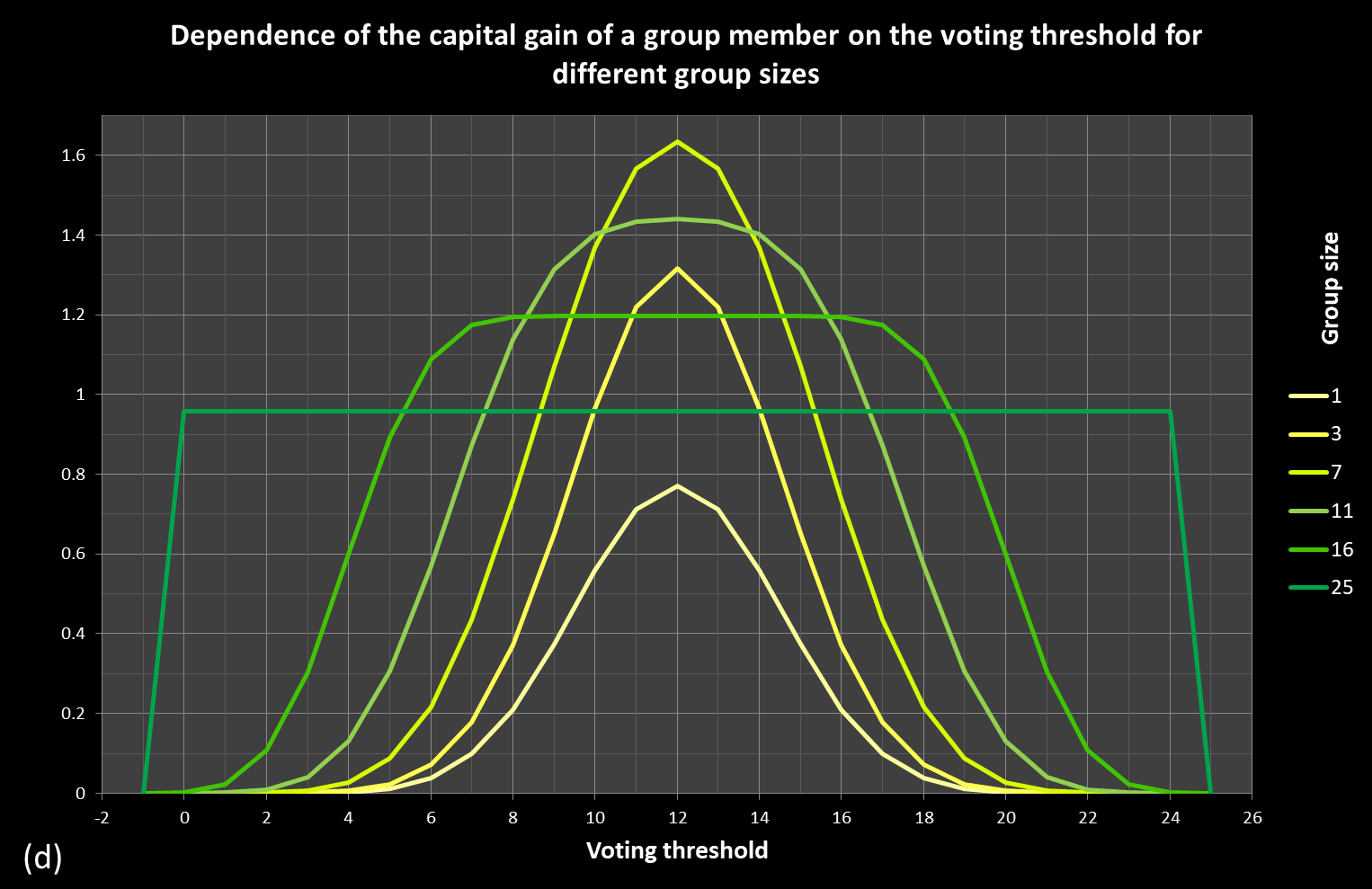}
}
\caption{Expected one-step capital gain (\ECG) of group members: $n=25$ agents; $I|G$ societies; $\NOlt.$ 
\label{fig:Group}}\end{figure}

\begin{figure}[!t]\centering 
\yy{\!%
\includegraphics[height=\wE]{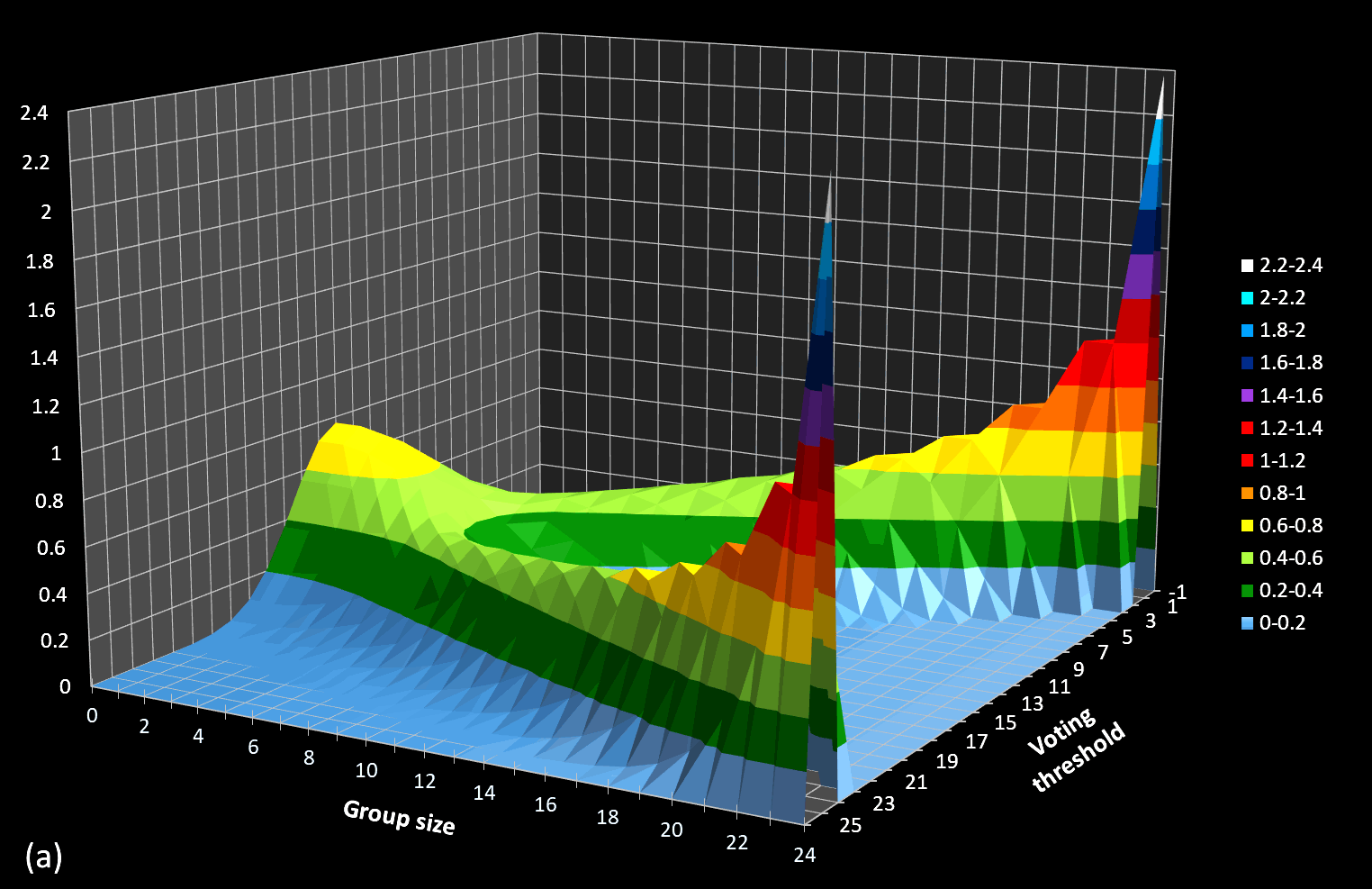}\xy\includegraphics[height=\wE]{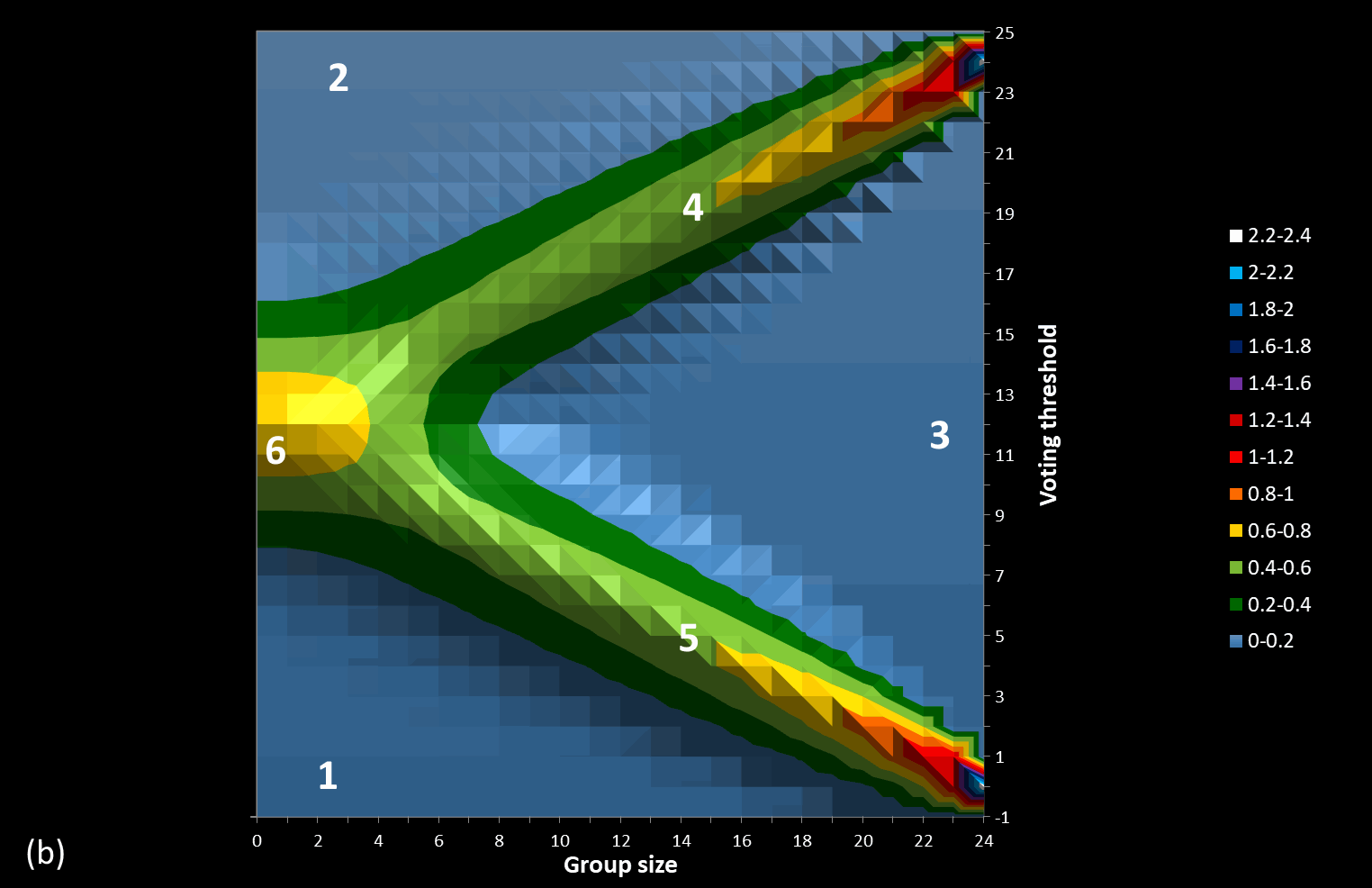}\\
\includegraphics[height=\wE]{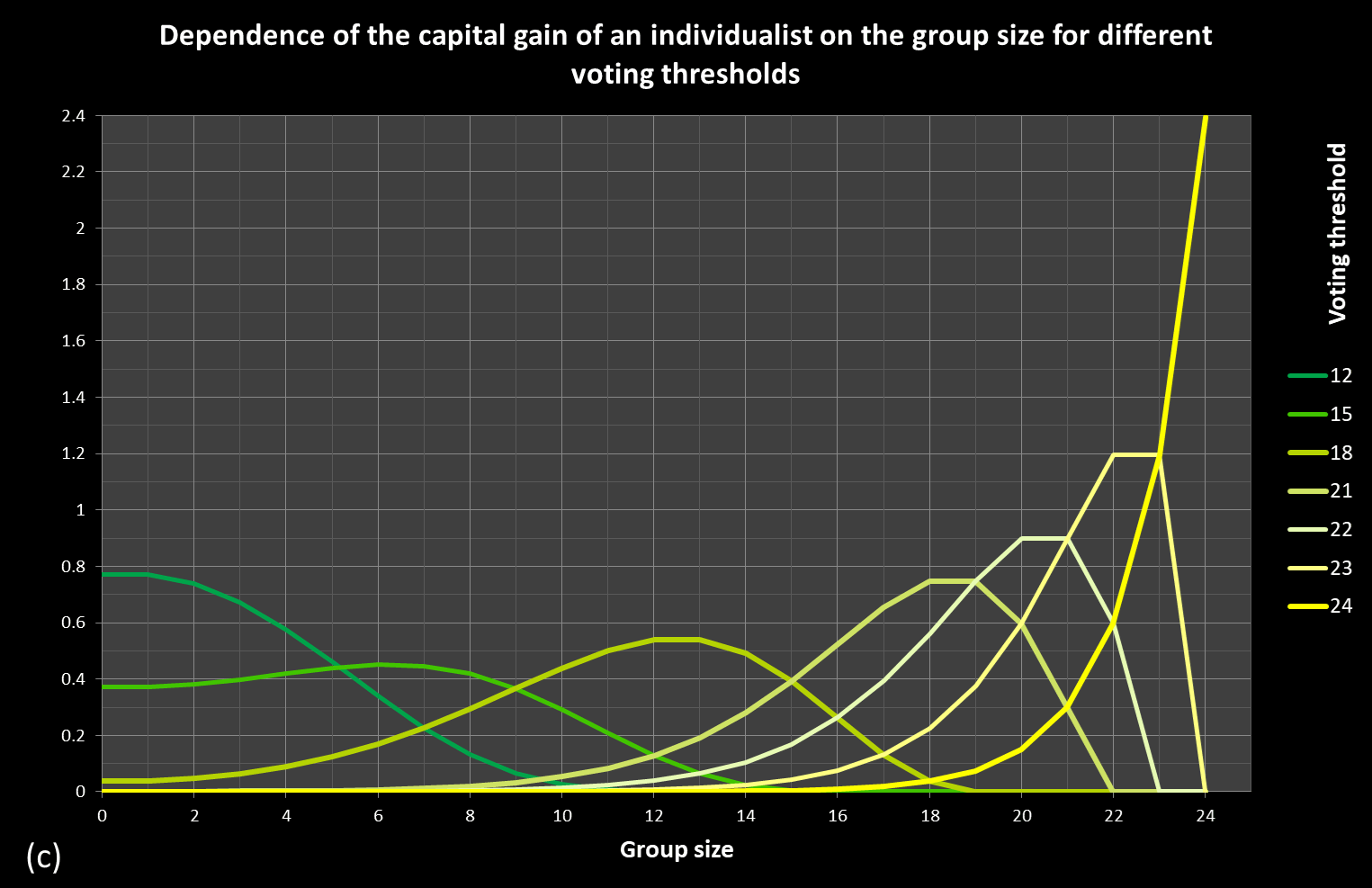}\xy\includegraphics[height=\wE]{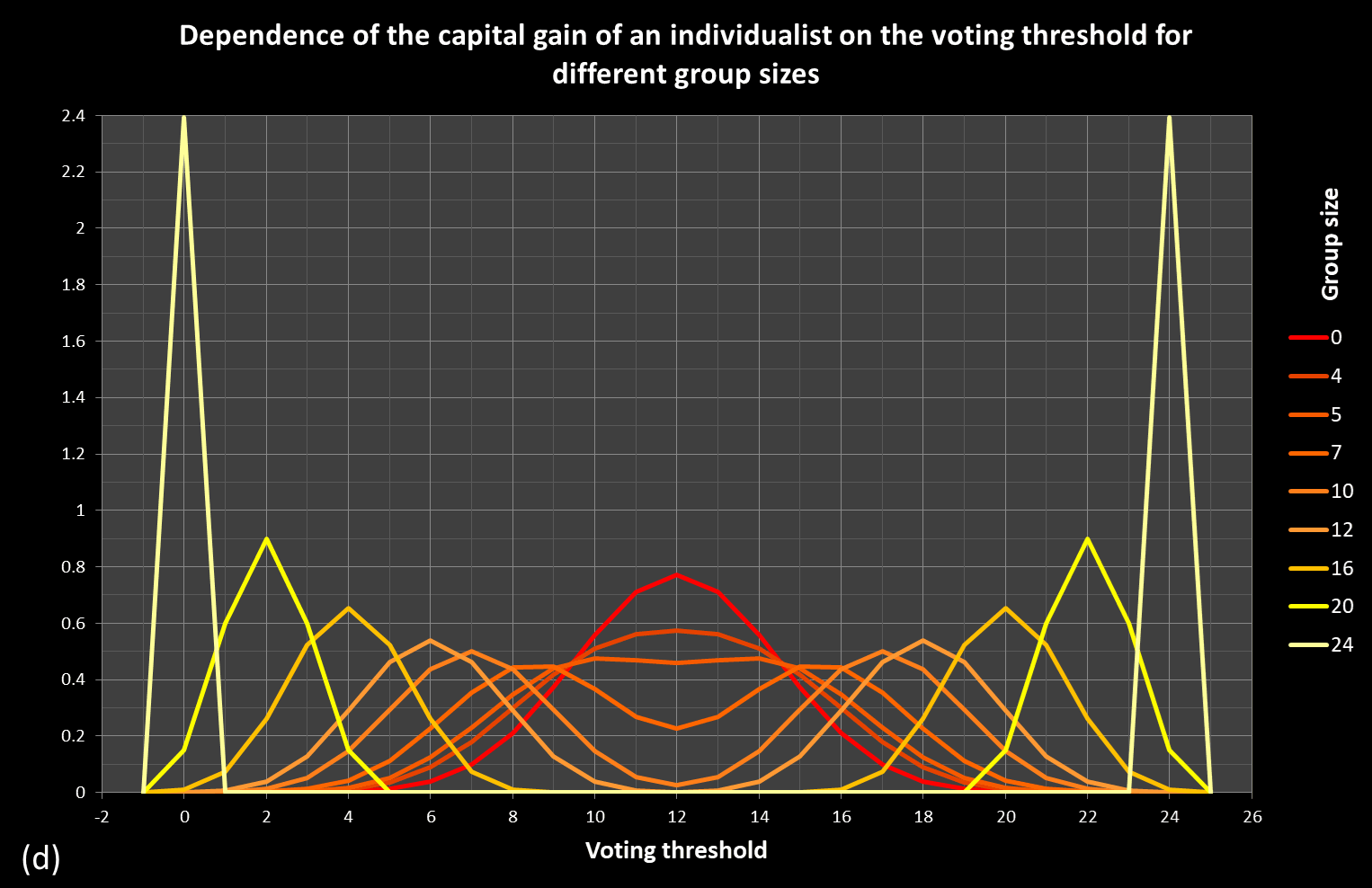}
}
\caption{\ECG\x{Expected one-step capital gain} of individualists: $n=25$ agents; $I|G$ societies; $\NOlt.$
\label{fig:Indi}}\end{figure}

Consider the $I|G$ societies\x{ of type} consisting of $\lL$ individualists\x{individualists} and $g_1\equiv g$ (as $g_2=0$) group members: $n=\lL+g.$
The performance of group members and 1-agents measured by the expected capital gain (\ECG) as functions of the group size $g$ and the\x{ strict} voting threshold $t$ is illustrated\x{ shown for $n=25$} in Figures~\ref{fig:Group} and \ref{fig:Indi}, respectively.

\textbf{Strategic equivalence of boundary states.}
\label{par:StrategicEquiv}
A utilitarian group consisting of a single agent follows exactly the same
voting strategy as an individualist. Thus, designating an individualist
as a singleton group or removing such a designation changes neither
the voting strategies nor the capital gains of any agent, regardless of
the voting threshold and the gain generator. In particular, the states
$(t,0)$ and $(t,1)$ in an $I|G$ society are strategically equivalent.

Although such states are represented separately in the diagrams for
the sake of uniformity, transitions between them merely change the
representation of a strategic configuration. We therefore allow these
neutral transitions as part of desirable paths, irrespective of the
institutional types of the groups involved.

Each figure shows (a)~a surface in $\R^3$ passing through the points $(t,g,\mbox{\ECG})$ with integer coordinates $t\in[-1;25]$ and $g\in[0;25]$, where the corresponding \ECG\ is defined; (b)~its top view along the \ECG\ axis, and its sections obtained by fixing\x{corresponding to} several values of: (c)~threshold~$t$ or (d)~group size~$g.$ 

\subsection{Group Agents}
\label{ss_GrAg}

For $n=25$, the overall maximum of a group member's \ECG\ is attained
at $g=7$ and $t=12$ (simple majority).
This interior optimum results from two competing effects:
as the group grows, its influence on collective decisions increases,
while its average gain from proposals it supports decreases owing to
the concentration of the group average around $\mu=0$ (see \eqref{eq:ECG-pivotality}).

\begin{theorem}[Asymptotically optimal group size]
\label{th:optimal-group-size}
Suppose that the gain generator $\xi$ has a continuous distribution
symmetric about zero, with finite positive variance $\sigma^2$.
Consider $I|G$ societies of $n$ agents under simple majority,
$t=\lfloor n/2\rfloor$. If $g_n$ maximises the \ECG\ of a group
member over all group sizes $1\le g\le n$, then
\[
g_n\sim c_*\sqrt n,
\]
where $c_*=1.399985\ldots$ is the unique positive solution of
\[
4c\fOl(c)=2\NOl(c)-1,
\]
and $\fOl$ and $\NOl$ are the standard normal PDF and CDF.
Thus, the optimal fraction of group members is asymptotically
$c_*/\sqrt n$.
\end{theorem}

As the group size moves away from the optimal size, the \ECG\ decreases monotonically. The dependence of the optimal\x{most advantageous} group size on the voting threshold is presented in Table~\ref{tab:ThreS}.

\renewcommand{\arraystretch}{1.0}
\begin{table}[ht]
  \centering
  \caption{Best group size for group members and for 1-agents; group size intervals where 1-agents are ahead of group agents:
  25 agents including one group; $N^{0,\sigma}$ gain generator.\x{ normal distribution; $\mu=0$.}}\label{tab:ThreS}
    \begin{tabular}{lcccccccccccc}
   \hline
  Threshold,                    $t$\! &\!11--13\! &\!10, 14\! &\!9, 15\! &\!8, 16\! &7, 17\! &6, 18\! &5, 19\! &4, 20\! &3, 21\! &2, 22\! & 1, 23\! &0, 24$\mathstrut^{\mathstrut}$\\
  \hline
  Best group size\\ for the group       &7       &9       &12    &14    &16    &17    &19    &21    &22    &23    &24    &25\\
  Best group size\\ for 1-agents      \!&0, 1  \!&0, 1  \!&6   \!&8  \!&10, 11\!&12, 13\!&14, 15\!&16, 17\!&18, 19\!&20, 21\!&22, 23\!&24\\
  1-agents surpass\x{outpace outrun}\\group agents\\
  when $g\in$                          &$\varnothing$&$\varnothing$&$\varnothing$&$\varnothing$&$\varnothing$&[5, 9]&[3, 13]&\![2, 16]\!&\![2, 19]\!&\![2, 21]\!&\![2, 23]\!&\![2, 24]\!\\
  \hline
\end{tabular}
\end{table}

\begin{figure}[!t]\centering 
\yy{
\includegraphics[height=\wF]{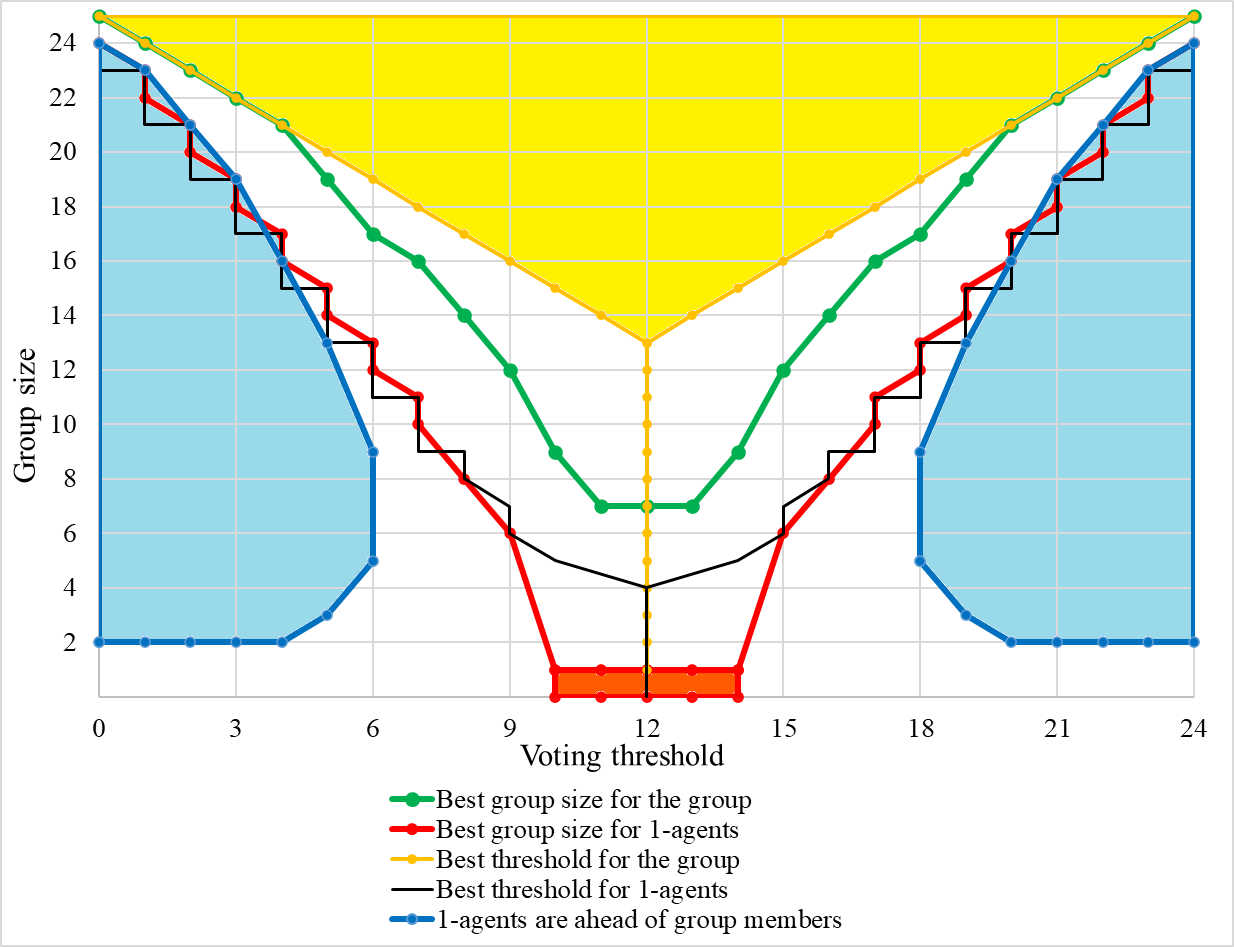}
}
\caption{Best values of the group size for group agents (green) or for individualists (red) at each voting threshold; best values of the voting threshold for group agents (yellow) or for 1-agents (black) at each group size; areas where 1-agents are ahead of group members%
\x{ in terms of \ECG\ and optimum \ECG\ of 1-agents and group members in terms of number/threshold at a fixed threshold/number. 25 participants}: $I|G$ societies; normal distribution; $\mu=0$.\label{fig:Ahead}}\end{figure}

For the group, the optimal voting rule is always simple majority. However, if $g>13$ then the range of optimal voting thresholds extends to $t\in[25-g,g-1],$ where $25-g=\lL$: under such voting rules, majority decisions coincide with group opinions. The best voting thresholds and group sizes for group members and 1-agents\x{ at each group size} are shown in Figure~\ref{fig:Ahead}.

When the voting threshold moves away from the optimal one, the \ECG\ of a group member drops to almost zero. 
For $1\le g\le25$, the ratio of a group member's ECG at simple majority to that at either extreme non-degenerate threshold is $2^\ell\Pr(12-g<K\le12)$, where $K\sim\Bi(\ell,1/2)$. It equals $2^\ell$ for $g>12$ and is smaller for $g\le12$.

\begin{proposition}
\label{prop:group-extreme-thresholds}
Suppose that the gain generator $\xi$ has a continuous distribution symmetric about zero, and consider an $I|G$ society with $\ell$ individualists and a group of size $g>\ell$.

The \ECG\ of a group member is the same for all voting thresholds
$t\in[\ell,g-1]$ and is $2^\ell$ times its value at either extreme threshold\tu:
\[
\E(d^{\rm gr}\mid t)
=
2^\ell\E(d^{\rm gr}\mid t=0)
=
2^\ell\E(d^{\rm gr}\mid t=n-1),
\qquad \ell\le t\le g-1.
\]
\end{proposition}

\subsection{Individualists}
\label{ss_InAg}

The \ECG\ surface of individualists shown in Figure~\ref{fig:Indi} features two symmetrical connected\x{ relative to the plane $t=12$} ``mountain ranges'' (in what follows, also ``ridges''). They have high peaks\x{ maximum \ECG\ is achieved} when $g=24$ (just one 1-agent) while $t=24$ or $t=0$. In these peaks, the individualist's vote is sufficient to block\x{ the acceptance of proposals that are unfavourable for them, or to accept any favourable proposal} or accept any proposal, respectively.
The height of the peaks is the maximum \ECG\ over both categories of agents in all societies with $25$ agents.
\begin{proposition}
\label{prop:individualist-extreme-thresholds}
Suppose that the gain generator $\xi$ has a continuous distribution
symmetric about zero. In an $I|G$ society with $\ell\ge1$ individualists and a nonempty group, the \ECG\ of an individualist
under either threshold $t=0$ or $t=n-1$ is
\[
\E(d^{\rm ind}\mid t=0)
=
\E(d^{\rm ind}\mid t=n-1)
=
2^{-\ell}\E\bigl(\xi\,\bm1_{\{\xi>0\}}\bigr).
\]
\end{proposition}

Thus, at $t\in\{0,n-1\}$, the individualist's \ECG\ is halved whenever the number of individualists increases by one, as long as the group remains nonempty. 
For Gaussian generators with $\mu=0$, we have
\[
\E(d^{\rm ind}\mid t=0)
=\E(d^{\rm ind}\mid t=n-1)
=\frac{\sigma}{2^\ell\sqrt{2\pi}}.
\]

\begin{proposition}[A benefit of environmental deterioration]\label{prop:better-worse}
Consider an $I|G$ society with voting threshold $t=0$ and a single 1-agent in Gaussian environments with fixed~$\sigma$.
A sufficiently small decrease in $\mu$ from zero increases the ECG of the 1-agent if and only if $n\ge24$.
\end{proposition}

\begin{proof}
The probabilities of a\x{ proposal being supported} positive vote by the 1-agent and the group are $p=\NOl(\mu/\sigma)$ and $p_G=$ $\NOl(\mu\sqrt{g}/\sigma),$ respectively, where $g=n-1$ is the group size. Since a proposal is accepted if either votes in favour, the ECG of the 1-agent is
\[
 e(\mu)=p_G\mu+(1-p_G)A(\mu), \quad\text{where}\quad
 A(\mu)=\sigma\fOl(\mu/\sigma)+\mu p.
\]
Using $A'(\mu)=p$, we obtain
\[
e'(0)=\frac34-\frac{\sqrt{g}}{2\pi}.
\]
This derivative is negative if and only if
$g>9\pi^2/4\approx22.2066$, i.e., $n\ge24$.
\end{proof}

The mechanism behind this seemingly paradoxical effect is that, as the environment deteriorates, the group becomes less likely
to impose proposals detrimental to the 1-agent, while the latter retains the ability to secure the acceptance of personally
beneficial proposals. With a sufficiently large group, the former effect initially outweighs the declining quality of proposals.
For $n=25$ and $\sigma=12$, the resulting local maximum of the
1-agent's ECG is attained at $\mu\approx-3.2163$ and exceeds
its value in the neutral environment by about 14\%.

An institutional interpretation of this configuration is a society with two centres of decision-making: an organised citizenry pursuing its
aggregate interests and a leader pursuing personal interests, either of whom can implement a proposal independently of the other.
The proposition then illustrates how a deteriorating environment can benefit the leader by reducing the activity of the other decision-making centre.

Returning to the neutral environment, in addition to the peaks, the \ECG\ surface of 1-agents has a local maximum in a fully atomised society $(g\in\{0,1\})$ under simple majority ($t=12$).

Interestingly, the group size $g=7$, at which group members attain their overall maximum \ECG, also minimises the maximum \ECG\ attainable by individualists over voting thresholds. For this group size, their \ECG\ is maximised at $t=9$ and $t=15$, where it is almost twice their \ECG\ under simple majority.

Thus, individualists benefit most from being a small minority under very low or very high voting thresholds (the ridges marked 4 and 5
in Figure~\ref{fig:Indi}). The local maximum in a purely individualistic society under simple majority is lower. Elsewhere, the individualists' \ECG\ is either zero (Region~3) or relatively small (Regions 1 and~2).

\subsection{Comparing Group and Individualists} 
\label{ss_CompIG}

The\x{ indicated} maximum \ECG\ of a group member is $68\%$ of the highest \ECG\ of 1-agents (the ``peaks'' in Figure~\ref{fig:Indi}). On the other hand, under a simple majority, this maximum is $2.1$ times higher than the \ECG\ in a society of 25 1-agents and $1.7$ times higher than that in the single-group society without 1-agents.
Thus, a group member in a mixed society can achieve a substantially higher \ECG\ than an agent in either homogeneous society, although the highest individualist \ECG\ is even greater.

\begin{figure}[!t]\centering 
\yy{
\includegraphics[height=\wF]{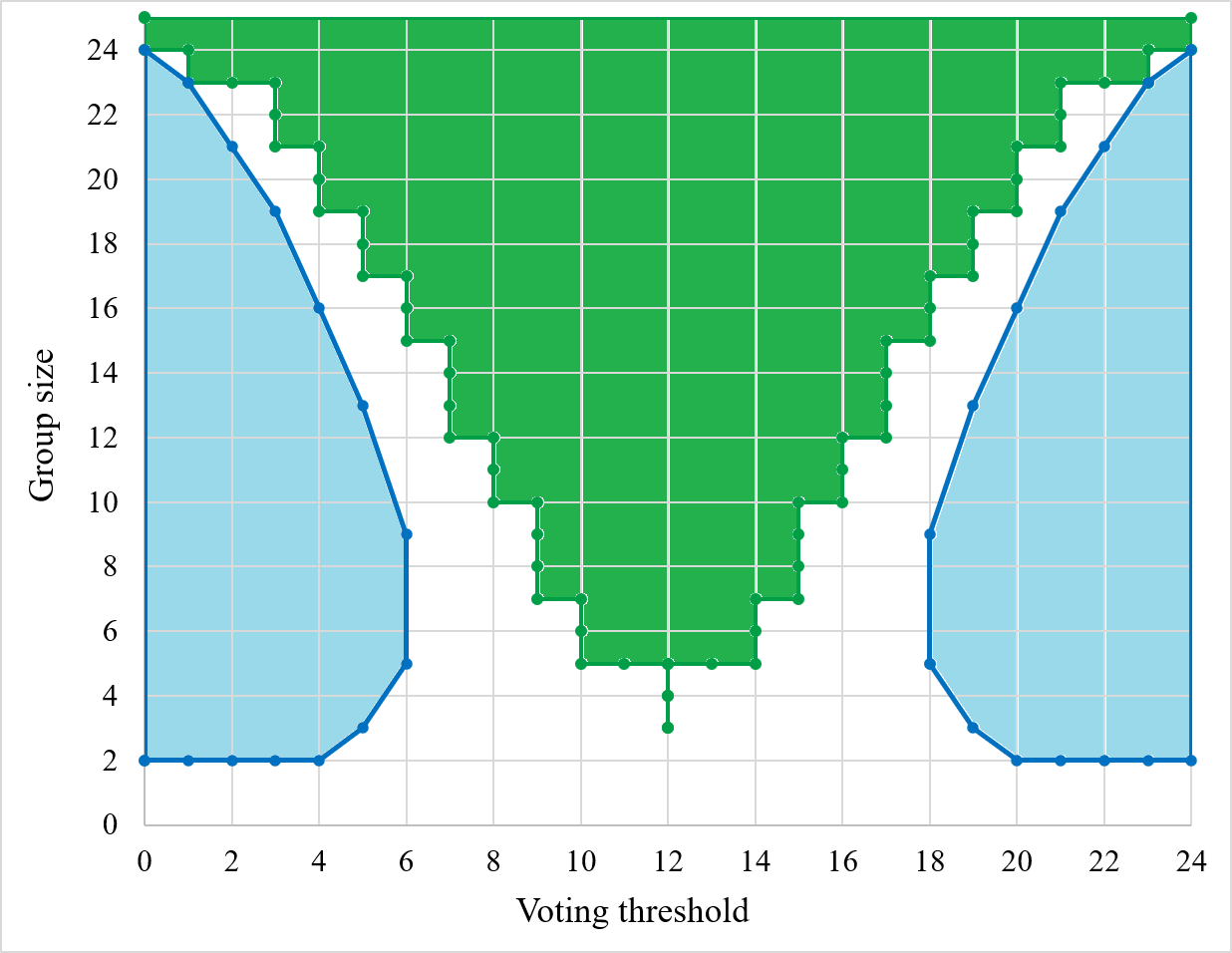}
}
\caption{25-Pareto set of societies for the $N^{0,\sigma}$ \x{gain }generator (green);
regions where 1-agents surpass\x{have a higher \ECG\ than} group members (blue).
\label{fig:Pareto}}\end{figure}

These comparisons concern the gains of particular categories of agents, rather than the welfare of society as a whole. The societal \ECG\ provides
an aggregate measure, but a higher value may conceal losses for a majority of agents. Pareto dominance offers a more demanding criterion for
comparing societies.
Let us say that \emph{society A dominates society~B} if for some bijection between the sets of agents of societies A and B, each agent in A has an \ECG\ no lower, and at least one higher, than the corresponding agent in~B. Clearly, this is a kind of Pareto domination. The set of undominated societies with $n$ agents\x{under consideration} (consisting of 1-agents and at most one group) can\x{will} be called the \emph{$n$-Pareto set}.
Figure~\ref{fig:Pareto} presents the 25-Pareto set in green. 

There is no Pareto society without a group: such societies are dominated by the clique-like society without 1-agents. The group strategy in the latter society is in fact cooperative. Voting results in the clique-like societies are independent of $t\in[0,24]$ since all agents vote in the same way.

\begin{example}\label{ex:pareto-inverse}
Among the societies where 1-agents have a higher \ECG\ than group members (blue in Figure~\ref{fig:Pareto}), only four societies, i.e., those with $(t,g)\in\{(0,24),(24,24),(1,23),(23,23)\},$ are Pareto ones. For example, the society with $(t,g)=(1,22),$ where the \ECG\ of each of three 1-agents is 2.3 times greater than that of a group member, is dominated by the ``group-inverse'' Pareto society $(t,g)=(12,3)$ in which the {\ECG}s in a
small and large ``factions'' are greater than that of the small and large categories of the $(t,g)=(1,22)$ society by 1.1 and 1.3 times, respectively. \end{example}

Thus, although individualists outperform group members in many $I|G$ societies, almost all such societies are Pareto-dominated by other configurations.
Several examples of 25-Pareto societies (including those mentioned above) are given in Table~\ref{tab:ExPar}. Note that if in society A the \ECG\ of both 1-agents and group members is higher than that in society B, this does not imply that A dominates~B. Indeed, if in B both the rich and the poor are poorer on average than in A, it cannot be concluded that B as a whole is poorer, since in B almost everyone can be rich, while in A, almost everyone can be poor.

\renewcommand{\arraystretch}{1.3}\begin{table}[ht]
  \centering
  \caption{Examples of societies belonging to the 25-Pareto set with the $\NOlt$ generator.}\label{tab:ExPar}
    \begin{tabular}{lcccccccccc}
   \hline
  Group size, $g$    &\x{5}3     &7     &\x{15}13    &25    &24      &23      &23      &15      &12      &10\\
  Voting
  threshold, $t$\!\!\!\!
                     &\!12\!&\!12\!&\!12\!&\!12\!&\!0;\,24\!&\!1;\,23\!&\!3;\,21\!&\!6;\,18\!&\!9;\,15\!&9;\,15\\
  \hline
Group member's \ECG\!\!\!\!
                    &\!\x{1.578}1.317\!&\!1.635\!&\!\x{1.236}1.328\!
                                                     &\!0.957\!&\!0.489\!&\!0.749\!&\!0.998\!&\!1.024\!&\!1.318\!&\!1.285\\
1-agent's \ECG\!&\!\x{0.460}0.671\!&\!0.226\!&\!0    &\!$-$\! &\!2.394\!&\!1.197&\!0    \!&\!0.393\!&\!0.129\!&\!0.292\\
Societal \ECG\!&\!0.749\!&\!0.621\!&\!0.690\!&\!0.957\!&\!0.565\!&\!0.785\!&\!0.918\!&\!0.771\!&\!0.700\!&\!0.690\\
  \hline
\end{tabular}
\end{table}

\begin{figure}[!t]\centering 
\yy{\!%
\includegraphics[height=\wE]{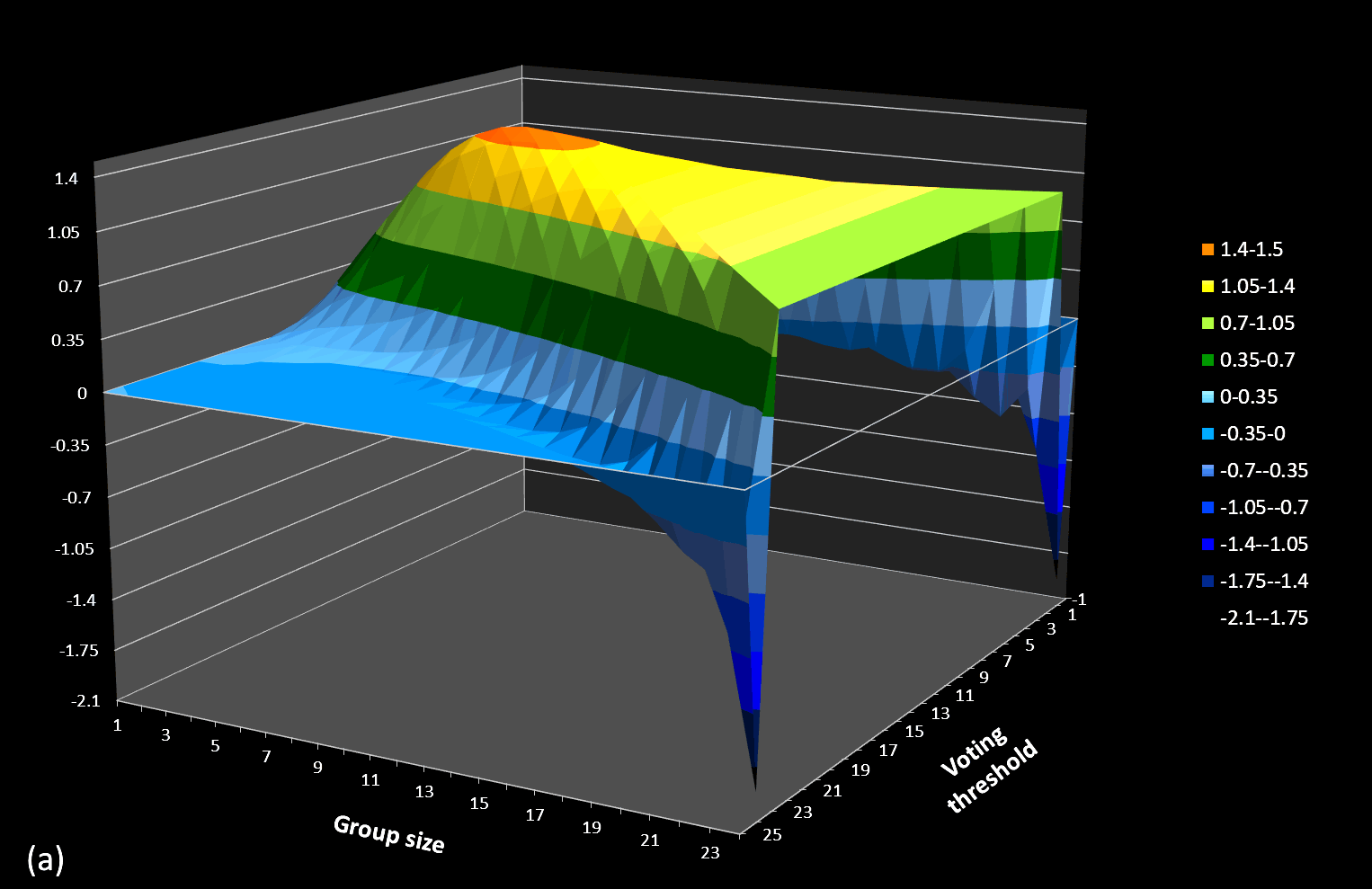}\xy\includegraphics[height=\wE]{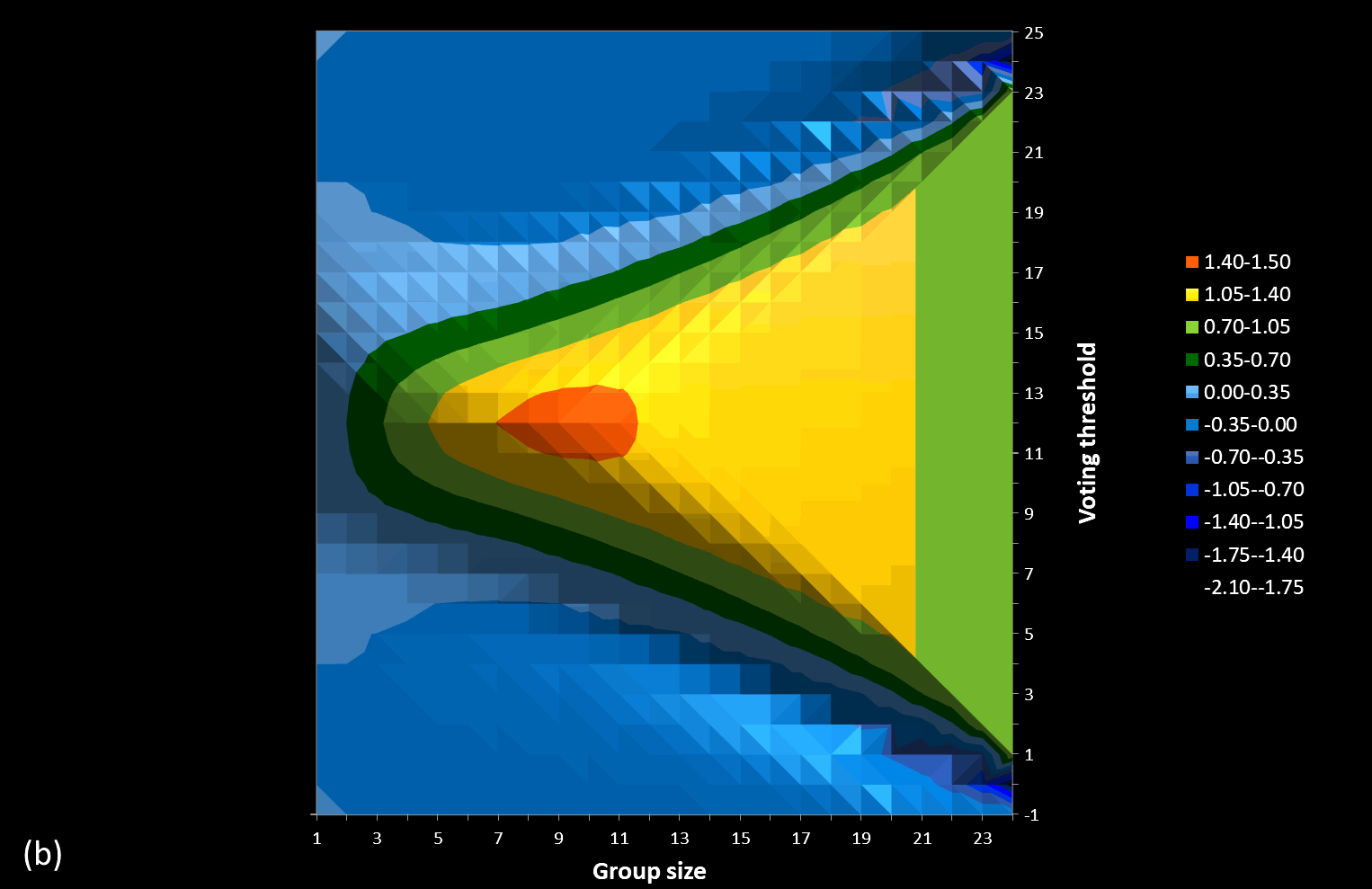}\\
\includegraphics[height=\wE]{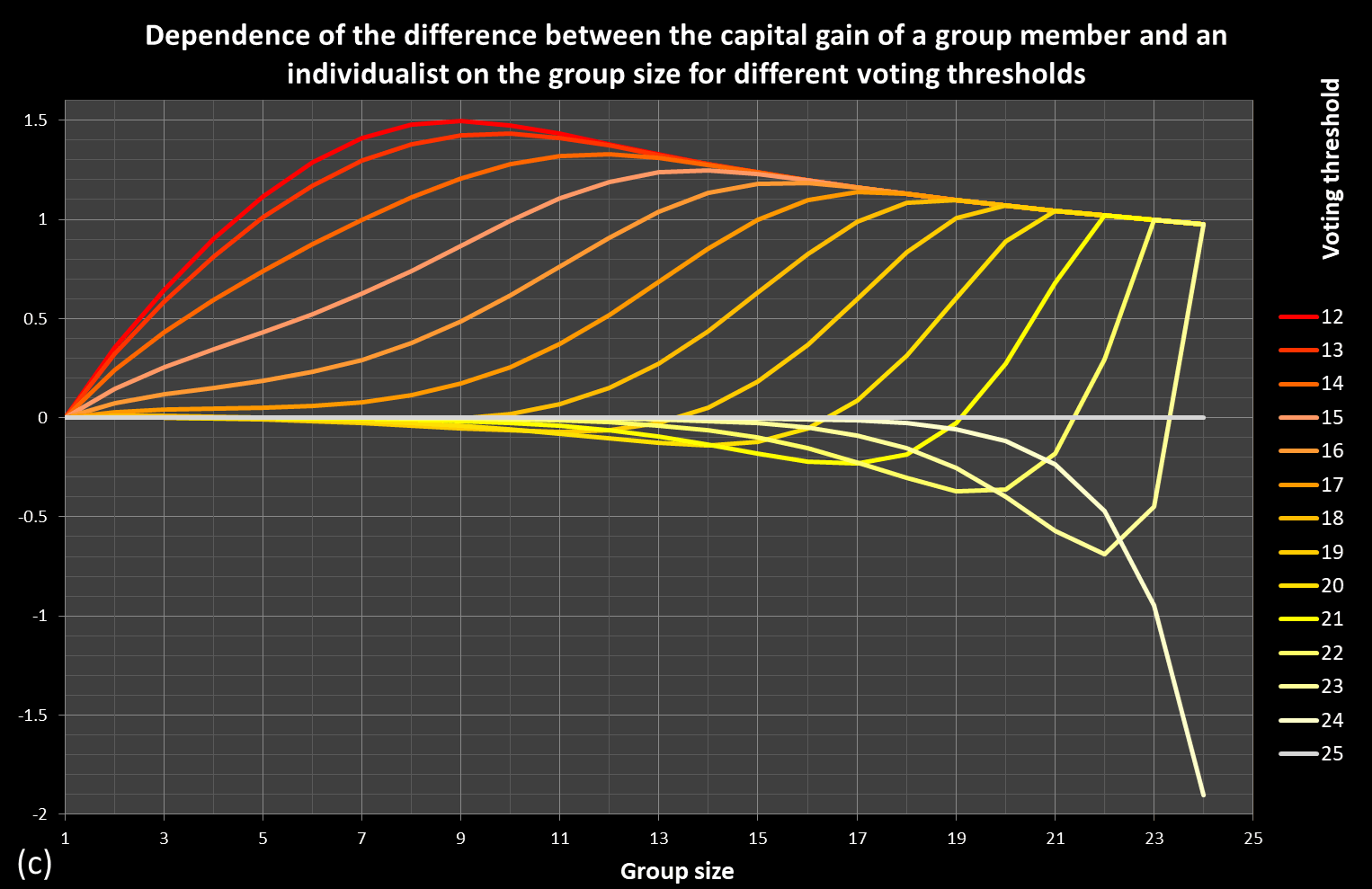}\xy\includegraphics[height=\wE]{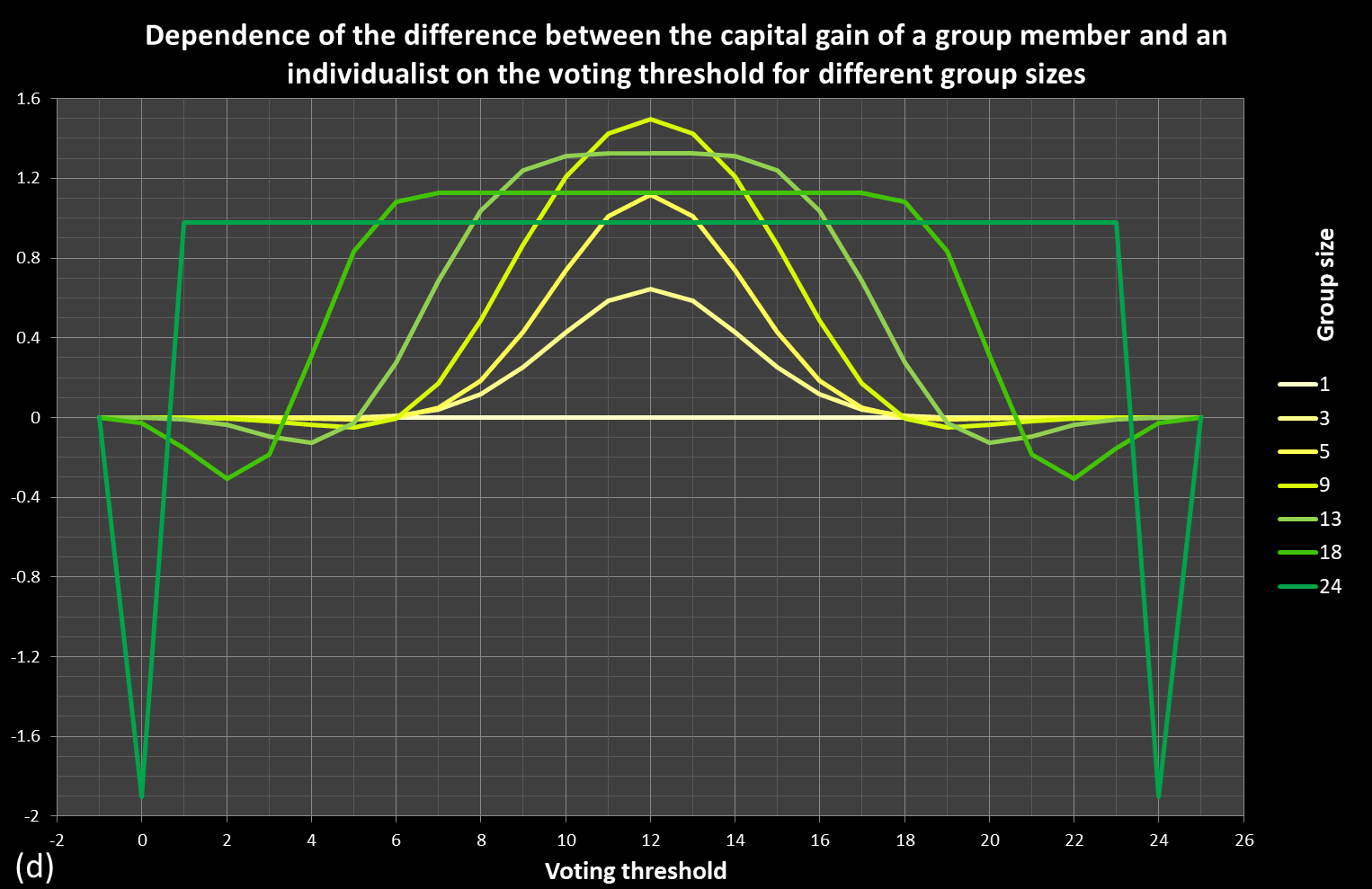}
}
\caption{Difference between the \ECG\ of a group member and an individualist: $n=25$ agents; $I|G$ societies; $\NOlt.$
\label{fig:Differ}}\end{figure}

It is instructive to consider the difference between the \ECG\ of a group member and a $1$-agent (Figure~\ref{fig:Differ}).
Due to the following corollary, this difference has a fairly compact analytical form.

\begin{corollary}
With the $\Nmusi$ gain generator and the notation of Section~{\ref{s:Nota},} the difference between the \ECG\ of a group member and a $1$-agent is expressed as follows\/$\/:$
\eqs{
\Eg{}-\Ei
&\;=\;\tfrac{\sigma\tilde f}{q}\xz\left(\xzz\bigl(P_{t-g,\lL}^p-P_{t,\lL}^p\bigr)\left(\tfrac{q}{\sqrt{g}\tilde f}\fOl\msg+
                                                                          \NOl\xz\msg\xzz\right)\right.\\
&\;-\;                               (P_{t-g-1,\lL-1}^p-P_{t-1,\lL-1}^p)       \NOl\xz\msg
                                 -\bigl(P_{t  -1,\lL-1}^p-P_{t  ,\lL}^p\bigr)\xzz\Bigr).
}
\end{corollary}

For \(n=25\), this difference is strictly positive for every \(2\le g\le24\) whenever $t\in[7,17]$ (Figure~\ref{fig:Differ}): in all such societies, it is more beneficial to belong to a group. As $t$ moves away from the segment $[7,17]$, the range of group sizes at which it is more beneficial to be an individualist, expands. These ranges are shown in blue in Figures~\ref{fig:Ahead} and~\ref{fig:Pareto}.

What happens to the segment of universal group advantage\x{absolute group superiority} as $n\to\infty$?
\begin{theorem}[Two-thirds power law for universal group advantage]
\label{th:group-advantage-asymptotics}
Consider $I|G$ societies with $n$ agents under the neutral Gaussian
gain generator $N^{0,\sigma}$. Put
\[
a_*=\left(\frac{27}{32}\right)^{1/3}.
\]
For every $\varepsilon\in(0,a_*)$ and all sufficiently large $n$,
the following assertions hold:
\begin{enumerate}
\item Group members have a higher \ECG\ than individualists
for every group size $2\le g\le n-1$ at every integer threshold
satisfying
\[
\left|t-\frac{n-1}{2}\right|
\le (a_*-\varepsilon)n^{2/3}.
\]
\item There exists a group size $g$ such that individualists have
a higher \ECG\ than group members at every integer threshold
$t\in[0,n-1]$ satisfying
\[
\left|t-\frac{n-1}{2}\right|
\ge (a_*+\varepsilon)n^{2/3}.
\]
In particular, one can take $g=\lfloor(n/2)^{2/3}\rfloor$.
\end{enumerate}
\end{theorem}
Thus, the number $W_n$ of integer thresholds at which group members
outperform individualists for every group size $2\le g\le n-1$
satisfies
\[
W_n\sim 2\left(\frac{27}{32}\right)^{1/3}n^{2/3}.
\]
In particular, the proportion of such thresholds vanishes
at the rate $n^{-1/3}$.

At thresholds close to either extreme, 1-agents outperform group members for most group sizes.
Their superiority is most noticeable where the surface of the 1-agents' \ECG\ has ``peaks'', i.e. in those parts of Regions~4 and~5 where the votes of a small number of 1-agents are sufficient to accept or reject proposals\x{ that are beneficial or block proposals that are unfavourable for them}.
In turn, a group member has the greatest superiority over a $1$-agent when $g=9$ (36\% of society) under\x{ and the rule is} a simple majority.
The same point delivers a local minimum to the societal ECG, which we analyse in the next subsection.

\begin{figure}[!t]\centering 
\yy{\!%
\includegraphics[height=\wE]{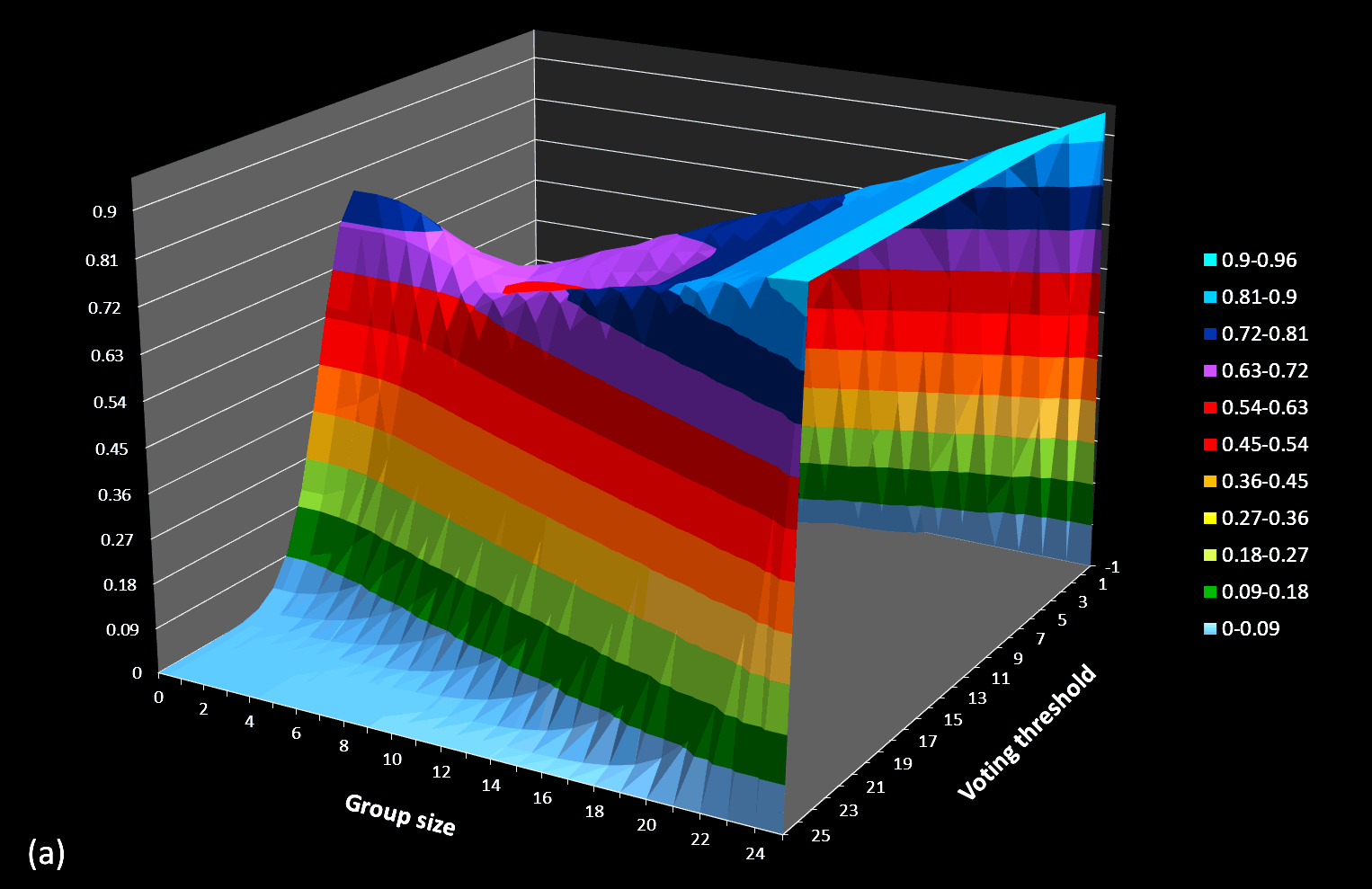}\xy\includegraphics[height=\wE]{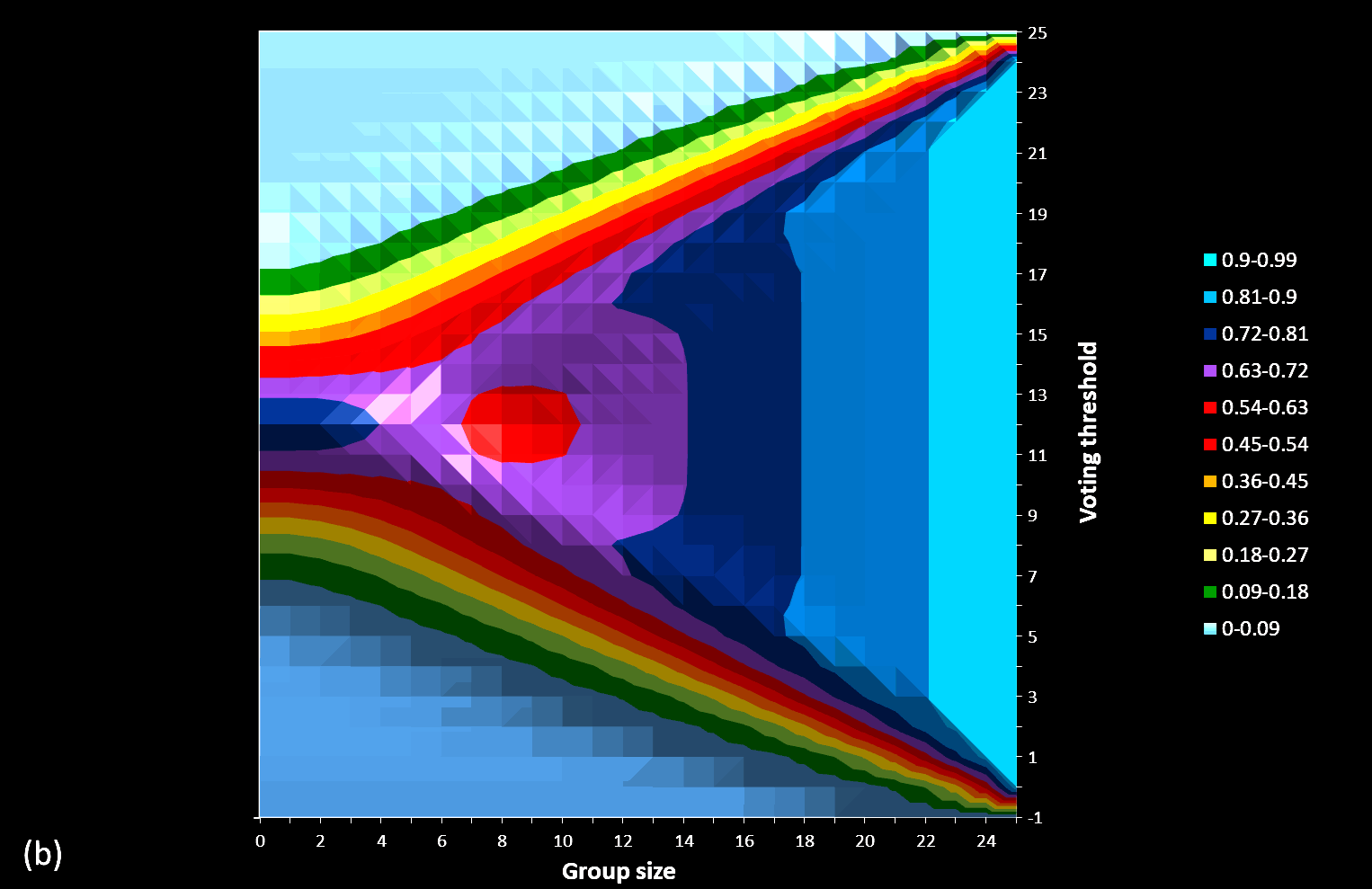}\\
\includegraphics[height=\wE]{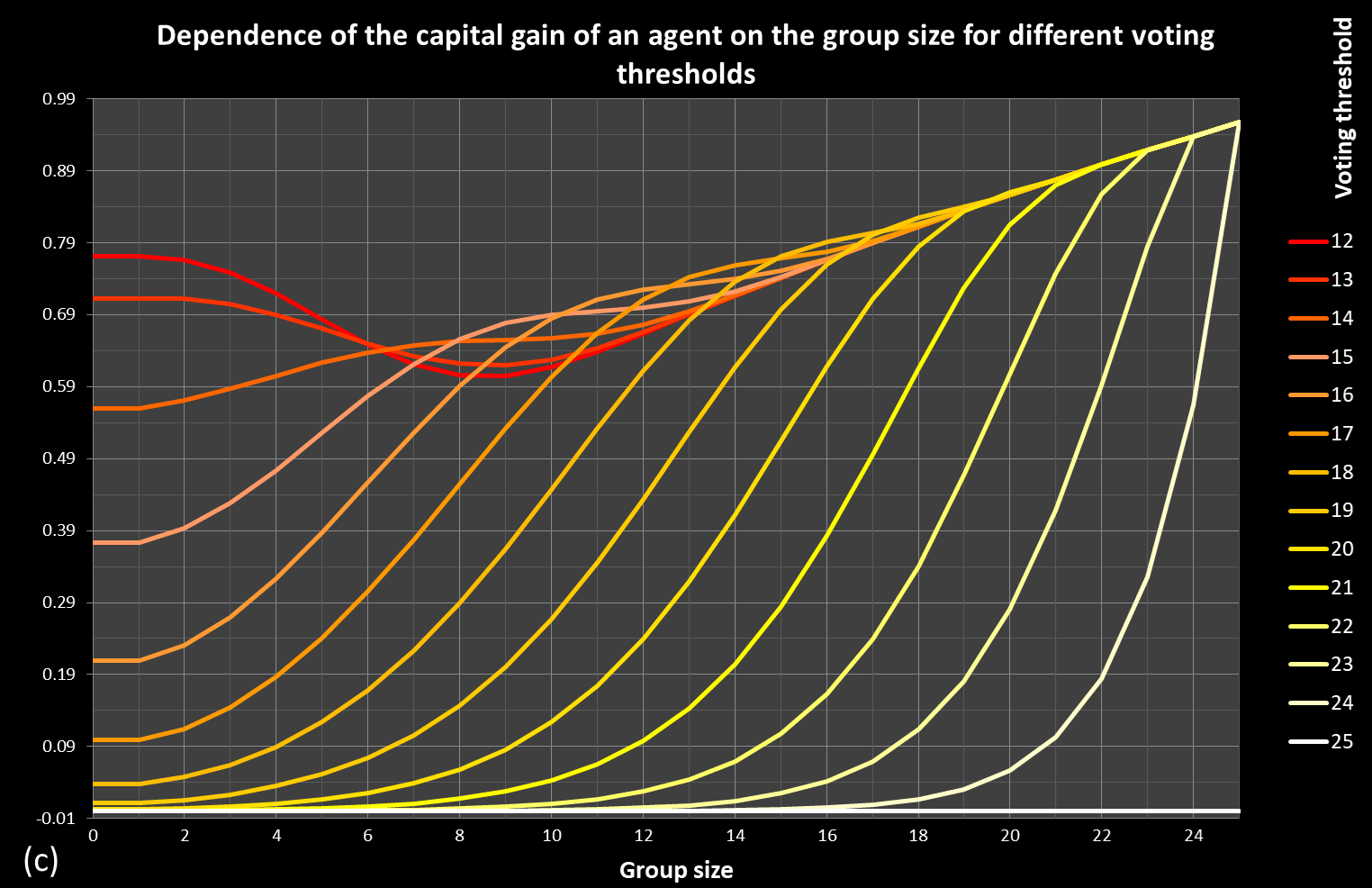}\xy\includegraphics[height=\wE]{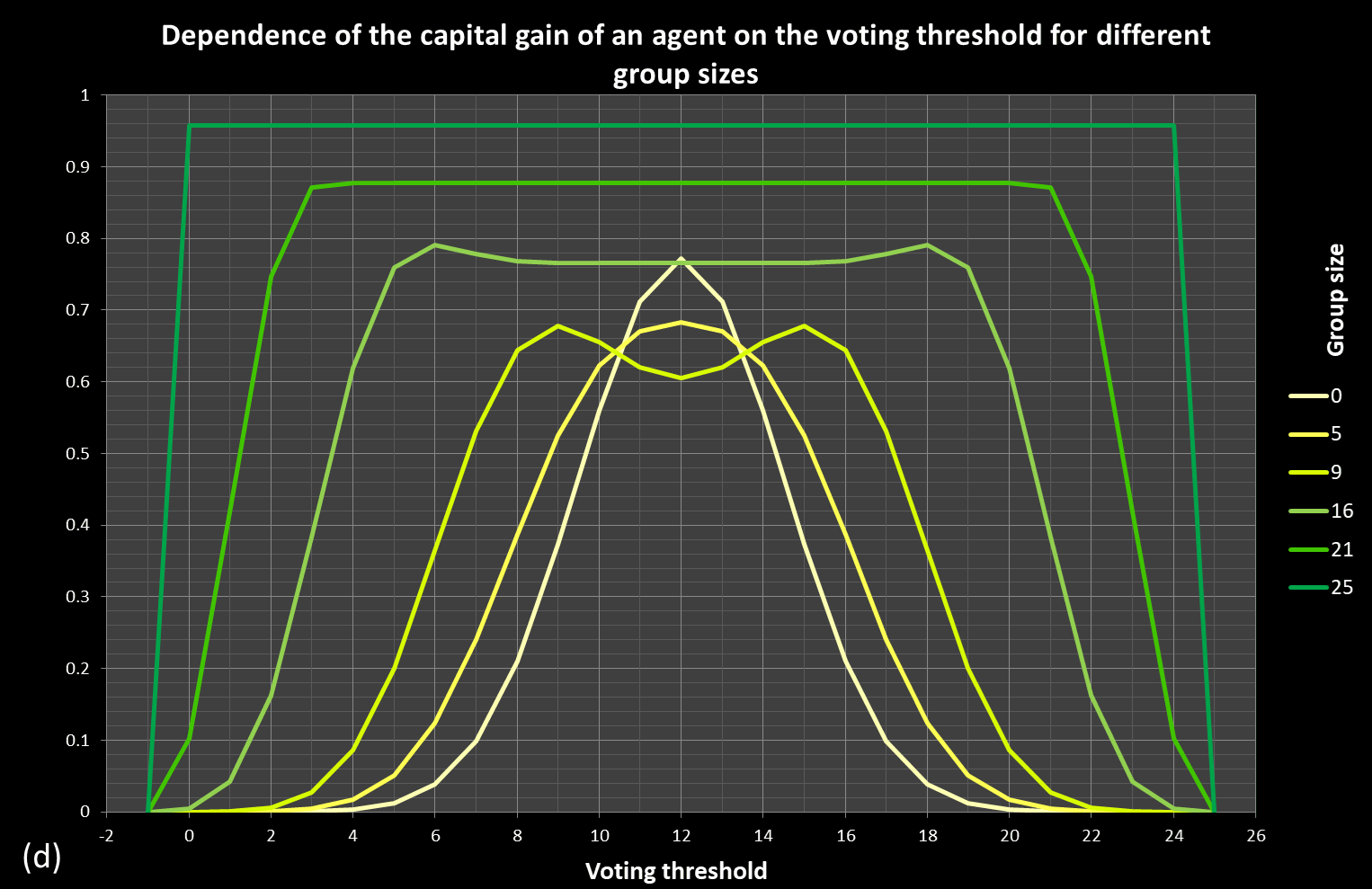}
}
\caption{Societal \ECG: $n=25$ agents; $I|G$ societies; $\NOlt$ generator.
\label{fig:Soc}}\end{figure}

\subsection{Societal ECG} 
\label{ss_SocW}

Figure~\ref{fig:Soc} shows the societal \ECG. Under simple majority, it
reaches its minimum at $g=9$, when the group comprises 36\% of society. This minimum lies within a broad
depression, roughly spanning group sizes from 4 to 16 and thresholds from 7 to 17, which largely overlaps
the region most favourable to group members (cf. Figure~\ref{fig:Group}).\label{par:soc-group}

Under simple majority, introducing and enlarging a group initially reduces the societal \ECG. It exceeds the
individualistic level only for $g>16$. The highest societal \ECG\ is attained in the fully utilitarian
society ($g=25$): it is 24\% higher than in the individualistic society under simple majority and
58\% above the minimum at $g=9$. Moreover, for $2\le g\le15$, no threshold yields a higher
societal \ECG\ than that of the individualistic society under simple majority.

Thus, the group members' optimum at $g=7$ is close to the minimum of societal ECG under simple majority, attained at $g=9$.
Moreover, even if the voting threshold is chosen to maximise the societal \ECG\ for each
group size, the smallest of these maxima occurs at $g=7$.

Under simple majority, further group expansion beyond $g=7$ increases the group's aggregate contribution to the societal \ECG, despite the decreasing gain per member. Up to $g=9$, however, this increase is outweighed by the declining contribution of individualists; beyond that point, the balance reverses. Once the group has an absolute majority, the individualists' \ECG\ vanishes and the societal \ECG\ increases with~$g$.

The square-root law established in Theorem~\ref{th:optimal-group-size}
has parallels in the literature on voting power and organised groups.
Penrose (\citeyear{Penrose46JRSS}) showed that, under simple majority, individual voting power scales inversely with the square root of the
number of voters. This scaling follows from the probability of a tie among the other voters, assuming independent and equiprobable votes
and an odd number of voters.
A particularly close parallel is provided by Leech and Leech (\citeyear{LeechLeech006PuCh}), who studied the trade-off between the increasing power of a majority-voting bloc and the decreasing power of its individual members. For $n=100$, their optimal bloc has 13 members, compared with 14 for a utilitarian group in our model; at $g=13$, the latter's \ECG\ is only 0.12\% below its maximum.
Related scaling results have been obtained for parliamentary representation \citep{AuriolGaryBobo012PuCh} and influential elites in social networks
\citep{AvinPeleg18SqR}. The latter study relates the size of social elites to Price's square root law, according to which approximately half of
scientific output is produced by the most prolific $\sqrt{n}$ of $n$ authors.

\section{Desired and Approved Transitions in Two-component Societies}\label{s:Tra2Comp}

In the previous sections, we examined the performance of agents
in different states of society. We now study transformations that
agents may find desirable and the conditions under which these
transformations can be approved.
We distinguish two types of transformations: structural and
procedural. Structural transformations change the group size $g$,
whereas procedural transformations change the voting threshold $t$.
We focus on \emph{elementary transitions}, in which exactly one
of these parameters changes by one unit.

\subsection{Types of Transitions between Societies}
\label{ss:Transi}

\begin{figure}[!t]\centering
\yyy{
\includegraphics[height=\wF]{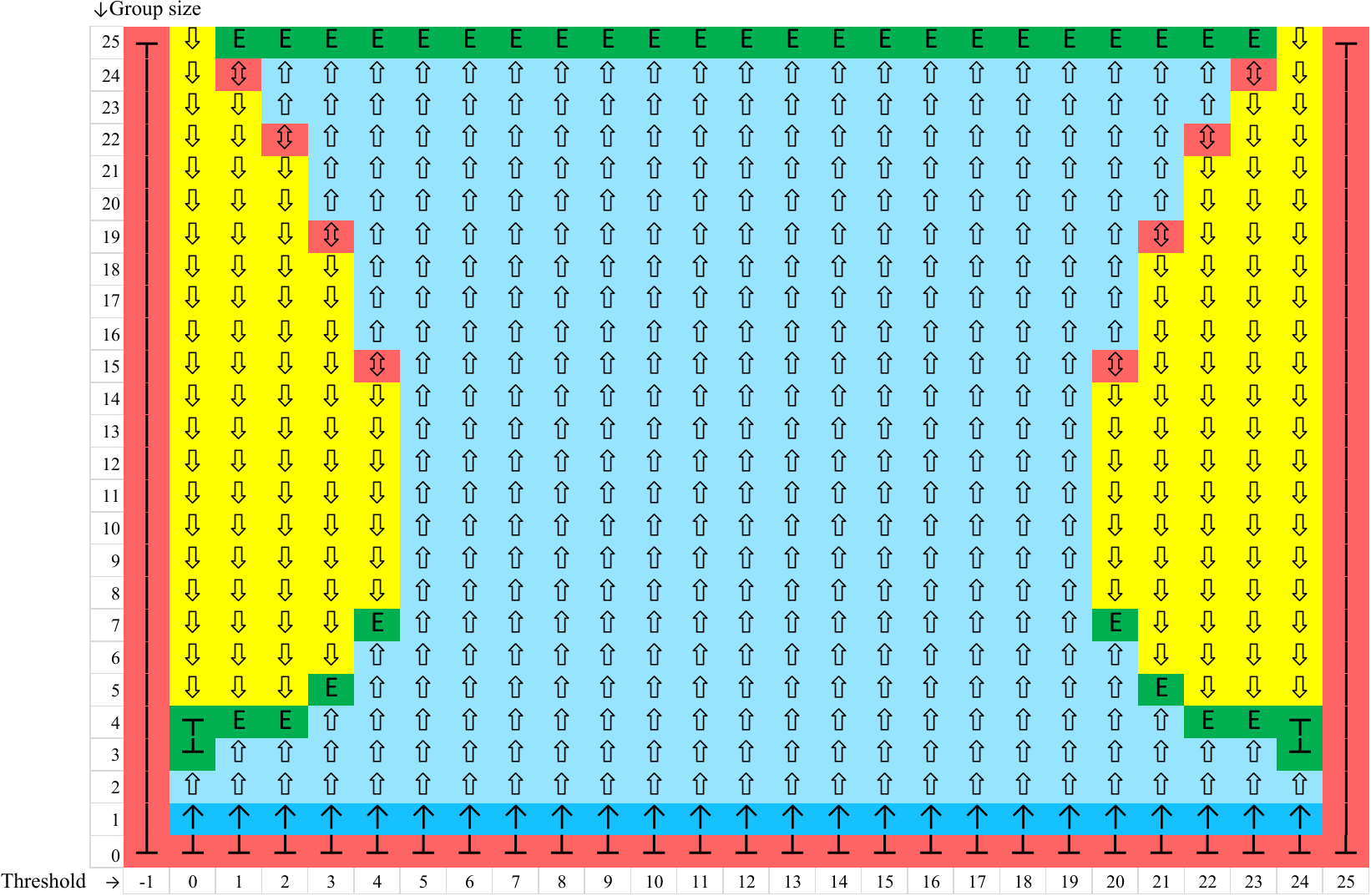}
}
\caption{Individually rational structural transitions in
societies $(t,g)$ with $n=25$ agents and a neutral Gaussian
gain generator.
Blue cells indicate states where a 1-agent benefits from joining
the group, $(t,g)\to(t,g+1)$; yellow cells indicate states where
a group member benefits from leaving, $(t,g)\to(t,g-1)$.
Double-headed arrows $\vAA$ indicate that both types of potential
movers benefit from changing their strategies.
Green cells denote structural equilibria, where neither\x{ type of
defection} move yields a higher ECG.}
\label{fig:T1}
\end{figure}

To represent these transformations, we use diagrams of the type
shown in Figure~\ref{fig:T1}.
Each cell represents a state of society characterised by a pair
$(t,g)$, where $t$ is the voting threshold and $g$ is the group
size. Adjacent cells correspond to states differing by a single
elementary transition.
By Theorem~\ref{th:threshold-reflection}, for a continuous gain
generator symmetric about zero, the ECG comparisons underlying
structural transitions are invariant under the reflection
$t\mapsto n-1-t$. Hence, the corresponding diagrams are symmetric
about $t=(n-1)/2$, which is $t=12$ for $n=25$.

\begin{table}[ht]\centering
\caption{Symbols encoding opposite elementary transitions from a state.
\label{t:SymbTrans}}
\yyy{
\includegraphics[width=0.85\textwidth]{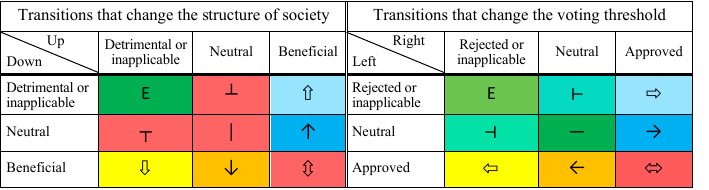}
\Up{1}
}
\end{table}

The two halves of Table~\ref{t:SymbTrans} encode vertical and horizontal one-step transitions, respectively. In two-component societies, vertical
transitions change group size and are classified as beneficial, neutral, or detrimental according to the ECG comparison of the agent or category considered.
Horizontal transitions change the voting threshold and are classified as approved, neutral, or rejected according to the procedural convention defined below.
In Section~\ref{s:3comp}, horizontal transitions may also be structural; there the horizontal symbols are read as beneficial, neutral, or detrimental
rather than approved, neutral, or rejected.

For ECG-based comparisons, neutrality means that the relevant ECG remains unchanged. For procedural transitions, it means that the proposed change is acceptable but not approved under the current voting rule (Paragraph~\ref{par:NeutralProc}).
The labels ``detrimental or inapplicable'' and ``rejected or inapplicable'' include nonexistent directions at boundaries, solely for the purpose of
encoding opposite directions by a single symbol. The separate symbol ``-'' (distinct from neutrality ``$\hNN$'') denotes an inapplicable comparison, typically because the category whose ECG is assessed is empty. An ECG comparison favourable to one category does not alone establish that a structural transition is personally or institutionally admissible.
If an applicable structural transition leaves no stationary agents of the category under consideration, their assessment of the transition is treated as neutral. This is a degenerate case of neutrality, reflecting the absence of affected agents rather than equality of ECG values.

For visual clarity, the diagrams are colour-coded. Colours may distinguish transition symbols or highlight particular patterns, regions of the state space, and their boundaries.

\subsection{Cooperation versus Atomisation: Incentives and Endogenous Transitions}
\label{ss:atomi}
\subsubsection{Incentive structure of agents}

In the societies under consideration, each agent is either a 1-agent or a group member, as defined in Section~\ref{s:2compon}.
An elementary structural transition involves a single agent
switching between these categories, while all other agents retain their current strategies.
We refer to the agent changing her category as the \emph{mover}.

When both categories are present, a 1-agent may join the
group, generating $(t,g)\to(t,g+1)$, while a group member
may leave it, generating $(t,g)\to(t,g-1)$.

A potential mover compares her ECG in the current state
with the ECG she would obtain after changing her strategy.
Thus, a 1-agent favours joining if her ECG as a group member
in $(t,g+1)$ exceeds her ECG as a 1-agent in $(t,g)$.
Conversely, a group member favours leaving if her ECG as a
1-agent in $(t,g-1)$ exceeds her current ECG as a group member.
Figure~\ref{fig:T1} shows the resulting individually rational
transitions.
A structural transition is called \emph{voluntary} if it is beneficial or neutral to the mover. 

Although only one agent changes category, the composition
of the group changes, and hence so does the set of gains
aggregated by its utilitarian voting strategy.
This may affect the votes cast by agents who remain in the group.

\begin{figure}[!t]\centering
\yyy{
\includegraphics[width=\wFH]{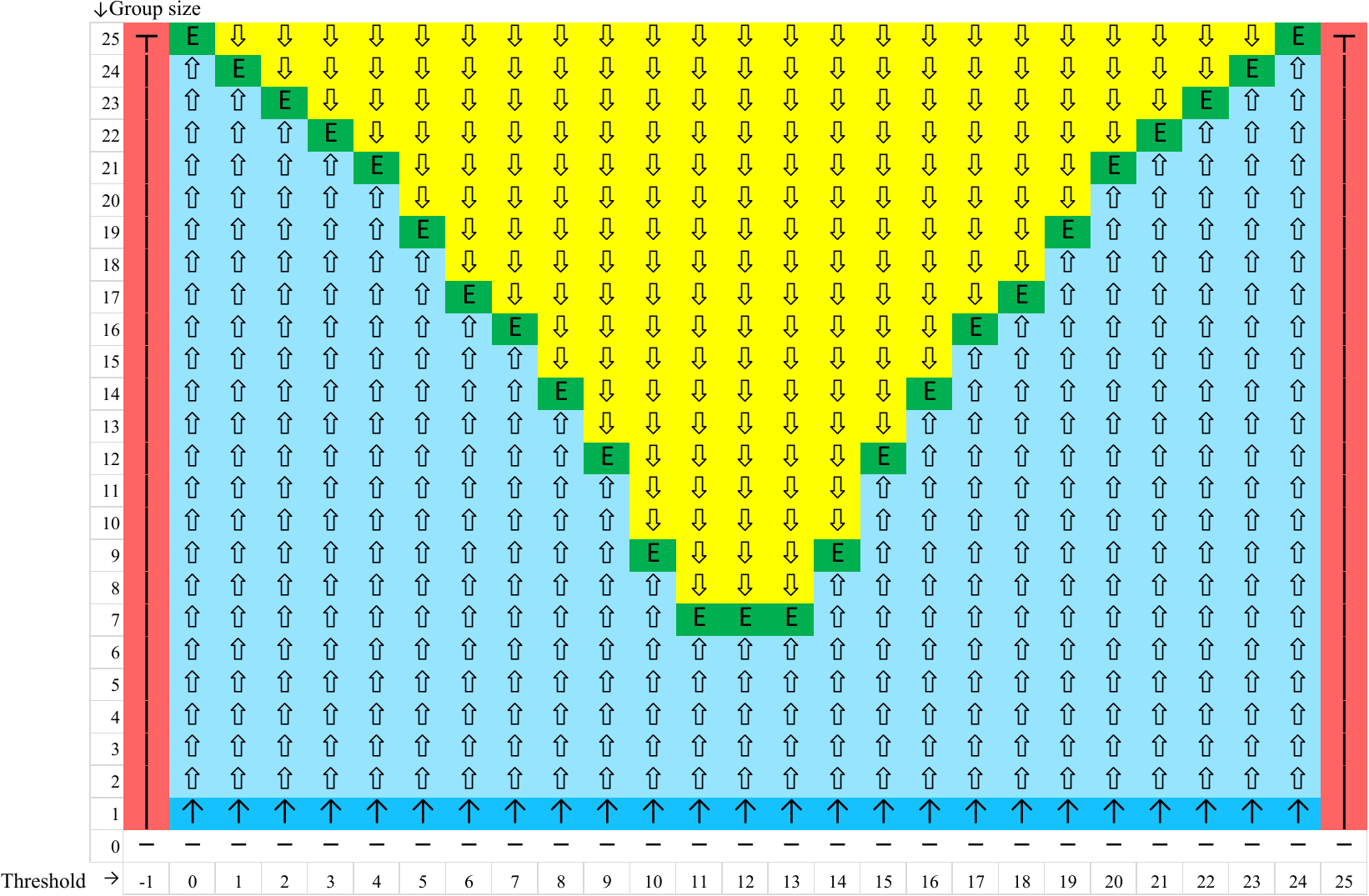}\;\includegraphics[width=\wFH]{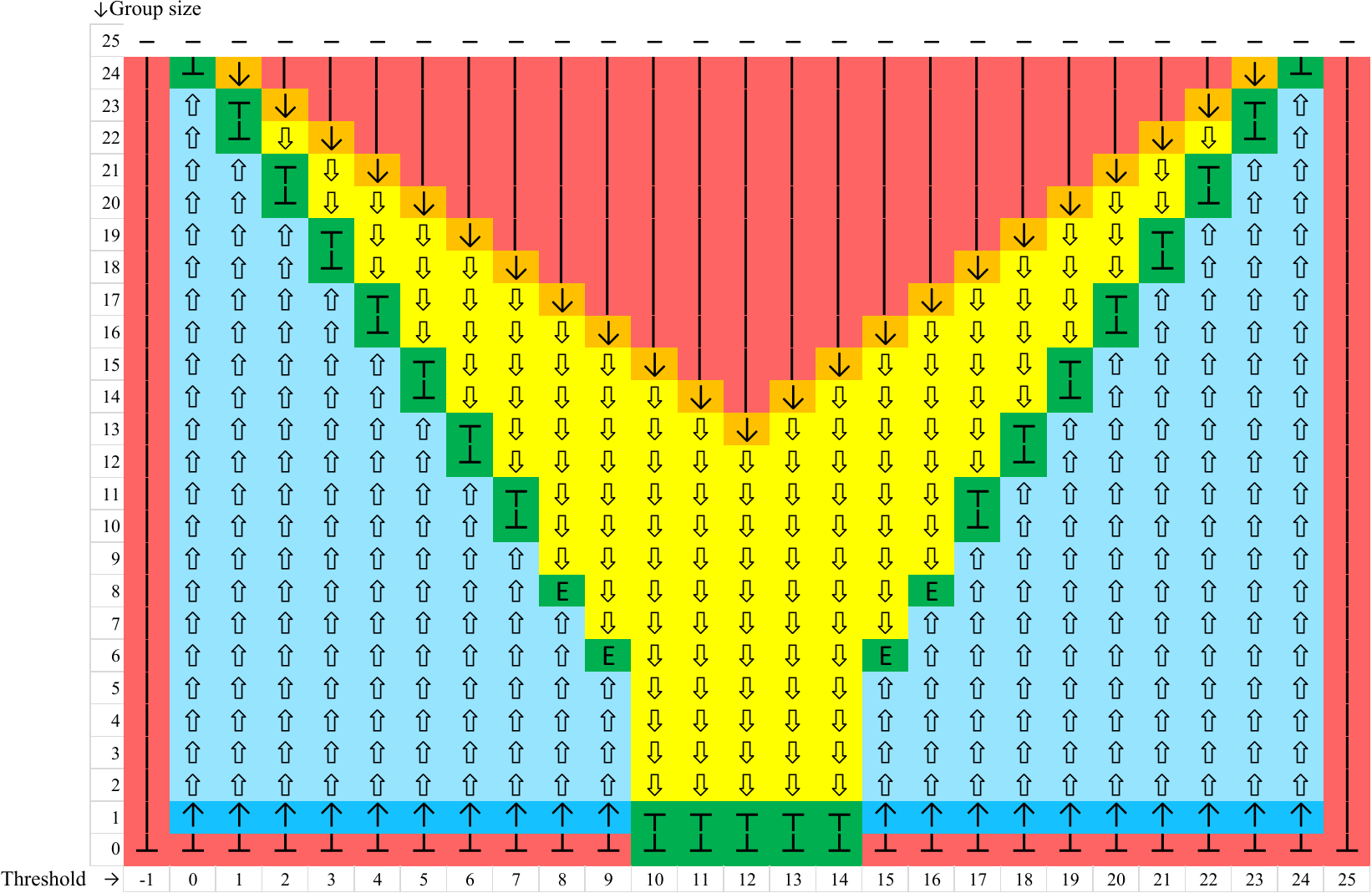}\\\ab
}
\caption{Effects of changes in the degree of cooperation on agents who retain their categories:
(a) group members; (b) 1-agents. For each society $(t,g)$, the vertical symbols indicate whether a
one-step increase or decrease in $g$, caused by another agent changing category, raises the ECG of
the respective type. Green cells indicate states or ranges where neither change yields a strictly
higher ECG. Colours distinguish regions favouring increased cooperation, atomisation, or neither.}
\label{fig:T2}
\end{figure}

The same transition can therefore also be evaluated by agents
who retain their categories. They compare their ECGs before
and after the proposed change without changing their own
strategies. Their interests need not coincide with those of
the mover, and institutional restrictions may make their
approval relevant to whether the transition is admissible.
While Figure~\ref{fig:T1} presents the incentives of movers,
Figure~\ref{fig:T2} shows how the same transitions affect
agents who retain their roles.

\subsubsection{Snowball of cooperation: a canonical expansion scenario}

A prominent pattern in the structural transition diagrams is the \emph{snowball of cooperation}
\citep{CheLog10ARC,CheMax21,Che21lib}.

In the neutral Gaussian case with $n=25$ illustrated in Figure~\ref{fig:T1}, every 1-agent in a society with
$1\le g\le24$ can increase their ECG by joining the group whenever $5\le t\le19$. For the same thresholds,
leaving the group is strictly disadvantageous to its members for $2\le g\le25$; at $g=1$ it is neutral.
The interval $5\le t\le19$ is wider than the interval $7\le t\le17$ of group superiority identified in Section~\ref{s:2compon}:
the former is based on ECG comparisons between neighbouring societies, whereas the latter compares group members
and individualists within the same society.

If entry is unrestricted and the voting threshold remains fixed, these incentives allow successive beneficial structural transitions
$(t,g)\to(t,g+1)$ until $g=n$. By the strategic equivalence of the states with $g=0$ and $g=1$ (Paragraph~\ref{par:StrategicEquiv}), the process
can start even in a fully atomised society. At the fully cooperative (clique-like) state, exit is not profitable, so the state is stable
against unilateral changes of strategy. The snowball scenario thus requires neither altruistic preferences nor a collective decision to expand the group: entrants act on their own interests.

The incentives of entrants need not coincide with those of existing group members. Under simple majority, for
instance, the ECG of a group member is maximised at $g=7$, although entry remains attractive to individualists
when $g>7$. This divergence becomes important when admission is subject to the group's approval.

\subsubsection{Beyond the snowball mechanism}

For more extreme voting thresholds, Figure~\ref{fig:T1} shows states in which entry is no longer attractive,
exit becomes profitable, or different potential movers favour opposite directions. These regimes may limit
the expansion of cooperation, produce partial atomisation, or permit back-and-forth structural transitions.
Which transitions can actually occur depends on the institutional rules governing group membership, as
examined below.
\subsection{Patterns of cooperation}

Figure~\ref{fig:T2} represents the signs of the one-step finite differences in $g$ of the ECG functions
shown in Figures~\ref{fig:Group}(b) and~\ref{fig:Indi}(b), for group members and 1-agents, respectively.

%
\textbf{Atomisation regimes.}
At highly liberal or highly conservative voting thresholds, group members
may instead benefit from leaving.
For the societies illustrated in Figure~\ref{fig:T1}, such incentives are
largely confined to intermediate group sizes. Below this region, exit
ceases to be beneficial; above it, entry becomes attractive again.
In particular, the reduction of group size from two to one is detrimental
to the departing agent at every non-degenerate threshold. Thus, even at
extreme thresholds, complete atomisation cannot be reached through
beneficial structural transitions.

\textbf{Equilibria and dynamic equilibria.}
We call states with no admissible structural transitions \emph{structural equilibria}, and states in which both entry and exit are beneficial to the respective potential movers and admissible under the institutional rules \emph{dynamic equilibria}. In the latter states, opposing individually motivated transitions can offset one another, leaving the group size unchanged while its membership changes.

\textbf{Equilibrium macrostates.}
In some regions, two neighbouring states are connected by neutral transitions and form an \emph{equilibrium macrostate}. No admissible structural transition leads outside this pair, so it is locally stable as a whole, even though it is not an isolated equilibrium state.

\textbf{Dependence on the voting threshold.}
Figure~\ref{fig:T2} shows that the effects of changing the group size differ substantially between group
members and 1-agents. In the illustrated societies, the group members' ECG is single-peaked as a function
of $g$, and the ECG-maximising group size generally increases with the distance of $t$ from simple majority.
For 1-agents, the ECG-maximising group size is usually smaller. Two features of these patterns hold more
generally and can be established analytically.

The following proposition states that, near simple majority, 1-agents perform best without a genuine group.
\begin{proposition}\label{prop:indiv-central-thresholds}
Let $n=2m+1\ge5$, and suppose that the gain generator has a continuous distribution symmetric about zero\x{and a finite first moment}. Among $I|G$ societies with $0\le g\le n-1$, for each
$t\in\{m-1,m,m+1\},$ the ECG of a 1-agent is maximised at $g\in\{0,1\}$.
\end{proposition}

The next proposition shows that, at the extreme thresholds,\x{ complete cooperation is optimal for} cooperation benefits group members regardless of\x{for any} population size. \x{, rather than just for the example $n=25$.}
\begin{proposition}\label{prop:group-extreme-size}
Suppose that the gain generator has a continuous distribution symmetric about zero\x{ and a finite first moment}.
For a fixed society size $n\ge2$ and either extreme threshold $t\in\{0,n-1\}$, the ECG of a group member in
an $I|G$ society increases strictly with the group size $g=1,\ldots,n$. In particular, its maximum is attained
in the fully cooperative society $g=n$.
\end{proposition}

For $g>\ell$, Proposition~\ref{prop:group-extreme-thresholds} shows that at either extreme threshold, the ECG of a group member equals $2^{-\ell}$ times its value under the group's complete control.
The above proposition establishes that, despite this reduction, the ECG at an extreme threshold increases with the group size for every~$g$.

A further region of Figure~\ref{fig:T2}b admits a direct explanation. The group alone determines the voting
outcome precisely when $g>t$ and $n-g\le t$, or equivalently $g>\max(t,n-1-t)$. In that region, the decision
is independent of each individualist's vote or gain, so the ECG of every 1-agent is zero in a neutral environment.

\textbf{Interpretation.}
These patterns show how a voting rule changes the incentives for cooperation and atomisation. Liberal
thresholds permit proposals with relatively little support, while conservative thresholds allow relatively
few opposing agents to block proposals. The structural diagrams identify locally beneficial changes; which
of them can occur depends on the institutional rules considered below.

\subsection{Alignment and conflict of incentives}

\begin{figure}[!t]\centering
\yyy{
\includegraphics[width=\wFH]{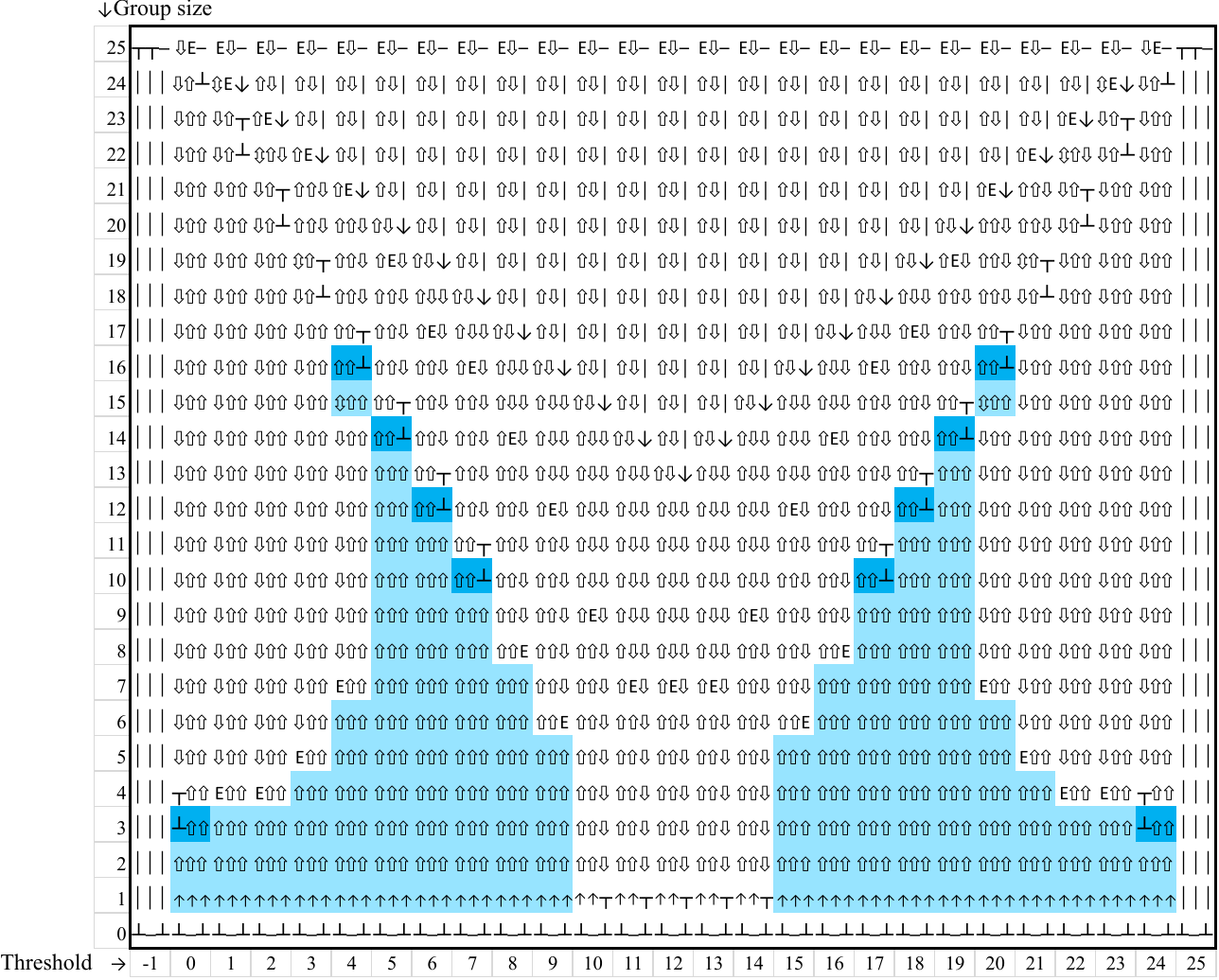}\ \includegraphics[width=\wFH]{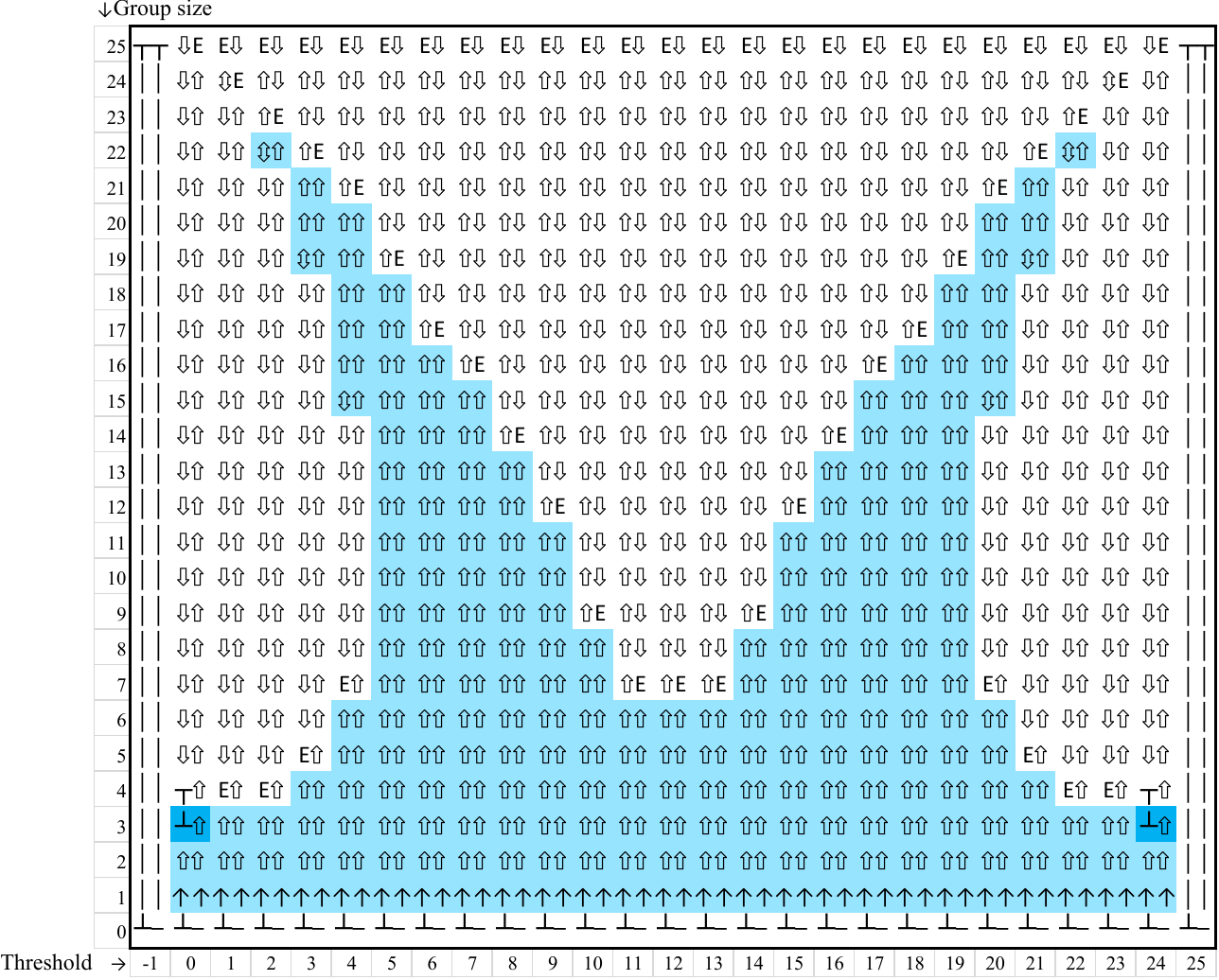}\\\ab\\ 
\includegraphics[width=\wFH]{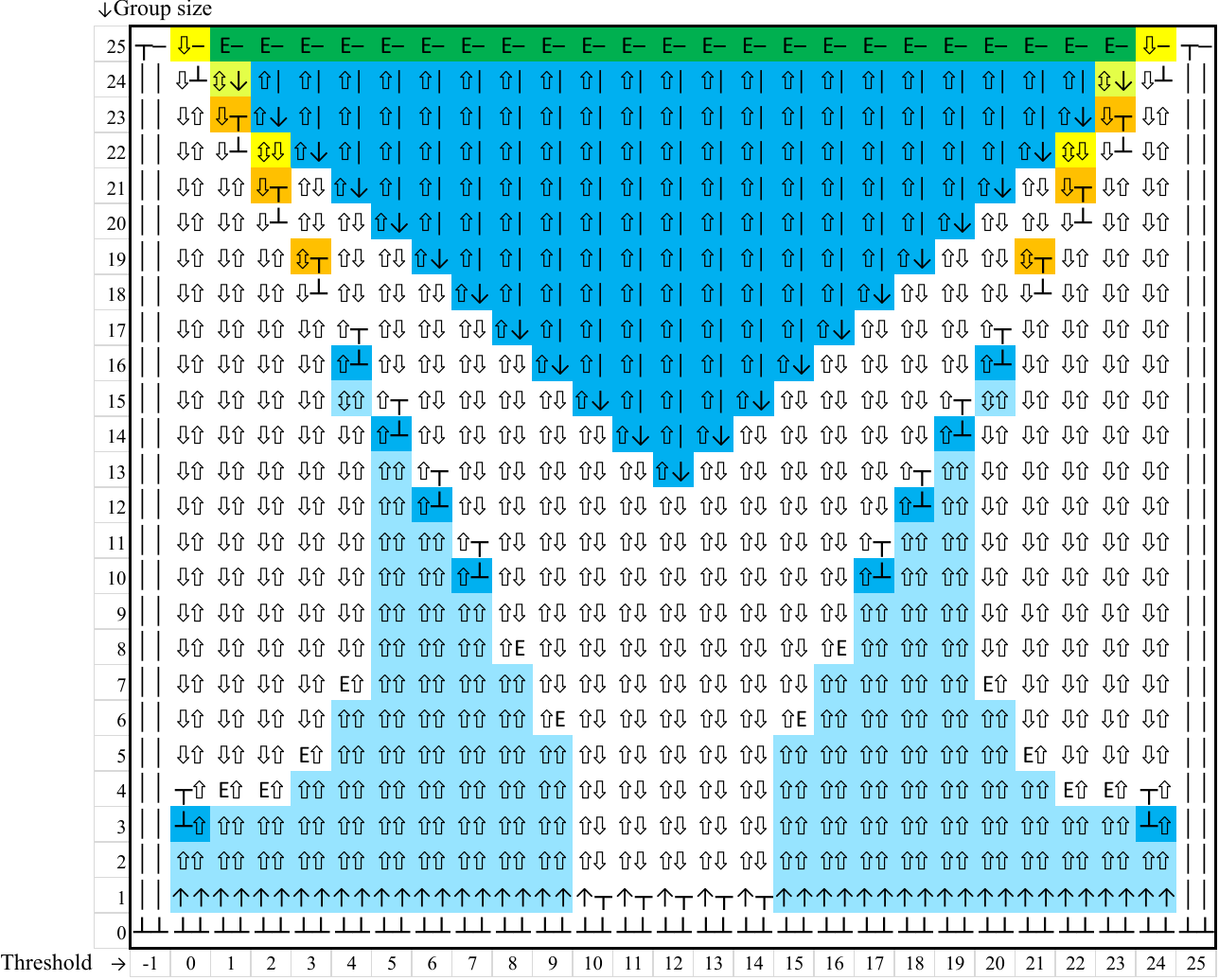}\ \includegraphics[width=\wFH]{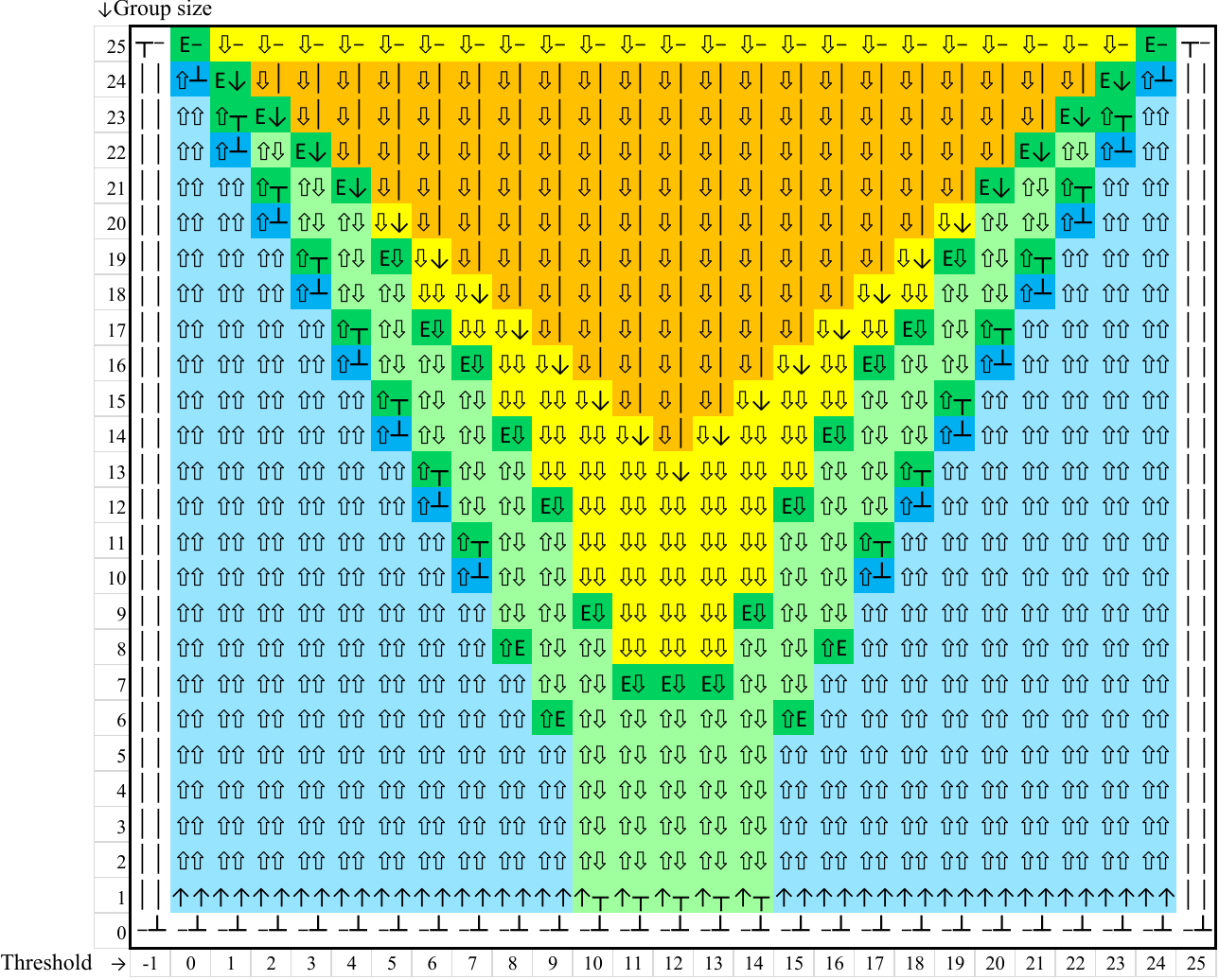}\\\cd
}
\caption{Approval of structural transitions by different categories of agents.
Panels show agreement patterns between:
(a) movers, group members, and 1-agents;
(b) movers and group members;
(c) movers and 1-agents;
(d) group members and 1-agents.
Within each cell, symbols are ordered from left to right according to the categories listed above.
Colours distinguish strong approval (beneficial for all listed categories) from weak approval (beneficial for some and neutral for others).
In panel (d), green marks equilibria under the mandatory-transition rule; dark green distinguishes those reachable from non-equilibrium states.
\label{fig:Concord}\label{fig:T4}}\end{figure}

Structural transitions may affect the mover, the remaining group members, and the remaining 1-agents
differently. Figure~\ref{fig:T4} compares their incentives, showing agreement among all three categories
in panel (a) and between each pair in panels (b)--(d). Both strong agreement (all categories benefit)
and weak agreement (some benefit while others remain neutral) are distinguished.

\textbf{Agreement among all categories.}
All transitions supported by all three categories increase the group size (Figure~\ref{fig:T4}a).
They represent the strongest form of the snowball of cooperation, in which group expansion benefits
not only the entrant but also the agents who retain their categories. Such agreement is concentrated
away from simple majority and only occurs when the group is small or medium-sized.

\textbf{Agreement between movers and group members.}
Transitions supported by both categories also increase cooperation (Figure~\ref{fig:T4}b).
They occur across all\x{over a wide range of} voting thresholds (with the exception of $-1$ and $25$) and all group sizes (except for very large ones), though\x{ although, while} their admissibility\x{ may} depends on the group's institutional rules. In particular, this panel provides the basis for determining which entries are permitted by democratic and mafia groups.

\textbf{Agreement between movers and 1-agents.}
The interests of these categories often conflict (Figure~\ref{fig:T4}c). When they agree, the supported transitions \x{generally}mainly increase group size, apart from a small number of exits at extreme voting thresholds. In many cases, agreement is weak because the remaining 1-agents are neutral
towards a transition beneficial to the mover.

\textbf{Agreement between group members and 1-agents.}
Figure~\ref{fig:T4}d reveals a different pattern. Both categories support group expansion in two
broad regions at liberal and conservative thresholds, but they also favour reductions in group size
in a V-shaped region around simple majority. Their agreement need not extend to the mover, whose
opposing interest may prevent the transition under the voluntary rules considered so far.

\textbf{Mandatory transitions.}
We now consider an alternative rule for structural changes. Suppose that a transition is allowed whenever it benefits at least one of the two\x{ non-defecting} stable categories and is detrimental to neither, regardless of the mover's own preference. If the transition is detrimental to the
mover, its implementation requires compelling that agent to enter or leave the group. We call such a move a \emph{mandatory transition}.

Under this rule, the equilibria of structural dynamics form the Y-shaped region highlighted in green in Figure~\ref{fig:T4}d. Dark green marks those equilibria that are reachable from non-equilibrium states through transitions admissible under this rule.

\subsection{Democratic and Mafia Groups}

So far we have assumed that group membership is unrestricted: any 1-agent may join the group, and any group member may leave it at will---{\em free exit--free entry} (FX-FE) membership rights according to \citet{Karakaya011MSS}. We refer to such an arrangement as an \emph{open group}.
These membership rights and their more restrictive variants have been extensively studied in hedonic coalition formation games \citep{Karakaya011MSS,AzizSavani16,KarakayaOzbilen23}.
Unlike hedonic games, however, the ViSE model involves coalition-formation externalities: an agent's \ECG\ depends not only on her own coalition but also on how other agents are organised.
Under the FX-FE assumption, structural transitions are governed by the incentives of potential movers, as shown in Figure~\ref{fig:T1}.

Many real-world groups, including political parties, professional associations, and clubs, impose restrictions on admission. Admission may require the consent of existing members, while exit remains unrestricted. \citet{Kovalev10} proposed a similar asymmetry between admission and exit.

\textbf{Democratic groups.}
We call a group \emph{democratic} if entry requires the group's approval, while any member is free to leave---{\em free exit--approved entry} (FX-AE) membership rights in \citet{Karakaya011MSS}.
The group does not oppose entry unless it reduces the ECG of its existing members. If entry is beneficial to
the prospective member, this condition may prohibit it. 

\begin{figure}[!t]\centering
\yyy{
\includegraphics[width=\wFH]{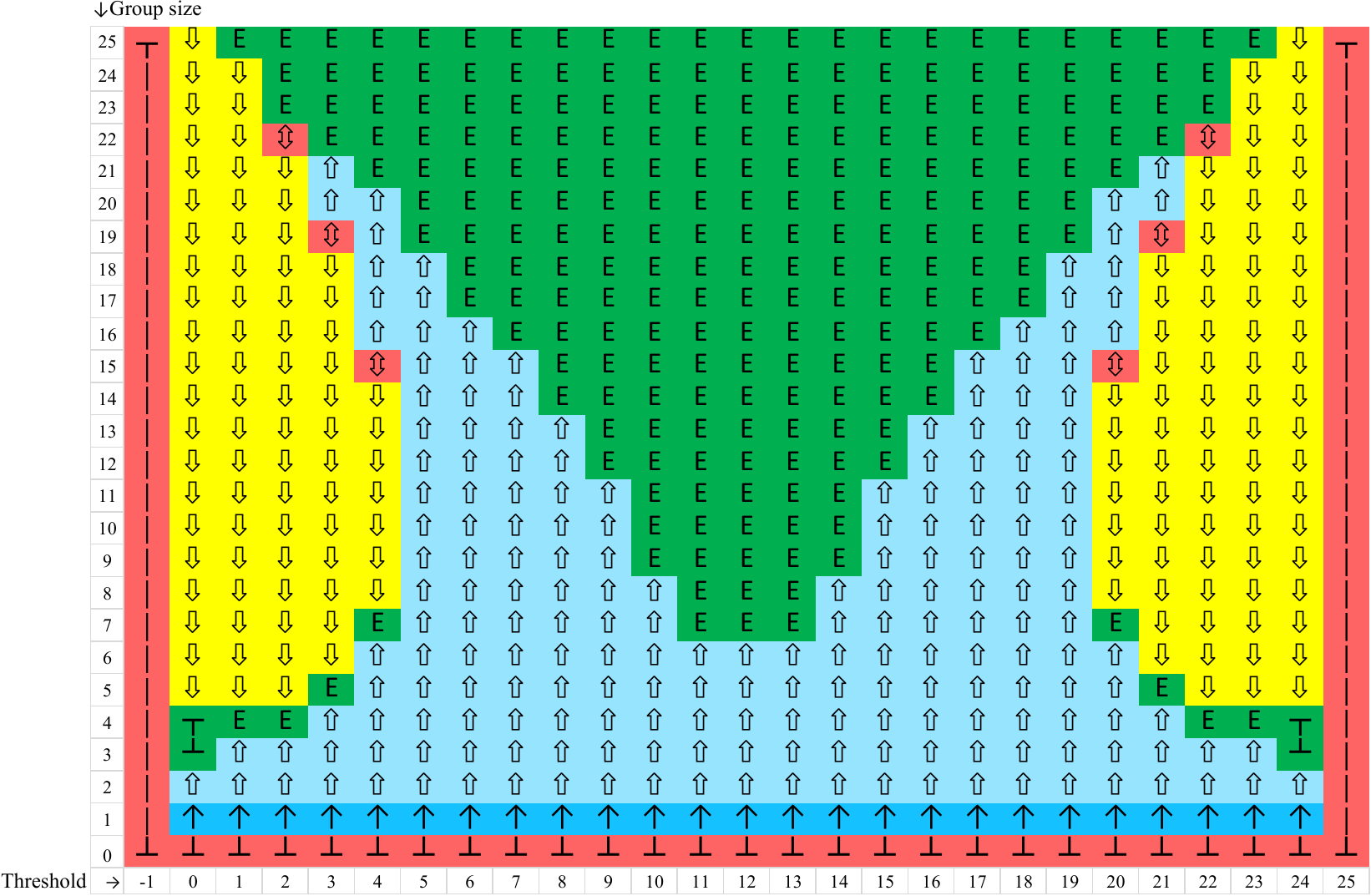}\;\includegraphics[width=\wFH]{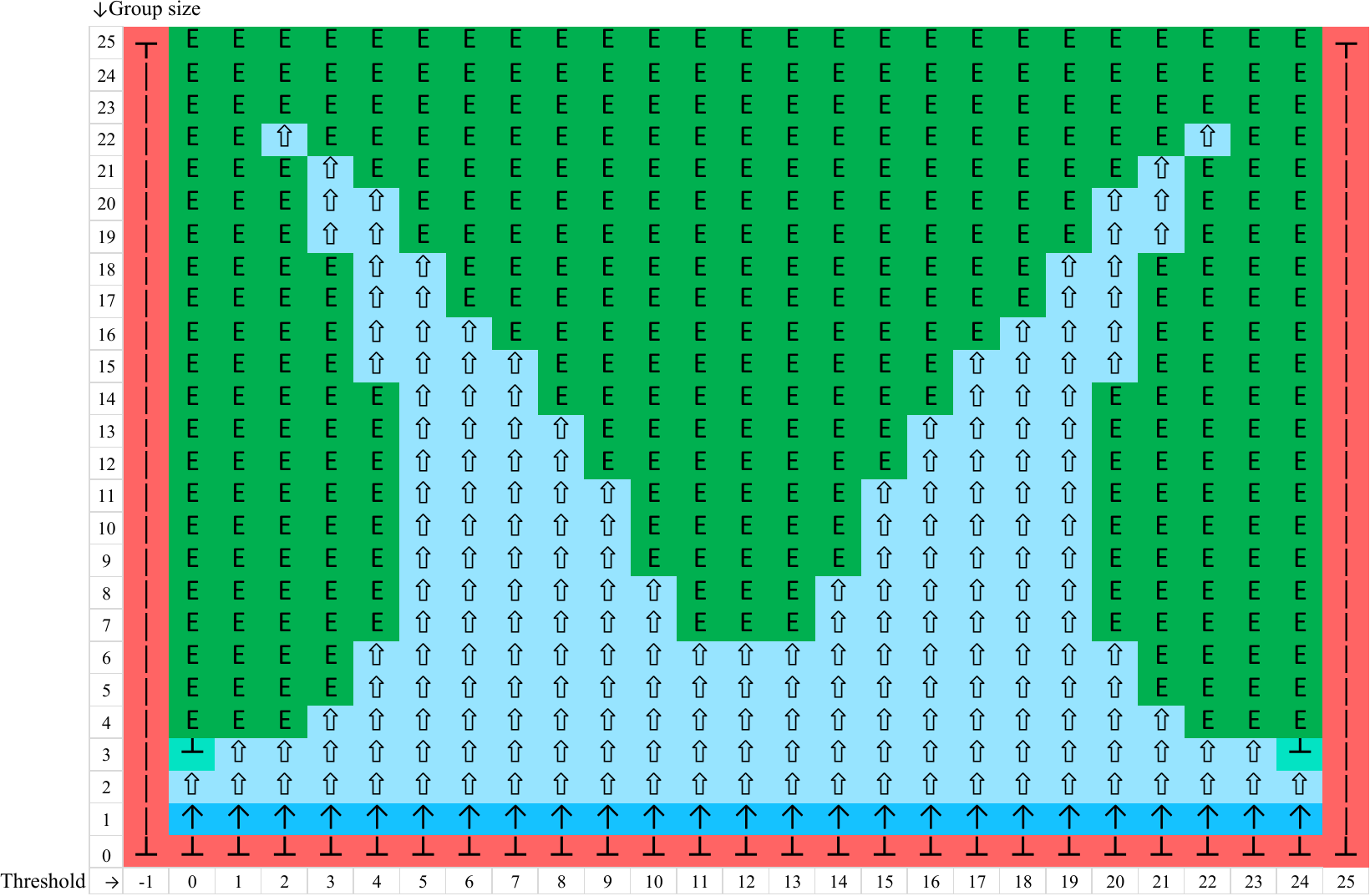}\\\ab
}
\caption{Approved changes in the degree of cooperation under restricted entry rules:
(a) a democratic group, where entry requires group approval but exit is free;
(b) a mafia group, where any transition that lowers group members' expected capital gain is blocked.
The classification of structural transitions as beneficial or neutral is based on the mover's \ECG\ comparison, subject to the applicable membership restrictions.\label{fig:T5}\label{fig:StruDemoc}}\end{figure}

This restriction reflects the fact that admitting a new member changes the set of agents whose gains determine
the group's voting decisions. The entrant's interests become part of the group's collective interest, potentially
reducing the expected gains of its existing members. Figure~\ref{fig:StruDemoc}a shows the resulting transition
diagram.

This diagram is obtained by applying the democratic entry rule to the incentives shown in Figure~\ref{fig:T4}b. Entry is admissible if it is voluntary and not detrimental to the existing group members. Exit remains governed solely by the mover's incentives, as in an open group.

Relative to an open group (Figure~\ref{fig:T1}), two qualitative changes arise. First, a large wedge-shaped region of structural
equilibria emerges: entry is beneficial to potential movers but blocked by the group, while exit is detrimental
to potential movers. 
Second, at $(t,g)=(1,24)$ and $(23,24)$, both entry and exit benefit the respective movers under open membership. The democratic group vetoes entry, leaving exit as the only admissible structural move.

The location of the new equilibria depends on the voting threshold. Within the region where the group's veto
creates structural stability, the farther the threshold is from simple majority, the larger is the smallest
group size stabilised by the group's blocking power (Figure~\ref{fig:StruDemoc}a).

\textbf{Mafia groups.}
A more restrictive regime is that of a \emph{mafia group}, which can block any structural transition that reduces the ECG of its members. Both entry and exit are subject to the group's veto---{\em approved exit--approved entry} (AX-AE) membership rights of \citet{Karakaya011MSS}. A transition that is neutral for the group is not blocked on this account.

The corresponding transition diagram is shown in Figure~\ref{fig:StruDemoc}b.
Compared with the democratic regime, additional transitions are blocked because exit is now subject to the group's veto.
Figure~\ref{fig:StruDemoc}b is obtained from Figure~\ref{fig:T4}b by applying the same approval criterion to both entry and exit. A voluntary transition is admissible provided it is not detrimental to the agents who retain their group membership.
Thus, unlike a democratic group, a mafia group applies its veto to departures as well as entries.

Let us show that every exit to individualism beneficial to a potential mover is detrimental to the remaining group members and is therefore prohibited by a mafia group.
\begin{theorem}\label{th:mafia-no-exit}
In an $I|G$ or $I|G1|G2$ society, consider the exit of a member from a utilitarian group of size $g>1$ to individualism, with the voting threshold fixed. If the exit benefits this agent, it harms the remaining group members. If the exit is neutral for this agent, it cannot benefit the remaining group members.
\end{theorem}

\begin{corollary}\label{co:mafia-no-exit}
In an $I|G$ or $I|G1|G2$ society, a mafia group of size $g>1$
can permit a voluntary exit to individualism only if the exit
is neutral both to the mover and to the remaining members.
For a non-degenerate Gaussian generator, such an exit is admissible
if and only if the group's vote is never pivotal.
\end{corollary}

For a non-degenerate Gaussian generator in an $I|G$ society,
every group of size $g>1$ is pivotal with positive probability
when $0\le t\le n-1$, so voluntary exits from a mafia group
are impossible. In an $I|G1|G2$ society, however,
another group may determine every voting outcome, permitting
neutral departures from the non-pivotal mafia group. Thus the
no-exit property does not extend without qualification to
societies with competing groups.

\textbf{Institutional comparison.}
These three regimes illustrate how institutional constraints reshape the set of admissible transitions without
changing the underlying ECG comparisons. Open groups leave entry and exit decisions to potential movers;
democratic groups can block entry; and mafia groups can block both entry and exit. Thus, identical local incentives can produce
different evolutionary paths depending on the institutional rules governing group membership.
The absence of beneficial structural transitions under these three regimes corresponds to analogues of Nash, individual, and contractual individual stability, respectively \citep{BogomolnaiaJackson02,KarakayaOzbilen23}. Our notion of equilibrium additionally excludes neutral transitions.

\subsection{Procedural transitions}\label{ss:LibCons}

So far, we have considered structural transitions, which change the size of the group while keeping the
voting threshold fixed. We now examine \emph{procedural transitions}: one-step changes in the threshold
$t$ that leave the composition of society unchanged. Unlike structural transitions, these changes affect
the decision rule itself.

We evaluate a proposed change in the threshold as if it were put to a vote under the current threshold. An agent supports the change if it increases her ECG, opposes it if it decreases her ECG, and abstains otherwise.

\textbf{Neutral procedural transitions.}\label{par:NeutralProc}
Consider a one-step change from the current threshold $t$ to $t'=t\pm1$. Let $n^+(t')$, $n^-(t')$, and $n^0(t')$ be the numbers of agents who support, oppose, and are indifferent to the change. At the approval stage, abstentions receive weight $\alpha\in\{0,1/2\}$, so the effective support is
$n^+_\alpha(t')=n^+(t')+\alpha n^0(t')$.
The change is approved if $n^+_\alpha(t')>t$. If approval fails, we apply a relaxed criterion: the change is \emph{acceptable} if the number of agents who do not oppose it exceeds the threshold, $n^+(t')+n^0(t')>t$. An acceptable but unapproved change is classified as neutral; otherwise it is rejected. This assessment of acceptability does not require that a second vote actually be held.

\begin{figure}[!t]\centering
\yy{
\includegraphics[width=\wFH]{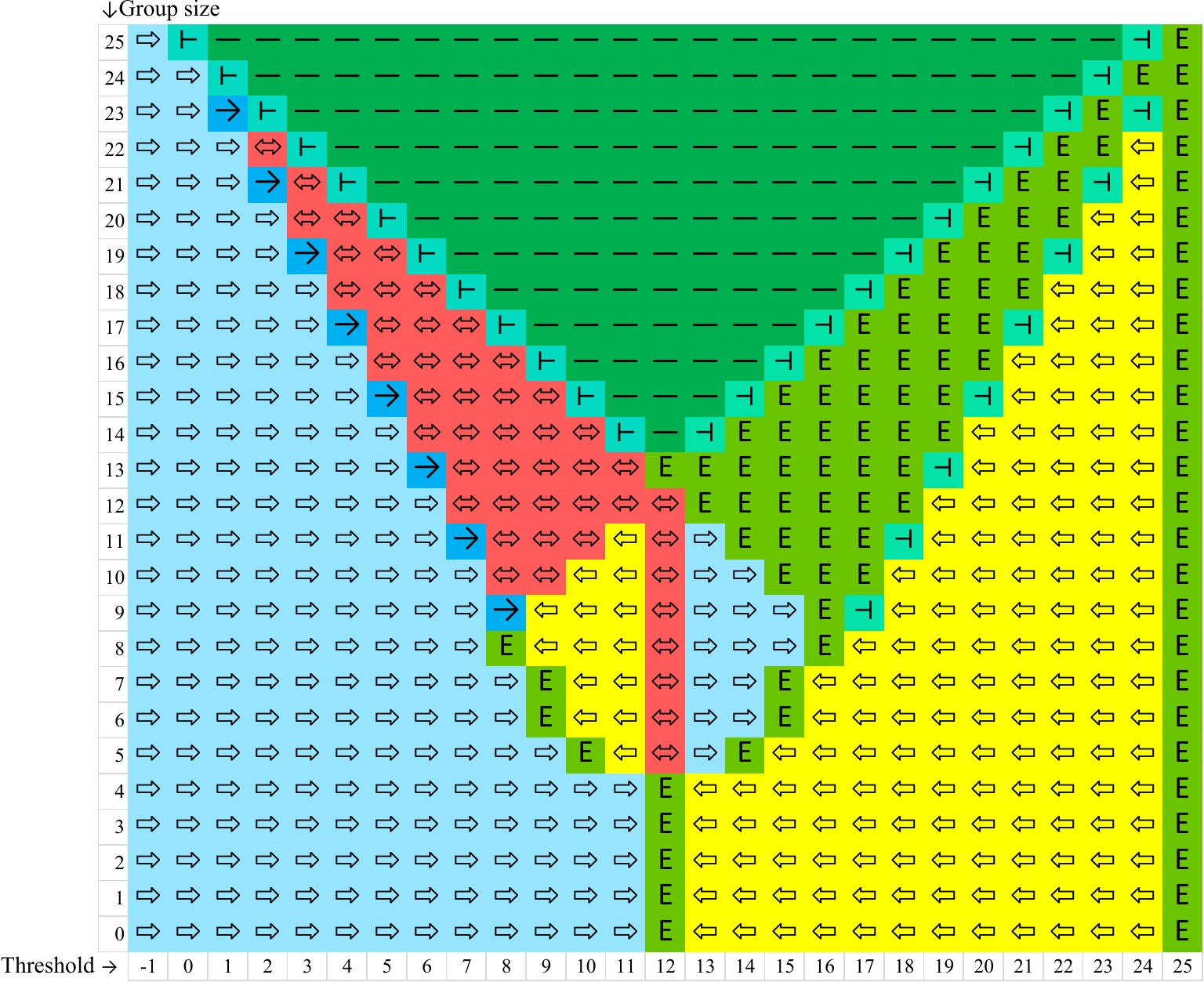}\ \includegraphics[width=\wFH]{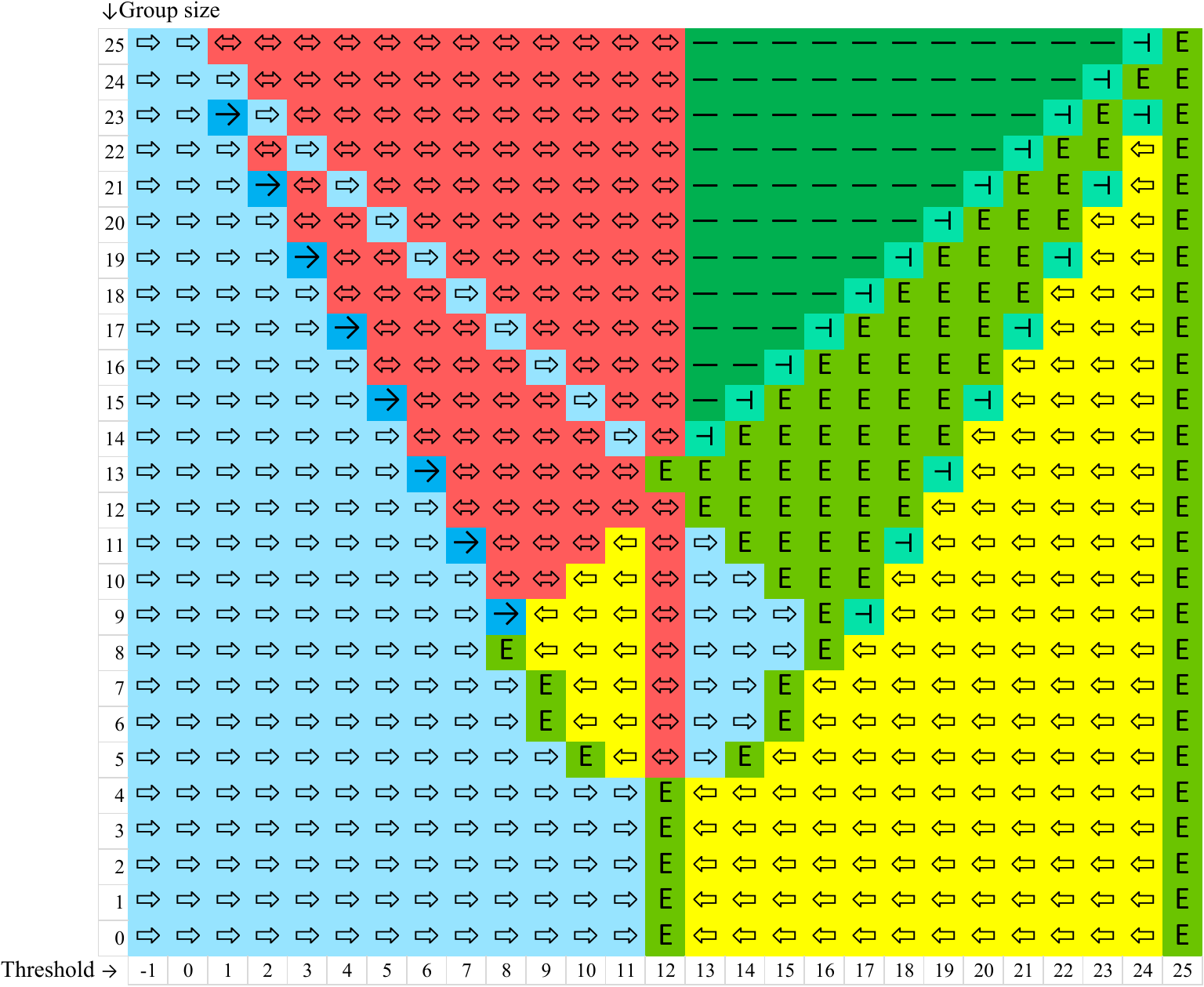}\\\ab
}
\caption{One-step procedural transitions under the current voting threshold.
Panels differ in how abstentions are treated:
(a) abstentions do not increase support;
(b) abstentions are counted with half weight.
\label{fig:T7}}
\end{figure}

Figure~\ref{fig:T7} shows the resulting transition diagrams under two conventions:
(a) abstentions contribute no votes in favour or against ($\alpha=0$);
(b) each abstention contributes half a vote both in favour and against ($\alpha=1/2$).
Under this convention, giving abstentions half weight can only turn neutral changes into approved ones; rejected changes remain rejected.
Henceforth, with the exception of Figure~\ref{fig:Nega}d, we set $\alpha=0$.

\textbf{Procedural equilibria.}
A state is a \emph{procedural equilibrium} if neither neighbouring threshold can be reached by an approved or neutral procedural transition.
This notion is related to the self-stability of voting rules \citep{BarberaJackson04,MessnerPolborn04}, but differs in two respects: we consider one-step threshold changes rather than arbitrary replacements of the current rule, and distinguish neutral transitions from rejected ones. Simple majority ($t=12$) is such an equilibrium for $g\le4$. For $5\le g\le8$, there are instead two equilibria situated on opposite sides of simple majority. The diagrams also contain larger equilibrium regions, particularly on the conservative side, and the equilibria at $t=25$ and $0\le g\le25$.

\textbf{Equilibrium macrostates.}
When the group controls collective decisions---that is, in the interval $\ell\le t\le g-1$---all thresholds produce the same voting outcomes. Hence these thresholds are equivalent in terms of ECG and form an equilibrium macrostate. 
Transitions within such a macrostate are always admissible, although their classification as neutral or approved may depend on the treatment of abstentions.

\textbf{Bidirectional transitions.}
In another region, both increasing and decreasing the threshold are approved under the current
rule. This creates procedural instability and permits movements in either direction. Such approval may arise when the two agent categories favour opposite changes and $t<\min\{\ell,g\}$, so that either category can secure its preferred change.
It can also arise when the same category benefits from either change. In particular, a locally unfavourable threshold need not
produce an incentive to move in only one direction.

\textbf{Centripetal and centrifugal tendencies.}
Radically liberal and radically conservative voting rules generally tend to be unstable: approved threshold changes move society towards simple majority, and this tendency is more pronounced the smaller the group. At intermediate group sizes, however, a region centred approximately
at $(t,g)=(12,8)$ exhibits the opposite tendency: approved changes lead away from majority rule, towards more liberal or conservative thresholds. Depending on the direction and group size, such trajectories may reach procedural equilibria or regions of bidirectional transitions.

Thus, the simple majority rule may act as an attractor or a repeller, depending on the level of
cooperation. Moreover, the threshold-reflection symmetry of ECG does not imply a corresponding
symmetry of procedural transitions, since changes in the voting rule are themselves decided
under the current threshold.

\section{Induced Evolutionary Dynamics of Societies}\label{s:Combi}

\begin{figure}[!t]\centering
\yy{
\includegraphics[width=\wFH]{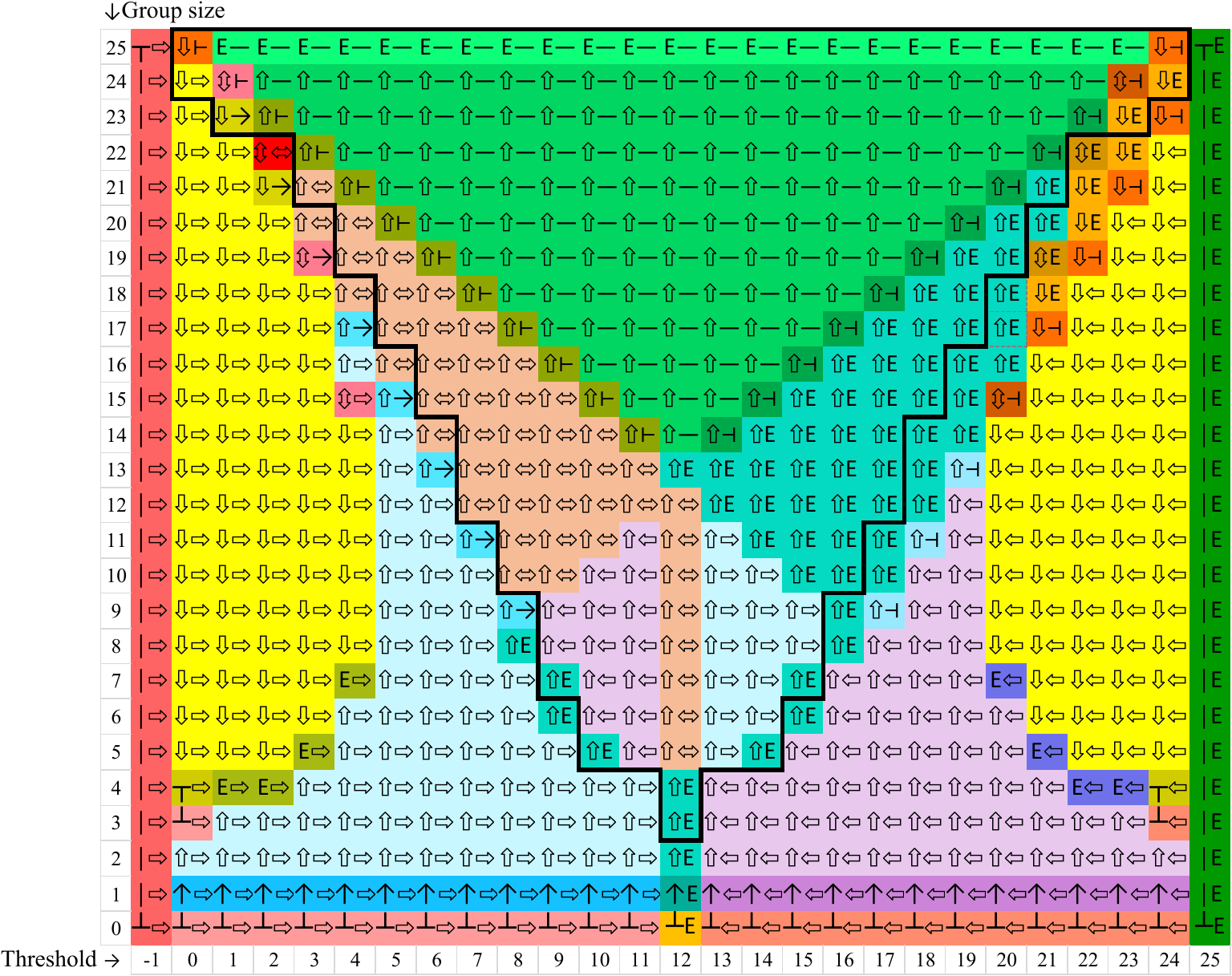}\;\includegraphics[width=\wFH]{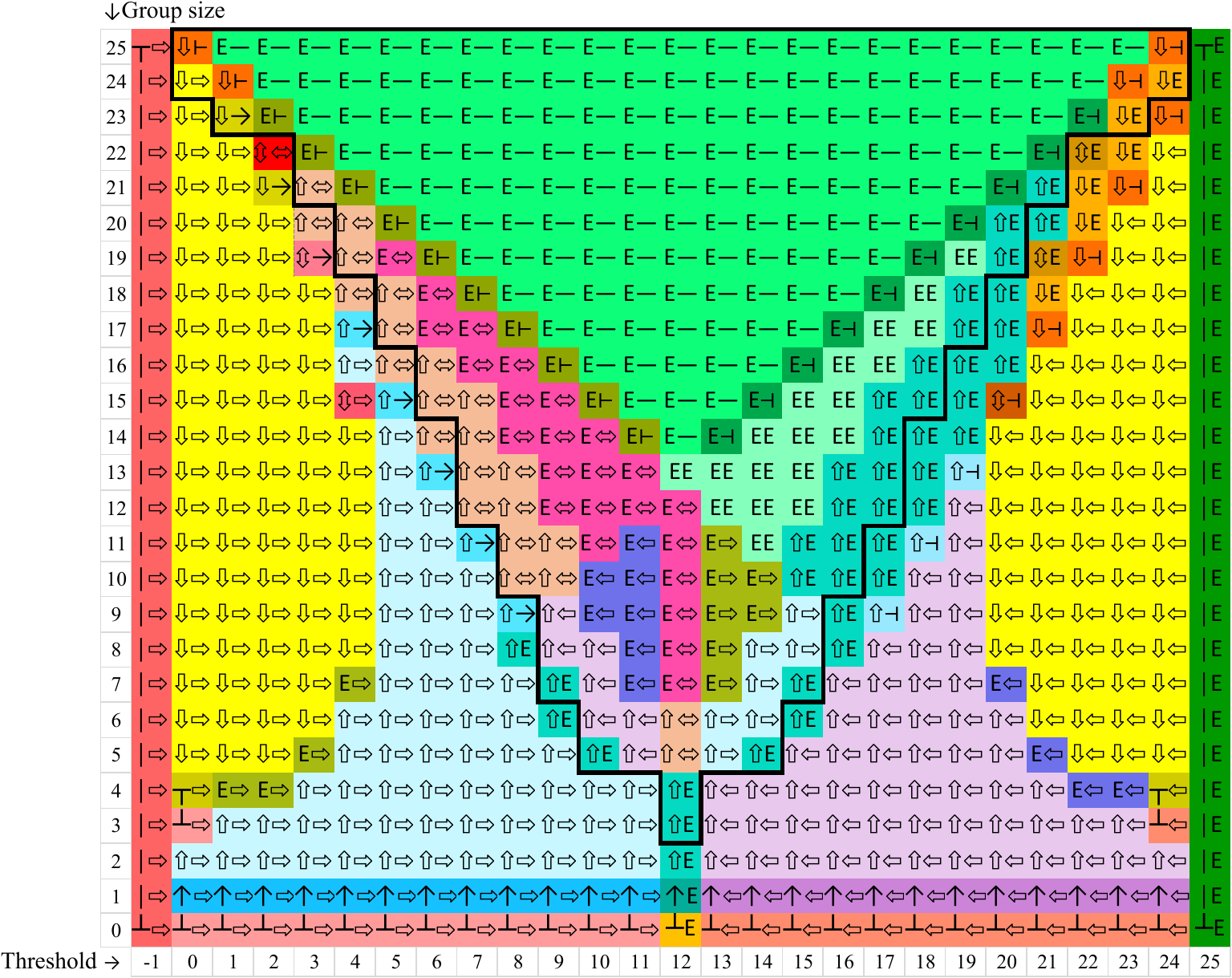}\\\ab
}
\caption{Combined structural and procedural transition patterns for (a)~an open group and (b)~a democratic group.
For each society $(t,g)$, arrows indicate desirable one-step changes in group size or voting threshold under the current rules. The boundary of the 25-Pareto set is shown in black.
\label{fig:T8}\label{fig:2ChO}}
\end{figure}

\textbf{The transition graph.}
The elementary transitions identified in Section~\ref{s:Tra2Comp} and combined in Figure~\ref{fig:2ChO}\x{ below} define a directed graph on the space of institutional states $(t,g)$. An arrow connects two states whenever the corresponding one-step change in voting threshold is approved or the change in group size is beneficial subject to the institutional rules.\x{ the agents' incentives and} We collectively refer to beneficial structural transitions and approved procedural transitions as \emph{desirable}. Both desirable and neutral transitions are admissible.
The admissibility of a neutral transition does not in itself provide a reason for its implementation. Its actual occurrence requires a motive not captured by the criteria of admissibility.

\textbf{Paths and equilibria.}
This graph allows us to study possible evolutionary paths, cycles, and mutual reachability.
States with no admissible outgoing transitions are equilibria. We now examine how the
elementary transitions can be combined into evolutionary scenarios.

\subsection{Combined structural and procedural transitions}\label{ss:BothTrans}

We now allow both types of changes: agents may switch between categories, and the society may adjust its voting threshold. The admissible elementary transitions are obtained by combining the corresponding structural and procedural diagrams. Figure~\ref{fig:2ChO} illustrates the resulting patterns for open and democratic groups.
In analysing reachability and strongly connected components of the graph of desirable transitions, we identify the strategically equivalent states $(t,0)$ and $(t,1)$ (Paragraph~\ref{par:StrategicEquiv}).
\label{par:Identify}

For an open group (Figure~\ref{fig:2ChO}a), structural transitions can move society between regions
with different procedural tendencies. In particular, group expansion near simple majority may carry
society from a region of centripetal threshold adjustments into the centrifugal region around
$(t,g)=(12,8)$, where departures from majority rule are approved.
All terminal strongly connected components reachable from states with $t<n$
are singletons corresponding to full cooperation ($g=n$).
In particular, the large cyclic component is not closed: it has exits from which full cooperation is reachable.

For a democratic group (Figure~\ref{fig:2ChO}b), blocking entry in the wedge-shaped region of
Figure~\ref{fig:StruDemoc}a eliminates structural transitions available to open groups.
Where procedural changes are also blocked, this creates additional equilibria of the combined
transition system. Where only changes between equivalent thresholds remain, it gives rise to
equilibrium macrostates.
In contrast to the open-group case, full cooperation is unreachable
along desirable paths from any state with $g<n$. All terminal strongly
connected components reachable from states with $g<n$ and $t<n$
are singletons corresponding to partial cooperation. The large cyclic
component remains non-terminal.

The comparison shows that institutional restrictions affect not only individual structural
transitions but also the possible outcomes of combined structural and procedural adjustments.

\subsection{Combined transitions in an unfavourable environment}

\begin{figure}[!t]\centering
\yyy{
\includegraphics[width=\wF]{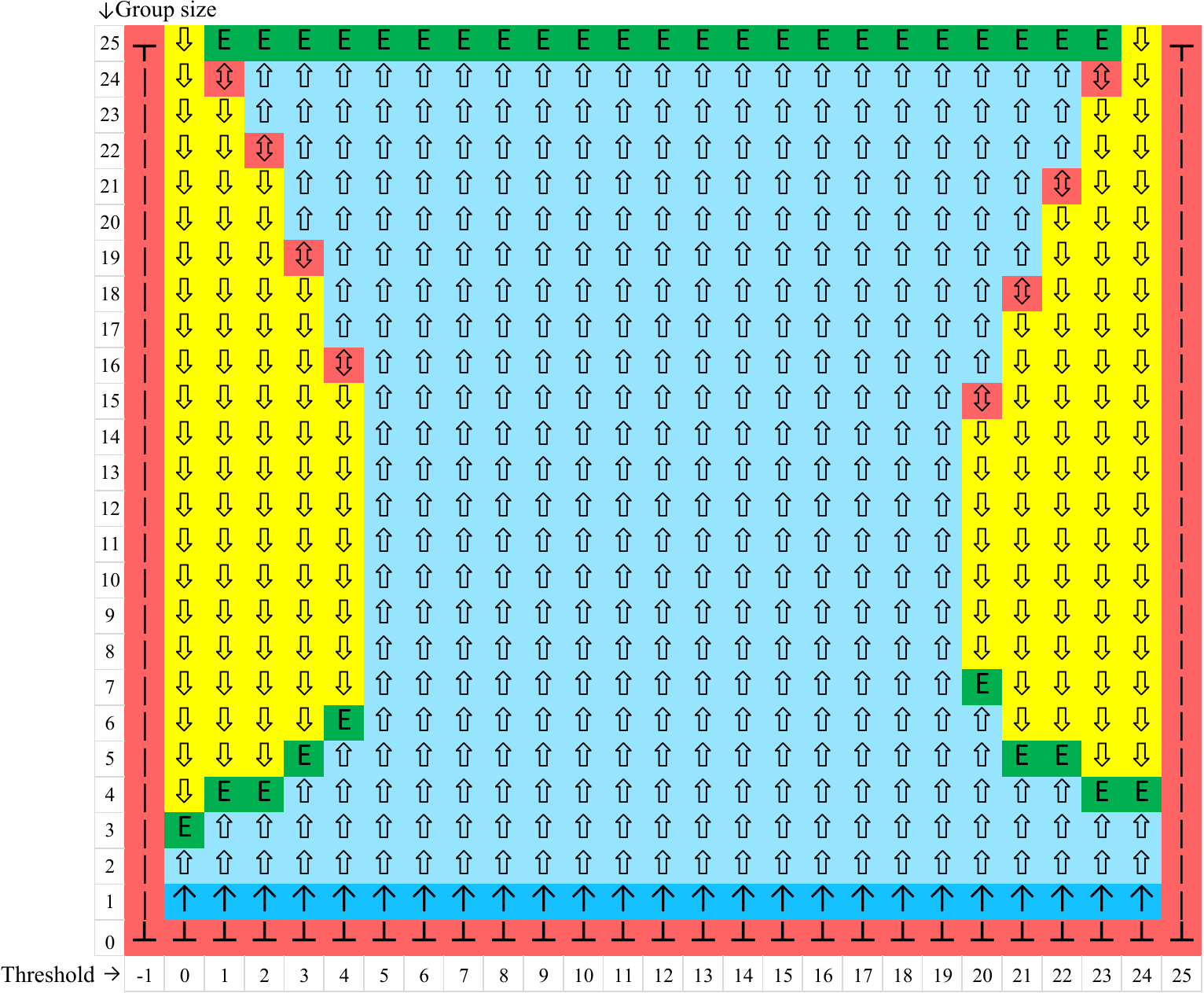}\ \includegraphics[width=\wF]{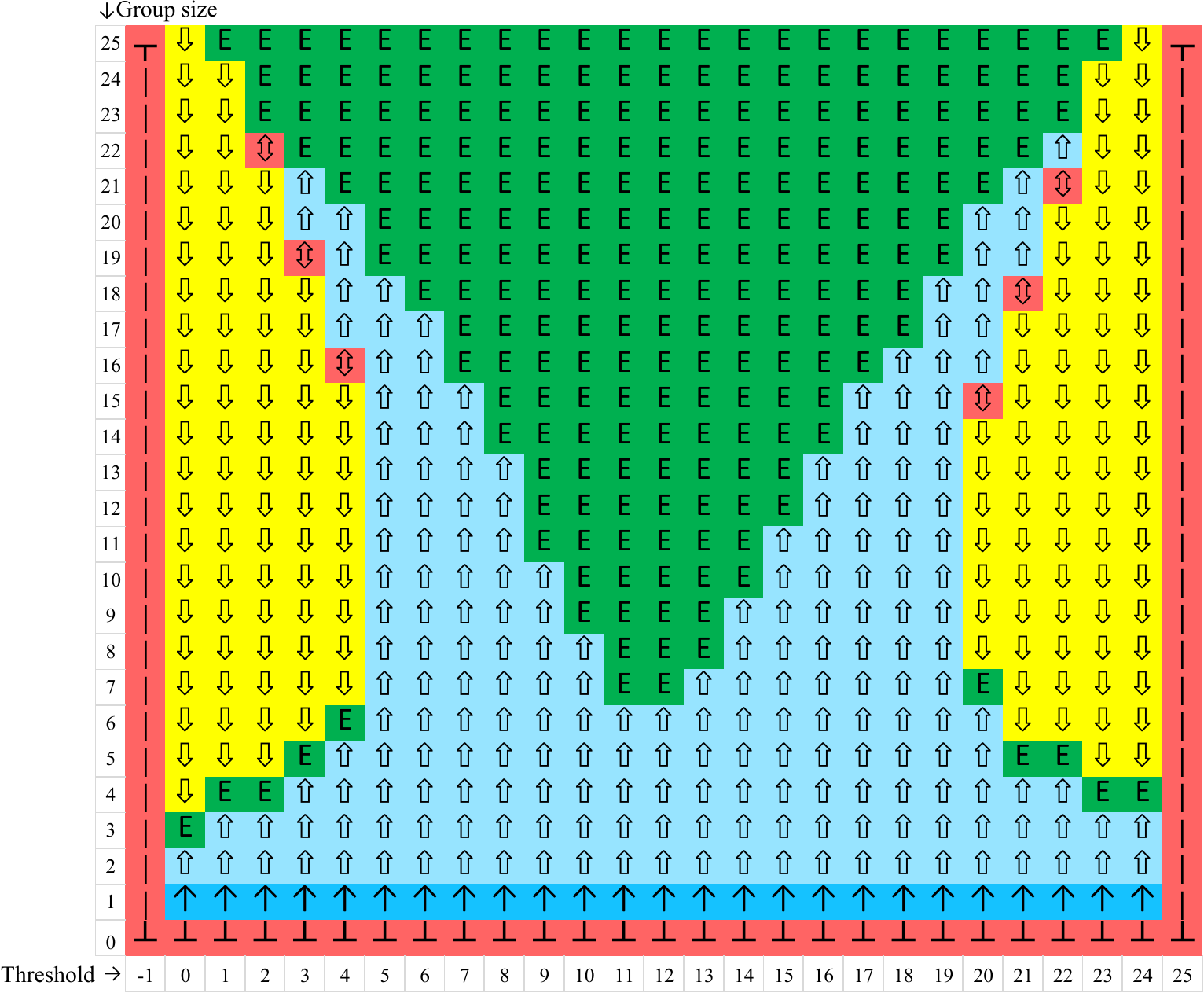}\\\ab\\
\includegraphics[width=\wF]{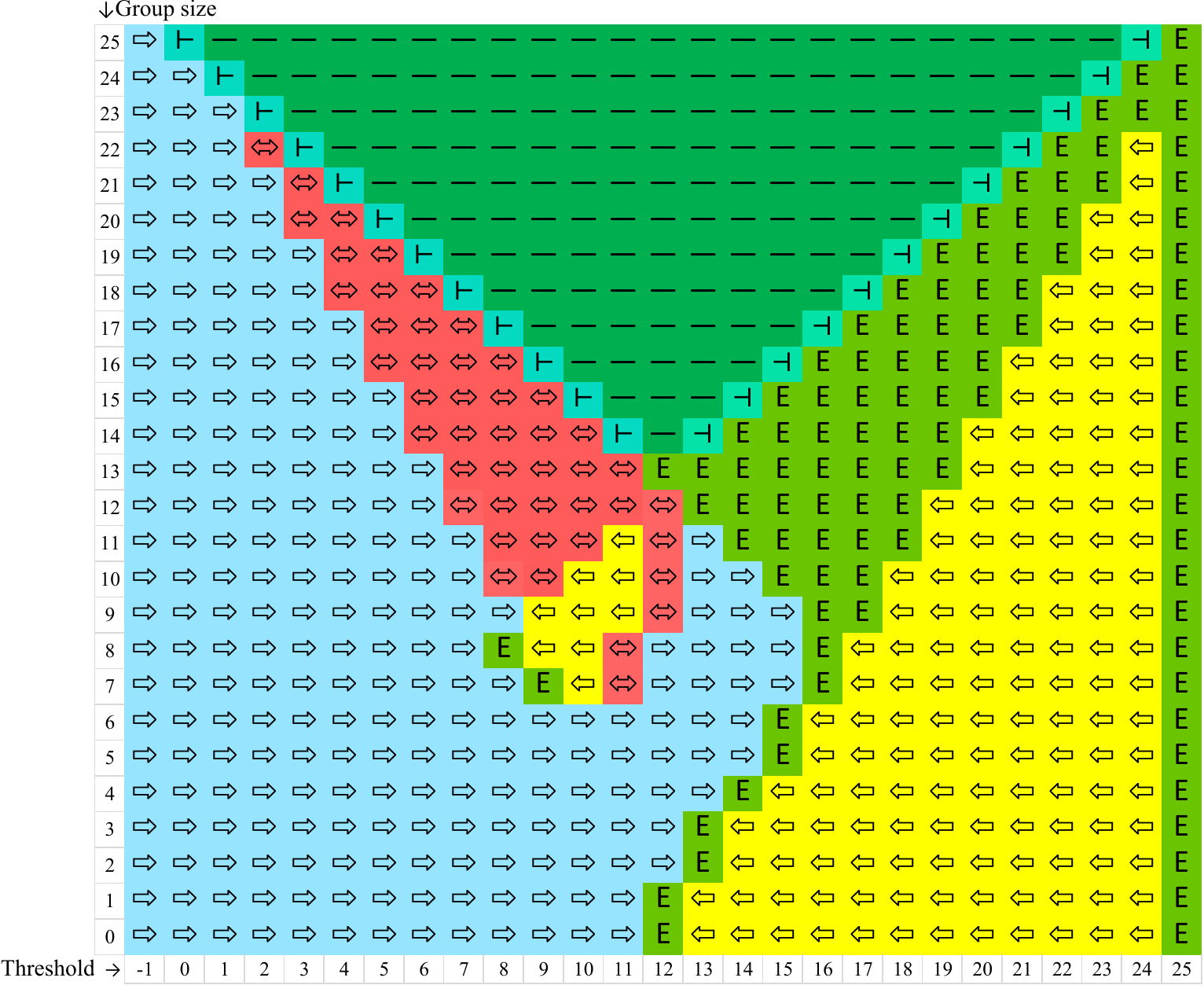}\ \includegraphics[width=\wF]{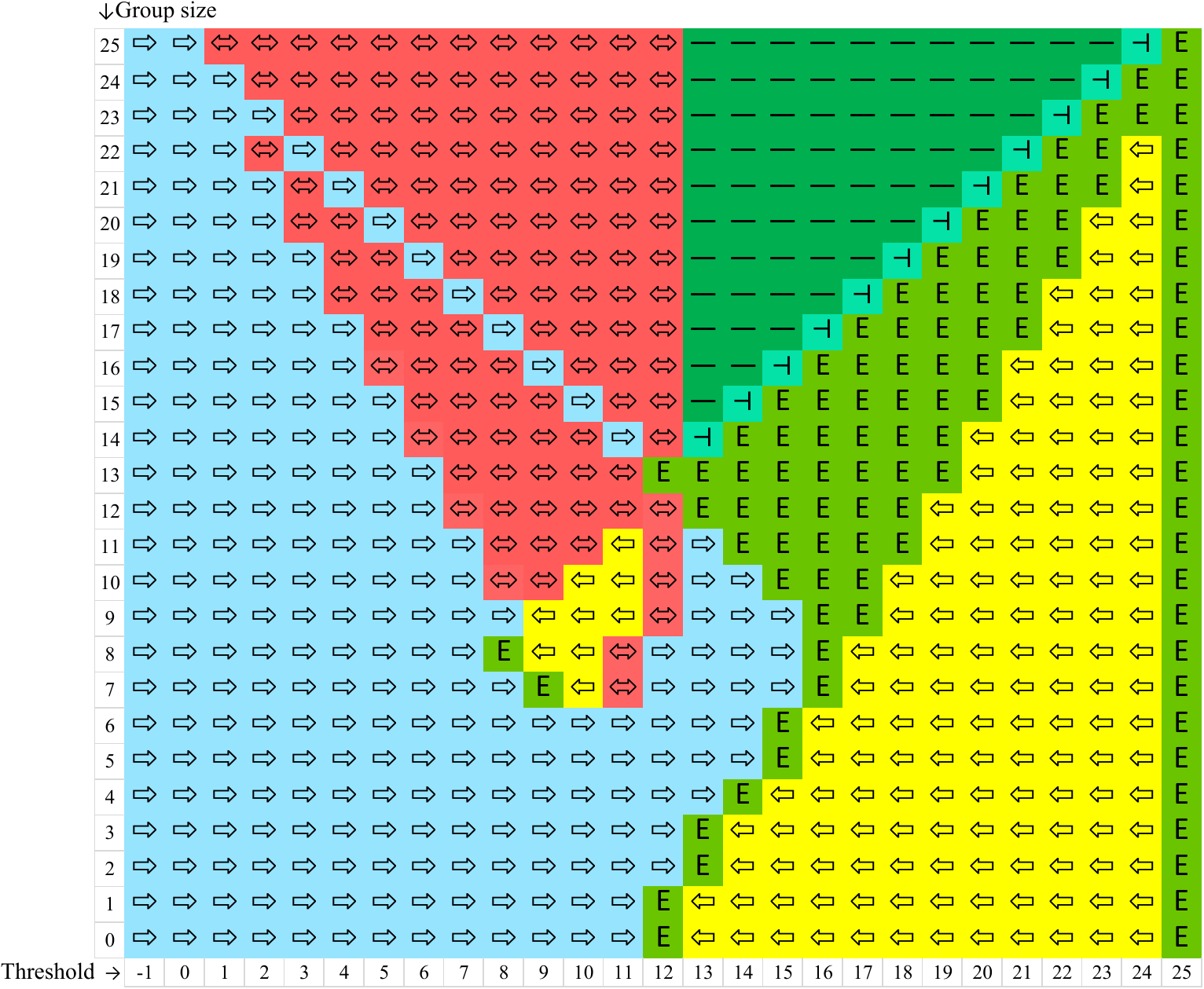}\\\cd\\
\includegraphics[width=\wF]{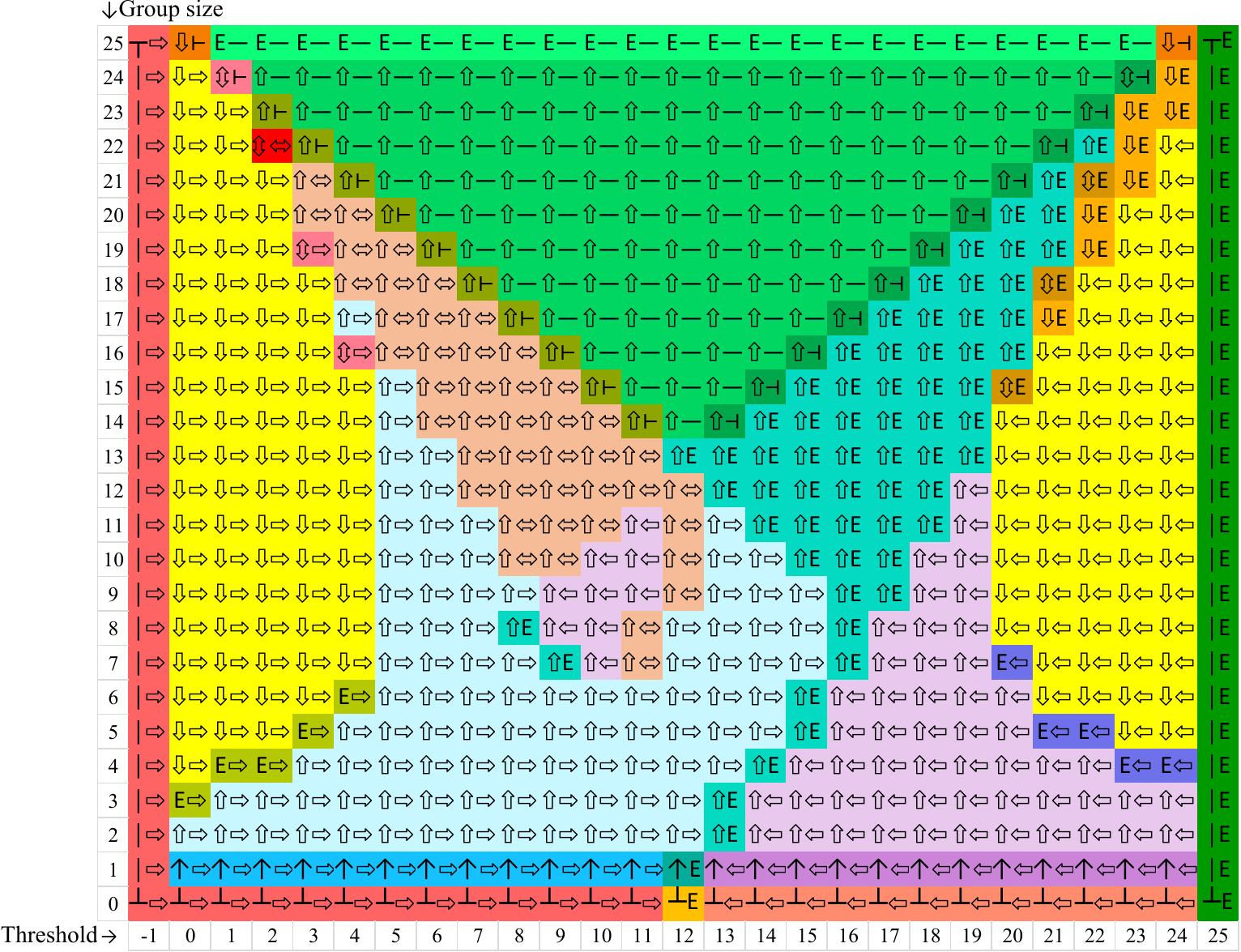}\ \includegraphics[width=\wF]{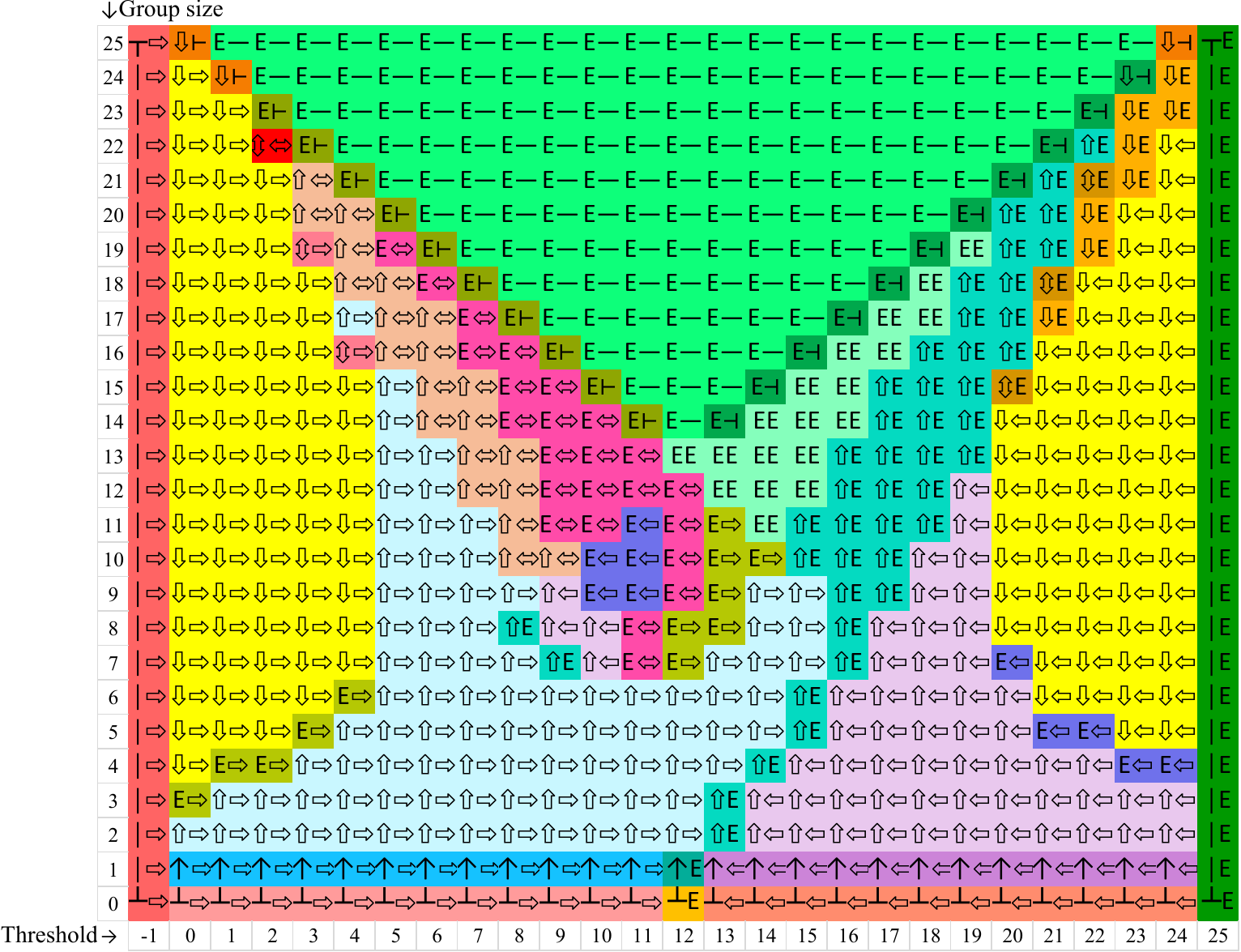}\\\ef
}
\caption{One-step transition patterns under an unfavourable environment ($\mu=-1$, $\sigma=12$).
Panels (a,b) show structural transitions for an open and a democratic group, respectively
(cf. Figures~\ref{fig:T1} and~\ref{fig:StruDemoc}a);
panels (c,d) show procedural transitions under the two abstention conventions
(cf. Figure~\ref{fig:T7});
panels (e,f) show the combined transition patterns while ignoring abstention votes
(cf. Figure~\ref{fig:2ChO}).
Compared with the neutral case ($\mu=0$), the unfavourable environment changes the location
and shape of admissible transition regions.
\label{fig:T10}\label{fig:Nega}}
\end{figure}

We now examine how an unfavourable environment affects the combined transition patterns.
Figure~\ref{fig:Nega} presents the structural and procedural transitions separately and then combines them for open and democratic groups, assuming a Gaussian generator with $\mu=-1$ and $\sigma=12$.

\textbf{Asymmetric transition patterns.}
Unlike the neutral case, the structural diagrams are no longer symmetric under threshold reflection.
Regions associated with atomisation become more prominent on the liberal side and contract on the conservative side, while several smaller transition regions disappear. In particular, the centrifugal tendency observed near simple majority is partly replaced by a conservative one, favouring increases in the voting threshold.
Notably, the state $(t,g)=(2,22)$, which admits elementary transitions in all four directions in a neutral environment (Figure~\ref{fig:T8}a), retains this property in the unfavourable environment (Figure~\ref{fig:T10}e).

\textbf{Bounded conservative drift.}
Although procedural incentives generally shift towards more conservative rules, the increase
in the threshold within the main region of conservative drift is limited to approximately
$t=15$ ($t/n\approx0.6$). This observation is consistent with earlier results on optimal
voting thresholds in unfavourable Gaussian environments \citep{CheMal18opt}.
Some near-majoritarian equilibria for small groups are also shifted towards higher thresholds.

\textbf{Asymmetry of reachability.}
\label{par:AsymReach}
For an open group, the combined transition diagram (Figure~\ref{fig:Nega}e)
admits a path consisting entirely of desirable transitions from every state
with $g\ge1$ and $t<n$ to full cooperation ($g=n$).
In regions favouring atomisation, such a path may first involve a reduction
in group size, followed by a movement of the threshold towards simple
majority and subsequent group expansion.

By the strategic equivalence of the boundary states
(Paragraph~\ref{par:StrategicEquiv}), this reachability result also extends
to $g=0$. The only exception is the boundary $t=n$, where reaching full
cooperation from a state with $g<n$ requires neutral structural transitions.

In contrast, no path consisting of desirable transitions leads from a state
with $g>1$ to any state with $g\le1$, that is, to complete atomisation.
Thus, apart from the boundary $t=n$, full cooperation is universally
reachable, whereas complete atomisation is unreachable from any state
in which it has not already been attained.

\subsection{Combined Evolution Scenarios}

An \emph{evolution scenario} is a finite or infinite sequence of institutional states in which each
consecutive pair is connected by a desirable elementary transition or by a neutral transition
between strategically equivalent states (Paragraph~\ref{par:StrategicEquiv}).
Different choices among\x{ admissible} desirable moves may lead to different trajectories from the same initial state.

We call a scenario \emph{combined} if it includes both structural and procedural transitions.
The order of these transitions matters: changing the group size may affect which subsequent threshold
changes are\x{ admissible} desirable, and vice versa.

Rather than attempting a full classification of possible scenarios, we illustrate several representative
routes and identify regions of mutually accessible states, where each state can be reached from any other
by a sequence of\x{ admissible} desirable transitions.

\begin{figure}[!t]\centering
\yy{
\includegraphics[height=\wF]{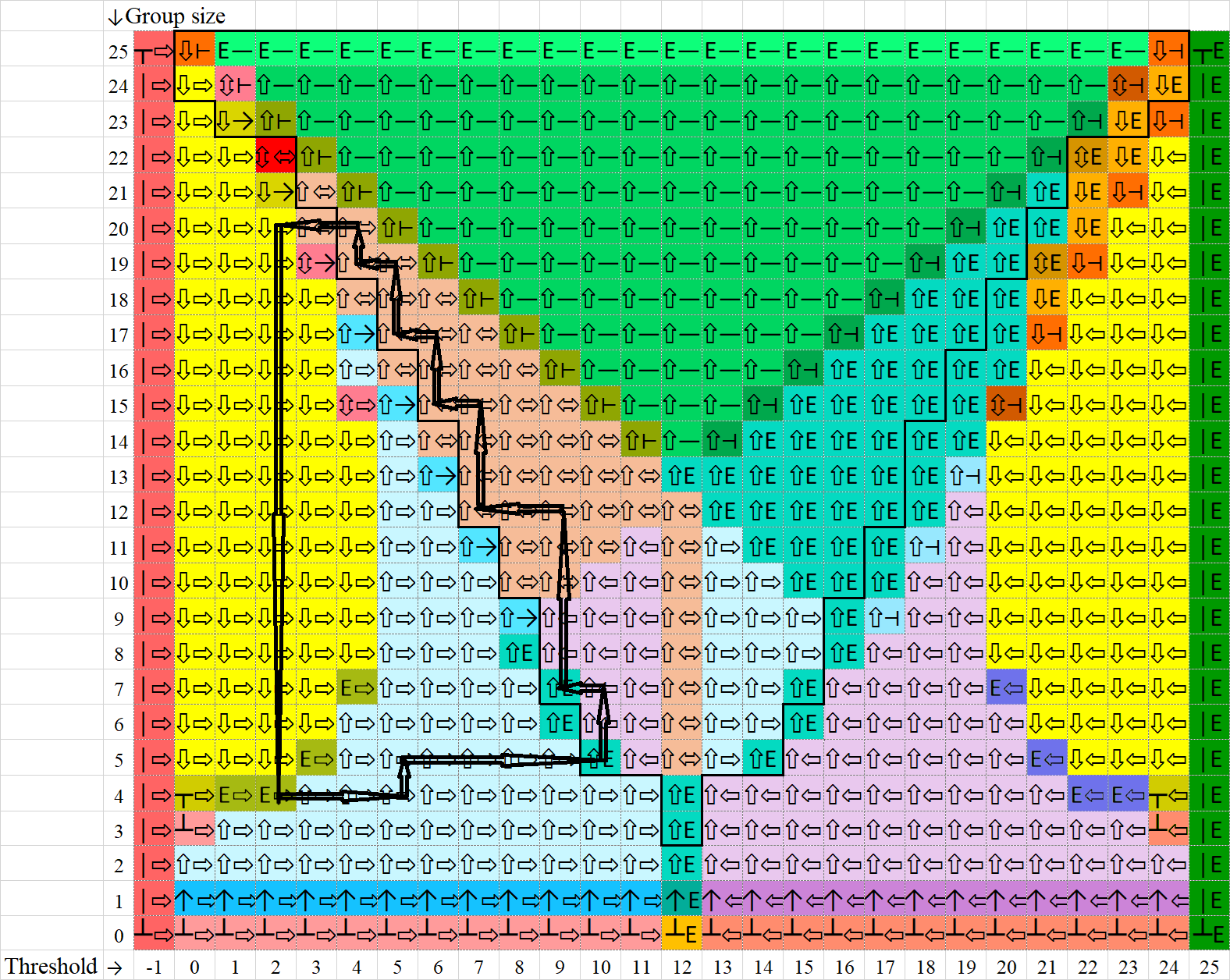}
}
\caption{A cyclic scenario for a two-component society with an open group.
The highlighted path shows a closed sequence of\x{ admissible} desirable one-step transitions in the $(t,g)$ space.
\label{fig:CycTrae}}
\end{figure}

\textbf{Cyclical scenarios.}
A sequence of\x{ (admissible) beneficial structural and approved procedural} desirable transitions may return society to its initial state.
\begin{example}\label{ex:combined-cycle}
Figure~\ref{fig:CycTrae} illustrates such a cycle for a society with an open group.
Starting from a state with $g=20$ and $t=2$, the society first reduces its group size, then adjusts the voting threshold and subsequently expands the group, eventually returning to its initial configuration through a sequence of\x{ admissible} desirable one-step transitions.
\end{example}

\begin{figure}[!ht]\centering
\yy{
\includegraphics[width=\wFH]{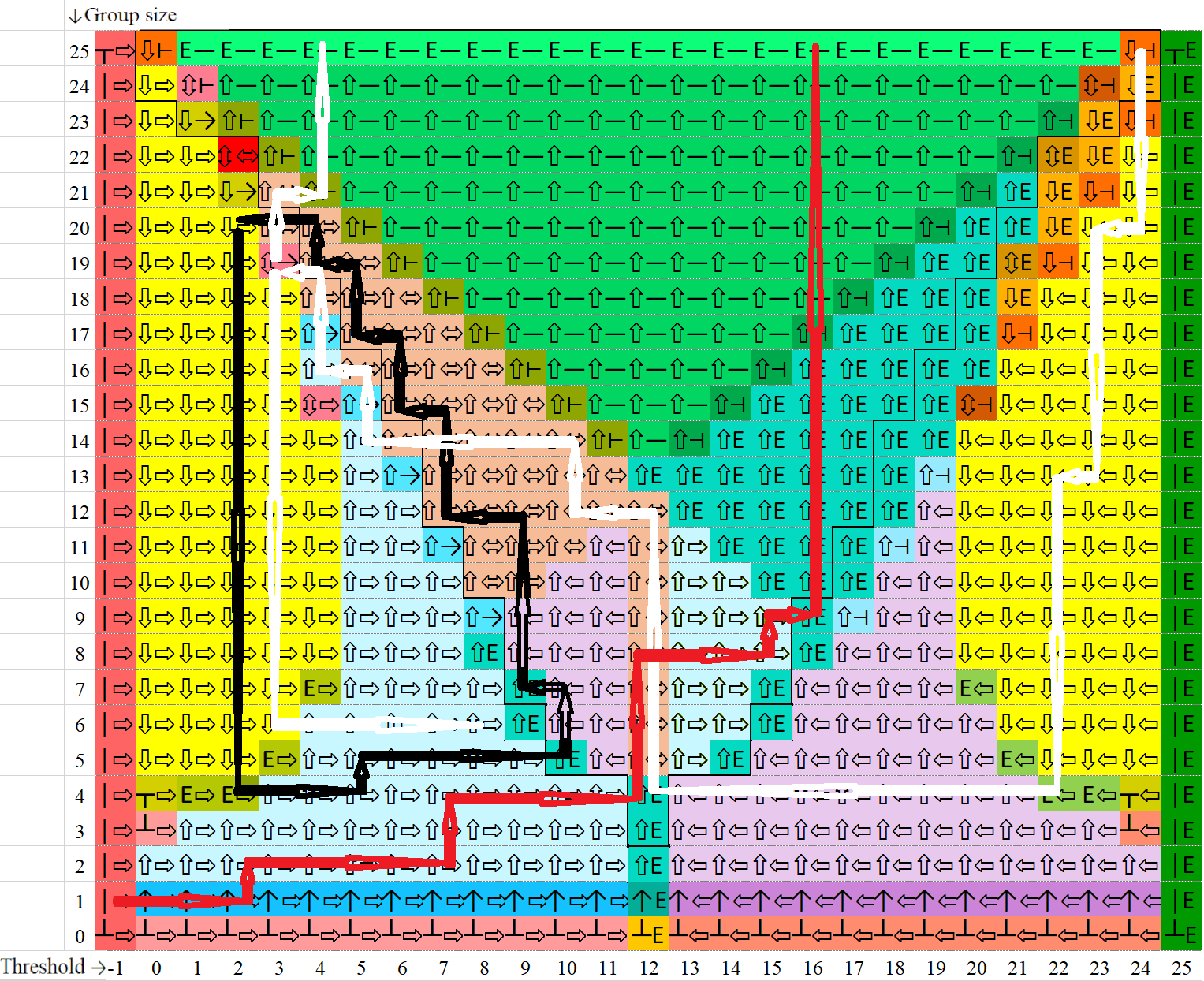}\ \includegraphics[width=\wFH]{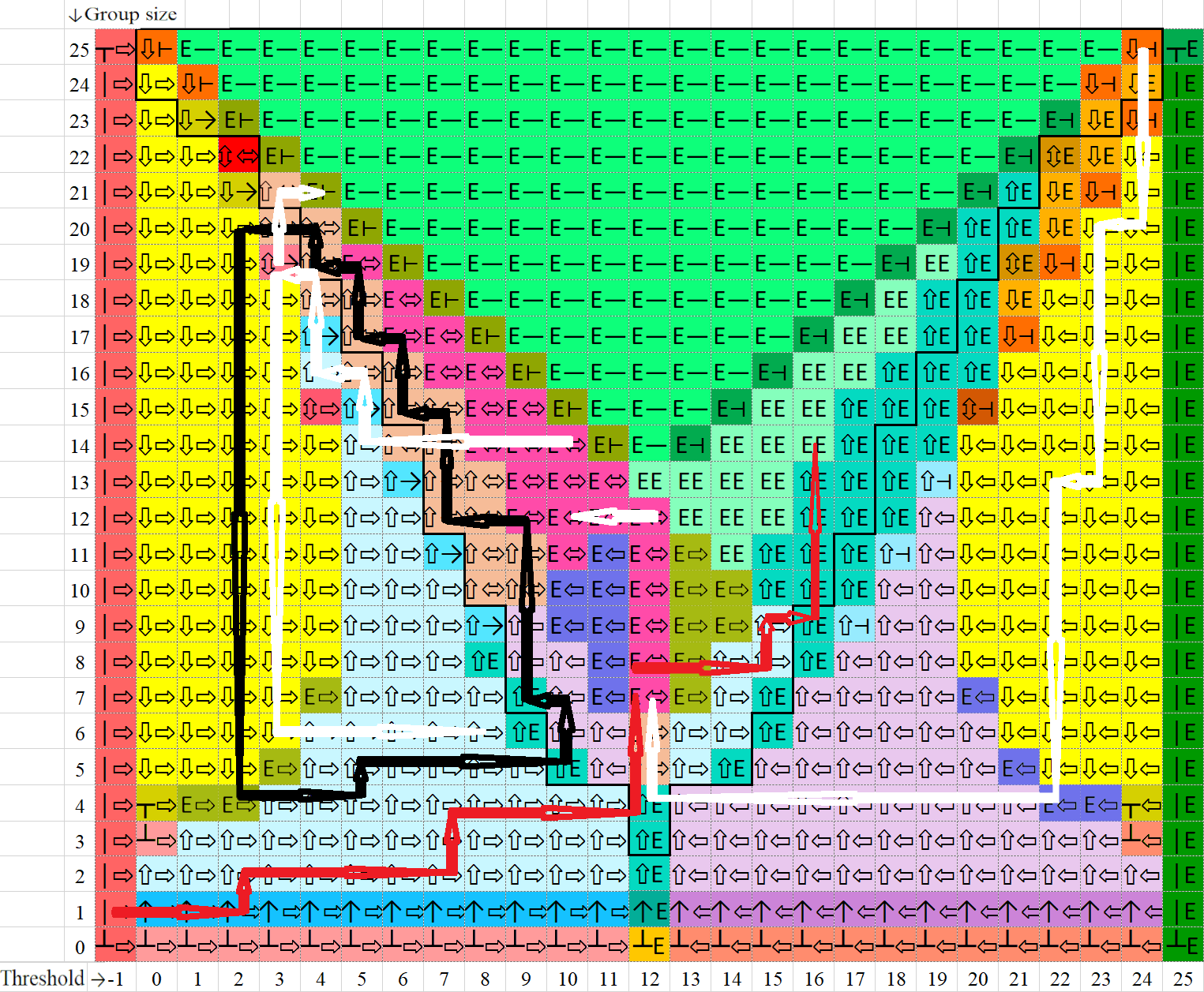}\\\ab
}
\caption{Combined scenarios of institutional change in a two-component society: (a) with an open group; (b) with a democratic group.
The highlighted routes consist of\x{ admissible} desirable one-step\x{ structural and procedural} transitions.
\label{fig:T12}\label{fig:Combi}}
\end{figure}

\textbf{Variety of routes.}
Figure~\ref{fig:Combi}a illustrates several combined routes for an open group. Some reach societies
with large groups, while others branch into paths leading to different regions of the parameter space.
The examples demonstrate the diversity of institutional configurations that can be connected by\x{
admissible} sequences of desirable structural and procedural transitions.

\textbf{Effect of democratic constraints.}
Figure~\ref{fig:Combi}b illustrates how restrictions on entry modify the available routes.
Some remain desirable\x{admissible}, while others are interrupted by the group's veto and cannot
be completed as shown. Nevertheless, democratic groups still admit combined cycles.

\begin{figure}[!t]\centering
\yy{
\includegraphics[height=\wF]{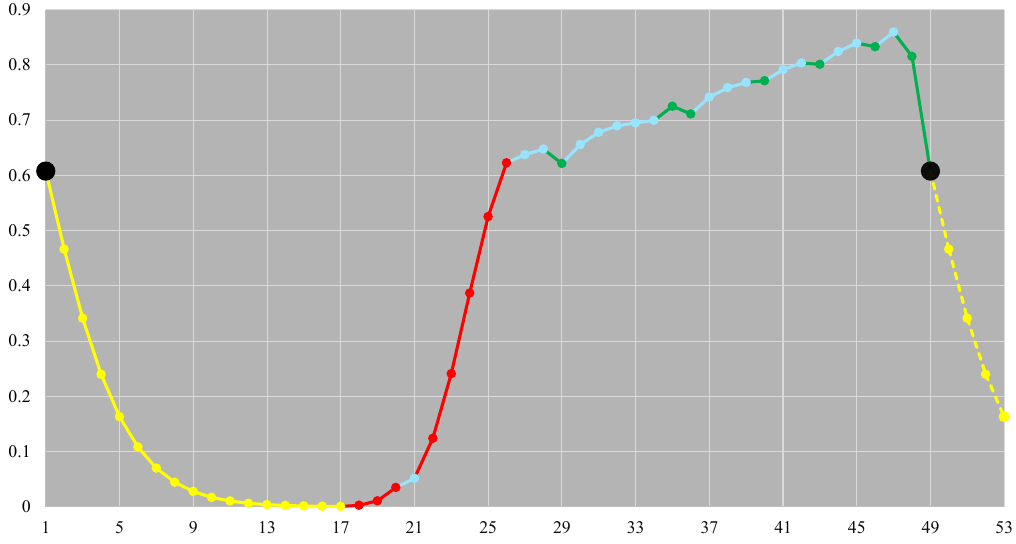}
}
\caption{Societal ECG along the cyclic route in Figure~\ref{fig:CycTrae}, for $\sigma=12$.
The colours indicate transitions towards greater atomisation (yellow), greater cooperation (blue), simple majority (red), and more liberal voting rules (green).
State 49 repeats the initial state; the dashed segment shows the beginning of the next cycle.
\label{fig:CycCapi}} 
\end{figure}

\textbf{Evolution of societal ECG.}
Figure~\ref{fig:CycCapi} shows the societal ECG along the cyclic route in
Figure~\ref{fig:CycTrae}. Along this route, transitions increasing atomisation reduce societal ECG,
whereas group expansion and movements towards simple majority increase it. Most transitions towards
more liberal voting rules also reduce ECG in this example. Thus, individually beneficial exits
from an open group may substantially reduce societal ECG.

\begin{figure}[!ht]\centering
\yy{
\includegraphics[height=\wF]{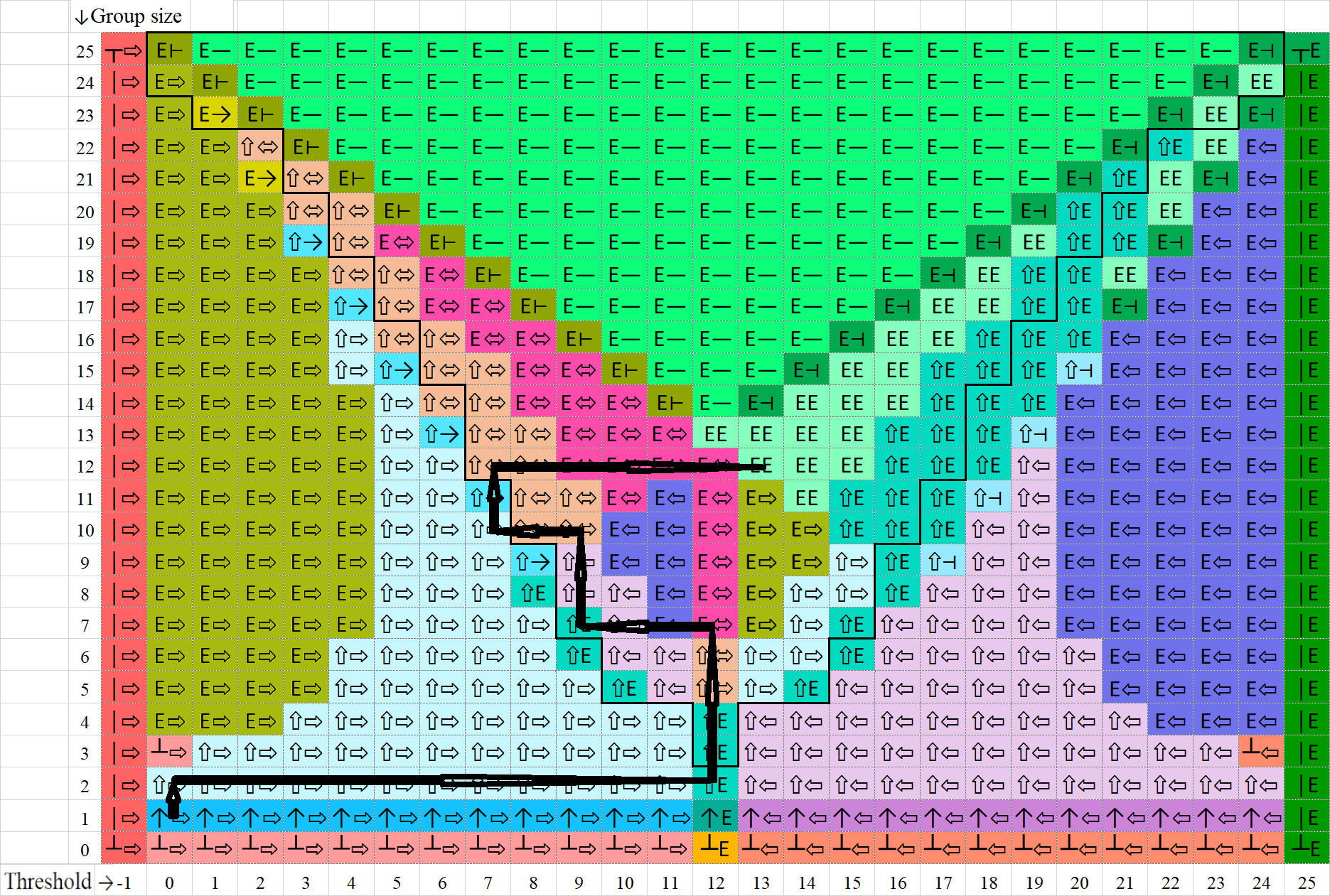}
}
\caption{An example of a combined scenario for a society with a mafia group.
The highlighted route includes changes in the voting threshold and a non-decreasing group size.
Transitions reducing group size are blocked by the group.
\label{fig:T14}\label{fig:CombiMaf}}
\end{figure}

\textbf{Restricted structural reversibility under mafia constraints.}
In an $I|G$ society with $0\le t\le n-1$, a mafia group of size $g>1$ cannot shrink by voluntary departures
(Corollary~\ref{co:mafia-no-exit}). Hence any cycle involving a non-trivial group contains no structural changes, although
procedural cycles remain possible. Neutral switches between an empty group and a singleton group are
a degenerate exception, involving no change in voting strategies (Paragraph~\ref{par:StrategicEquiv}).
Figure~\ref{fig:CombiMaf} illustrates a combined route with non-decreasing group size and non-monotonic threshold changes.
The conclusion need not hold for two competing groups, where neutral departures from a non-pivotal mafia may be admissible.

\begin{figure}[!ht]\centering
\yy{
\includegraphics[height=\hFH]{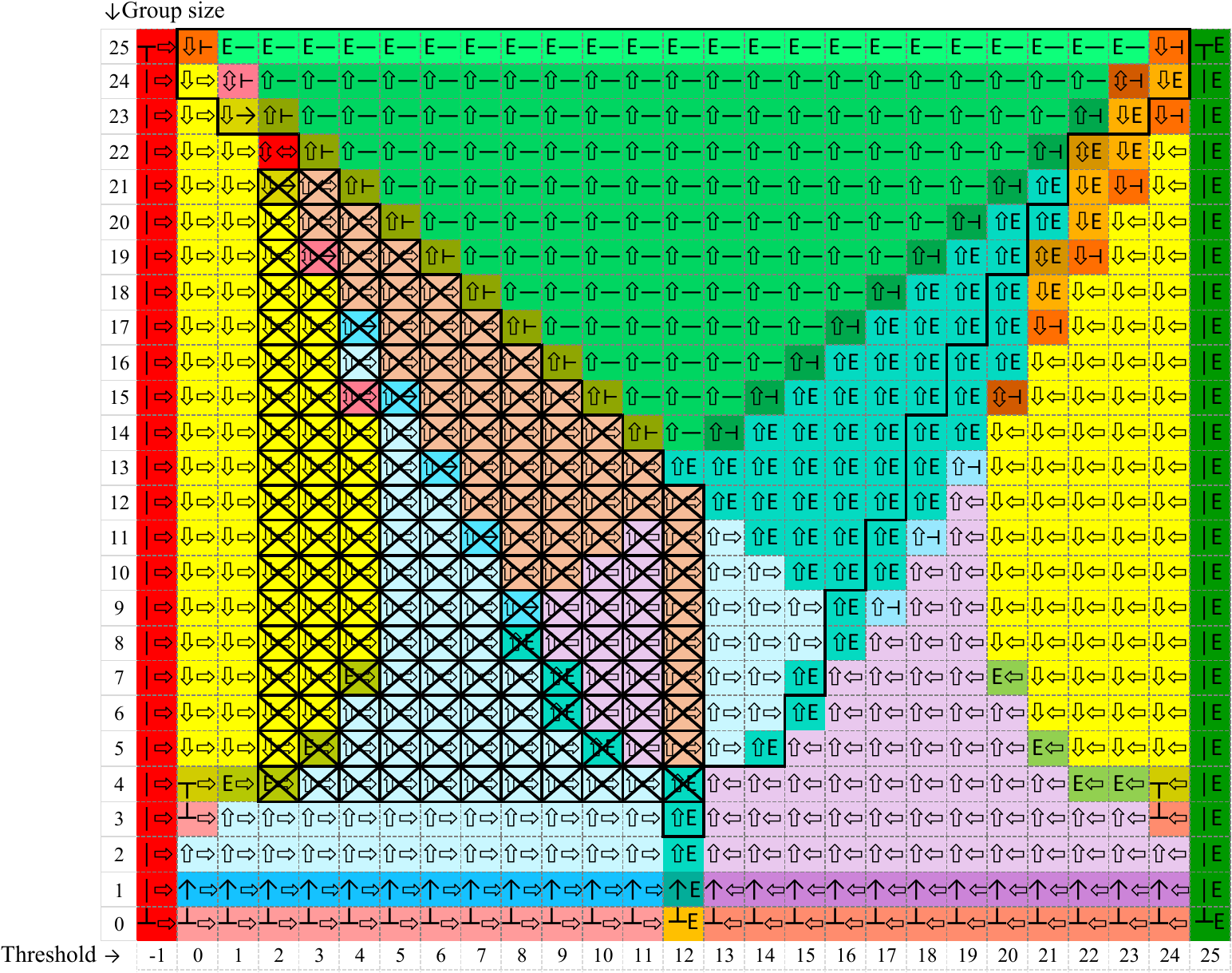}\ \includegraphics[height=\hFH]{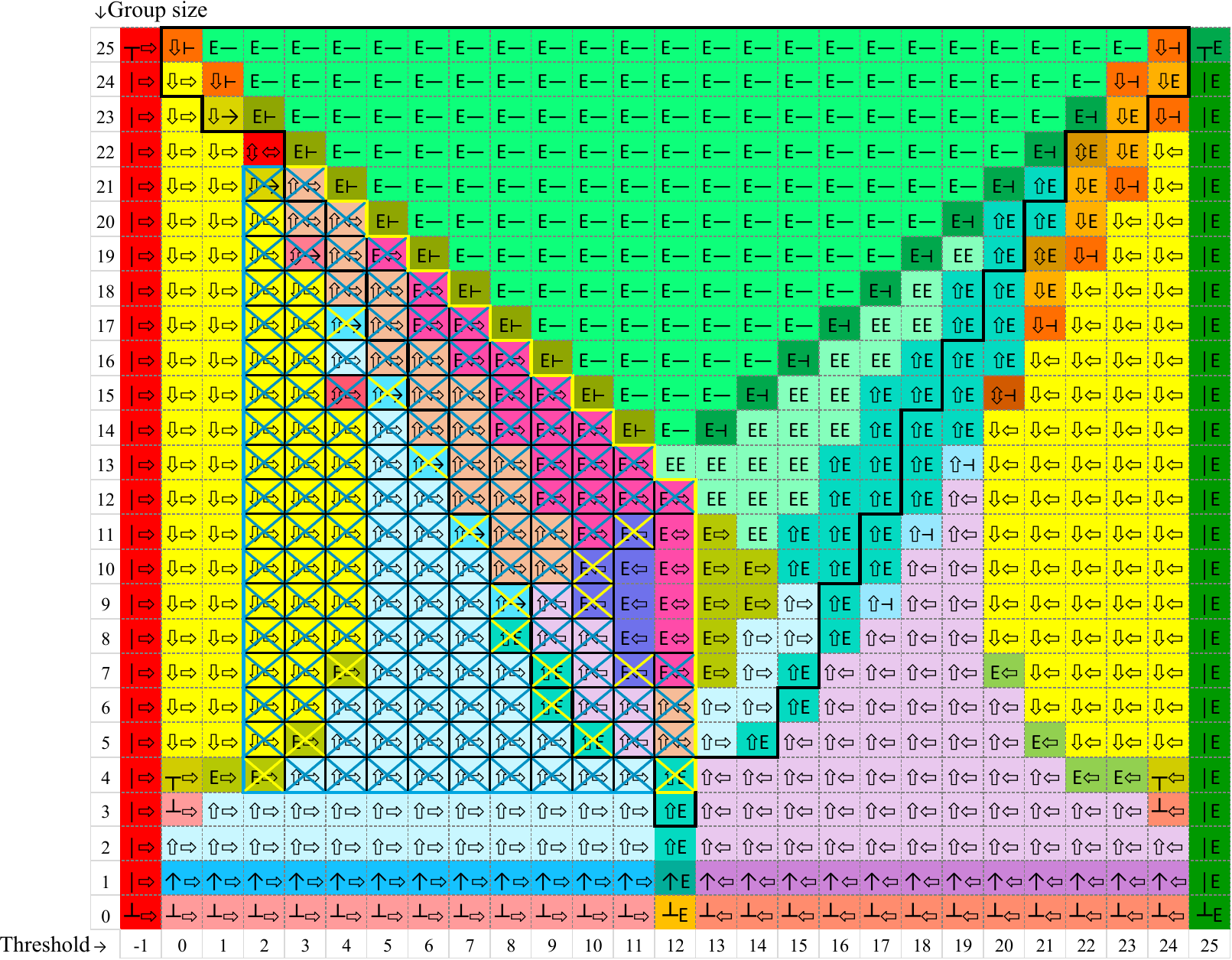}\\\ab  
}
\caption{Crosses mark the largest strongly connected component for (a)~an open group and (b)~a democratic group. In each panel, the only other nontrivial component consists of $(1,22)$ and $(2,22)$.
\label{fig:Domains}} 
\end{figure}

\textbf{Regions of mutual reachability.}
Figure~\ref{fig:Domains} shows the largest strongly connected components for the cases involving open or democratic groups. The states in these components are marked with crosses. Any state in each component can be reached from any other through a sequence of desirable transitions.
For a democratic group, the region contains seven fewer states than for an open group: $t=11$, $g\in\{8,9,10\}$, and $t=12$, $g\in\{8,9,10,11\}$.
In each case, the only other nontrivial component consists of $(1,22)$ and $(2,22)$.

\noindent\textbf{From one group to two.}
The analysis of two-component societies has revealed a variety of possible evolutionary patterns,
including cycles, mutually accessible regions, and equilibria. The institutional rules governing
entry and exit substantially affect these patterns, while structural and procedural transitions
together determine the range of possible evolutionary paths.
A second group introduces comparisons that do not arise in two-component societies: the groups
may differ in size and influence, and their members may receive different ECGs despite following
the same utilitarian strategy. The next section therefore considers three-component societies
$I|G1|G2$ and examines how the relative performance of the groups depends on their sizes and
the voting threshold.
%

\needspace{5\baselineskip}
\section{Capital Gains and Transitions in 3-Component Societies}\label{s:3comp} 
\subsection{Which Group Has a Greater Capital Gain?}

Consider an $I|G1|G2$ society with $1\le g_1<g_2$ and
$\ell=n-g_1-g_2$ individualists in a neutral Gaussian environment
$N^{0,\sigma}$. Let $t\in\{0,\ldots,n-1\}$ be the strict voting
threshold. The number of individualists voting in favour is distributed
as $Y\sim\Bi(\ell,1/2)$. For the comparison of the two
groups, define
\begin{equation}\label{eq:group_windows}
 C_t=\Pr(t-g_1-g_2<Y\le t),\qquad
 D_t=\Pr(t-g_2<Y\le t-g_1).
\end{equation}
Since the second interval is contained in the first,
$0\le D_t\le C_t$, and $C_t>0$ for the specified thresholds.

\begin{theorem}[Comparison of utilitarian groups]\label{th:group_comparison}
Under the above assumptions, the following statements hold.
\begin{enumerate}
\item[\tu{(i)}] \textit{General comparison criterion.}
The expected capital gains of members of the two groups are
\begin{equation}\label{eq:group_ECG_comparison}
 \E(d^{\mathrm{gr1}})
   =\frac{\sigma}{2\sqrt{2\pi g_1}}(C_t-D_t),\qquad
 \E(d^{\mathrm{gr2}})
   =\frac{\sigma}{2\sqrt{2\pi g_2}}(C_t+D_t).
\end{equation}
Consequently,
\begin{equation}\label{eq:group_comparison_criterion}
 \E(d^{\mathrm{gr2}})>\E(d^{\mathrm{gr1}})
 \quad\Longleftrightarrow\quad
 \frac{D_t}{C_t}>
 \frac{\sqrt{g_2}-\sqrt{g_1}}{\sqrt{g_2}+\sqrt{g_1}}.
\end{equation}
Replacing $>$ by $=$ or $<$\, on both sides also gives an equivalence.

\item[\tu{(ii)}] \textit{Dominance near simple majority.}
If $n=2m+1$ and $g_2\le m$, then for\,
$t\in\{m-1,m,m+1\}$,
\begin{equation}\label{eq:group_majority_bound}
 \frac{\E(d^{\mathrm{gr2}})}{\E(d^{\mathrm{gr1}})}
 \ge \sqrt{\frac{g_2}{g_1}}>1.
\end{equation}
Thus the larger group has a strictly higher per-member ECG at
simple majority and at both adjacent integer thresholds.

\item[\tu{(iii)}] \textit{Sharpness of the majority neighbourhood.}
For every odd $n=2m+1\ge5$, the society with
$g_1=m-1$, $g_2=m$ and $\ell=2$ satisfies, at $t=m\pm2$,
\begin{equation}\label{eq:group_first_reversal}
 \frac{\E(d^{\mathrm{gr1}})}{\E(d^{\mathrm{gr2}})}
 =\sqrt{\frac{m}{m-1}}>1.
\end{equation}
Hence two votes is the smallest distance from simple majority
at which the smaller group can outperform the larger one
when both are submajoritarian.

\item[\tu{(iv)}] \textit{Extreme thresholds.}
Without the restrictions of \tu{(ii)} on $n$ and $g_2,$
if $0\le t<g_1$ or $n-g_1\le t\le n-1,$ then
\begin{equation}\label{eq:group_extreme_bound}
 \frac{\E(d^{\mathrm{gr1}})}{\E(d^{\mathrm{gr2}})}
 =\sqrt{\frac{g_2}{g_1}}>1.
\end{equation}
Equivalently, $D_t=0$ precisely at these thresholds;
$D_t>0$ for $g_1\le t\le n-g_1-1$.
\end{enumerate}
\end{theorem}

\subsection{Setting 1: Desired Transitions When One Group Is Fixed}

We examine three-component societies in which Group~1 is fixed and Group~2 may gain or lose members.
We compare the ECGs of the three categories of agents and the incentives of potential movers.

\subsubsection{Cooperation vs Atomisation}\label{sss1:atomi}

As before, we consider $n=25$ agents in a neutral Gaussian environment ($\mu=0$, $\sigma=12$).
Suppose that Group~1 is fixed, of size $g_1=6$, Group~2 is variable of size $0\le g_2\le19$, and there are $\ell=19-g_2$ 1-agents.
The voting threshold $t$ varies from $-1$ to $25$. The diagrams below show the effects of one-step changes in $g_2$, with $g_1$ fixed.

\begin{figure}[!t]\centering
\yy{
\includegraphics[height=\TDh]{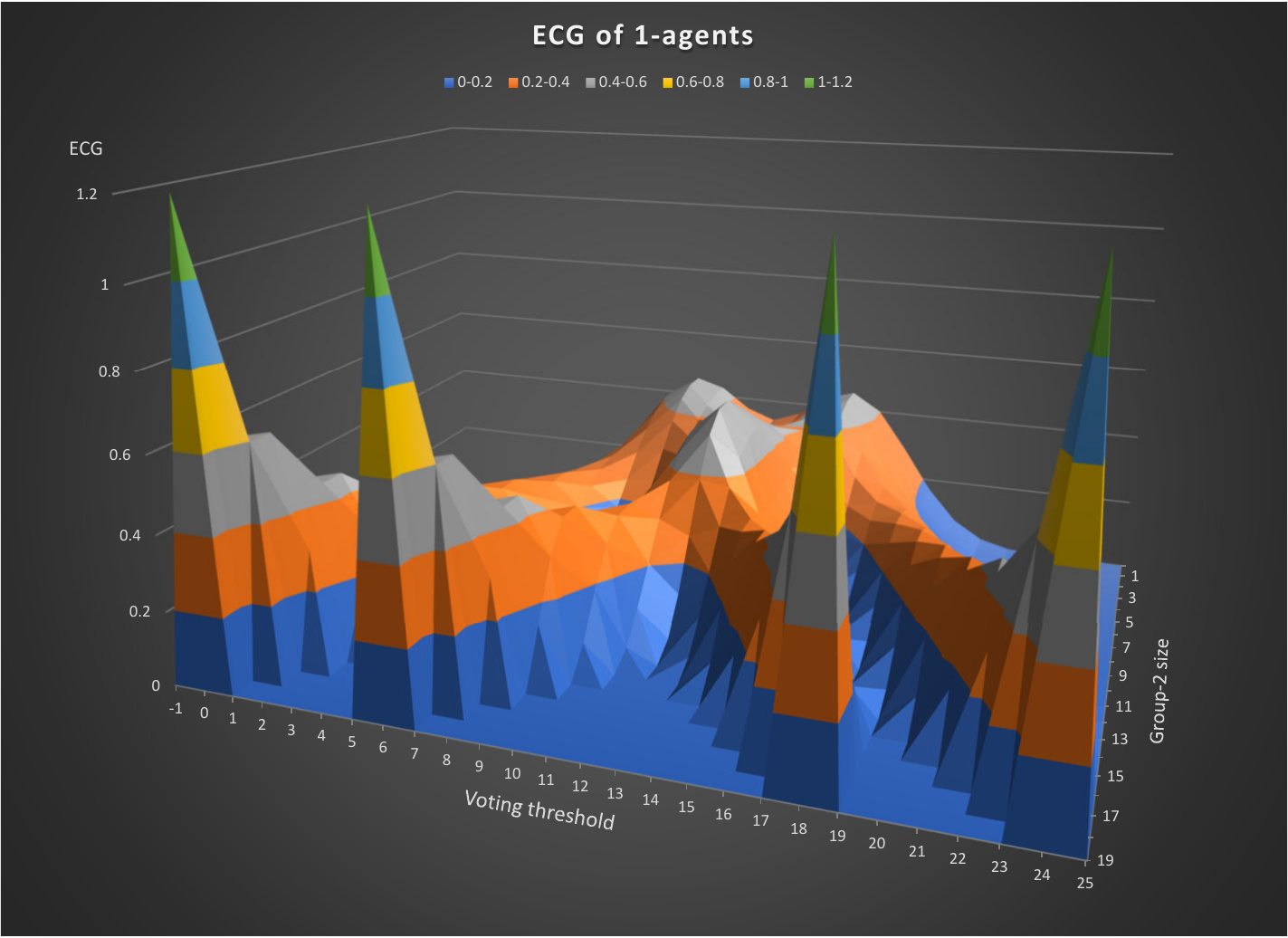}\ \includegraphics[height=\wE]{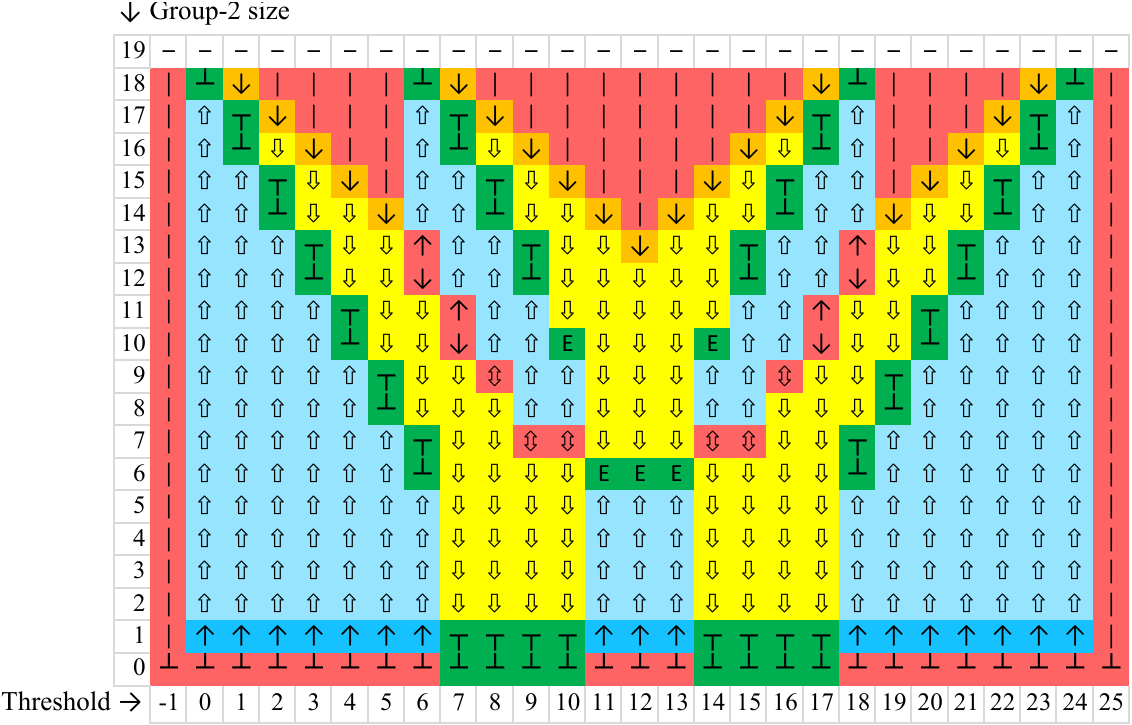}\\\ab
}
\caption{(a)~\ECG\ of 1-agents as a function of $g_2$ and $t$;
(b)~structural transitions beneficial to 1-agents, for $g_1=6$.
\label{fig:A2}}
\end{figure}

Figure~\ref{fig:A2}a shows the ECG of 1-agents. In accordance with Theorem~\ref{th:threshold-reflection}, the surface is symmetric about $t=12$ (as well as the ECG surfaces of all other agents in this environment). It has four global maxima, all at $\ell=1$ ($g_2=18$), with $t\in\{0,6,18,24\}$. 

At these thresholds, the sole 1-agent can be pivotal in different ways. At $t=0$, her positive vote alone secures acceptance; at $t=6$ or $t=18$, it completes a winning coalition with Group~1 or Group~2, respectively; and at $t=24$, she can block a proposal even if both groups support it.
As $g_2$ decreases, the peaks extend into lower ridges and local maxima.

In the red triangular regions of Figure~\ref{fig:A2}b, the ECG of 1-agents is zero. 
In blue and yellow regions, their ECG increases as $g_2$ increases and decreases, respectively.
Transitions towards neighbouring ridges are favourable to 1-agents, and equilibrium states or macrostates occur along parts of the ridges.

For $t\in[0,6]\cup[18,24]$, the highest ECG of 1-agents occurs when they are in a minority.
For $t\in\{7,8,16,17\}$, an absent or minimal Group~2 yields a local maximum, but larger values
of $g_2$ give a higher ECG. For $t\in\{9,10,14,$ $15\}$, the global maximum is attained at
$g_2\in\{0,1\}$. Near simple majority ($t\in[11,13]$), the optimal configuration has two groups
of equal size, $g_2=g_1=6$.

\begin{figure}[!t]\centering
\yy{
\includegraphics[height=\TDh]{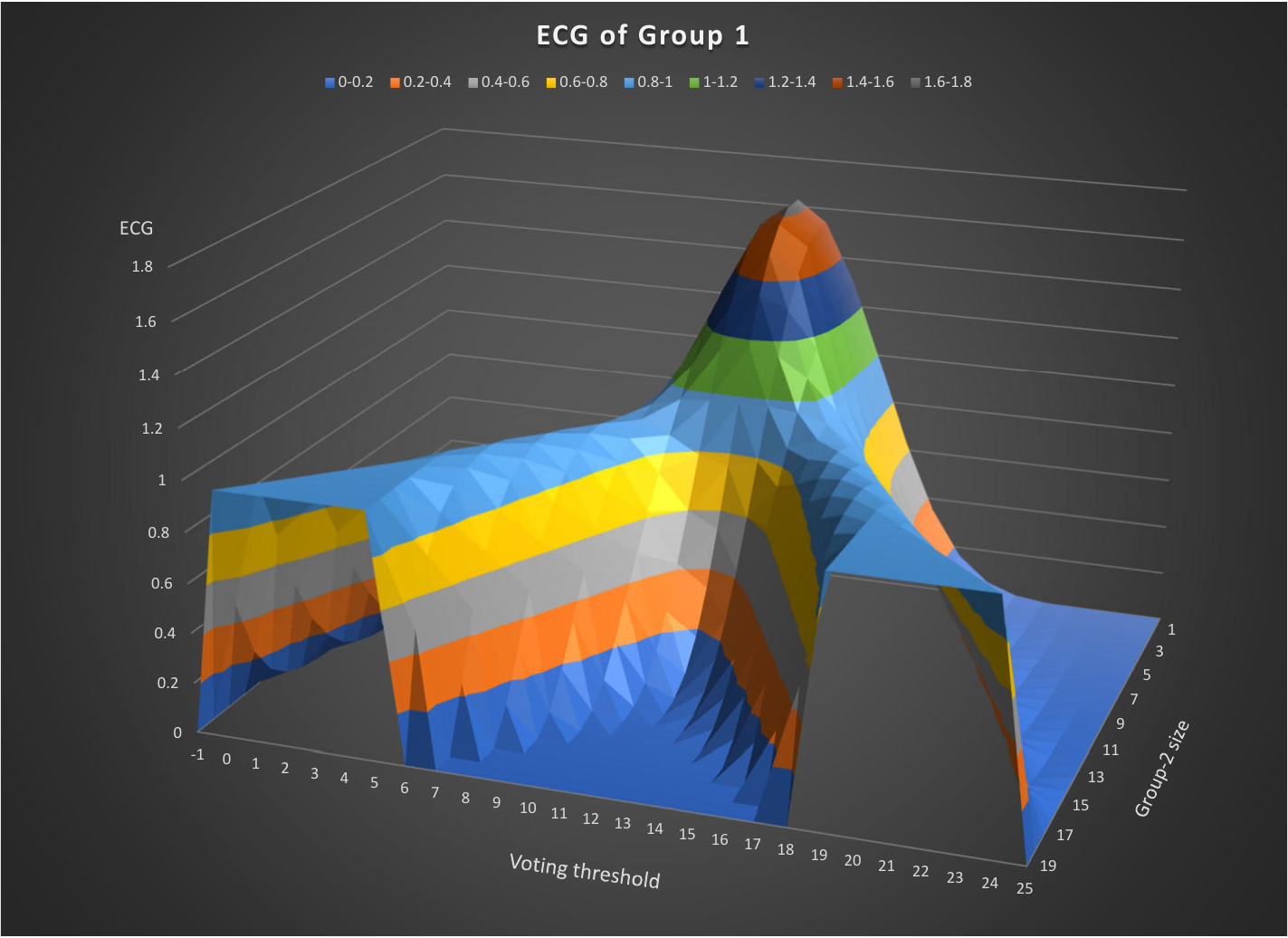}\ \includegraphics[height=\wE]{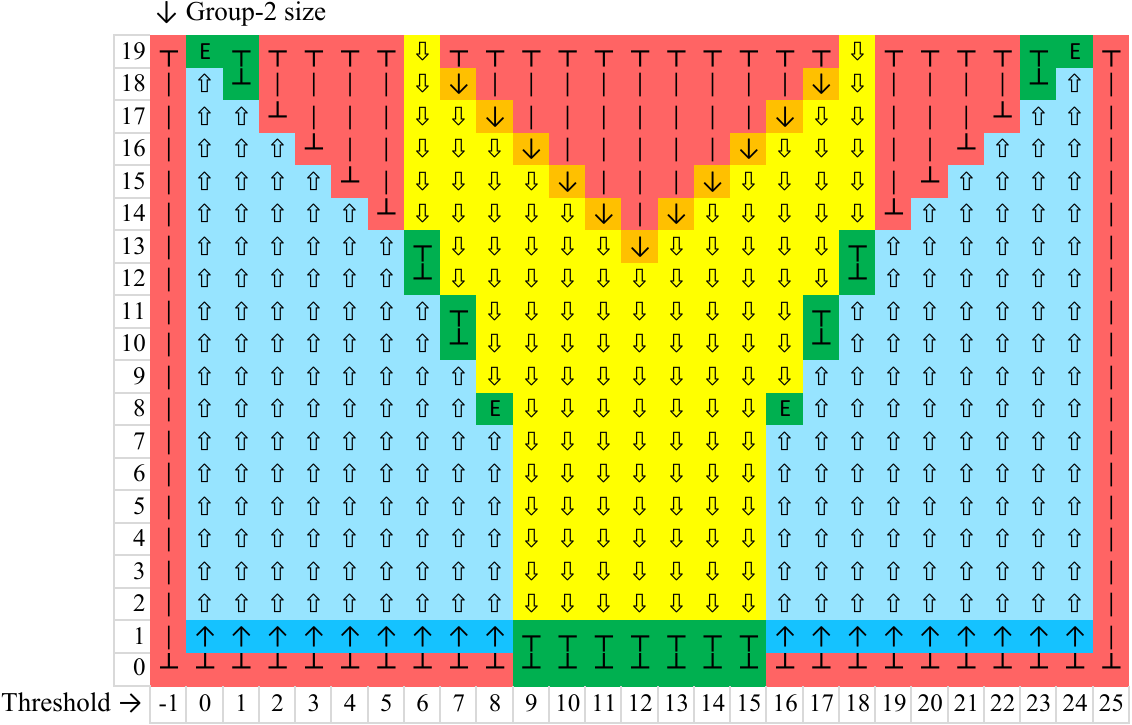}\\\ab
}
\caption{(a)~\ECG\ of members of Group~1 as a function of $g_2$ and $t$;
(b)~structural transitions beneficial to members of Group~1, for $g_1=6$.
\label{fig:A3}}
\end{figure}

Figure~\ref{fig:A3} gives the corresponding results for members of Group~1. Its ECG surface has
two ridges meeting at a global maximum at $t=12$ and $g_2\in\{0,1\}$, when Group~2 is absent or
consists of a single agent. At this maximum, the ECG of a 1-agent is about 21\% of that of a
Group~1 member. The transition diagram is Y-shaped and symmetric about $t=12$.

\begin{figure}[!t]\centering
\yy{
\includegraphics[height=\TDh]{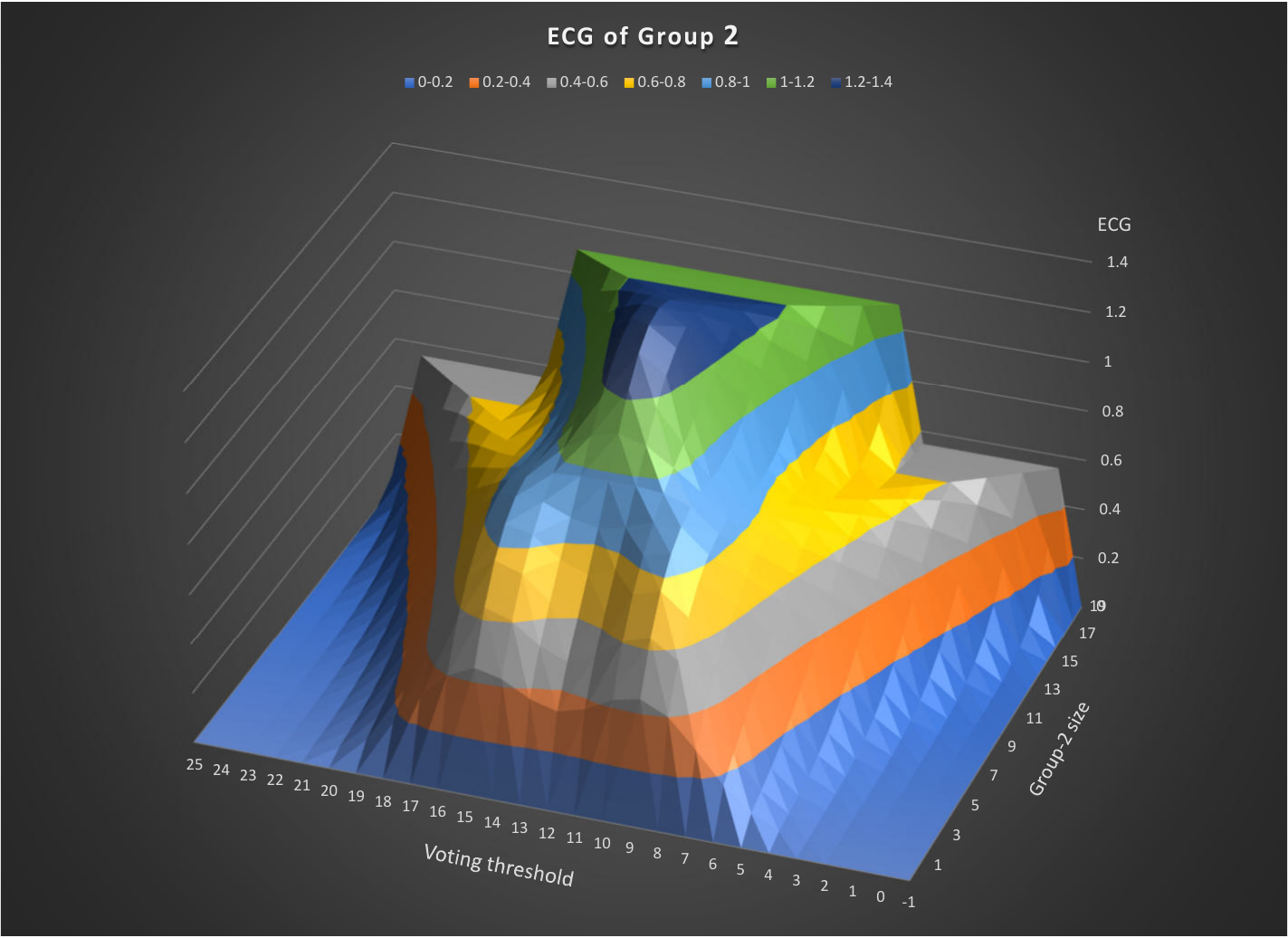}\ \includegraphics[height=\wE]{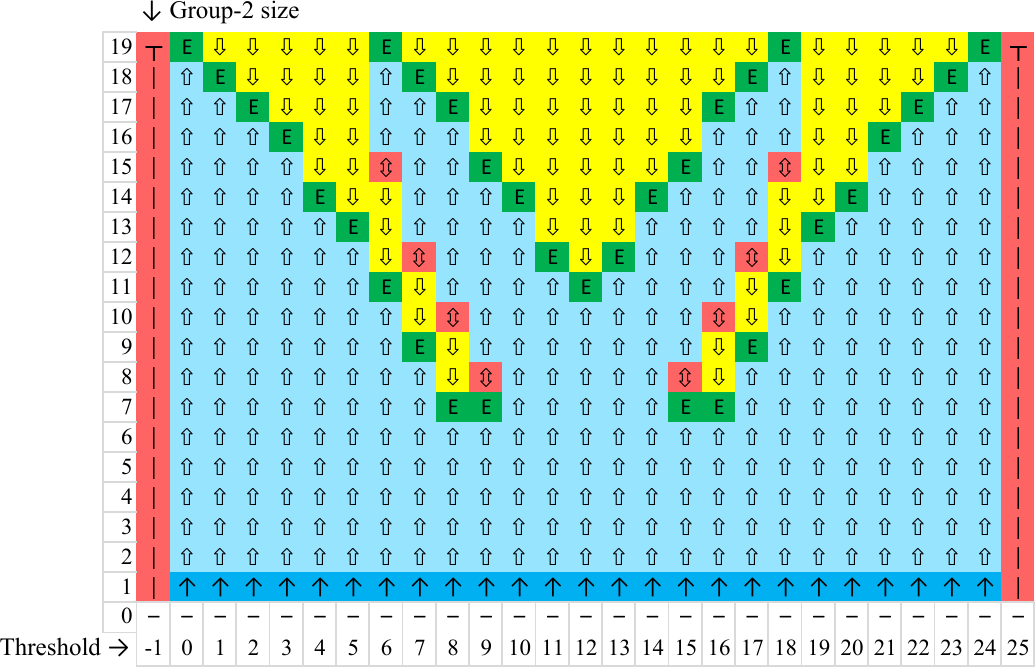}\\\ab
}
\caption{(a)~\ECG\ of members of Group~2 as a function of $g_2$ and $t$;
(b)~structural transitions beneficial to members of Group~2, for $g_1=6$.
\label{fig:A4}}
\end{figure}

For Group~2 (Figure~\ref{fig:A4}), the global ECG maximum occurs at $(t,g_2)=(12,11)$.
At this state, Group~2 almost controls collective decisions: proposals supported by it are nearly
always accepted, while those opposed by it are nearly always rejected. Its control is not complete,
however, and further enlargement at $t=12$ reduces the ECG of its members. The transition diagram
also shows ridges of equilibria at liberal and conservative thresholds.

\begin{figure}[!t]\centering
\yy{
\includegraphics[height=\wE]{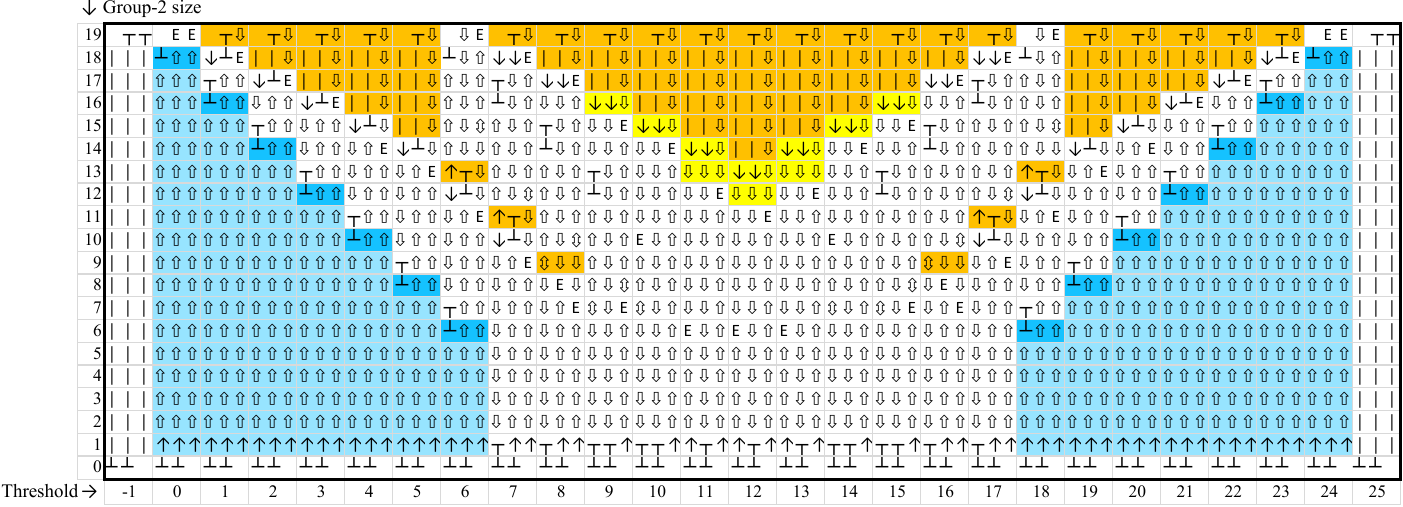}
}
\caption{Agreement on structural transitions among 1-agents (left symbol), members of Group~1
(central symbol), and members of Group~2 (right symbol), for $g_1=6$.
\label{fig:A5}}
\end{figure}

Figure~\ref{fig:A5} combines the ECG comparisons shown in Figures~\ref{fig:A2}b,
\ref{fig:A3}b, and~\ref{fig:A4}b. Blue regions at strongly liberal and conservative thresholds
indicate broad agreement among the three categories on expanding Group~2. In the dark-blue regions, one category is neutral. Together, these regions account for about one third of the non-trivial states. Smaller triangular regions show agreement on reducing Group~2, often with two categories remaining neutral.

Outside these regions, the interests of the three categories diverge. Conflict between the two
groups is especially pronounced near simple majority ($t\in[10,14]$), where expansion of Group~2
may substantially reduce the ECG of members of Group~1.

\begin{figure}[!t]\centering
\yy{
\includegraphics[height=\wEe]{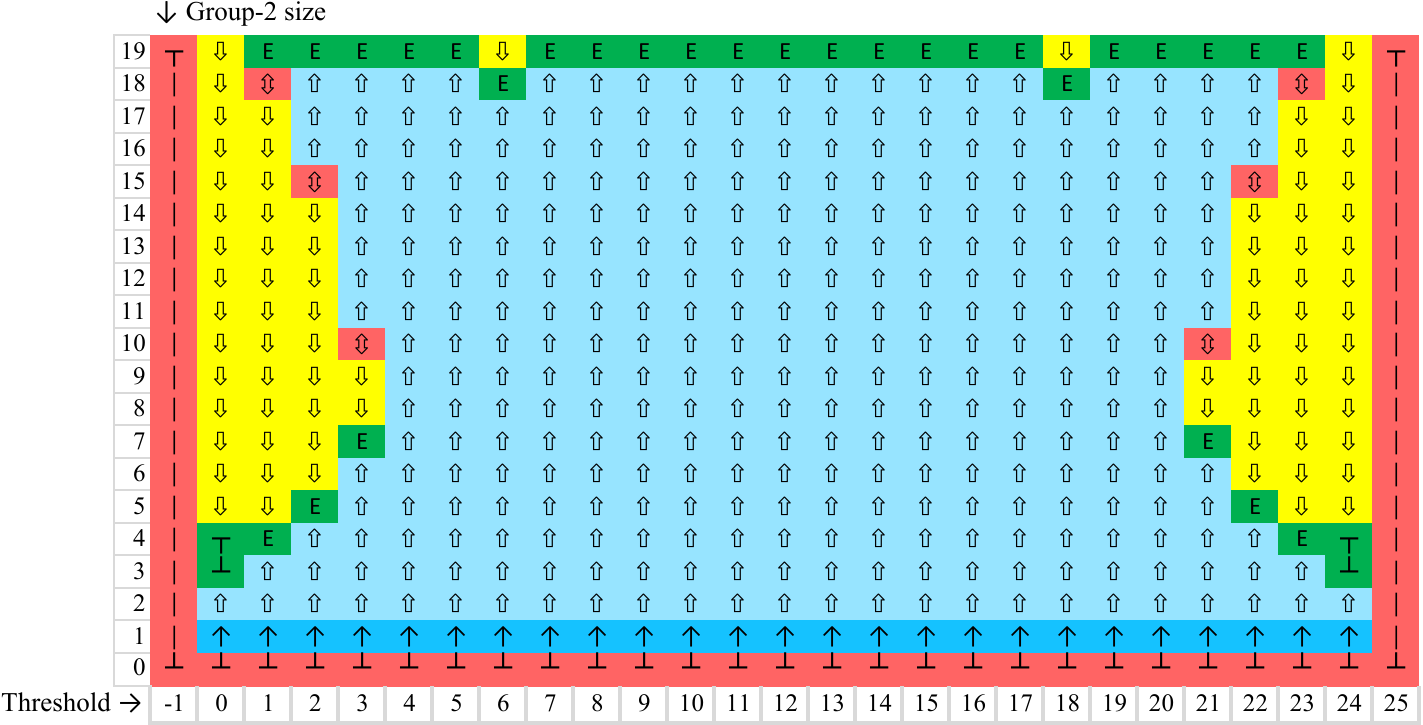}\ \includegraphics[height=\wEe]{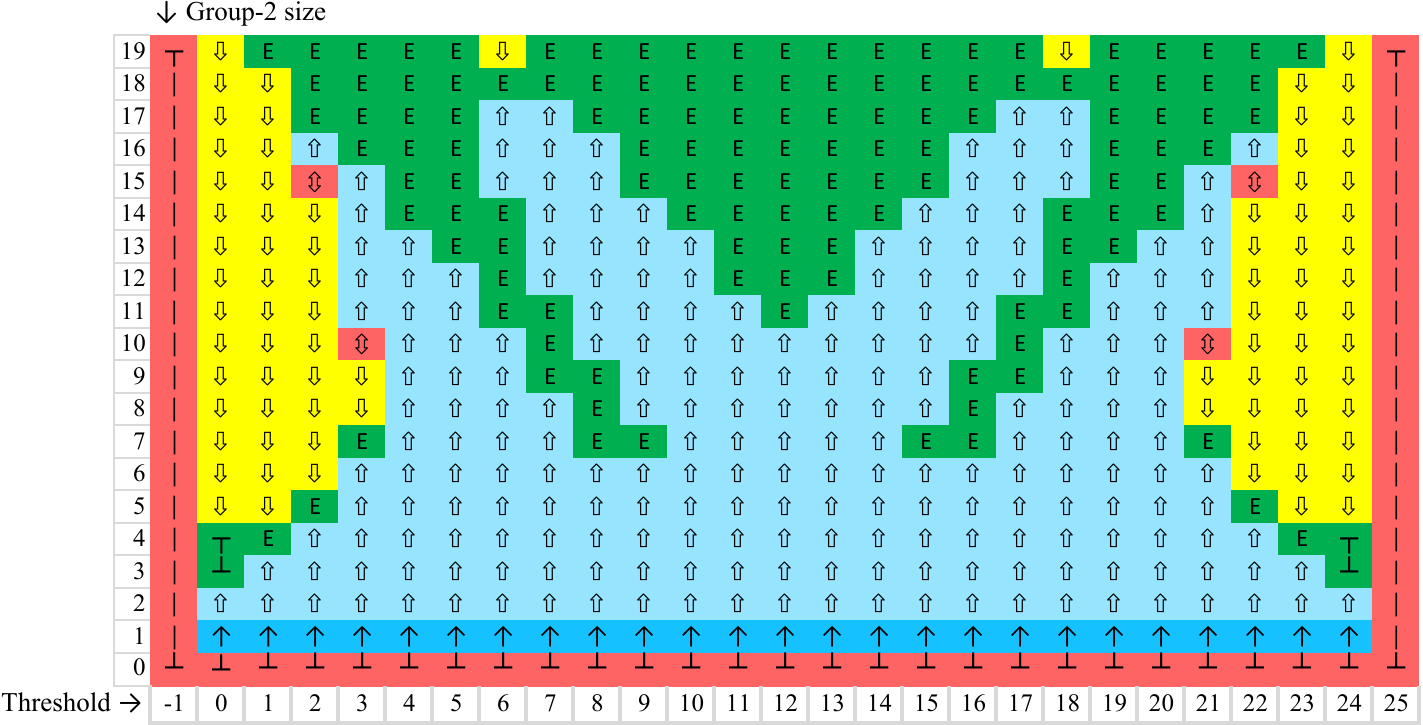}\\\ab\\
\includegraphics[height=\wEe]{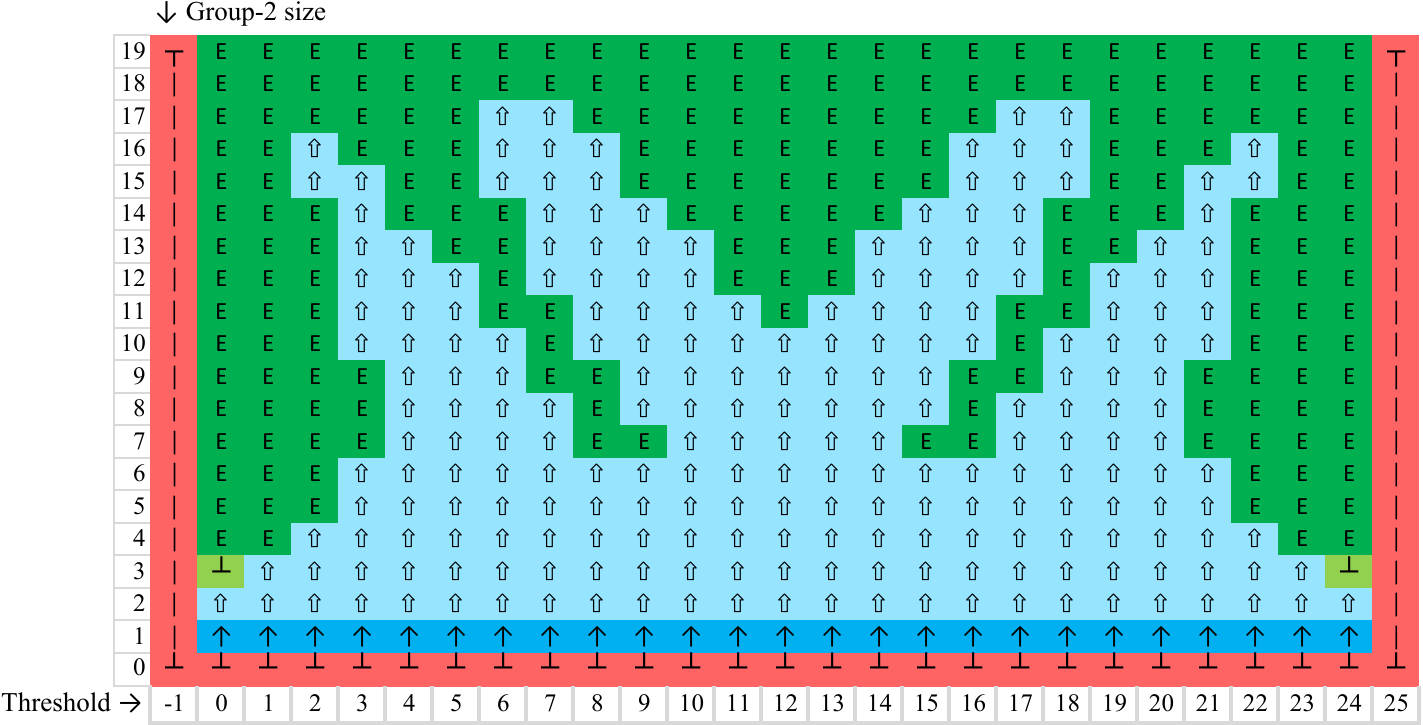}\\(c)
}
\caption{Structural transitions beneficial to potential movers, for $g_1=6$, when Group~2 is
(a)~open, (b)~democratic, and (c)~mafia-type.
\label{fig:A6}}
\end{figure}

We now consider the incentives of potential movers: 1-agents who may join Group~2 and
members of Group~2 who may leave it and become 1-agents (Figure~\ref{fig:A6}).

For an open Group~2 (Figure~\ref{fig:A6}a), the transition diagram resembles that of a
single-group society (Figure~\ref{fig:T1}). At intermediate thresholds $4\le t\le20$,
entry is beneficial to 1-agents throughout the range $1\le g_2\le18$, except at
$(t,g_2)=(6,18)$ and $(18,18)$. This creates a broad region of snowball-type cooperation.
By contrast, atomisation regimes occur at strongly liberal ($t\in[0,3]$) and strongly
conservative ($t\in[21,24]$) thresholds.

Successive reductions of Group~2 in the atomisation regions lead towards equilibria or
equilibrium macrostates, depending on the threshold. Even when $g_2=19$ and no 1-agents remain,
exit from Group~2 can be beneficial at $t=6$ or $t=18$. At $t=6$, the mover's vote can
complete a winning coalition with Group~1; at $t=18$, it can be decisive alongside Group~2.

Compared with the open-group case, Figures~\ref{fig:A6}b and~\ref{fig:A6}c display additional
equilibria because democratic and mafia-type rules block some transitions beneficial to movers.

In particular, a democratic Group~2 of size $g_2=18$ vetoes the last individualist's entry for $1\le t\le23$ except at $t=6,18$. At these two thresholds, the group would welcome entry, but the individualist would lose.
At $t\in\{4,10,14,20\}$, group expansion is admissible up to $g_2=14$, but further entry is blocked because it reduces the ECG of existing members.

Figure~\ref{fig:A6}c shows no voluntary exits from the mafia Group~2 in the illustrated setting with a\x{ fixed} six-member Group~1 at $g_2>1,\ 0\le t\le24$. This is consistent with Corollary~\ref{co:mafia-no-exit}: for $0\le t\le n-1$, Group~2 has a positive probability of being pivotal whenever it contains more than one member.

\subsubsection{Liberalism vs Conservatism}\label{sss1:LibCons}

\begin{figure}[!t]\centering
\yy{
\includegraphics[width=0.48\textwidth]{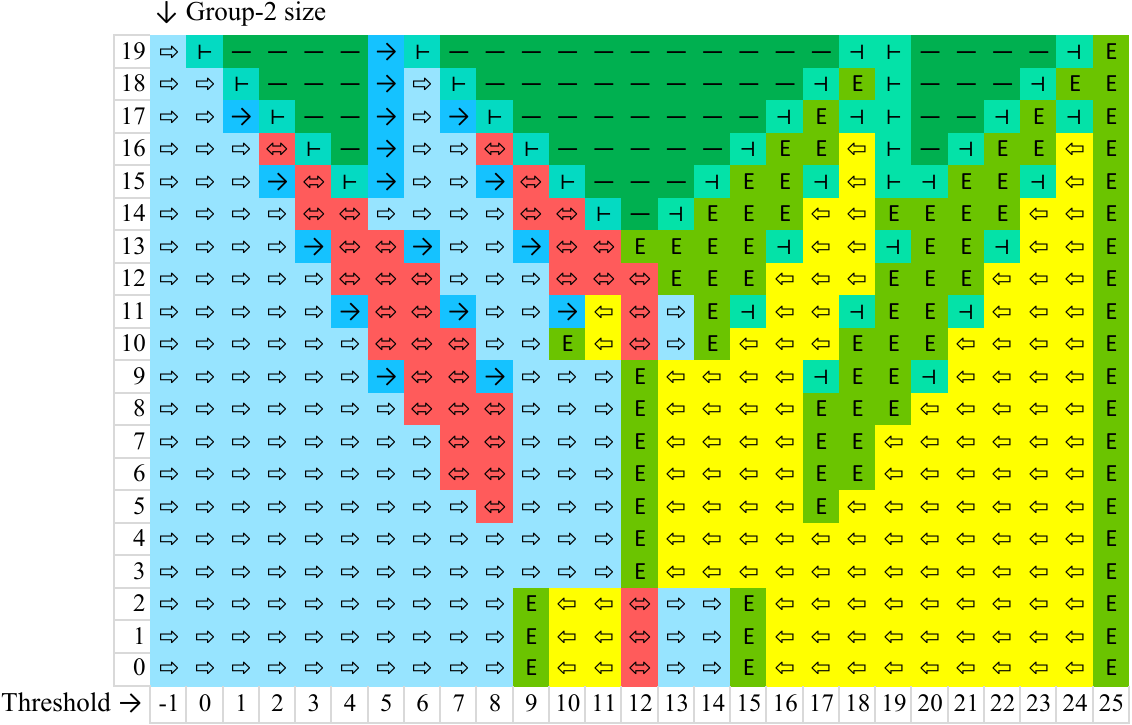}\ \includegraphics[width=0.48\textwidth]{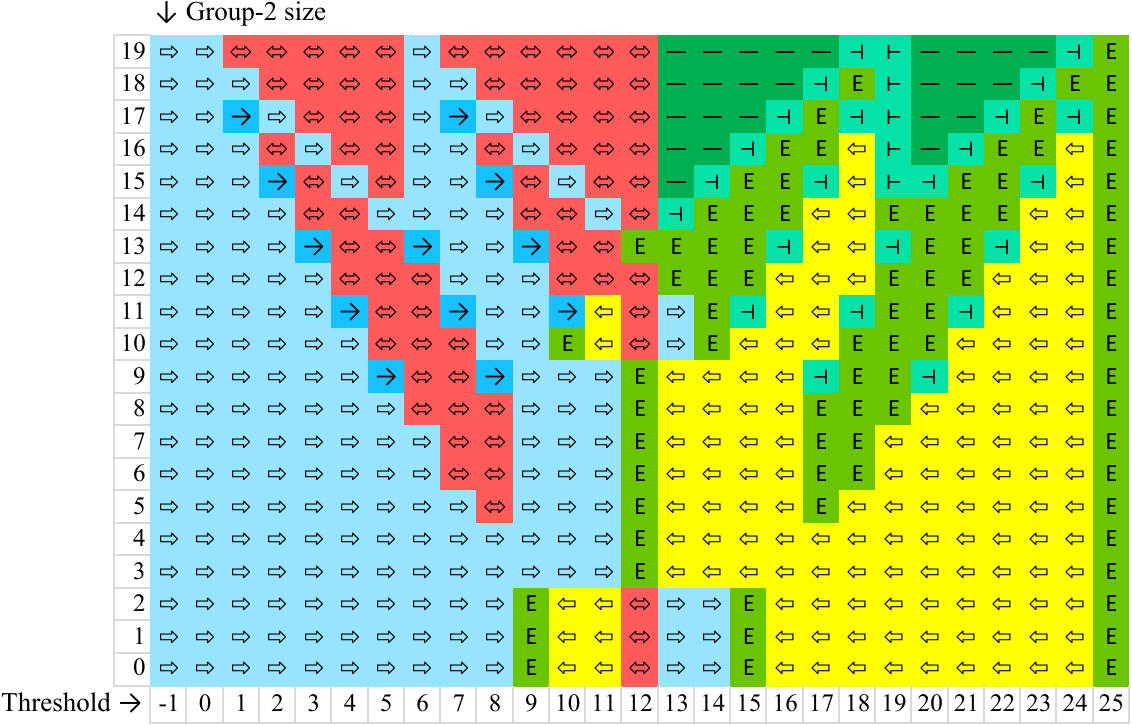}\\\ab
}
\caption{Procedural transitions: one-step changes in the voting threshold $t$ at $g_1=6$.
Abstentions are (a)~ignored or (b)~counted with weight $0.5$.
\label{fig:A7}}
\end{figure}

Figure~\ref{fig:A7} shows one-step changes of the threshold, each decided by voting under the
current rule. Agents support a change that raises their ECG, oppose one that lowers it, and
abstain when their ECG is unchanged. The diagrams differ in whether abstentions contribute
nothing (panel (a)) or half a vote in favour (panel (b)).

\textbf{The role of abstentions.}
Under the second convention, a threshold change can be approved even when strict supporters alone cannot secure its adoption. In such cases, the half votes of abstaining agents provide the additional support.
Figure~\ref{fig:A7} shows that this support can become decisive when $t\le12$ and the transition under the first convention is neutral.

The diagrams contain several regions of procedural equilibria, where no change to either neighbouring threshold is admissible\x{approved}. 
For intermediate values of $g_2$ ($3\le g_2\le9$), simple majority ($t=12$) \x{can be}is an equilibrium; when Group~2 is very small or absent ($0\le g_2\le2$), equilibria may instead lie away from $t=12$.
The prevailing tendency is towards majority rule, but at very small or medium ($g_2\in\{10,11\}$) group sizes some near-majoritarian states exhibit centrifugal tendencies towards more liberal or conservative rules.

\subsection{Setting 2: Transitions Between Groups}

In this setting, $\ell=6$ individualists remain outside the groups, while the other $19$ agents may switch between Group~1 and Group~2.
Thus, $g_1+g_2=19$, and each structural transition increases one group by one member while reducing the other by one.
We call such intergroup structural transitions \emph{transfers}.
Unlike the preceding setting, they leave the total number of group members and individualists unchanged.

\subsubsection{Intergroup Redistribution}\label{sss2:atomi}

\begin{figure}[!t]\centering
\y{
\includegraphics[height=\TDh]{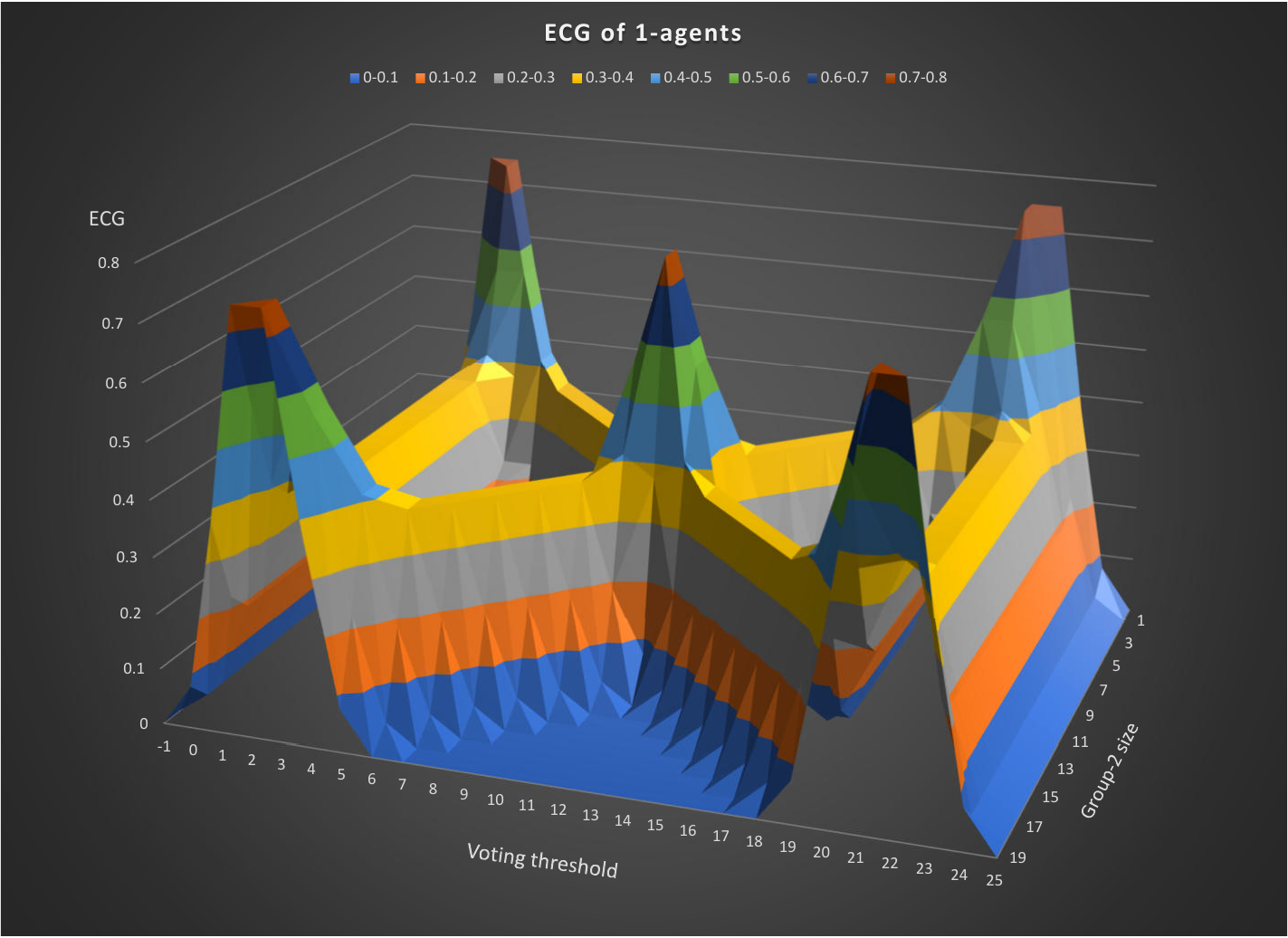}\ \includegraphics[height=\wE]{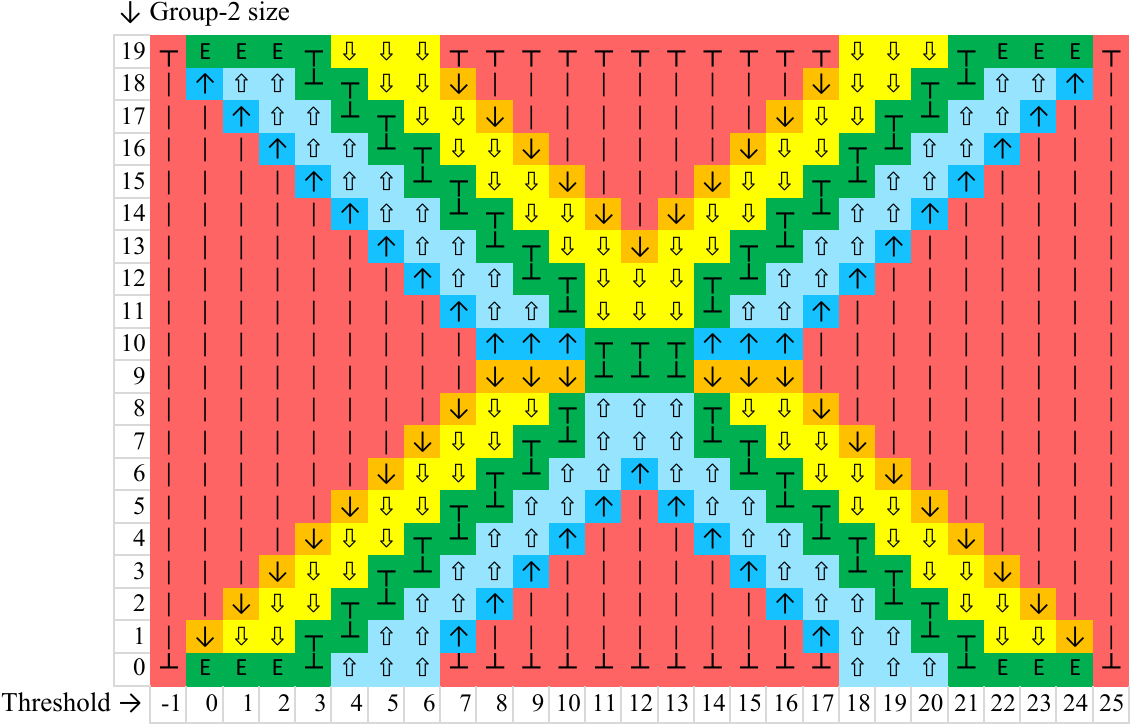}\\\ab
}
\caption{(a)~\ECG\ of 1-agents as a function of $g_2$ and $t$;
(b)~changes in group sizes beneficial to 1-agents, with $\ell=6$.
\label{fig:A8}}\end{figure}

\textbf{Individualists and group balance.}
The \ECG\ of 1-agents (Figure~\ref{fig:A8}a) is symmetric about $t=12$ and
$g_2=9.5$. The latter symmetry follows from the interchangeability of the two
groups. Figure~\ref{fig:A8}b identifies the directions in which a transfer between
groups would benefit the individualists, who themselves do not change strategy.
In the\x{ broad} region of zero or very low \ECG, their incentives concerning such
transfers are correspondingly weak or neutral.

Near simple majority, the best configurations for 1-agents have nearly equal groups, $g_2\in\{9,10\}$ and $g_1=19-g_2$. These neighbouring configurations are equivalent for individualists. With increasingly liberal or conservative thresholds, their preferred configurations instead involve groups of markedly unequal sizes. The explanation lies in the composition of decisive coalitions:
the group-size split that most often makes individualists' votes pivotal depends on the voting threshold. In particular, near simple majority, winning coalitions supported by only one group often also require votes from some of the six individualists.

\begin{figure}[!t]\centering
\y{
\includegraphics[height=\TDh]{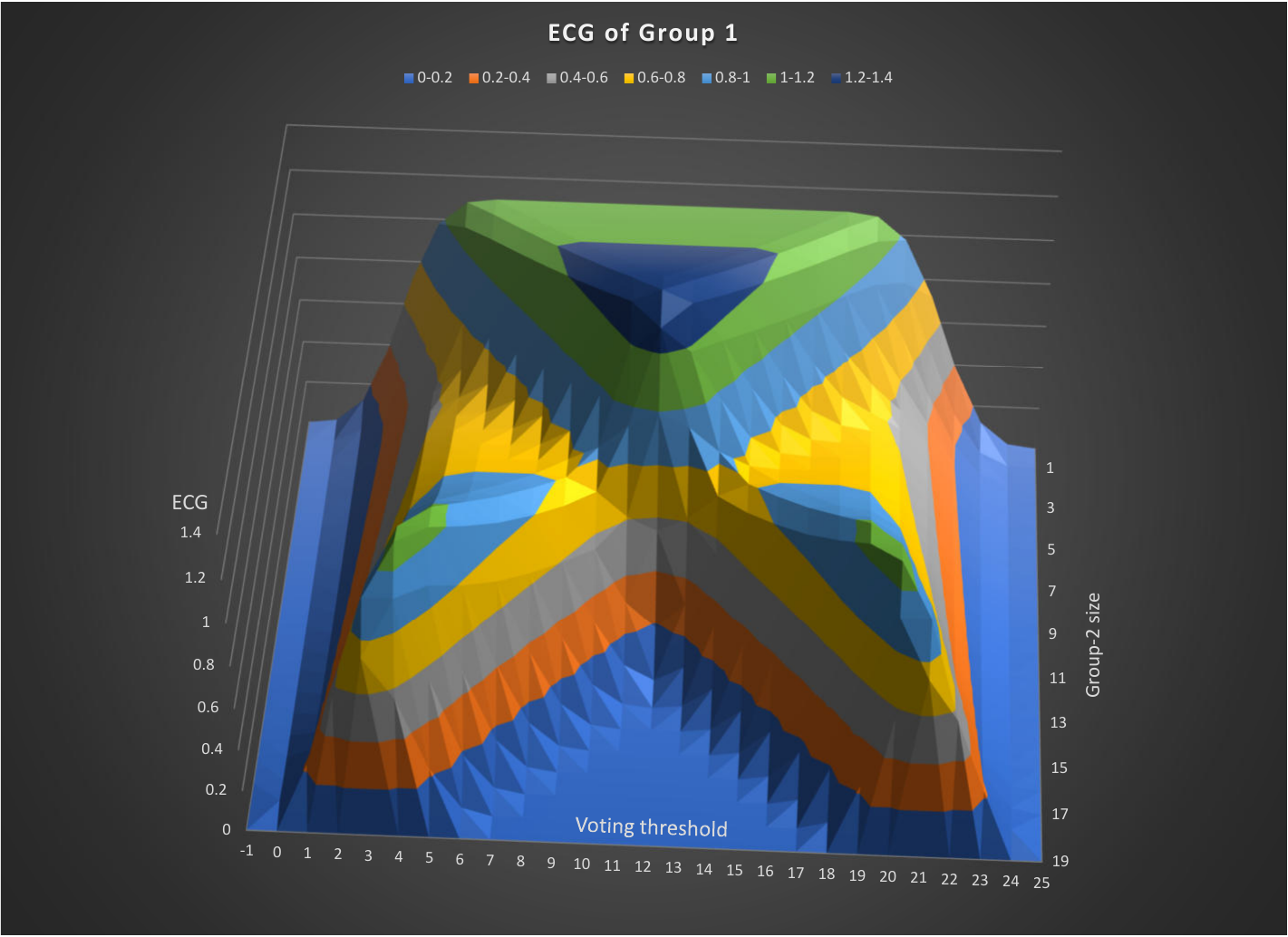}\ \includegraphics[height=\wE]{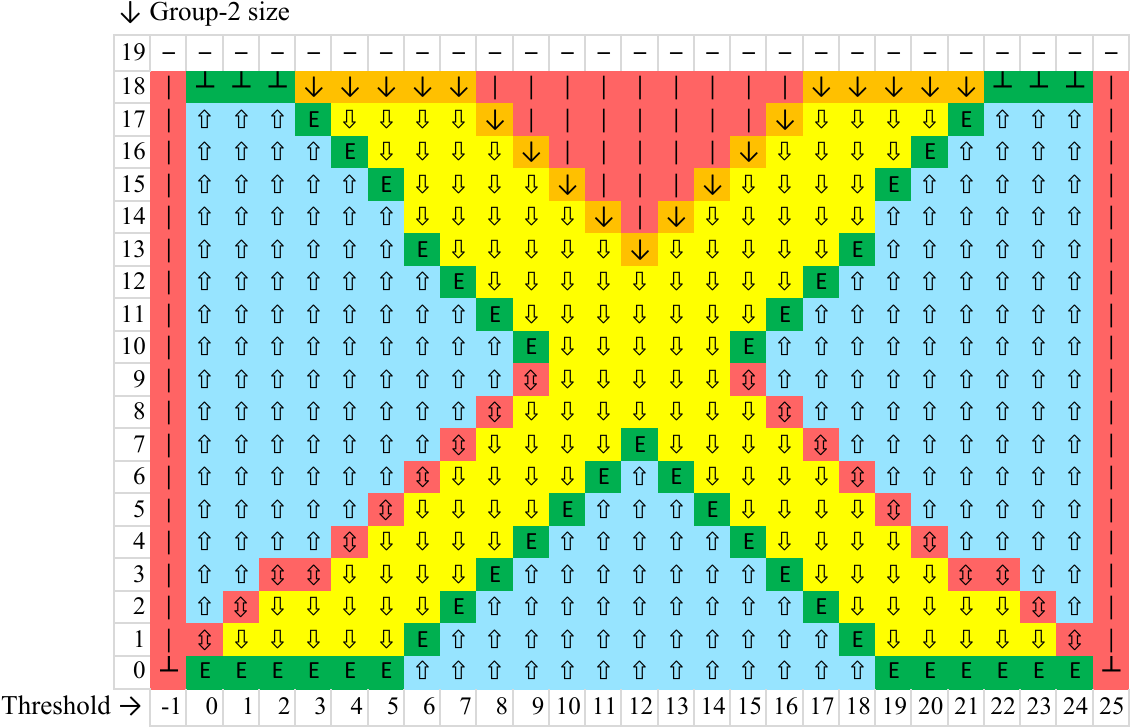}\\\ab
}
\caption{(a)~\ECG\ of members of Group~1 as a function of $g_2$ and $t$;
(b)~changes in group sizes beneficial to Group~1 members, with $\ell=6$.
\label{fig:A9}}\end{figure}

For members of Group~1 (Figure~\ref{fig:A9}), the \ECG\ surface is symmetric
about $t=12$. Its global maximum occurs at $(t,g_1)=(12,12)$, where $g_2=7$.
The favourability diagram (Figure~\ref{fig:A9}b) reveals two distinct bands in which Group~1 benefits from expansion, running along the lines $g_2=t-1$ and $g_2=23-t$ (equivalently, $g_1=20-t$ and $g_1=t-4$). These bands correspond to configurations in which Group~1 can support or block proposals in coalition with 1-agents. Outside these bands, Group~1 generally benefits from contraction, except in the upper triangular region where Group~2 controls the voting outcome and Group~1 is indifferent, with zero \ECG.

The corresponding \ECG\ surface and favourability diagram for Group~2 are obtained by interchanging the two groups, or equivalently by reflecting
$g_2$ about $9.5$ and reversing the directions of changes in $g_2$.

\begin{figure}[!t]\centering
\y{
\includegraphics[height=\wE]{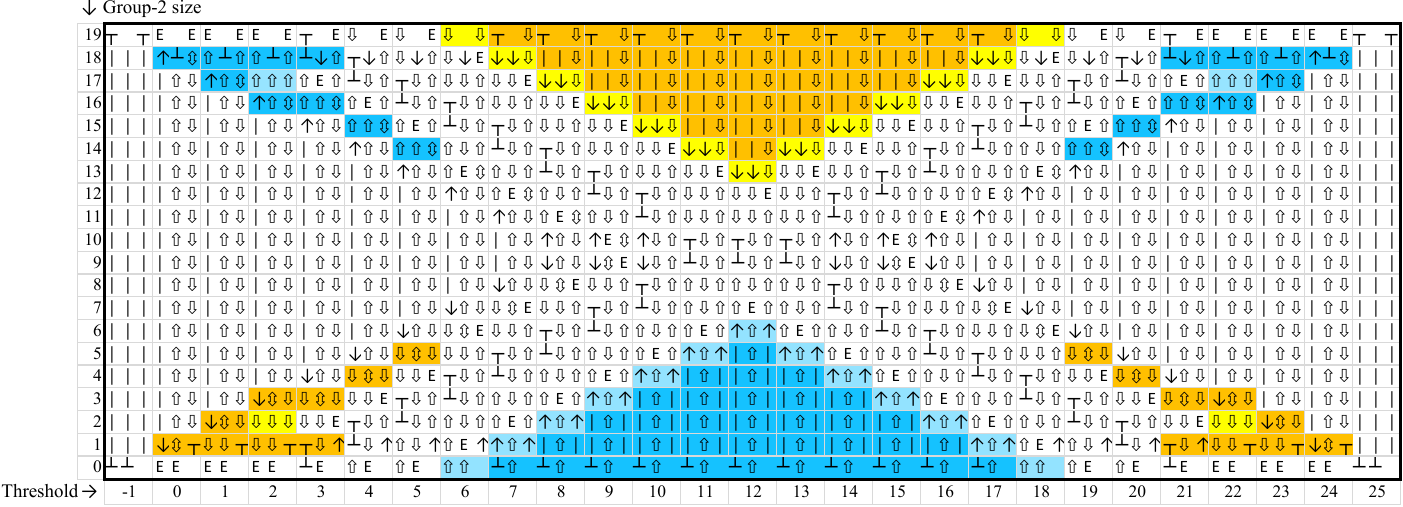}
}
\caption{Assessment of intergroup transfers by 1-agents (left symbol), members
of Group~1 (central symbol), and members of Group~2 (right symbol), with
$\ell=6$. 
\label{fig:A11}}\end{figure}

\begin{figure}[!t]\centering
\y{
\includegraphics[height=0.33\textwidth]{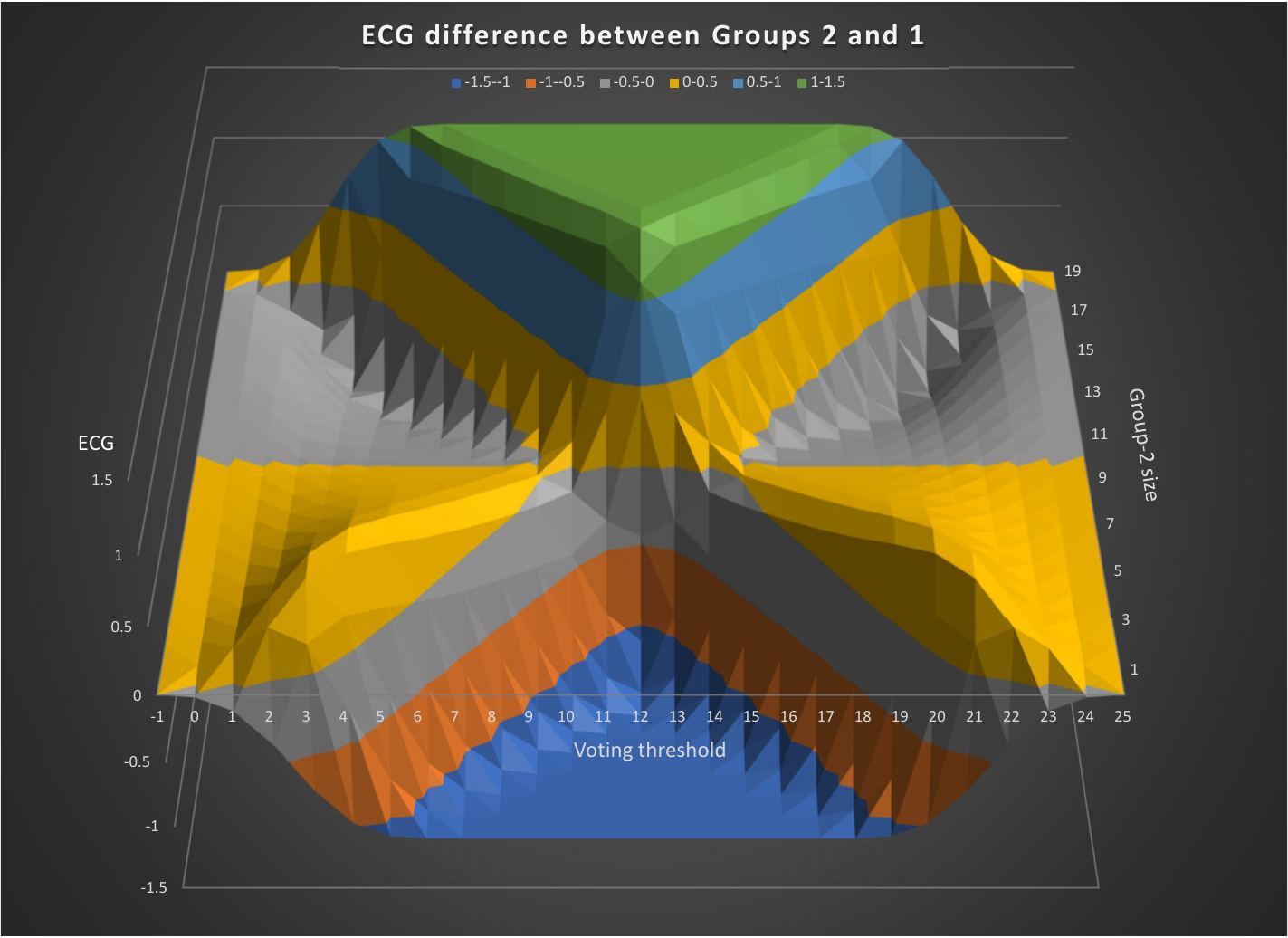}\,\;\ \ \includegraphics[width=\wFH]{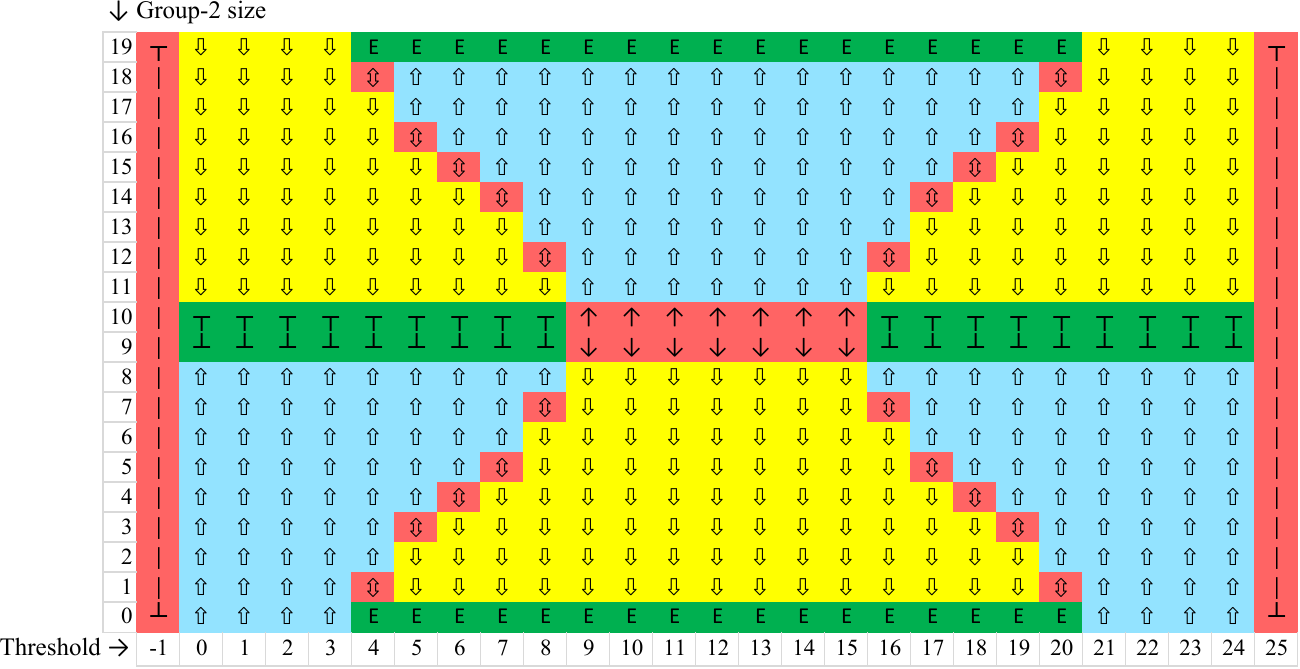}\ \\\ab\\
\includegraphics[width=\wFH]{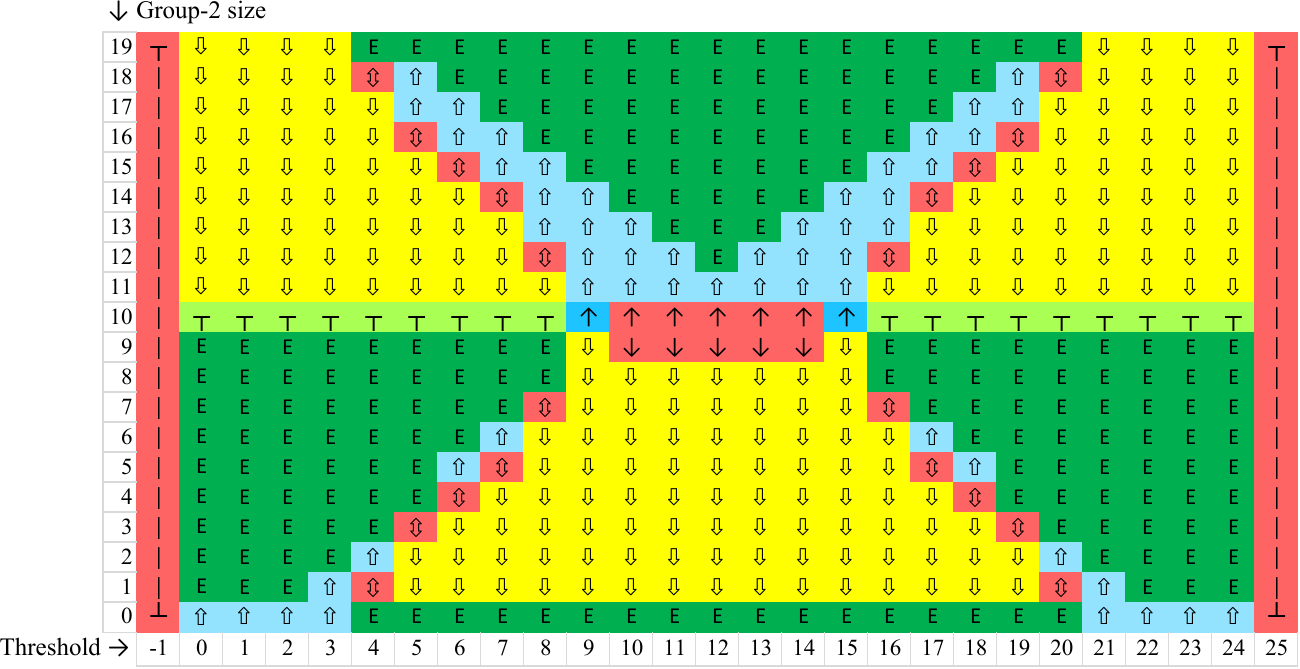}\ \ \includegraphics[width=\wFH]{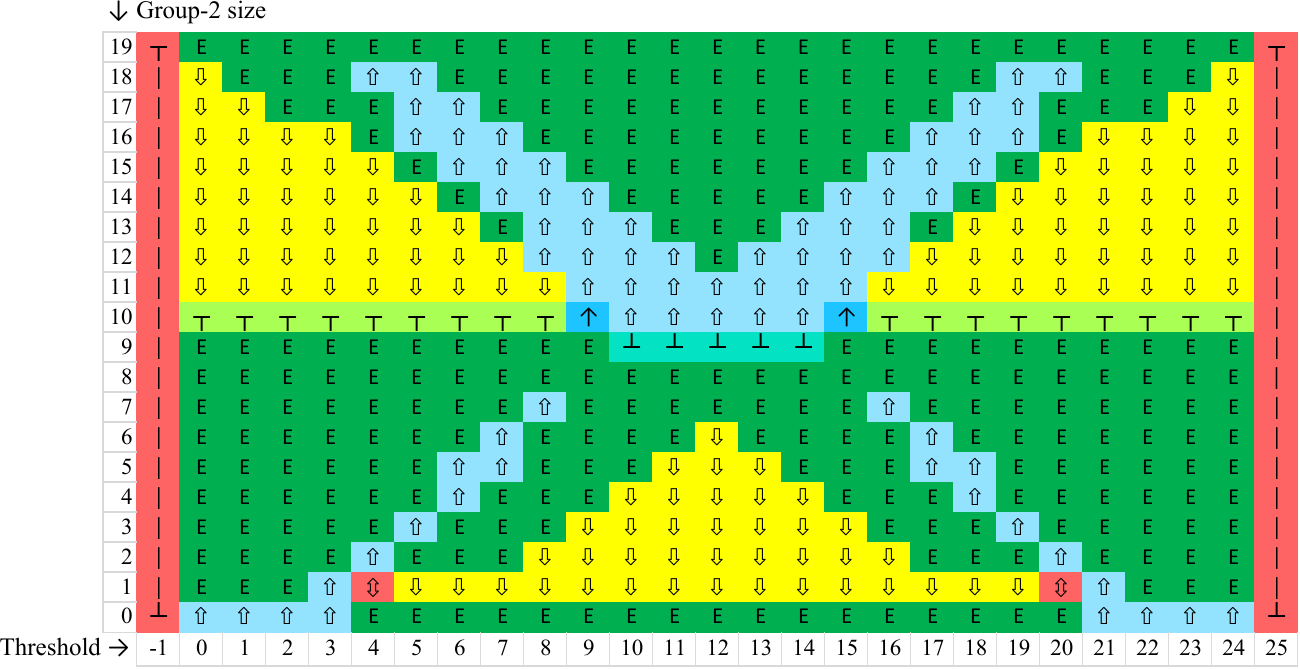}\\\cd
}
\caption{(a)~Difference between the ECGs of members of Group~2 and Group~1
within the same society; (b)--(d)~admissible transfers between the groups,
with $\ell=6$. Group~1 is open; Group~2 is (b)~open, (c)~democratic, or
(d)~mafia-type.
\label{fig:A12}}\end{figure}

Figure~\ref{fig:A11} compares the effects of intergroup transfers on the
three categories of stationary agents. A transfer has \emph{soft consensus}
if it benefits at least one category and harms none. This evaluation does
not modify the mover's personal incentives or institutional restrictions.
Besides threshold symmetry, the diagram is symmetric under
$g_2\mapsto n-\ell-g_2$, with the two groups interchanged.

The prominent corner in Figures~\ref{fig:A11} and \ref{fig:A9}a is associated with the
boundary of unilateral voting control. Put
$h(t)=\max\{t,n-1-t\}$ and call $h(t)$ the \emph{critical size}:
Group~2 determines every voting outcome on its own when $g_2>h(t)$,
whereas at $g_2=h(t)$ it needs one additional vote to secure acceptance,
rejection, or both. This boundary is feasible precisely when
$\ell-1\le t\le n-\ell$, allowing an empty Group~1 at the endpoints.

\begin{lemma}[ECG at the boundary of unilateral control]
\label{le:A11Critical}
Consider an $I|G1|G2$ society with\x{ $\ell\ge0$ individualists,} $g_2>0$ and $g_2\ge h(t)$ in a neutral Gaussian environment $N^{0,\sigma}$. If $g_2=h(t),$ assume $g_1>0$. Then
\eq{e:g2reduct}{
\E(d^{\mathrm{gr2}})=\frac{\sigma}{\sqrt{2\pi g_2}}\cdot
\begin{cases}
1, & g_2>h(t),\\
p_t, & g_2=h(t),
\end{cases}
\qquad
p_t=\begin{cases}
1-2^{-\ell}, & 2t=n-1,\\
1-2^{-(\ell+1)}, & 2t\ne n-1.
\end{cases}
}
\end{lemma}

\begin{proposition}[Soft-consensus contraction]
\label{pr:A11Critical}
In the setting of Lemma~{\ref{le:A11Critical}} with $n>1$,
every transfer $g_2\to g_2-1$ from Group~2 to Group~1 with $g_2\ge h(t)+2$ is supported by soft consensus.
The transfer $g_2=h(t)+1\to h(t)$ is supported by soft consensus if and only if $p_t\ge\sqrt{h(t)/(h(t)+1)},$ where $p_t$ is defined in \eqref{e:g2reduct}.
\end{proposition}

For $n=25$ and $\ell=6$, the critical boundary lies at
$5\le t\le19$, tracing the lines $g_2=t$ and $g_2=24-t$.
Group~1 is empty at the two endpoints, where Lemma~\ref{le:A11Critical} for
two non-empty groups is not invoked. For odd $n$, the feasible vertex
$t=g_2=(n-1)/2$ has $g_2-g_1=\ell-1$.
For $n=25$ and $\ell=6$, this vertex can be reached from every larger feasible $g_2$ by soft-consensus
transfers. Direct evaluation shows that the critical size maximises
Group~2's \ECG\ at each of these thresholds; the absolute maximum is
at the vertex $(t,g_2)=(12,12)$. Here $g_2-g_1=\ell-1=5$:
at simple majority, the critical group can both pass and block a proposal
with one additional vote. Neither the optimality of the critical size
nor the location of the absolute maximum holds for arbitrary $n,\ell$.

The diagram in Figure~\ref{fig:A11} also contains four fragments of \emph{polarisation} at $t\in[0,5]\cup[19,24]$, where soft-consensus
transfers increase the difference between group sizes. In the illustrated society these movements are at most three-step (at $t=2,22$), two-step at $t=1,23$, and otherwise one-step.

\begin{figure}[!t]\centering
\y{
\includegraphics[width=\w3]{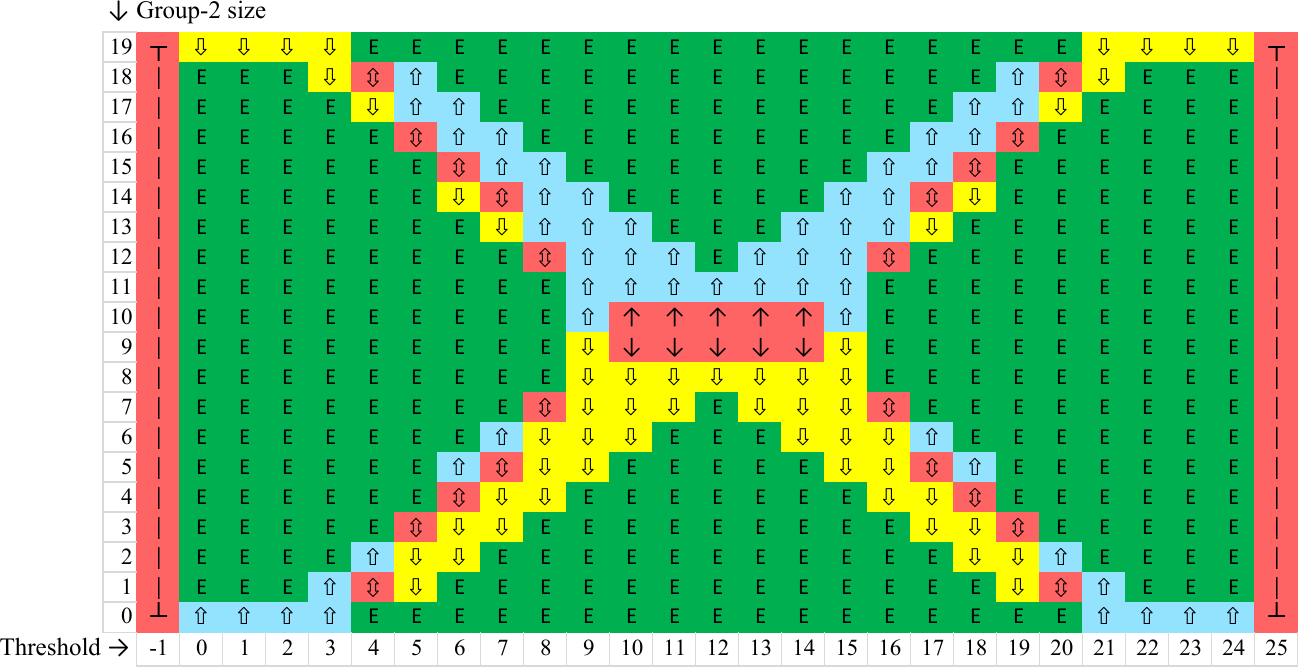}\ \includegraphics[width=\w3]{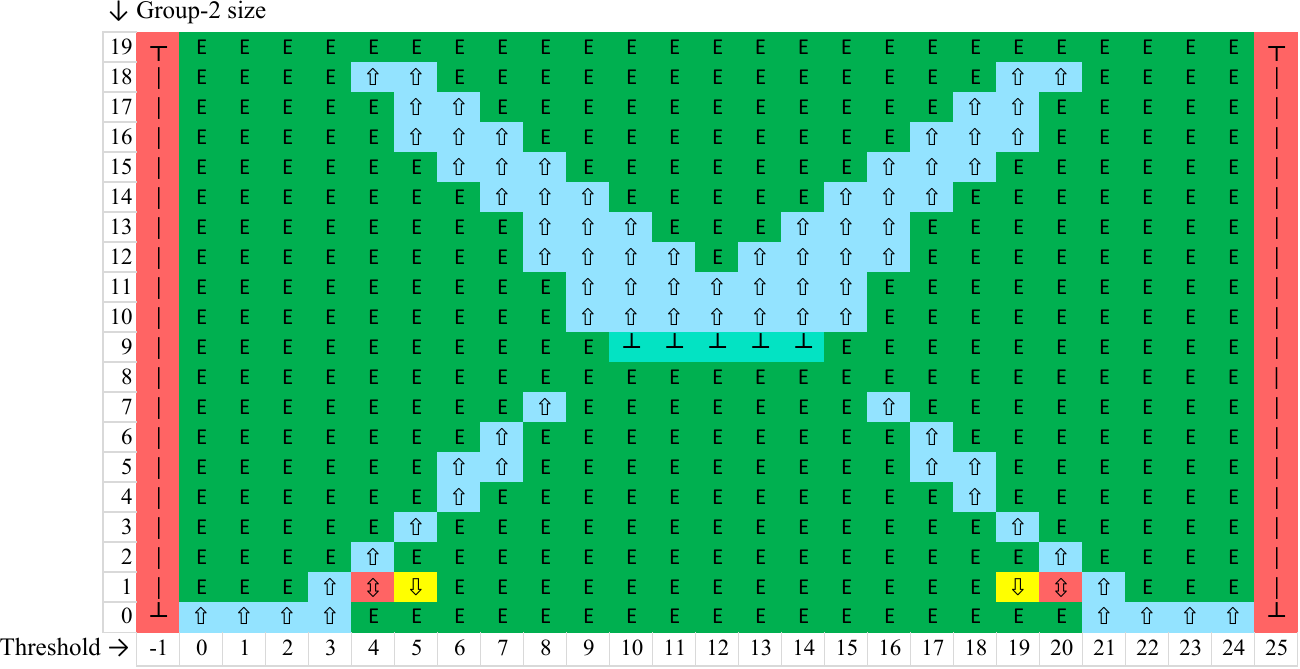}\ \includegraphics[width=\w3]{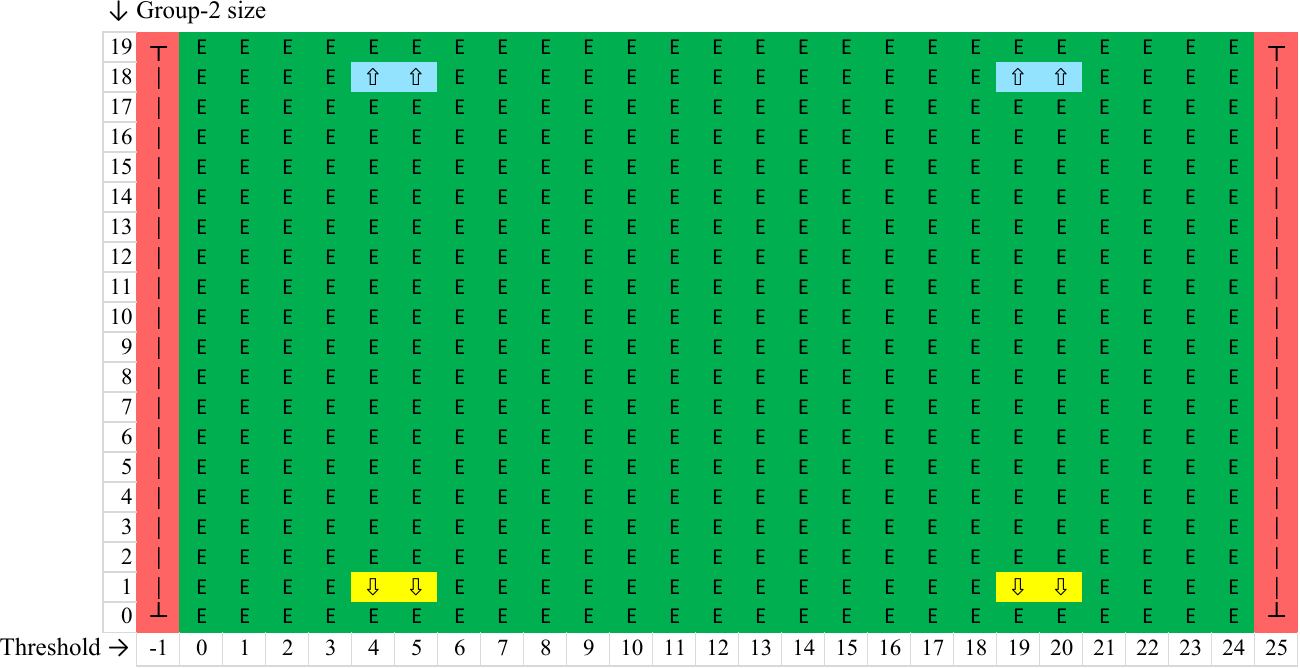}\\\abc
}
\caption{Admissible transfers between the groups, with $\ell=6$:
(a)~both groups democratic; (b)~Group~1 democratic and Group~2 mafia-type; (c)~both groups mafia-type.
\label{fig:A13}}\end{figure}

\textbf{Incentives of movers.}
Figures~\ref{fig:A12}b--d and~\ref{fig:A13} describe transfers initiated by
agents who change group membership. A mover compares their own \ECG\ in
the source group before the move with their \ECG\ in the receiving group
afterwards. A positive difference favours the move, a negative difference
rules it out, and a zero difference makes it individually neutral and hence
admissible unless blocked by an institutional restriction. No secondary
motivation based on the interests of either group is assumed.

The distinction between these comparisons and Figure~\ref{fig:A12}a is
essential: the latter compares the two groups \emph{within one state}, whereas
a mover compares their gains in \emph{two different states}. Institutional
rules provide a further filter: an open group does not restrict entry or exit;
a democratic group vetoes each entry that is detrimental to its members;
and a mafia group also vetoes exits that would harm its remaining members (cf. \citet{Karakaya011MSS}).

\textbf{Open groups.}
When both groups are open (Figure~\ref{fig:A12}b), the direction of a profitable
transfer depends strongly on the threshold. Near simple majority, movers
typically favour moving from the smaller group to the larger one, reinforcing
an existing imbalance. Under strongly liberal or conservative rules, the
opposite tendency predominates: joining the smaller group is often more
profitable. Theorem~\ref{th:group_comparison} explains the associated
comparison of \emph{group members' ECGs}: for submajoritarian groups, the
larger group has the advantage at and immediately around simple majority,
whereas sufficiently extreme thresholds favour the smaller group. The theorem
does not by itself determine a mover's choice, since a transfer changes the
group sizes by one.

A useful boundary case is a transfer between groups of sizes $10$ and $9$.
A member of the larger group who joins the smaller group remains in a group
of size $10$ after the transfer, with the other group of size $9$. By the
symmetry between the groups, this particular move is individually neutral
at every threshold. Group approval, where required, may permit or prevent
the move but cannot make it personally beneficial.

\textbf{Democratic entry restrictions.}
If Group~2 is democratic while Group~1 remains open
(Figure~\ref{fig:A12}c), some transfers that are profitable or neutral for
movers are blocked because Group~2 would lose from admitting them.
If both groups are democratic (Figure~\ref{fig:A13}a), the diagram is
symmetric under the exchange of the two groups; restrictions on entry
operate in both directions, producing a much larger set of states with
no admissible structural transfer.

\textbf{Mafia-type restrictions.}
Figures~\ref{fig:A12}d and~\ref{fig:A13}b,c concern a mafia Group~2. Unlike a move into individualism (Figure~\ref{fig:A6}c),
a transfer to Group~1 may benefit the members remaining in Group~2 because it can affect the receiving group's vote.
When Group~1 is open (Figure~\ref{fig:A12}d), this allows voluntary decreases of $g_2$ with $t\in[0,24]$ even when $g_2>1$.
When Group~1 is democratic or mafia-type (Figures~\ref{fig:A13}b,c), such 
admissible decreases do not occur\x{shown occur at $g_2=1$}. In these cases, the sole member of Group~2 can join Group~1 at $t\in\{4,5,19,20\}$, leaving no members who could veto the exit. Admissibility then depends on the mover's incentive and the receiving group's approval.


\subsubsection{Liberalism vs Conservatism}\label{sss2:LibCons}

\begin{figure}[!t]\centering
\y{
\includegraphics[height=\wE]{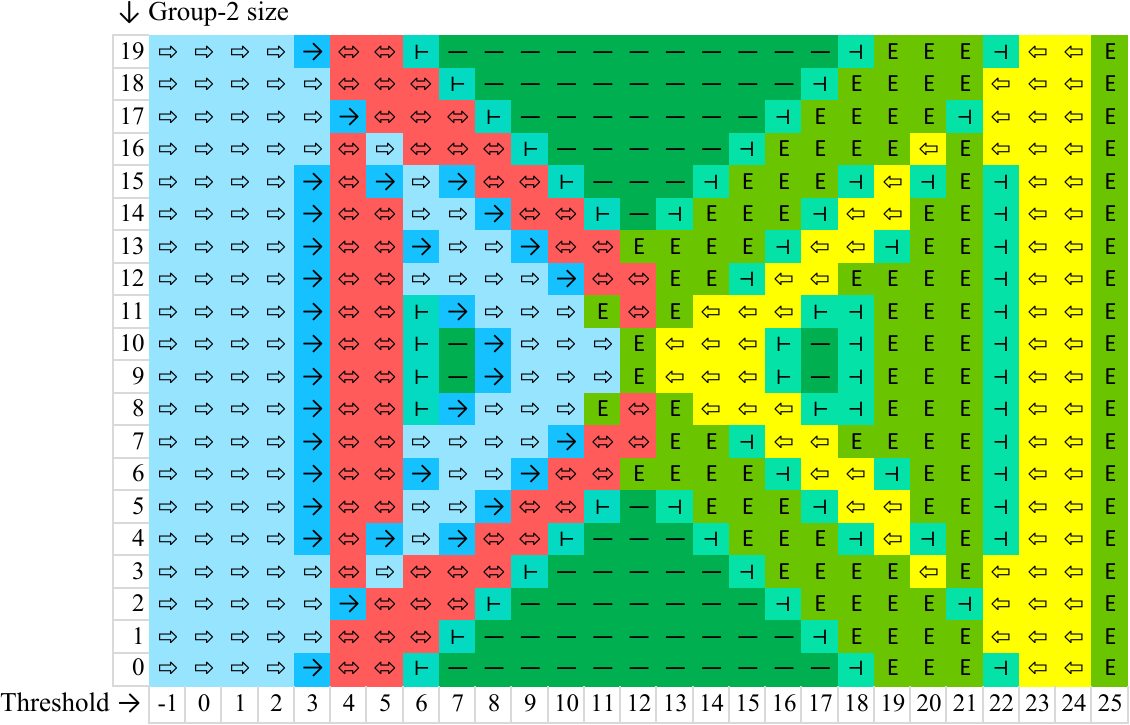}\ \includegraphics[height=\wE]{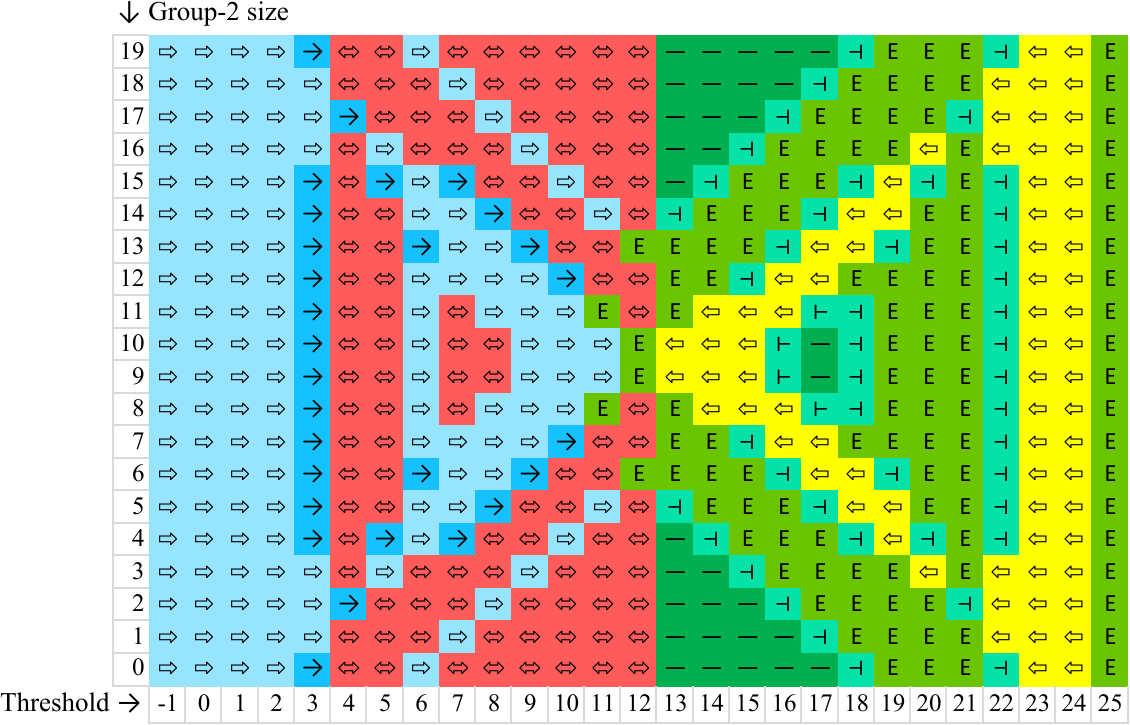}\\\ab
}
\caption{Procedural transitions: one-step changes in the voting threshold
at $\ell=6$. Abstentions are (a)~ignored or (b)~assigned weight $0.5$
to each side.
\label{fig:A14}}\end{figure}

We now examine one-step procedural changes $t\to t\pm1$, voted on under the
current threshold. Agents support a change if it raises their \ECG, oppose
it if it lowers their \ECG, and otherwise abstain. Figure~\ref{fig:A14}
compares two treatments of abstentions: ignoring them or assigning half a
vote to each side.

As in Paragraph~\ref{par:NeutralProc}, a proposed change is approved if its effective support exceeds the current threshold. If it is not approved,
it is neutral when the number of agents who do not oppose it exceeds the threshold, and rejected otherwise. Each direction is assessed separately.

\textbf{Centripetal and bidirectional tendencies.}
The prevailing tendency in both diagrams is centripetal: from liberal and
conservative thresholds, approved changes generally point towards less
extreme voting rules. There is no corresponding general centrifugal
tendency. However, this convergence is neither uniform nor inevitable:
regions of equilibrium and conditional neutrality interrupt it, and some
states admit changes in both directions.

Bidirectional tendencies become more prominent when abstentions contribute
half a vote to each side (Figure~\ref{fig:A14}b). The interruptions of
centripetal movement are extensive on the conservative side. As the threshold approaches simple majority, the relevant equilibrium (with partial neutrality) regions become increasingly concentrated around configurations with two nearly equal groups. Thus, the balance between the groups, as well as the treatment of abstentions, shapes the extent to which the prevailing centripetal movement can proceed.

These procedural diagrams are not required to be symmetric about $t=12$,
even though the \ECG\ surfaces in a neutral environment are symmetric:
a reform is voted on at the \emph{current} threshold. The degenerate
boundary $t=25$ does not affect the main tendencies described above.

\noindent\textbf{From variable thresholds to fixed majority.}
The preceding settings examined structural and procedural incentives while
allowing the voting threshold to vary. We now hold the voting rule fixed at
simple majority and consider changes in group composition alone. This
isolates intergroup competition under a constant voting rule.

\subsection{Setting 3: Structural Transitions under Simple Majority}

We now fix the strict voting threshold at simple majority, $t=\lfloor n/2\rfloor$, so that $t=12$ for the $n=25$ societies considered here. Only structural changes are allowed:
an elementary\x{ structural} transition moves one agent between any two of the three categories, thereby changing either one group size and the
number of individualists, or both group sizes.
Unlike Setting~2, $\lL$ is not fixed. The diagrams refer to the neutral Gaussian environment $N^{0,12}$. This setting isolates group competition and institutional restrictions under a constant decision rule.

\begin{figure}[!t]\centering
\y{
\includegraphics[height=\TDh]{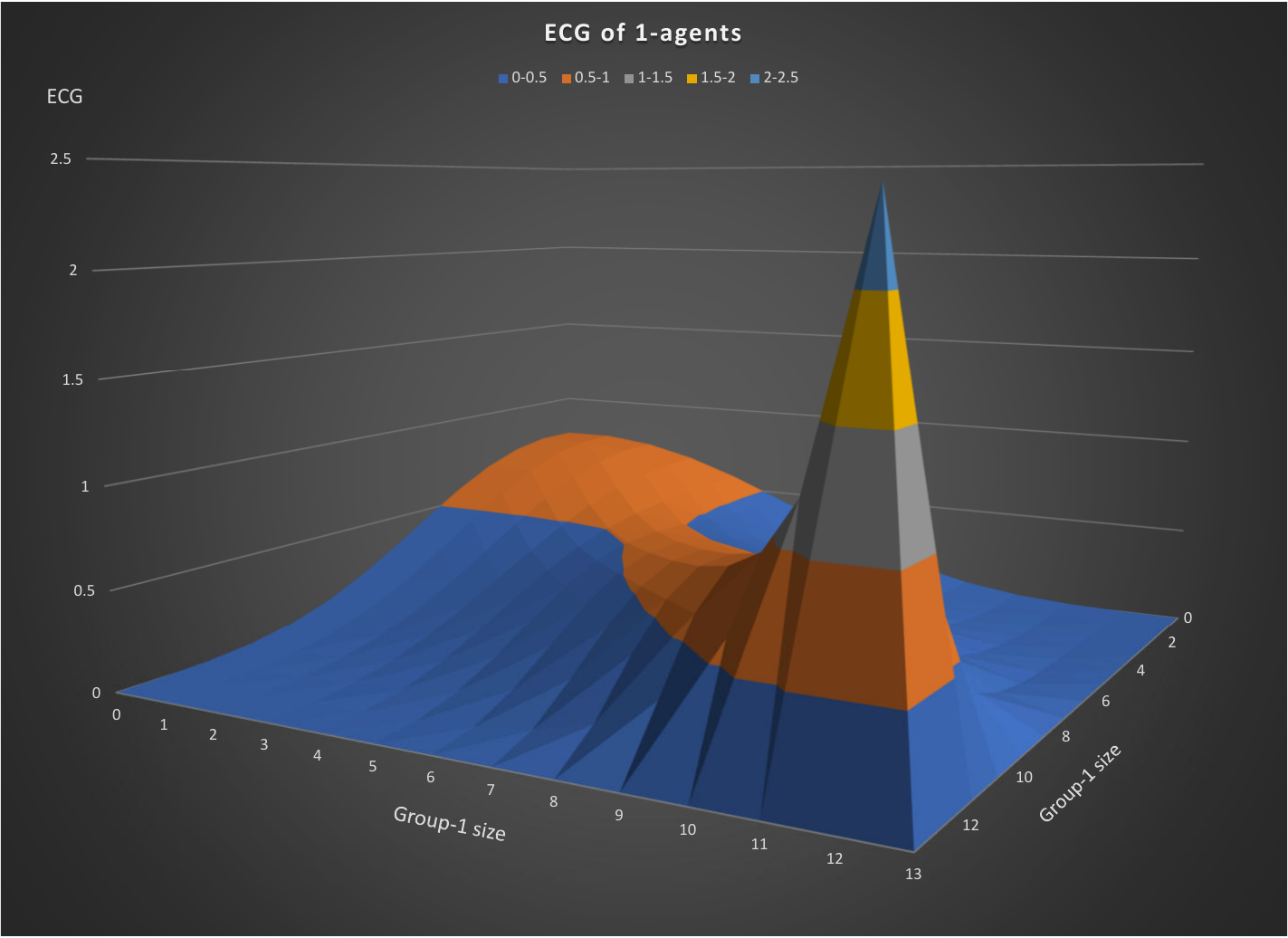}\ \ \includegraphics[height=\wE]{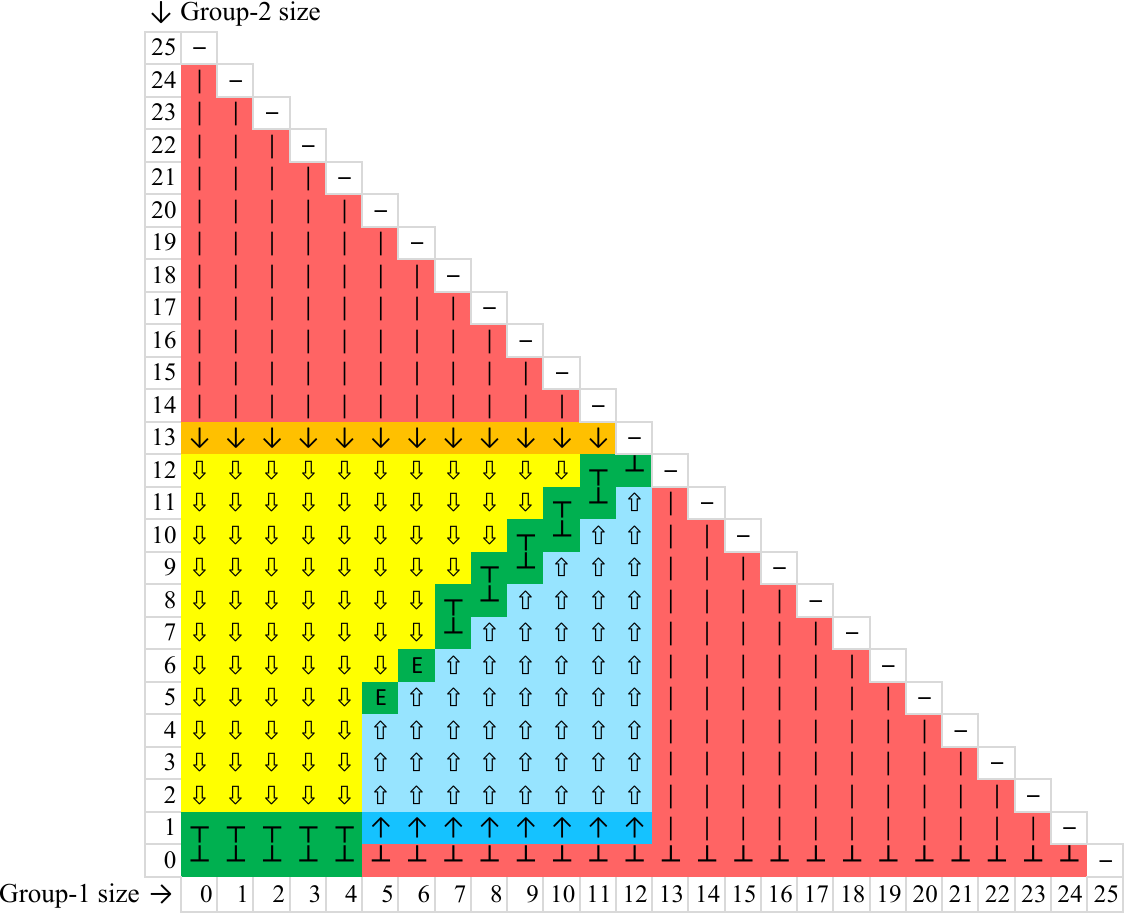}\\\ab
}
\caption{(a)~\ECG\ of 1-agents as a function of $g_1$ and $g_2$ under simple
majority ($t=12$); (b)~their assessment of one-step changes in $g_2$ at fixed
$g_1$. The diagram includes neutral transitions and equilibrium states or
macrostates where applicable.\label{fig:A15}}
\end{figure}

\textbf{Individualists and the balance of groups.}
For a neutral Gaussian generator, a 1-agent's \ECG\ is the positive-part
expectation of her proposed gain multiplied by the probability that the other
agents cast exactly $t$ affirmative votes. Thus her performance is governed by
the frequency with which her vote is pivotal.

\begin{example}\label{ex:pivotal-individualist}
Figure~\ref{fig:A15}a has a unique global maximum at $(g_1,g_2,\lL)=(12,12,1)$. When the two groups disagree, which occurs with
probability $1/2$, the sole individualist decides whether their joint vote passes the majority threshold. When the groups agree, her vote is immaterial.
The corresponding \ECG\ is $\sigma/(2\sqrt{2\pi})$. More generally, fairly
balanced groups can make individualists pivotal, especially when the groups
jointly account for most of the population. By contrast, if either group has
at least $13$ members, it controls every vote and 1-agents have zero \ECG.
\end{example}

Figure~\ref{fig:A15}b shows the resulting incentives concerning changes in
$g_2$, with $g_1$ fixed. For relatively small groups, individualists often
prefer a reduction of~$g_2$. Near two large, comparable groups, the preferred
direction is instead towards a more even division of influence between the groups. Equal or nearly
equal group sizes can therefore form local equilibria or equilibrium
macrostates for the stationary individualists.

\begin{figure}[!t]\centering
\y{
\includegraphics[height=\TDh]{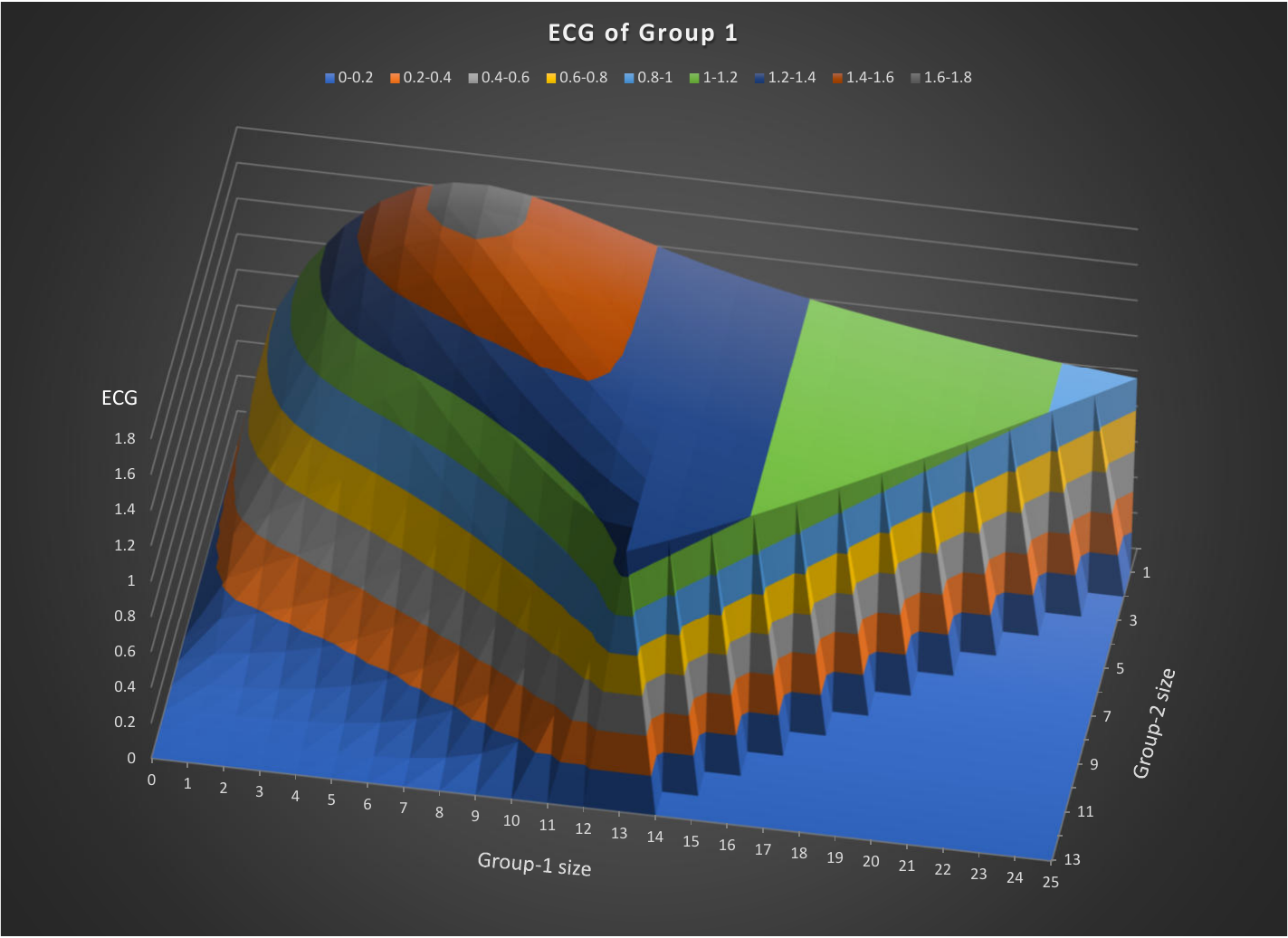}\\\aonly\\
\includegraphics[height=\wE]{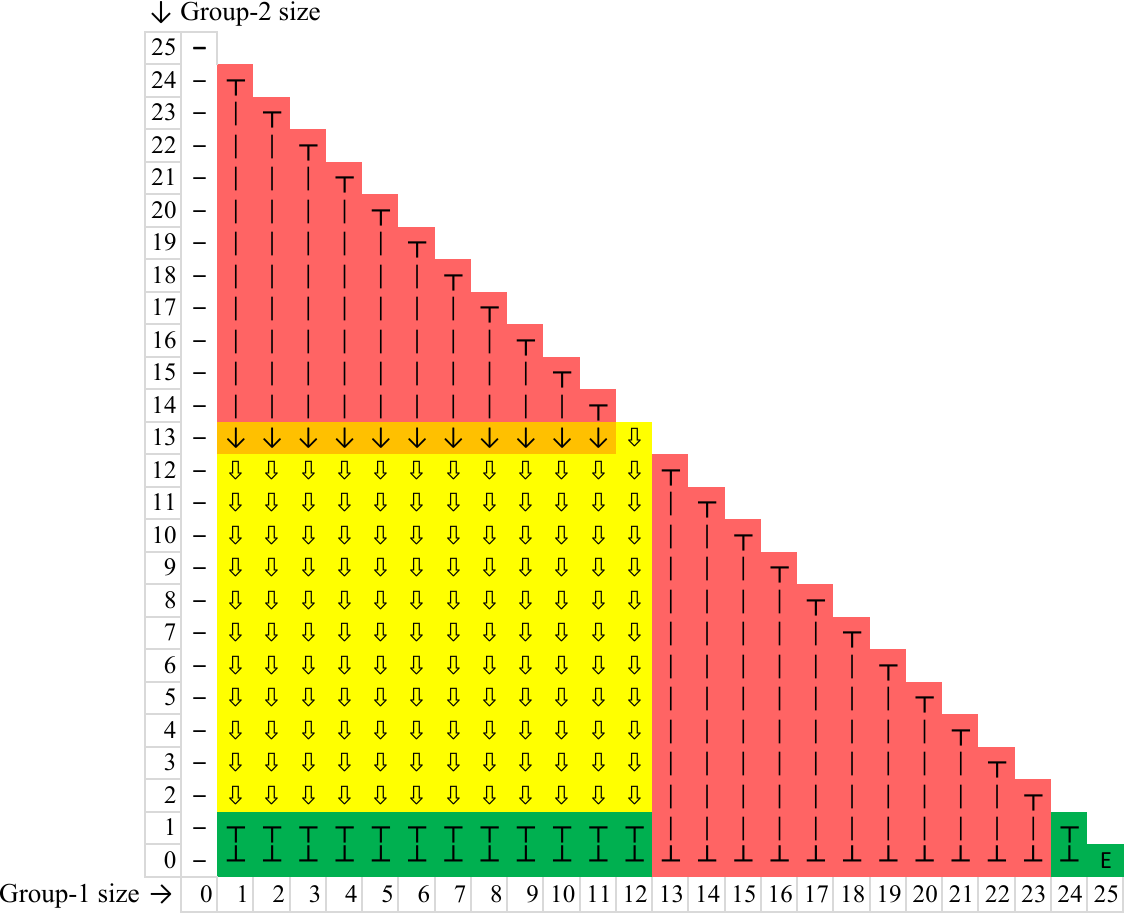}\ \ \includegraphics[height=\wE]{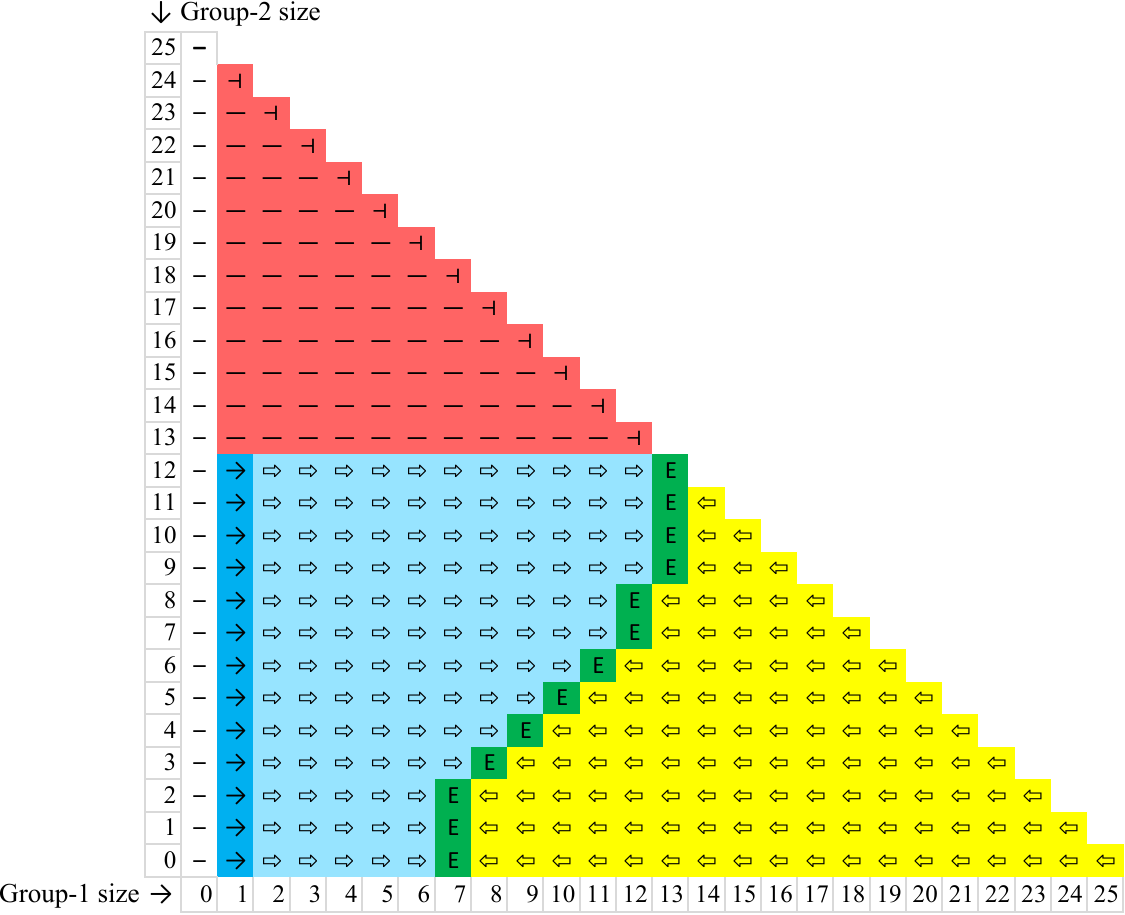}\\\bc
}
\caption{(a)~\ECG\ of Group~1 members as a function of $g_1$ and $g_2$;
(b)~their assessment of one-step changes in $g_2$ at fixed $g_1$;
(c)~their assessment of one-step changes in $g_1$ at fixed $g_2$.
The voting rule is simple majority.
\label{fig:A16}}
\end{figure}

\textbf{Group performance and competing sizes.}
Figure~\ref{fig:A16} separates two effects. First, when $g_2\ge13$,
Group~2 determines the outcome of every vote, and the \ECG\ of Group~1
members is zero. Where $g_1\ge13$, Group~1 itself controls the vote;
its members' \ECG\ equals $\sigma/\sqrt{2\pi g_1}$. In particular, further
expansion of an already dominant Group~1 lowers its per-member gain, while
the other categories remain neutral as long as its control persists.

Second, when neither group has a majority, increasing Group~1 may improve
its decisiveness, but this benefit eventually gives way to the reduction in
per-member gains associated with larger groups. At fixed $g_2$, the preferred
size of Group~1 rises with the size of its competitor: Figure~\ref{fig:A16}c
places its optimum at $g_1=7$ for $g_2=0,1$, and at $g_1=13$ for
$9\le g_2\le12$. The intermediate optima form the boundary between the
regions favouring expansion and contraction. Conversely, for $g_1\le12$,
Group~1 generally benefits from a reduction in $g_2$ when that group still
influences decisions (Figure~\ref{fig:A16}b). These directions reflect
strategic influence, not an unconditional preference for a larger group.

\begin{figure}[!t]\centering
\y{
\includegraphics[height=\wE]{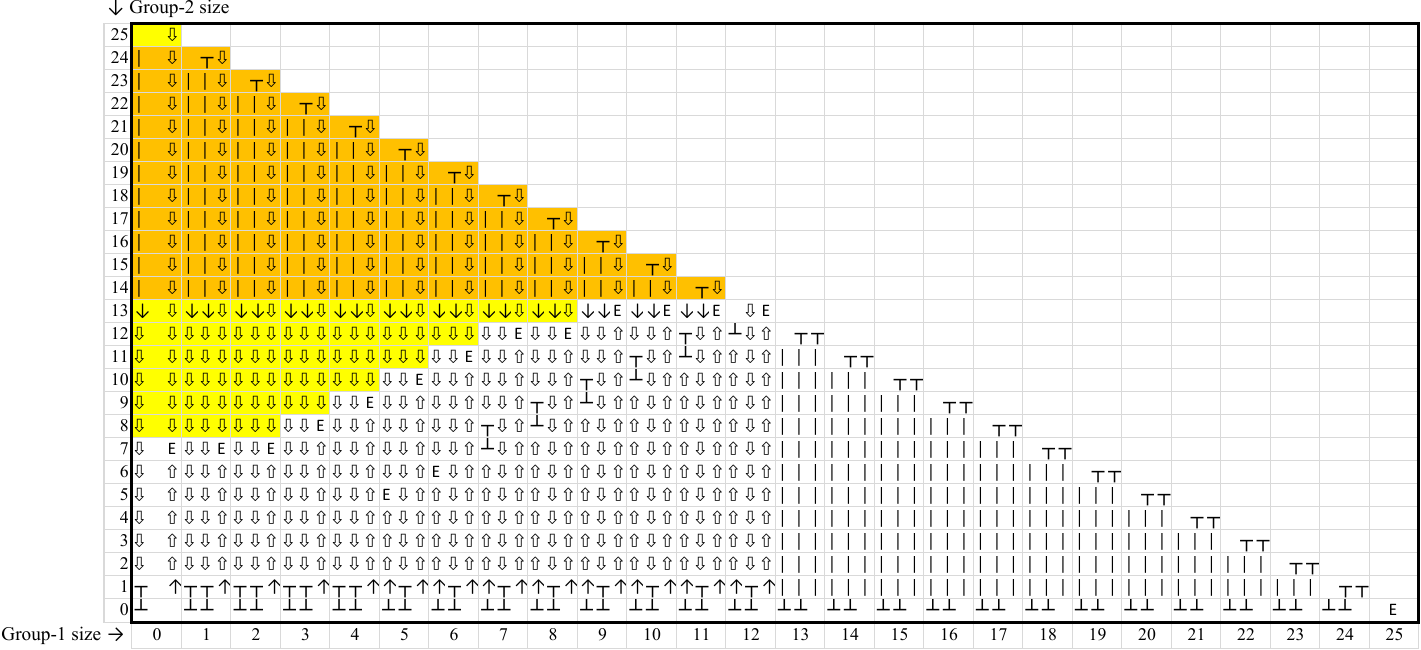}
}
\caption{Joint assessment of one-step changes in $g_2$ by stationary 1-agents (left symbol), Group~1 members (central symbol), and Group~2
members (right symbol), under simple majority. Highlighted regions include transitions supported by soft consensus; assessments with neutrality are distinguished from strict improvements.\label{fig:A18}}
\end{figure}

\textbf{Consensus among stationary agents.}
Figure~\ref{fig:A18} reveals two distinct patterns of agreement on reductions of Group~2. When $g_2\ge14$, the remaining members
of Group~2 benefit from contraction, while the other stationary categories remain neutral because Group~2 retains its majority.

Below this region, a roughly trapezoidal area with $8\le g_2\le13$ exhibits a stronger form of agreement:
reducing Group~2 strictly benefits all stationary categories present. This region extends from $g_1\in[0,2]$ at $g_2=8$
to $g_1\in[0,8]$ at $g_2=13$.

\begin{figure}[!t]\centering
\y{
\includegraphics[height=\hE]{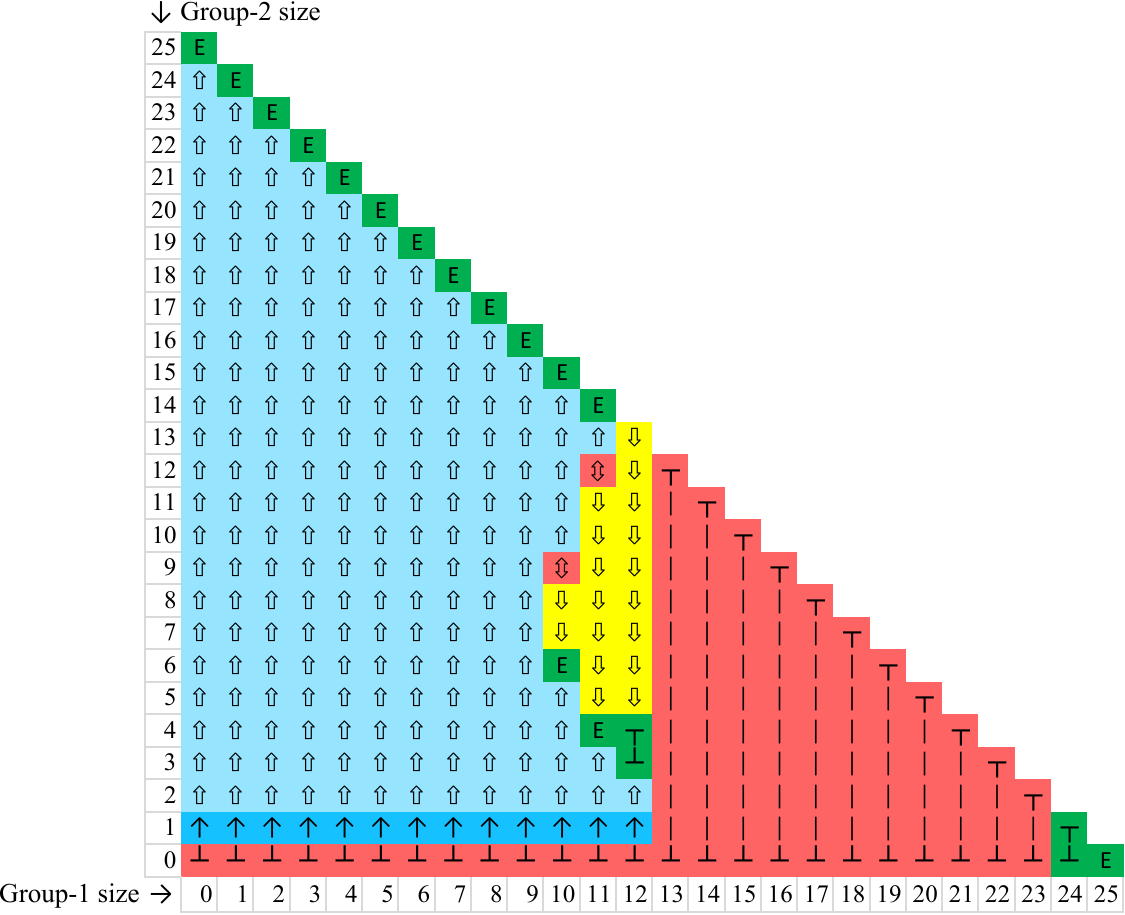}\ \
\includegraphics[height=\hE]{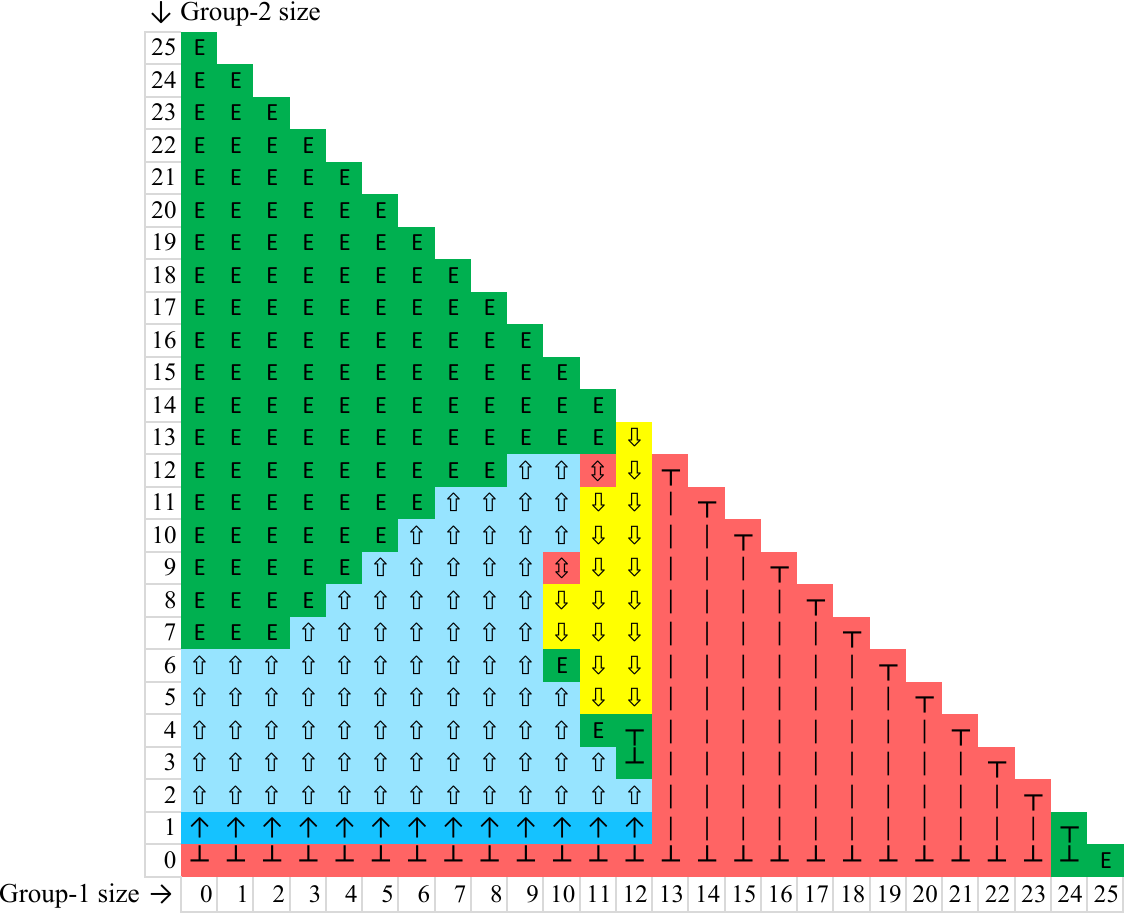}\ \
\includegraphics[height=\hE]{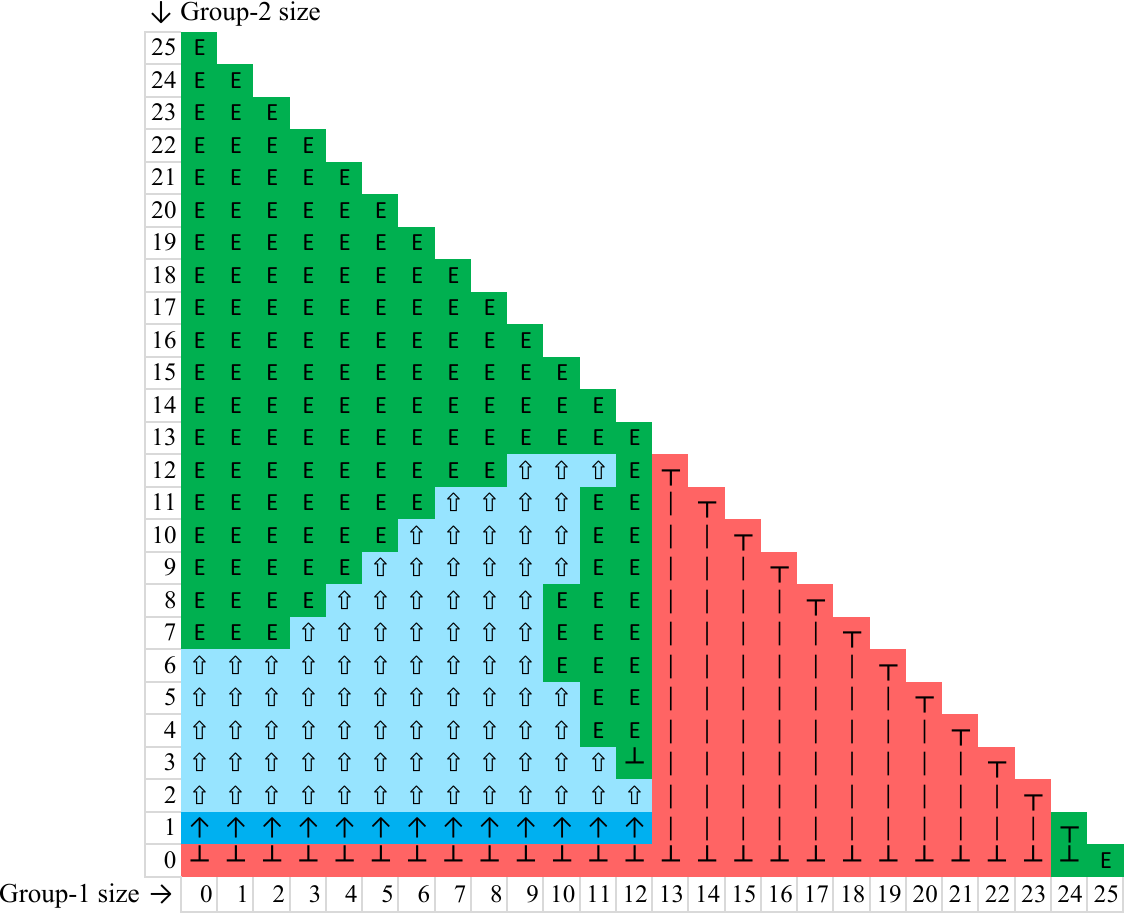}\\\abc
}
\caption{Structurally admissible one-step switches between individualism and
Group~2 under simple majority, with Group~2 (a)~open, (b)~democratic,
(c)~mafia-type. The diagrams account for both beneficial and
individually neutral mover transfers, subject to the relevant entry and exit
restrictions. Equilibria ($\vhDD$) have no admissible outgoing move of the depicted type.
\label{fig:A19}}
\end{figure}

Such agreement concerns only agents who retain their roles. It neither replaces the personal comparison made by the moving agent nor overrides
entry and exit restrictions. A soft-consensus direction in Figure~\ref{fig:A18} therefore need not correspond to a voluntarily admissible transfer\x{ defection} in Figure~\ref{fig:A19}.

\textbf{Movers and institutional restrictions.}
Figure~\ref{fig:A19} shows admissible switches between individualism and
Group~2. A mover acts on her own \ECG: a beneficial move is
preferred, whereas a neutral move remains admissible unless prohibited
by an institutional rule. 

\begin{example}\label{ex:profitable-exit}
With open membership (Figure~\ref{fig:A19}a), profitable entry often produces snowball-type expansion when neither group has a majority.
However, the reverse movement may also be profitable. For example, an agent leaving Group~2 in the state $(g_1,g_2,\lL)=(12,13,0)$
becomes pivotal in $(12,12,1)$. Thus, a society without individualists need not be structurally absorbing.
\end{example}

A democratic Group~2 requires its members' approval of entry but permits
free exit (Figure~\ref{fig:A19}b). This blocks some expansions available
under open membership and creates additional equilibria. A mafia
Group~2 also restricts exits (Figure~\ref{fig:A19}c): it blocks those
that harm its remaining members, but need not block exits leaving them
neutral. Beneficial entries from individualism remain possible. Since
these moves do not alter Group~1, its institutional type is immaterial
here; even two mafia groups can grow by admitting individualists.

\begin{figure}[!t]\centering
\y{
\includegraphics[height=\hE]{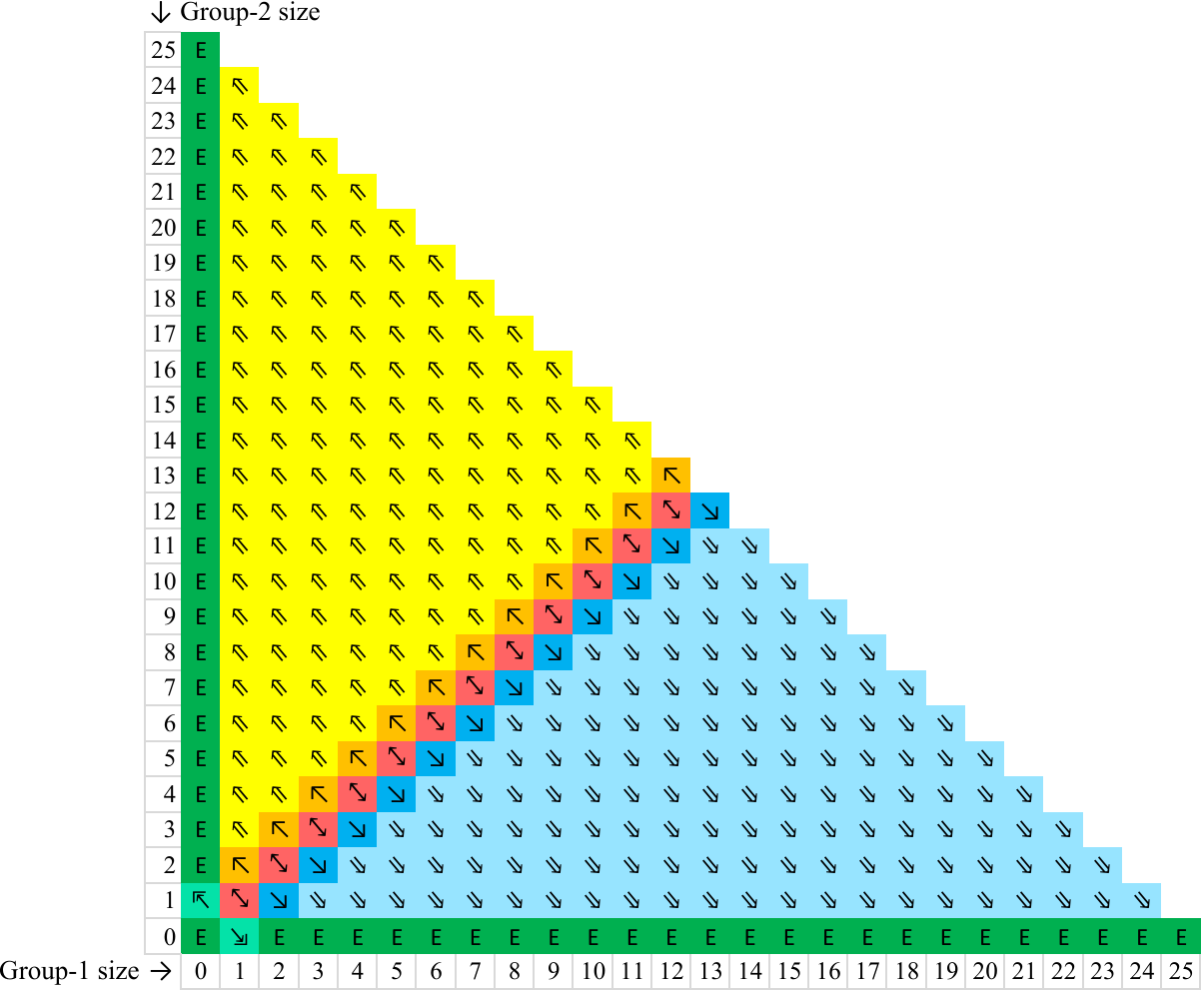}\ \
\includegraphics[height=\hE]{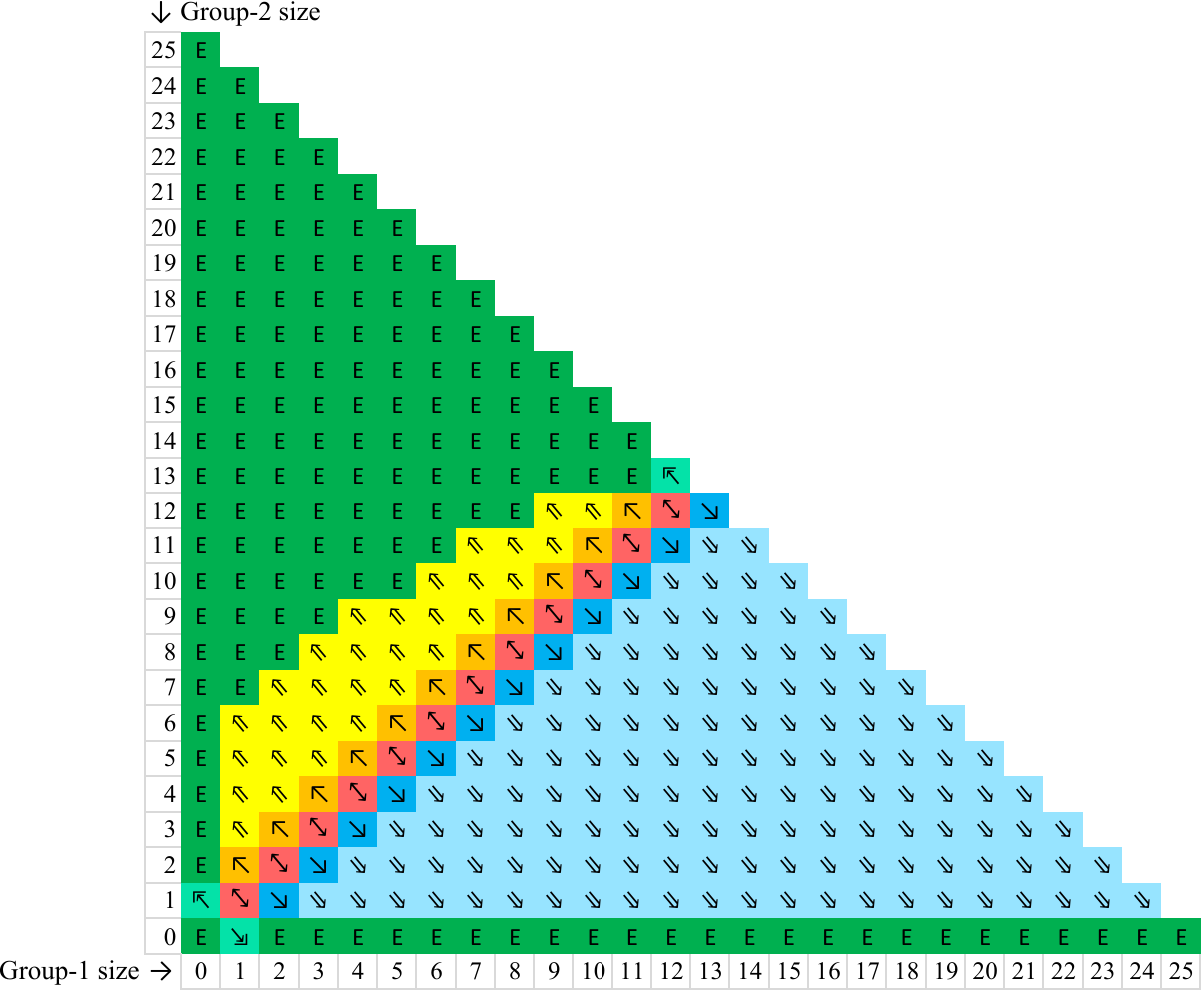}\ \
\includegraphics[height=\hE]{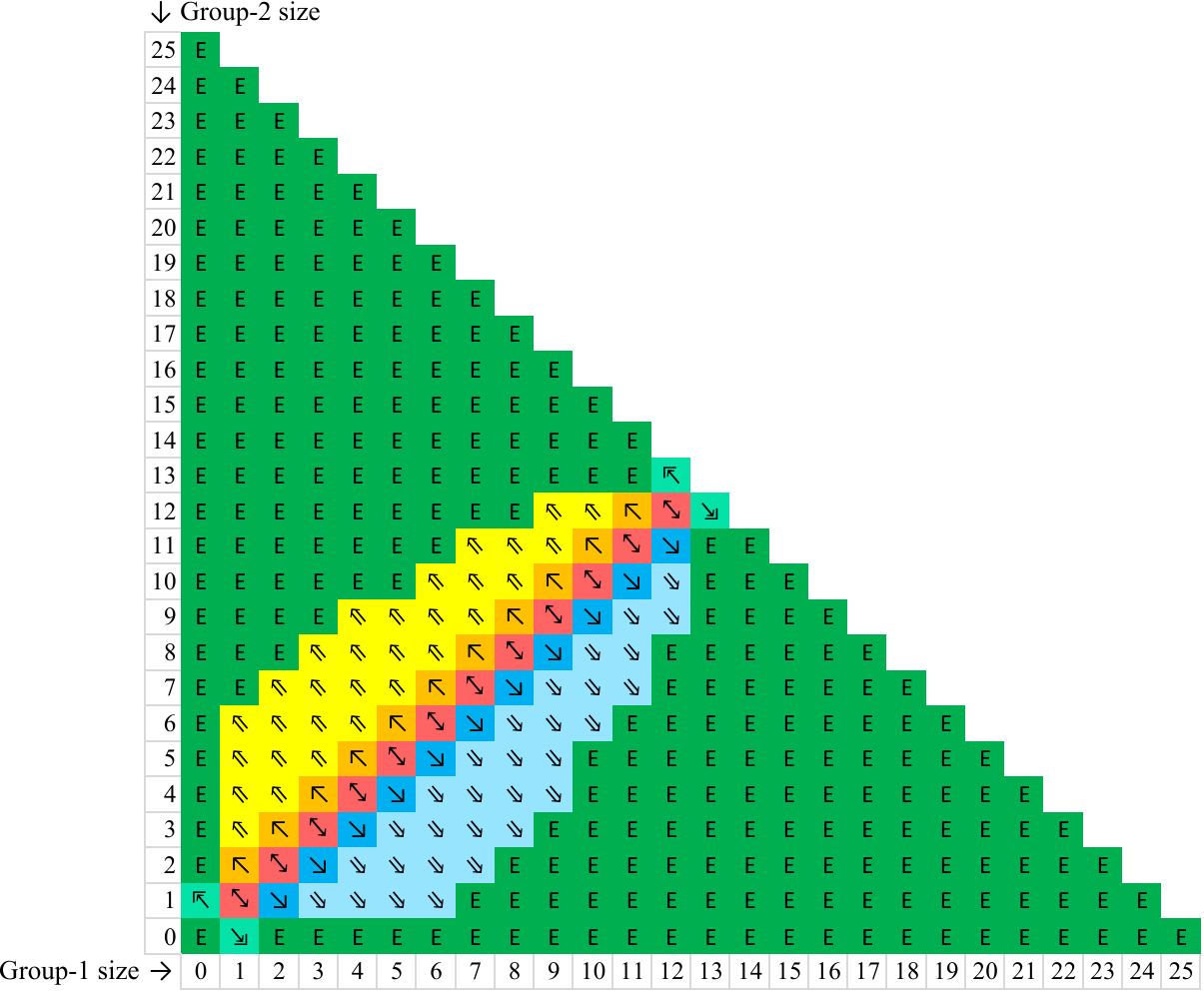}\\\abc\\
\includegraphics[height=\hE]{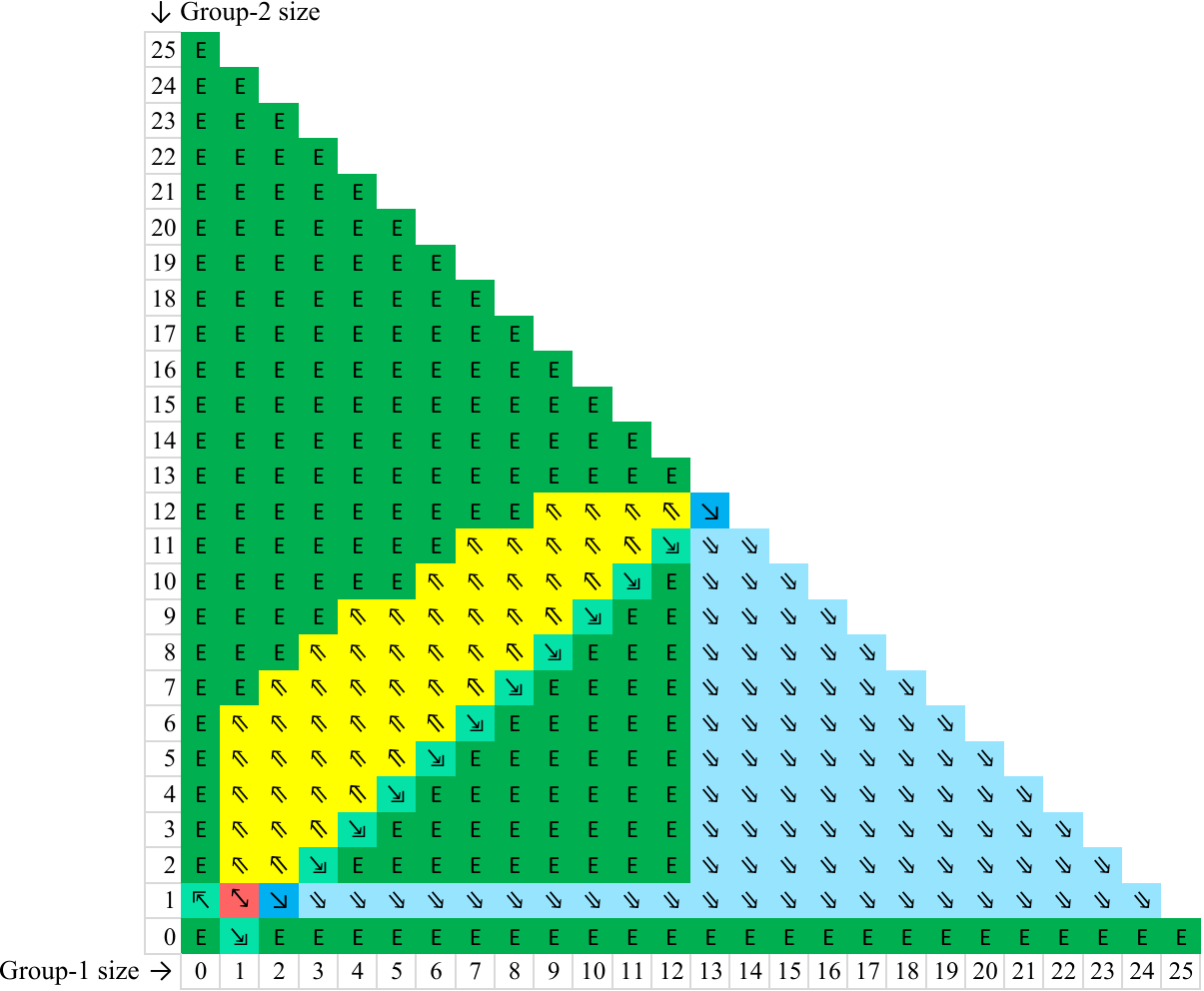}\ \
\includegraphics[height=\hE]{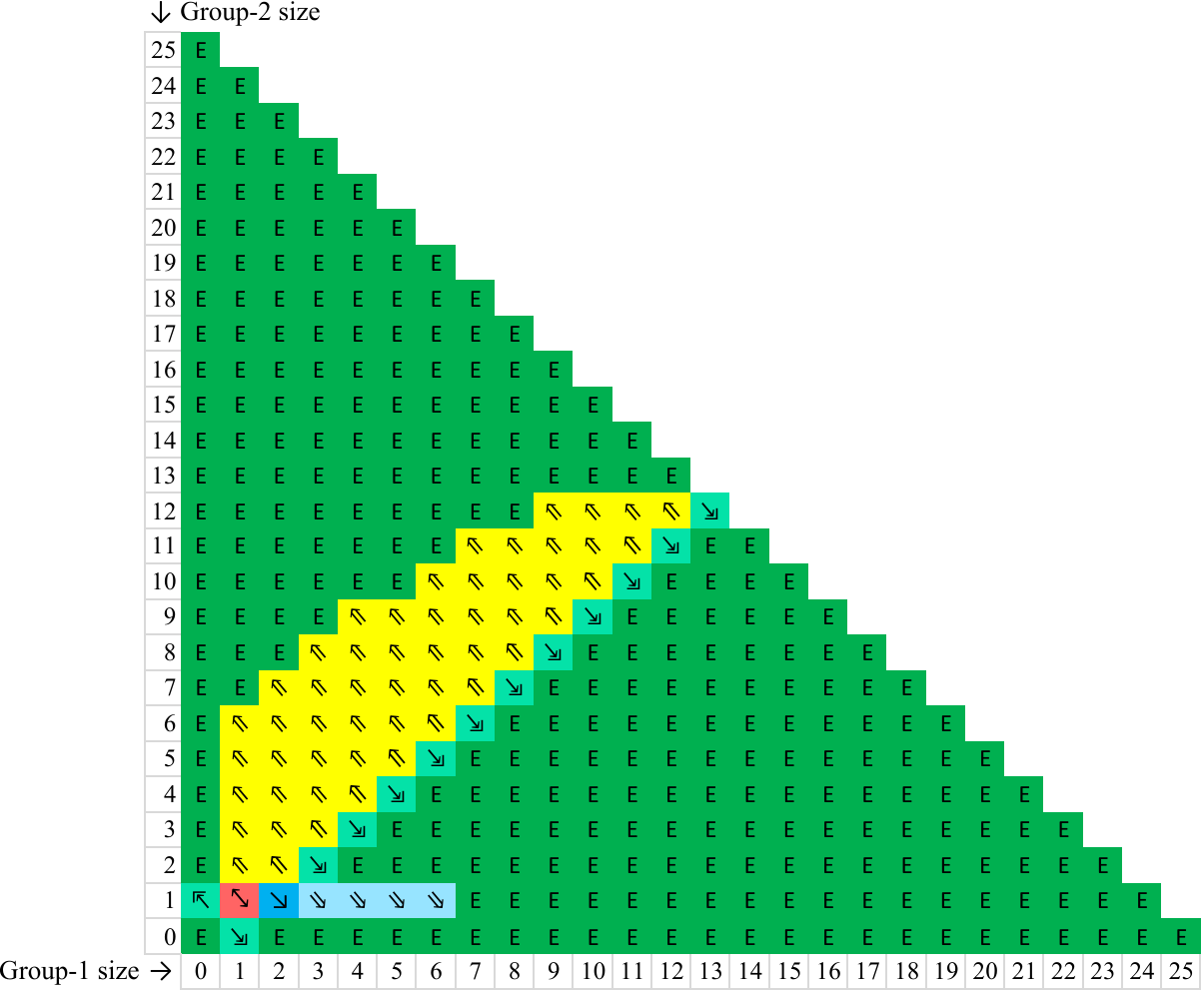}\ \
\includegraphics[height=\hE]{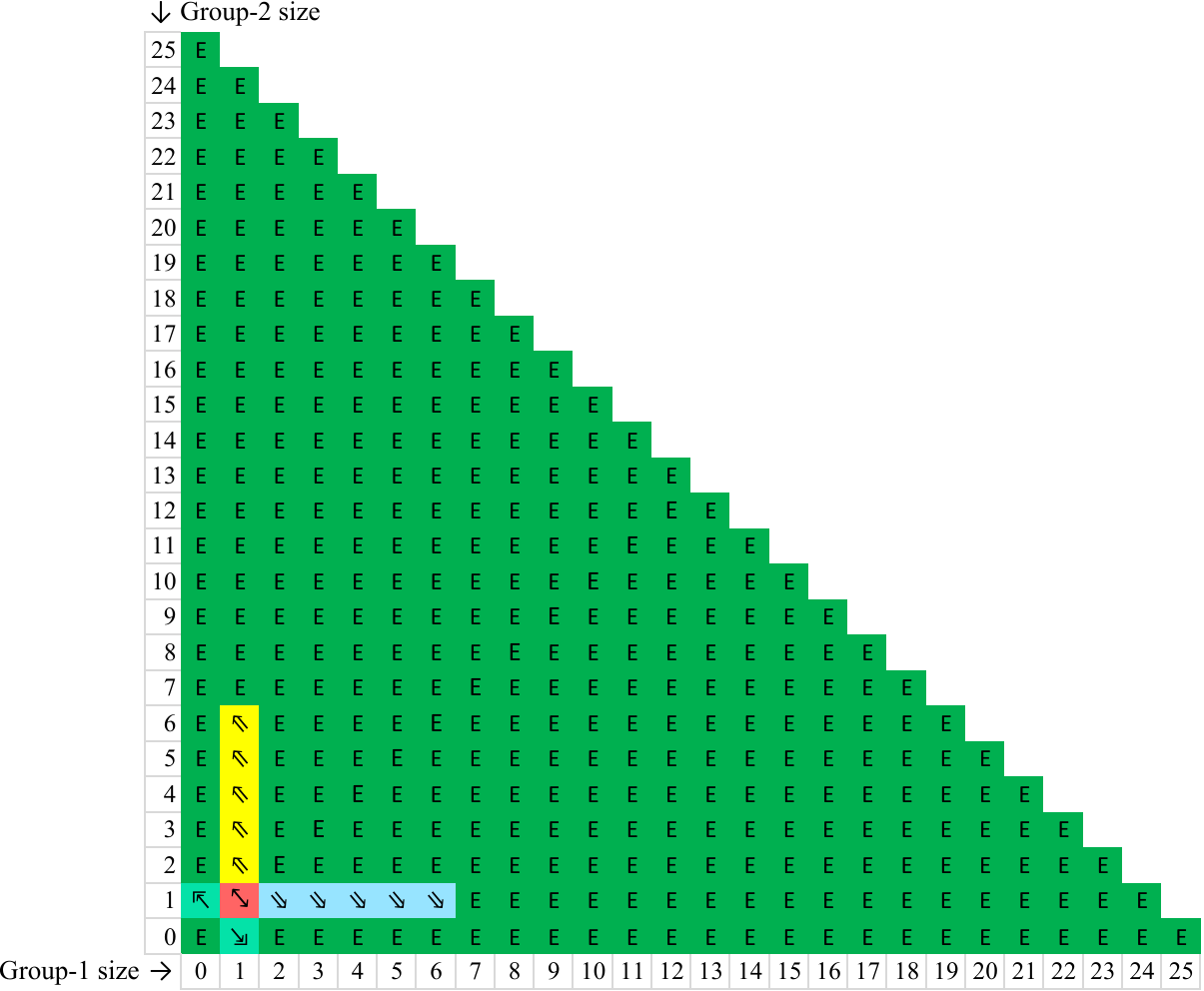}\\\deF
}
\caption{Admissible one-agent intergroup transfers under simple majority.
The membership regimes of Groups~1 and~2, respectively, are
(a)~open--open; (b)~open--democratic; (c)~democratic--democratic;
(d)~open--mafia; (e)~democratic--mafia; (f)~mafia--mafia.
\label{fig:A20}}
\end{figure}

\begin{table}[!t]\centering
\caption{Symbols encoding one-agent intergroup transitions\x{ in Figure~\ref{fig:A20}}.
\label{t:SymbTrans2}}
\yyy{
\includegraphics[width=0.40\textwidth]{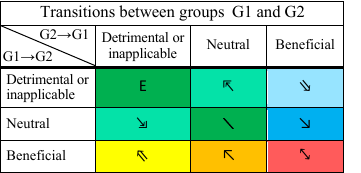}
\Up{.3}
}
\end{table}

\textbf{Intergroup transitions.}
We now turn to transfers between Groups~1 and~2. Such a transfer changes
$(g_1,g_2)$ to $(g_1-1,g_2+1)$ or $(g_1+1,g_2-1)$, leaving the number of
individualists unchanged. Figure~\ref{fig:A20} compares the six
combinations of open, democratic and mafia-type membership rules. The
symbols are explained in Table~\ref{t:SymbTrans2}.

\textbf{Intergroup polarisation and its limits.}
In the open--open regime (Figure~\ref{fig:A20}a), beneficial intergroup transfers increase the difference between group sizes: they run from the smaller group to the larger one, or break a tie between equally sized groups. Neutral transfers occur only when the group sizes differ by one; they exchange the groups' sizes without changing their absolute difference. The direction of strict improvements is a dynamic
counterpart of the larger group's advantage near simple majority in Theorem~\ref{th:group_comparison}(ii). The theorem compares group
members within one society; the following lemma compares the same agent before and after a transfer.

\begin{lemma}[Direction of beneficial intergroup transfers]
\label{lem:majority-direction}
In an $I|G1|G2$ society with a neutral Gaussian environment $N^{0,\sigma}$ and simple majority $t=\lfloor n/2\rfloor,$ a one-agent transfer from the larger of two non-empty groups to the smaller is neutral to the mover if the group sizes differ by one, and detrimental if their difference exceeds one.
\end{lemma}

Like Theorem~\ref{th:group_comparison}(ii), the lemma rests on the
symmetry and unimodality of binomial pivotality probabilities. Unlike
that theorem, it also covers even populations and groups exceeding
half the population.

Democratic admission restrains this polarising tendency. In the
democratic--democratic regime (Figure~\ref{fig:A20}c), for $n=25$,
intergroup transfers can increase the difference between group sizes
to at most~7. Beyond this bound, further polarisation is blocked by
the receiving group. The intermediate regimes illustrate the distinct
roles of admission and exit restrictions. In particular, comparison of
Figures~\ref{fig:A20}d and~\ref{fig:A20}e show that a transfer out of
a mafia Group~2 may be admissible when it is neutral for the
remaining members, yet blocked if the receiving Group~1 is democratic.

In the democratic--mafia and mafia--mafia regimes (Figure~\ref{fig:A20}e,f), admissible transfers out of a mafia group occur only when the departing mafia group consists of a single member and consequently disappears, as also observed in Setting~2 (Figure~\ref{fig:A13}).

\begin{proposition}[Restrictions on transfers from mafia groups under simple majority]
\label{pr:mafia-transfer-majority}
In an $I|G1|G2$ society with a neutral Gaussian environment $N^{0,\sigma}$ and simple majority $t=\lfloor n/2\rfloor,$
no voluntary transfer from a mafia group of size greater than one to a democratic or mafia group is admissible.
\end{proposition}

The restriction to simple majority matters: at other thresholds, intergroup transfers can benefit the mover and both groups. 
\begin{example}\label{ex:mafmaf-move}
With $n=25$, $t\in\{8,16\}$ and $\lL=17$, the transfers $(g_1,g_2)=(4,4)\to(3,5),$ $(4,4)\to(5,3),$ $(5,4)\to(6,3),$ and $(4,5)\to(3,6)$ are beneficial to all three parties.
Thus the absence of such transfers in Figure~\ref{fig:A20}f 
is not a consequence of admission rules alone.
\end{example}

\textbf{Cycles of structural improvements.}
The polarising direction of intergroup transfers does not by itself
exclude cycles in the\x{ full} structural dynamics of two open groups:
individualists may also join or leave either group. Nevertheless, 
under  simple majority, the digraph of beneficial transitions 
is always acyclic.

\begin{theorem}[Acyclicity of beneficial structural transitions]
\label{th:majority-acyclic}
Under simple majority in a neutral Gaussian environment, the graph of beneficial one-agent structural transitions in an $I|G1|G2$ society with two open groups is acyclic for every population size~$n$.
\end{theorem}

Related questions of convergence and cycling under individual
deviations have been studied in hedonic games
\citep{BrandtBullingerWilczynski23}.
In particular, identical preferences over coalition sizes
ensure convergence of strictly improving moves via a potential function \citep{Suksompong15}.
In the ViSE model, however, coalition-formation externalities preclude a direct application of this argument.
Note that admitting neutral transitions permits cycles, including cycles containing beneficial steps.

\begin{figure}[!t]\centering
\includegraphics[width=0.4\textwidth]{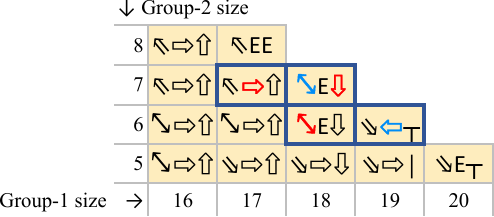}$\quad$ \includegraphics[width=0.51\textwidth]{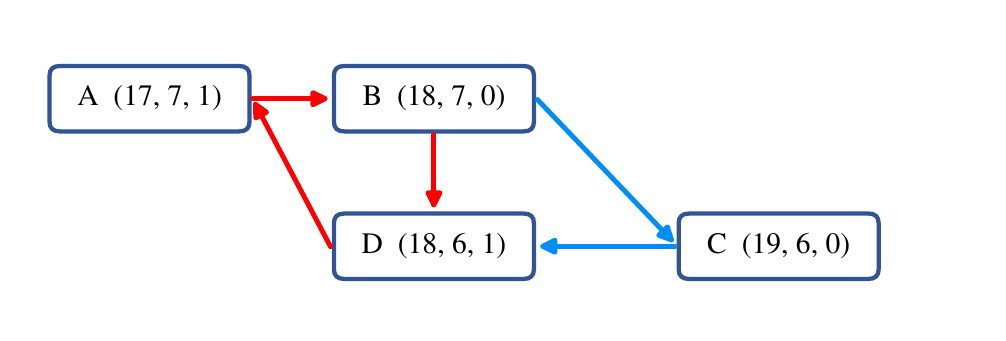}
\caption{(a) Local structural dynamics of two open groups at $n=25$ and $t\in\{18,6\}$.
The three symbols in each cell follow the conventions of Figures~\ref{fig:A19}
and~\ref{fig:A20}. Highlighted arrows trace the three-step cycle described in Example~\ref{ex:strict-voluntary-cycles} and the four-step cycle involving $(19,6,0)$. (b)~Directed graph showing these cycles.
\label{fig:strict-cycle}}
\end{figure}

The restriction to simple majority in Theorem~\ref{th:majority-acyclic} is essential.
\begin{example}\label{ex:strict-voluntary-cycles}
For $n=25$ and the conservative threshold $t=18$\x{ or the liberal threshold $t=6$}, two open groups admit a\x{ the following} cycle of beneficial structural transitions:
\[
(18,7,0)\longrightarrow(18,6,1)
\longrightarrow(17,7,1)\longrightarrow(18,7,0),
\]
where each triple gives $(g_1,g_2,\lL)$. The successive moves are exit from Group~2 to individualism, transfer from Group~1 to Group~2,
and entry from individualism into Group~1. Writing $c=\sigma/\sqrt{2\pi}$, their strict profitability follows from
\[
\frac{c}{2\sqrt7}<\frac c4,\qquad
\frac{3c}{4\sqrt{18}}<\frac{c}{2\sqrt7},\qquad
0<\frac{c}{2\sqrt{18}}.
\]
Figure~\ref{fig:strict-cycle} shows this cycle, a 4-cycle that involves $(19,6,0),$ and the alternative moves available at their states and around.
By threshold-reflection symmetry, the same cycles exist at $t=6$.
\end{example}

An exhaustive check of all one-agent structural transitions for $n=25$ finds beneficial cycles only at $t\in\{4,5,6,18,19,20\}$. Every such cycle passes through a state with no individualists; in fact, all its states have $\lL\le1$.
Thus a fixed non-majoritarian voting rule can sustain cyclic mobility without neutral moves or procedural changes.

\subsection{Patterns of Three-Component Dynamics}

The three settings examine complementary aspects of structural and procedural change
in an $I|G1|G2$ society. Setting~1 varies the size of one group while the other is
fixed; Setting~2 considers transfers between groups at a fixed number of
individualists; Setting~3 examines all types of elementary structural transitions
under simple majority. The first two settings also allow changes of the voting
threshold. The diagrams concern neutral Gaussian societies with $n=25$, while several of the
analytical results apply to arbitrary population sizes. Throughout, the interests
of stationary agents, the personal incentives of movers, and institutional
admissibility must be distinguished.

The voting threshold substantially changes the balance of advantage between
cooperation and individualism, and between competing groups. Near simple majority,
the larger of two submajoritarian groups has the higher per-member \ECG, whereas
at more distant thresholds the smaller group may have the advantage.
Individualists, by contrast, can benefit from a balance between groups, especially
when their votes become pivotal. The preferred size of a utilitarian group also
depends on the size of its competitor. Thus no single configuration maximises the
benefits of all categories across voting rules.

Structural change can create a snowball of cooperation, but its direction depends
on who initiates the move and on the membership regime. In Setting~2, reducing a
group benefits its remaining members while its unilateral control persists;
transfers towards the boundary of such control can also have soft consensus among
stationary agents. Under simple majority, beneficial transfers between
two open groups reinforce their size imbalance. Democratic admission
limits this polarisation: in the illustrated society, intergroup transfers cannot
increase the difference between two democratic groups beyond seven.

Under simple majority, transfers from a mafia group to a mafia or democratic group are admissible
only if the departing group disappears, regardless of population size (Proposition~\ref{pr:mafia-transfer-majority}).
At other thresholds, such transfers may be acceptable even to both mafias (Example~\ref{ex:mafmaf-move}).

Procedural dynamics show a prevailing tendency from extreme thresholds towards
less extreme rules, but not an inevitable convergence to simple majority.
Equilibria, conditionally admissible neutral reforms, and the treatment of
abstentions affect the available paths. Moreover, symmetry of the \ECG\ surfaces
under threshold reflection does not imply symmetry of procedural transitions,
which are voted on under the current rule.

Finally, the occurrence of cycles of beneficial structural transitions depends on the voting rule. 
Their existence at non-majoritarian thresholds (Example~\ref{ex:strict-voluntary-cycles}) contrasts with their absence under simple majority (Theorem~\ref{th:majority-acyclic}).

\section{Discussion}

The ViSE framework separates the stochastic effects of proposals from the
rules by which agents decide whether to accept them. This separation makes it
possible to compare the performance of individual and collective strategies
and to ask how the resulting incentives affect group membership and voting
rules. The distinction between a favourable configuration and a transition
that agents are willing and permitted to make is central to the results.

\subsection{Collective influence, individual gains, and societal welfare}

Membership in a utilitarian group trades individual control over one's vote
for the greater influence of a coordinated bloc. Enlargement initially
increases that influence but also reduces the expected gain per member from
proposals favoured by the group. The resulting optimum need not coincide
with either maximal group size or maximal societal ECG. Under simple
majority in a neutral symmetric environment, the group size maximising its
members' \ECG\ grows asymptotically as $c_*\sqrt n$
(Theorem~\ref{th:optimal-group-size}), so the optimal fraction of
organised agents tends to zero.

The finite-society comparisons reveal a further tension: the configuration most favourable to group members may be among the least favourable to individualists and to society as a whole.
Theorem~\ref{th:group-advantage-asymptotics} establishes a complementary
two-thirds power law for Gaussian environments.
The square-root law governs the optimal group size under simple majority,
whereas the two-thirds power law governs the range of voting rules
ensuring group advantage irrespective of group size.
Although the number of such thresholds grows as $n^{2/3}$,
their proportion vanishes at the rate $n^{-1/3}$.
Neither result implies that a group's private advantage coincides with societal welfare or with incentives to change membership.

\subsection{Threshold symmetry and institutional change}

For a continuous gain distribution symmetric about zero, replacing voting threshold $t$ by $n-1-t$ leaves every agent's \ECG\ unchanged (Theorem~\ref{th:threshold-reflection}). The corresponding liberal and conservative rules differ in political effect: a small coalition can
secure acceptance under a liberal rule or block acceptance under a conservative one. Equal expected gains therefore do not imply equivalent
opportunities for institutional reform. A proposed threshold change is assessed under the current rule, but failure to obtain approval need not imply rejection: the change may satisfy the relaxed acceptability criterion. 
In the single-group transition diagrams, changes from extreme thresholds generally move towards majority, whereas for intermediate group sizes the rule can instead move away from it. Thus majority may be a local attractor or repeller even in a neutral environment.

The structure of preferences over voting rules is important for their stability. In contrast to the single-peaked preferences in the model of
\citet{BarberaJackson04}, individualists' \ECG\ can have two separated maxima with strictly lower values in between, even in a neutral environment.
This illustrates the importance of dependence between votes, discussed by these authors: in the ViSE model, such dependence arises from coordinated voting despite the independence of proposed individual gains.

In the basic model of \citet{MessnerPolborn04}, a voter's preferred majority requirement is independent of the distribution of reform quality.
In the ViSE model, changes in the distribution of proposed gains can alter preferences over voting rules and hence the directions of institutional change.

Section~\ref{s:Combi} shows that combining structural and procedural changes does more than superimpose two transition diagrams. A change of
group size can enable a subsequent reform of the threshold, and a change of threshold can alter the incentives to join or leave a group. The
resulting dynamics includes combined cycles and regions of mutual reachability, for both open and democratic groups (Figures~\ref{fig:CycTrae}, \ref{fig:Combi}, and~\ref{fig:Domains}). In both cases, the nontrivial components of mutual reachability are non-terminal. 
All terminal components reachable from states with $t<n$ and $g<n$, while identifying strategically equivalent $(t,0)$ and $(t,1)$ states (Paragraph~\ref{par:Identify}), correspond to full cooperation for an open group and to partial cooperation for a democratic group (Figure~\ref{fig:2ChO}).

In the illustrated cycle, societal \ECG\ rises and falls along
a sequence of \x{admissible}desirable transitions (Figure~\ref{fig:CycCapi}).
Thus local admissibility imposes no monotonicity requirement on societal ECG. Under an unfavourable Gaussian environment, threshold-reflection
symmetry is lost and the regions of cooperation, atomisation, and reform
change their shape and reachability (Figure~\ref{fig:Nega}). In the illustrated open-group society, full cooperation is reachable
along a desirable path from every initial state with $t<n$, whereas no desirable path leads from a state with a non-trivial group to
complete atomisation. At the degenerate threshold $t=n$, reaching full cooperation from a partially cooperative or fully atomised society
requires neutral structural transitions beyond those linking strategically equivalent states (Paragraph~\ref{par:AsymReach}).

\subsection{Competition, pivotal individuals, and membership rights}

The single-group diagrams show why favourable outcomes and feasible
changes must be distinguished. An individualist may benefit from joining
a group even after its size has passed the maximum of its members' \ECG.
Thus individually motivated expansion can continue despite opposition
from incumbents. Comparing a mover's incentive with the effects on
stationary agents also identifies transitions those agents would support
but the mover would not choose voluntarily. Admission and exit rights
translate these conflicts into different transition patterns.

The addition of a second utilitarian group makes voting power relational.
Near simple majority, the larger of two submajoritarian groups has the higher per-member \ECG\ for every odd $n$, while sufficiently distant thresholds can reverse that comparison (Theorem~\ref{th:group_comparison}). At the same time, individualists may benefit from the balance of two substantial groups: when the blocs disagree, even a single individualist may decide the outcome (Figure~\ref{fig:A15}). The interests of a mover, of the members remaining in each group, and of the individualists who do not move can therefore point in different directions. In particular, a transfer favoured by stationary agents need not be advantageous to the moving agent, and vice versa.

The institutional distinctions persist in two-group societies. Open
groups allow entry and exit, democratic groups may veto entries that
reduce their members' gains, and mafia groups also restrict exits.
An exit need not be blocked if it does not harm the remaining mafia members; when the group's sole member departs, this restriction is vacuous.
These restrictions affect not the underlying payoffs but which transitions can actually occur.

The six intergroup diagrams under simple majority (Figure~\ref{fig:A20})
show the consequences particularly clearly. Strictly beneficial transfers
between open groups reinforce the size imbalance
(Lemma~\ref{lem:majority-direction}), whereas democratic admission limits
that polarisation. In the illustrated society, such transfers cannot
increase the difference between two democratic groups beyond seven.
Transfers from a mafia group to a mafia or democratic group are excluded under simple
majority when the departing group remains non-empty (Proposition~\ref{pr:mafia-transfer-majority}), although either group may
still admit individualists. This prohibition is not inherent in mafia
membership alone: at another threshold, transfers can benefit the
mover and both groups. Likewise, a dominant group's loss of unilateral
control can be reached through transfers supported by soft consensus
among stationary agents (Proposition~\ref{pr:A11Critical}). Such agreement
should not be mistaken for the personal or institutional admissibility of
the transfer.

\subsection{From \x{admissible}desirable transitions to evolutionary paths}

Transition diagrams identify the moves allowed by local comparisons and
membership rules; they do not specify which move is selected when several
are available. Consequently, an equilibrium in one restricted diagram need
not be absorbing when other types of structural or procedural change are
admitted. In particular, the absence of individualists does not preclude a
profitable exit from a group, and a dominant group can have an incentive
to contract even when other categories have zero \ECG.

This distinction also matters for cycles and for the interpretation of
neutral moves. A move that leaves an agent's immediate \ECG\ unchanged
may create an opportunity for a later beneficial move. It can
therefore be instrumentally useful without invoking a secondary motive
based on other agents' gains. The model admits such moves but does not
assume that agents anticipate or optimise entire paths.
More fundamentally, the existence of purely structural cycles of strict personal improvements shows that local individual rationality need not
lead to a stable distribution of group membership, even under a fixed voting rule.

The broader interpretation of these findings is necessarily conditional.
The transition analysis uses one-step expected gains, elementary changes,
and specified admission and voting conventions; most diagrams concern
25-agent societies under Gaussian proposals. These assumptions isolate
mechanisms of cooperation and competition but do not by themselves
provide a model of the timing of reforms or predict which \x{admissible}desirable path
will occur. The analytical results and the computational observations
should therefore be distinguished when extending the conclusions beyond
the illustrated societies.

\section{Conclusion}

In the ViSE model, the performance of individualism and utilitarian group membership
depends jointly on the stochastic environment, the voting threshold, and the
number and sizes of groups. We derive general expressions for expected capital gains
in one- and two-group societies (Theorems~\ref{th:GenRes} and~\ref{th:GaussRes}), establish threshold-reflection symmetry for continuous gain distributions symmetric about zero (Theorem~\ref{th:threshold-reflection}), and identify two\x{ distinct} asymptotic laws:
\[
g_{\mathrm{opt}}\sim c_*n^{1/2},\qquad c_*=1.399985\ldots,
\]
for the group size maximising its members' \ECG\ under simple majority with a continuous symmetric gain generator of finite positive variance (Theorem~\ref{th:optimal-group-size}), and
\[
W_n\sim 2\left(\frac{27}{32}\right)^{1/3}n^{2/3},
\]
for the number of voting thresholds at which group members outperform individualists at every non-trivial group size in a neutral Gaussian environment (Theorem~\ref{th:group-advantage-asymptotics}).
We also establish conditions determining which of two utilitarian groups has the higher per-member \ECG, depending on their sizes and the voting
threshold (Theorem~\ref{th:group_comparison}).
A group size that maximises its members' \ECG\ may be close to one that minimises
societal \ECG. 

Under the most liberal non-degenerate voting rule,\x{At $t=0$,} the sole individualist's \ECG\ may increase as a neutral
Gaussian environment starts to deteriorate. This occurs precisely when $n\ge24$ (Proposition~\ref{prop:better-worse}).

Allowing agents to change affiliations and voting rules raises the question of which transitions benefit which agents.
Theorem~\ref{th:mafia-no-exit} states that every exit from a group to individualism beneficial to a potential mover is detrimental to the
remaining group members. Joining a group may increase the \ECG\ of the entrant while reducing that of the existing members.

Such conflicts of interest make membership rules crucial to the reachability of social configurations.
In the single-group model illustrated in Figure~\ref{fig:2ChO} with identified states $(t,0)$ and $(t,1)$ (see Paragraphs~\ref{par:StrategicEquiv} and~\ref{par:Identify}), apart from the boundary $t=n$, full cooperation is universally accessible by desirable paths under open membership and is the only reachable terminal regime. Under democratic admission, full cooperation cannot be reached from a society with a smaller group.

In this model, procedural reforms can move towards or away from simple majority, while combined structural and procedural changes can form cycles along which societal \ECG\ rises and falls. In two-group societies, beneficial transfers between open groups under simple majority reinforce polarisation, whereas strongly liberal or conservative voting rules tend to favour transfers towards the smaller group. Under simple majority, democratic admission can limit polarisation, and mafia-type restrictions can block it.

For two open groups in a neutral Gaussian environment, simple majority precludes cycles of beneficial structural transitions for any population size (Theorem~\ref{th:majority-acyclic}), 
whereas such cycles do exist at some other voting thresholds (Example~\ref{ex:strict-voluntary-cycles}).

\endparano



\section{Appendix A: Proofs}

\begin{proof}[Proof of Lemma~\ref{l1}]
Suppose first that $0<p<1$. Let $K$ be the number of positive
increments among the $m-1$ sample components other than $\xi_i$.
Then $K\sim\Bi(m-1,p)$ and $K$ is independent of $\xi_i$.
Conditioning on whether $\xi_i>0$ gives, for every integer $k$,
\[
 E^F_{k,m}=p\mu^+ P^p_{k-1,m-1}+q\mu^- P^p_{k,m-1}.
\]
Since $P^p_{k,m}=pP^p_{k-1,m-1}+qP^p_{k,m-1}$ and
$p(\mu^+-\mu^-)=\mu-\mu^-$, we obtain
\[
 E^F_{k,m}=\mu^-P^p_{k,m}+(\mu-\mu^-)P^p_{k-1,m-1}.
\]
For $p=0$ or $p=1$ the number of positive increments is deterministic.
For $k<0$ the proposal is always accepted, and for $k\ge m$ it
is always rejected. This proves the remaining assertions.
\end{proof}

\begin{proof}[Proof of Theorem {\ref{th:GenRes}}]
Throughout this proof, conditional expectations are considered only for conditioning events of positive probability, and terms corresponding to events of zero probability are omitted. 

We first find $\Ei,$ the expectation of\x{ the} individualist's\x{ one-step} capital gain. %
By definition, each voting step consists in the consideration of one proposal, which ends with its acceptance or rejection.
Let event $G_i$ be the support of the proposal by Group~$i$, $i\in\{1,2\},$ $\widebar{G}_i$ being the opposite event.
Since $G_1$ and $G_2$ are independent, we have
\eqss{\notag
\Ei
&\;=\;
        \Eii\mid \widebar{G}_1\wedge \widebar{G}_2)\,\Pr(\widebar{G}_1)\,\Pr( \widebar{G}_2)
\:+\:   \Eii\mid           G_1\wedge \widebar{G}_2)\,\Pr(          G_1)\,\Pr( \widebar{G}_2)\\
&\;+\; \Eii\mid \widebar{G}_1\wedge           G_2)\,\Pr(\widebar{G}_1)\,\Pr(           G_2)
\:+\:   \Eii\mid           G_1\wedge           G_2)\,\Pr(          G_1)\,\Pr(           G_2).
\label{e:MDe}
}

A group supports a proposal whenever it provides this group with a positive total (or, equivalently, average) gain of its members.
Therefore,
\eq{e:PG}
{
\Pr(\widebar{G}_i)=  \hF{i}(0);\quad
\Pr(        {G}_i)=1-\hF{i}(0),\quad
i\in\{1,2\}.
}

The support of a proposal by Group~$i$ brings $g_i$ votes to this proposal.
Table~\ref{tab:numvot} shows the strict threshold, $\tau,$ for the number of votes of the individualists needed for the approval of a proposal under each condition $C$ in the first row.
If the threshold is negative, then the proposal is adopted regardless of the support of the individualists.

\begin{table}[ht]
  \centering
  \caption{Strict threshold, $\tau,$ for the individualists' votes necessary for the support of a proposal under the  conditions in the first row.}\label{tab:numvot}
  \begin{tabular}{l|c|c|c|c}
  Condition, $C$    & $\widebar{G}_1\wedge\widebar{G}_2$ & $G_1\wedge\widebar{G}_2$ & $\widebar{G}_1\wedge G_2$ &       $G_1\wedge G_2$\\
  \hline
  Threshold, $\tau$ &                                $t$ &       $      t-g_1     $ &        $      t-g_2     $ & $      t-g_1-g_2     $\\
\end{tabular}
\end{table}

Observe that for the conditions $C$ under consideration, $\Eii\mid C)=E^F_{\tau,\lL},$ where $\tau$ is presented in Table~\ref{tab:numvot}. Specifically,
\eq{e:Edtau}{
\begin{array}{lll}
 \Eii\mid \widebar{G}_1\wedge \widebar{G}_2)&=E^F_{t,        \lL},
&\Eii\mid           G_1\wedge           G_2) =E^F_{t-g_1-g_2,\lL},\\[2pt]
 \Eii\mid           G_1\wedge \widebar{G}_2)&=E^F_{t-g_1,    \lL},\quad
&\Eii\mid \widebar{G}_1\wedge           G_2) =E^F_{t-g_2,    \lL}.
\end{array} 
}

Substituting \eqref{e:PG} and \eqref{e:Edtau} into \eqref{e:MDe} yields~\eqref{e:ego}.

Now we derive expression \eqref{e:dgr1}
for the expectation $\Eg{1}$ of the one-step capital gain of a
group member. Let $S_\tau$ and $\widebar{S}_\tau$ be the event that individualists give more than $\tau$ votes to the current proposal and the opposite event, respectively.
If $S_t$  happens, then the proposal is accepted regardless of the group members' support;
if $\widebar{S}_t\wedge S_{t-g_i}$ takes place, then the proposal is rejected when no group supports it, but it is accepted if Group~$i$ supports it;
if $\widebar S_{t-g_2}\wedge S_{t-g_2-g_1}$ occurs, then the support of Group~1 is necessary for the adoption of a proposal, the support of both groups being sufficient.
If $\widebar{S}_{t-g_1-g_2}$ happens, then the proposal is unequivocally rejected.
Furthermore, observe that if under some condition $C$ that does not affect Group~1, a proposal is inevitably accepted, then by independence $\Egg{1}\mid C)=\mu.$ On the other hand, if under such an ``external'' $C,$ a proposal is accepted iff Group~1 supports it, then Group~1 member's \ECG\ is equal to that of a unique voter in the environment with proposal distribution $\hF{1}$: $\Egg{1}\mid C)=E_{0,1}^{\hF{1}}.$
Therefore, using the law of total expectation, we obtain
\eqs{\notag
  \Eg{1}
&\;=\;\Egg{1}\mid\widebar G_2\wedge                         S_t          )\,
                             \Pr(\widebar G_2\wedge                         S_t           )\\
&\;+\;\Egg{1}\mid\widebar G_2\wedge\widebar S_t      \wedge S_{t-g_1}    )\,
                             \Pr(\widebar G_2\wedge\widebar S_t      \wedge S_{t-g_1}     )\\
&\;+\;\Egg{1}\mid         G_2                        \wedge S_{t-g_2}    )\,
                             \Pr(         G_2                        \wedge S_{t-g_2}     )\\
&\;+\;\Egg{1}\mid         G_2\wedge\widebar S_{t-g_2}\wedge S_{t-g_2-g_1})\,
                             \Pr(         G_2\wedge\widebar S_{t-g_2}\wedge S_{t-g_2-g_1} )\\
&\;=\;\mu                   \hF{2}(0)     P_{t,        \lL}^p
 + E_{0,1}^{\hF{1}}\hF{2}(0)\big(P_{t-g_1,    \lL}^p-P_{t,\lL}^p    \big)\\
&\;+\;\mu                    \big(1-\hF{2}(0)\big)     P_{t-g_2,    \lL}^p
 + E_{0,1}^{\hF{1}} \big(1-\hF{2}(0)\big)\big(P_{t-g_2-g_1,\lL}^p-P_{t-g_2,\lL}^p\big)\\
&\;=\;\mu\!\left(                   \hF{2}(0) P_{t,\lL}^p+ \big(1-\hF{2}(0)\big) P_{t-g_2,\lL}^p\right)\\
&\;+\;E_{0,1}^{\hF{1}}\!\left(\hF{2}(0)     \big(P_{t-g_1,    \lL}^p-P_{t,\lL}^p\big)
 +                        \big(1-\hF{2}(0)\big)\big(P_{t-g_1-g_2,\lL}^p-P_{t-g_2,\lL}^p\big)\!\right)
.
}
If $\ell=0$, the individualist ECG is undefined, while the derivation of the group-member formulas remains valid, using $P^p_{k,0}=1$ for $k<0$ and $P^p_{k,0}=0$ otherwise. If Group~$i$ is empty, we set $G_i=\varnothing$ and $\hF{i}(0)=1$. All terms involving $G_i$ then vanish, so the same argument applies to the remaining categories. This completes the proof.
\end{proof}

\begin{proof}[Proof of Lemma {\ref{l2}}]
As mentioned in
\citet{Che06ARC} (Eq.~(A.5)),
for the distribution $\Nmusi,$ $\mu^-=\mu-\frac{\sigma\tilde f}q$ holds.  
Substituting this into \eqref{Mvot} yields~\eqref{MvotN}.
\end{proof}

\begin{proof}[Proof of Lemma {\ref{l3}}]
Eq.~\eqref{e:E01N} follows from Eq.~(32) in \citet{Che06ARC} having in mind that the average of $g_1$ independent random variables with distribution $\Nmusi$ has distribution $N^{\mu,\sigma_1}.$
The same observation along with the continuity and symmetry of the normal distribution about its mean yield~\eqref{e:F01N}.
\end{proof}

\begin{proof}[Proof of Theorem~{\ref{th:GaussRes}}]
Substitution of the expressions provided by\x{in of from} Lemmas~\ref{l2} and~\ref{l3} into the general formulas of Theorem~\ref{th:GenRes} \x{proves}yields~\eqref{e:egoN} and~\eqref{e:dgr1N}.
\end{proof}

\begin{proof}[Proof of Theorem {\ref{th:threshold-reflection}}]
Let $\bm{\xi}=(\xi_1,\ldots,\xi_n)$ be the random proposal vector and
$\bm d=(d_1,\ldots,d_n)$ its realization. Let $V(\bm d)$ denote the number
of votes cast in favour of~$\bm d$. Since the distribution of $\xi$ is
continuous, with probability one neither an individual gain nor the total
gain of any group is zero. Hence, replacing $\bm d$ by $-\bm d$ reverses every
agent's vote, and therefore
\[
V(-\bm d)=n-V(\bm d).
\]

Let
\[
A_t(\bm d)=\bm1\{V(\bm d)>t\}
\]
be the indicator that proposal $\bm d$ is accepted under threshold $t$.
Then
\[
\begin{aligned}
A_{n-1-t}(-\bm d)
\x{&}=\bm1\{n-V(\bm d)>n-1-t\}
\x{&}=\bm1\{V(\bm d)\le t\}
\x{&}=1-A_t(\bm d).
\end{aligned}
\]

Since the distribution of $\xi$ is symmetric about zero,
\[
\bm{\xi}\mathrel{\overset{\mathrm d}=}-\bm{\xi},
\]
and $\E(\xi_i)=0$ for every agent $i$. Hence
\[
\begin{aligned}
\E\bigl(\xi_i A_{n-1-t}(\bm{\xi})\bigr)
\x{&}=\E\bigl(-\xi_i A_{n-1-t}(-\bm{\xi})\bigr)
\x{&}=\E\bigl(-\xi_i(1-A_t(\bm{\xi}))\bigr)
\x{&}=\E\bigl(\xi_i A_t(\bm{\xi})\bigr).
\end{aligned}
\]
The two sides are the ECGs of agent $i$ under the reflected thresholds
$n-1-t$ and $t$, respectively. The assertions for each category of
agents and for the societal ECG follow by averaging.
\end{proof}

\begin{proof}[Proof of Theorem~\ref{th:optimal-group-size}]
For a group of size $g$, put $\ell=n-g$ and let $S_g$ be
the sum of the gains of its members. Let $K$ be the number
of individualists supporting a proposal. By symmetry and
independence, $K\sim\Bi(\ell,1/2)$ and is independent
of $S_g$.

The group's vote affects the collective decision precisely
when $t-g<K\le t$. Since all group members have the same
expected gain and $S_g$ has a symmetric distribution,
\[
\begin{aligned}
\E(d^{\rm gr})
&=\Pr(t-g<K\le t)\,
  \E\bigl(\xi_i\bm1_{\{S_g>0\}}\bigr)\\
&=\frac{\E|S_g|}{2g}\Pr(t-g<K\le t).
\end{aligned}
\]

Suppose that $g/\sqrt n\to c\in(0,\infty)$. Then $\ell\sim n$,
and the central limit theorem gives
\[
\Pr(t-g<K\le t)\longrightarrow 2\NOl(c)-1.
\]
Moreover, the central limit theorem for $S_g$, together with
uniform integrability (which follows from the finite variance),
implies
\[
\frac{\E|S_g|}{\sigma\sqrt g}
\longrightarrow \sqrt{\frac2\pi}.
\]
Therefore,
\[
\frac{n^{1/4}}{\sigma}\E(d^{\rm gr})
\longrightarrow
f(c)=\frac{2\NOl(c)-1}{\sqrt{2\pi c}}.
\]

We now show that a maximising group size must have
$g\asymp\sqrt n$. By the Cauchy--Schwarz inequality,
$\E|S_g|\le\sigma\sqrt g$. If $g=o(\sqrt n)$, the standard
bound on binomial point probabilities gives
\[
\Pr(t-g<K\le t)=O(g/\sqrt n),
\]
and hence $\E(d^{\rm gr})=o(n^{-1/4})$.
If $g/\sqrt n\to\infty$, then
\[
\E(d^{\rm gr})\le\frac{\sigma}{2\sqrt g}
=o(n^{-1/4}).
\]
Neither regime can therefore contain a maximiser for
sufficiently large $n$, since $f(c)>0$ for $c>0$.

It remains to maximise $f(c)$. Its derivative has the sign of
\[
h(c)=4c\fOl(c)-2\NOl(c)+1.
\]
Since
\[
h'(c)=2\fOl(c)(1-2c^2),
\]
while $h(0)=0$ and $h(c)\to-1$ as $c\to\infty$, the function
$h$ has exactly one positive zero $c_*$. Thus $f$ has a
unique maximum at~$c_*$.

It follows that every sequence of maximising group sizes
satisfies $g_n/\sqrt n\to c_*$.
\end{proof}

\begin{proof}[Proof of Proposition~\ref{prop:group-extreme-thresholds}]
For every $t\in[\ell,g-1]$, the collective decision coincides with the group decision. Indeed, if the group supports a proposal, its $g$ votes are sufficient for acceptance, whereas if it does not, the $\ell$ individualists cannot provide more than $t$ votes. Hence $\E(d^{\rm gr}\mid t=s)$ has the same value for all $s\in[\ell,g-1]$.

At $t=0$, every proposal supported by the group is accepted. If the group does not support a proposal, it is rejected only when all $\ell$ individualists vote against it. By symmetry and continuity of the gain distribution, each individualist votes against with probability $1/2$, independently of the group decision. Hence this event has probability $2^{-\ell}$.

For any $s\in[\ell,g-1]$, $\E(d^{\rm gr}\mid t=s)$ is the expected gain of a group member from proposals supported by the group. Since the unconditional expected gain is zero, the expected gain from proposals not supported by the group is its negative. Therefore,
\[
\E(d^{\rm gr}\mid t)
=
2^\ell\E(d^{\rm gr}\mid t=0),
\qquad \ell\le t\le g-1.
\]
Finally, Theorem~\ref{th:threshold-reflection} gives\, $\E(d^{\rm gr}\mid t=n-1)=\E(d^{\rm gr}\mid t=0),$ which completes the proof.
\end{proof}
\begin{proof}[Proof of Proposition~\ref{prop:individualist-extreme-thresholds}]
Under $t=0$, a proposal is rejected only if every agent votes against
it. For a given individualist, this occurs when their gain is
non-positive, all other $\ell-1$ individualists vote against the
proposal, and the group also votes against it.

By symmetry and independence, the probability of the latter two
events is $2^{-\ell}$. Since $\E(\xi)=0$, we obtain
\[
\begin{aligned}
\E(d^{\rm ind}\mid t=0)
=-2^{-\ell}\E\bigl(\xi\,\bm1_{\{\xi\le 0\}}\bigr)
=2^{-\ell}\E\bigl(\xi\,\bm1_{\{\xi>0\}}\bigr).
\end{aligned}
\]
The equality for $t=n-1$ follows from Theorem~\ref{th:threshold-reflection}.
\end{proof}

\begin{proof}[Proof of Theorem~\ref{th:group-advantage-asymptotics}]
Put $\ell=n-g$ and $m=\ell-1$. In a neutral Gaussian
environment, the difference between the \ECG s of a group
member and an individualist is
\[
\Delta_{n,g}(t)
=\frac{\sigma}{2^\ell\sqrt{2\pi g}}D_{n,g}(t),
\]
where
\[
D_{n,g}(t)=
2\sum_{j=1}^{g-1}\binom{m}{t-j}
-(\sqrt g-1)
\left(\binom{m}{t}+\binom{m}{t-g}\right),
\]
and binomial coefficients with indices outside $[0,m]$
are taken to be zero.
By Theorem~\ref{th:threshold-reflection}, it suffices to
consider $t\le(n-1)/2$.

\medskip
\noindent\textit{Upper bound.}
Suppose that $0\le t<m/2$ and put
\[
r=\frac{t}{m-t+1}<1.
\]
Since the ratios of successive binomial coefficients satisfy
\[
\frac{\binom{m}{k-1}}{\binom{m}{k}}
=\frac{k}{m-k+1}\le r
\qquad (1\le k\le t),
\]
we obtain
\[
\sum_{j=1}^{g-1}\binom{m}{t-j}
\le \binom{m}{t}\frac{r}{1-r}.
\]
Consequently, $D_{n,g}(t)<0$ whenever
\[
\frac{2r}{1-r}
=\frac{2t}{n-g-2t}<\sqrt g-1,
\]
or, equivalently,
\[
t<\frac{n-g}{2}\left(1-\frac1{\sqrt g}\right).
\tag{*}
\]

The function
\[
h(b)=\frac b2+\frac1{2\sqrt b},\qquad b>0,
\]
attains its minimum $a_*=(27/32)^{1/3}$ at $b_*=2^{-2/3}$.
Choose $g=\lfloor b_*n^{2/3}\rfloor$. Then the right-hand
side of (*) equals
\[
\begin{aligned}
\frac{n-g}{2}\left(1-\frac1{\sqrt g}\right)
&=\frac{n-1}{2}
-\left(\frac{b_*}{2}+\frac1{2\sqrt{b_*}}\right)n^{2/3}
+O(n^{1/3})\\
&=\frac{n-1}{2}-a_*n^{2/3}+O(n^{1/3}).
\end{aligned}
\]
Hence, for every fixed $a>a_*$ and all sufficiently large $n$,
$D_{n,g}(t)<0$ whenever
\[
0\le t\le\frac{n-1}{2}-an^{2/3}.
\]
This proves the upper bound.

\medskip
\noindent\textit{Lower bound.}
Fix $a\in(0,a_*)$ and suppose that
\[
0\le u:=\frac{n-1}{2}-t\le an^{2/3}.
\]
Write
\[
C_j=\binom{m}{t-j},\qquad
S=\sum_{j=1}^{g-1}C_j,
\]
so that
\[
D_{n,g}(t)=2S-(\sqrt g-1)(C_0+C_g).
\]
By the symmetry and unimodality of the binomial coefficients,
$C_g\le C_0$. If $C_0=0$, then $C_g=0$ and $S>0$,
whence $D_{n,g}(t)>0$.

Suppose, to the contrary, that there is a sequence of states
with $n\to\infty$, $C_0>0$, and $D_{n,g}(t)\le0$.
Passing to subsequences, we consider four cases.

\smallskip
\noindent\textit{Case 1: $g$ is fixed.}
Since $t/n\to1/2$, we have $C_j/C_0\to1$ for $0\le j\le g$.
Consequently,
\[
\frac{D_{n,g}(t)}{C_0}\to2(g-\sqrt g)>0,
\]
a contradiction.

\smallskip
\noindent\textit{Case 2: $g\to\infty$ and $g=o(n^{2/3})$.}
Put $J=\lfloor2\sqrt g\rfloor$.
For $0\le j<J$, the ratios
\[
\frac{C_{j+1}}{C_j}
=\frac{t-j}{m-t+j+1}
\]
are uniformly $1+O(n^{-1/3})$.
Since $J=o(n^{1/3})$, we have $C_j/C_0=1+o(1)$
uniformly for $0\le j\le J$. Hence
\[
\frac{S}{C_0}\ge(2-o(1))\sqrt g.
\]
Together with $C_g\le C_0$, this implies $D_{n,g}(t)>0$
for all sufficiently large $n$.

\smallskip
\noindent\textit{Case 3: $g/n^{2/3}\to\infty$.}
In this case,
\[
t-\frac m2=\frac g2-u\sim\frac g2.
\]
Thus the coefficients $C_j$ are nondecreasing for
$0\le j\le J=\lfloor2\sqrt g\rfloor$.
It follows that $S/C_0\ge J$, which again implies
$D_{n,g}(t)>0$ for all sufficiently large $n$.

\smallskip
\noindent\textit{Case 4: $g/n^{2/3}\to b\in(0,\infty)$.}
Passing to a further subsequence, assume that
$u/n^{2/3}\to d\in[0,a]$.
For any fixed $K>0$, the ratios of successive coefficients satisfy
\[
\log\frac{C_{j+1}}{C_j}
=-(4d-2b)n^{-1/3}+o(n^{-1/3})
\]
uniformly for $0\le j\le Kn^{1/3}$. Therefore,
\[
\frac{C_j}{C_0}
=\exp\left(-(4d-2b)\frac{j}{n^{1/3}}\right)+o(1)
\]
uniformly on the same range.
A Riemann sum argument gives
\[
\liminf_{n\to\infty}
\frac{S}{n^{1/3}C_0}
\ge\int_0^K e^{-(4d-2b)x}\,dx.
\]
If $d\le b/2$, the integral grows without bound as
$K\to\infty$. Since $C_g\le C_0$ and
$\sqrt g/n^{1/3}\to\sqrt b$, we obtain $D_{n,g}(t)>0$
for all sufficiently large $n$.

If $d>b/2$, then
\[
\frac{C_g}{C_0}\le
\left(\frac{t}{m-t+1}\right)^g\to0.
\]
Letting $K\to\infty$, we obtain
\[
\liminf_{n\to\infty}
\frac{D_{n,g}(t)}{n^{1/3}C_0}
\ge\frac1{2d-b}-\sqrt b>0,
\]
where the last inequality follows from
\[
d\le a<a_*=\min_{b>0}h(b)\le h(b).
\]
This is again a contradiction.

Since the four cases exhaust all possible asymptotic regimes
after passing to subsequences, $D_{n,g}(t)>0$ for every
$2\le g\le n-1$ whenever
$0\le(n-1)/2-t\le an^{2/3}$ and $n$ is sufficiently large.
The result follows by threshold-reflection symmetry.
\end{proof}

\begin{proof}[Proof of Proposition~\ref{prop:indiv-central-thresholds}]
Let $c=\E\bigl(\xi\bm1_{\{\xi>0\}}\bigr)>0$, and put
\[
 b_r(k)=\begin{cases}2^{-r}\binom{r}{k},&0\le k\le r,\\0,&\text{otherwise}.\end{cases}
\]
For $g\ge1$, the group votes for and against a proposal with equal probability, independently of the
individualists. An individualist's gain affects acceptance precisely when the other $n-g-1$ individualists
cast exactly $t$ positive votes and the group opposes, or exactly $t-g$ positive votes and the group supports.
Thus the individualist's ECG, denoted here by $e_{\mathrm{ind}}(t,g)$, is
\[
e_{\mathrm{ind}}(t,g)=\frac c2\bigl[b_{n-g-1}(t)+b_{n-g-1}(t-g)\bigr],\qquad 1\le g\le n-1.
\]
At $g=0$, we have $e_{\mathrm{ind}}(t,0)=c\,b_{n-1}(t)=e_{\mathrm{ind}}(t,1)$.

Set $n=2m+1$. For $t=m$, binomial symmetry gives $e_{\mathrm{ind}}(m,g)=c\,b_{2m-g}(m)$, which cannot increase as
$g$ increases from $1$ to $n-1$: indeed, $b_{r+1}(m)\ge b_r(m)$ for $r\le2m-1$.

For $t=m-1$, the same symmetry yields
\[
e_{\mathrm{ind}}(m-1,g)=\frac c2\bigl[b_r(m-1)+b_r(m+1)\bigr],\qquad r=2m-g.
\]
The sum on the right is nondecreasing in $r=0,\ldots,2m-1$. For $r\le2m-3$ this follows termwise from
\[
 b_{r+1}(k)\ge b_r(k)\quad\text{whenever}\quad r+1\le2k.
\]
For the remaining step $r=2m-2$ to $r=2m-1$, direct use of Pascal's identity gives
\[
 \bigl[b_{2m-1}(m-1)+b_{2m-1}(m+1)\bigr]
 -\bigl[b_{2m-2}(m-1)+b_{2m-2}(m+1)\bigr]
 =b_{2m-2}(m-1)\,\frac{m-2}{m(m+1)}\ge0.
\]
Consequently $e_{\mathrm{ind}}(m-1,g)\le e_{\mathrm{ind}}(m-1,1)=e_{\mathrm{ind}}(m-1,0)$. The case $t=m+1$ follows from the
threshold-reflection symmetry (Theorem~\ref{th:threshold-reflection}).
\end{proof}

\begin{proof}[Proof of Proposition~\ref{prop:group-extreme-size}]
The argument used in the proof of Proposition~\ref{prop:group-extreme-thresholds} for $t=0$
does not require $g>\ell$. For any $g\ge1$, it gives
\[
A_g:=\E(d^{\rm gr}\mid t=0)=2^{g-n}\frac{H_g}{g},
\qquad H_g=\E(S_g^+),\quad S_g=\sum_{i=1}^g\xi_i.
\]
Since $x^+$ is convex and $\E(\xi_{g+1})=0$, Jensen's inequality yields
\[
H_{g+1}=\E(S_g+\xi_{g+1})^+\ge\E(S_g^+)=H_g.
\]
Consequently,
\[
\frac{A_{g+1}}{A_g}
=\frac{2g}{g+1}\frac{H_{g+1}}{H_g}>1
\qquad (g\ge2).
\]
For $g=1$, the inequality is also strict. Indeed, symmetry and independence give
\[
H_2=\frac12\E\max(|\xi_1|,|\xi_2|)
>\frac12\E|\xi_1|=H_1,
\]
where strictness follows from the continuity and non-degeneracy of the distribution.
Thus $A_g$ strictly increases with $g$. By Theorem~\ref{th:threshold-reflection},
the same holds for $t=n-1$.
\end{proof}

\begin{proof}[Proof of Theorem~\ref{th:mafia-no-exit}]
Fix a proposal and let $S$ be the sum of proposed capital increments of the
$g$ original group members. Let $K$ be the number of affirmative votes cast
by agents outside this group; these votes are unchanged by the exit.
Write $I$ and $I'$ for the proposal-acceptance indicators before and after
one member leaves for individualism.

If $K>t$, both indicators equal $1$; if $K+g\le t$, both equal $0$.
Otherwise, the original group is decisive, so $I=\bm1_{\{S>0\}}$.
In all cases, therefore, $IS\ge I'S$: a single bloc cannot obtain a lower
aggregate gain for its original members than the split bloc, proposal by proposal.
Taking expectations gives
\[
 g e\ge (g-1)e'+d',
\]
where $e$ is the original per-member \ECG, while $e'$ and $d'$ are the
post-exit \ECG\ of a remaining member and of the mover, respectively.
The two claims follow immediately.
\end{proof}

\begin{proof}[Proof of Corollary~\ref{co:mafia-no-exit}]
The first assertion follows from Theorem~\ref{th:mafia-no-exit}
by requiring that neither the mover nor the remaining group
members lose expected capital gain.

For the Gaussian case, let $S$ be the sum of proposed increments
of the $g$ original group members and $K$ the number of votes in
favour cast by all other agents. The group's vote is pivotal
exactly when $t-g<K\le t$.
If this event has zero probability, the decision is independent
of the votes of all $g$ original members, both before and after
the exit. Every member's expected gain is therefore unchanged,
and the exit is neutral for both sides.

If the group is pivotal with positive probability, then the
proposal-by-proposal inequality $IS\ge I'S$ used in the proof
of Theorem~\ref{th:mafia-no-exit} is strict with positive
probability: with a non-degenerate Gaussian generator, the
remaining group's proposed total and the mover's proposed
gain can have opposite signs and magnitudes that cause the
split vote to select a different outcome from the original
utilitarian vote. Consequently,
\[
   ge>(g-1)e'+d',
\]
where $e$ is the original per-member ECG, $e'$ the ECG of a
remaining member, and $d'$ that of the mover after the exit.
It is therefore impossible that both $e'\ge e$ and $d'\ge e$.
If the mover does not lose, the remaining members strictly lose and veto the exit. Otherwise the mover loses. In either case the exit is inadmissible.
\end{proof}

\begin{proof}[Proof of Theorem~\ref{th:group_comparison}]
Let $Z_i$ denote the mean increment over members of Group $i$ in a random proposal. By \eqref{eq:pivot-member}, 
\eq{eq:group_positive_part}{
 \E\bigl[Z_i\,\bm1_{\{Z_i>0\}}\bigr]
 =\frac{\sigma}{\sqrt{2\pi g_i}},\quad i=1,2.
}
Moreover, the other group's vote is positive with probability $1/2$, independently of $Y$ and $Z_i$.

Let $H_i(t)$ denote the increase in the probability of acceptance
when Group $i$ changes its vote from negative to positive, averaging
over the votes of the individualists and of the other group. The
strict-threshold rule yields
\eqs{
 H_1(t)&=\frac12\Pr(t-g_1<Y\le t)
       +\frac12\Pr(t-g_1-g_2<Y\le t-g_2),\\
 H_2(t)&=\frac12\Pr(t-g_2<Y\le t)
       +\frac12\Pr(t-g_1-g_2<Y\le t-g_1).
}
The intervals in the first line are the two parts of the interval
for $C_t$ left after removing the interval for $D_t$; the two
intervals in the second line cover the interval for $C_t$, with
the interval for $D_t$ counted twice. Thus
\begin{equation}\label{eq:group_pivotalities}
 H_1(t)=\frac{C_t-D_t}{2},\qquad
 H_2(t)=\frac{C_t+D_t}{2}.
\end{equation}
The neutral environment and\ \eqref{eq:group_positive_part} therefore give
$\E(d^{\mathrm{gr}i})=
\sigma H_i(t)/\sqrt{2\pi g_i}$.
This proves \eqref{eq:group_ECG_comparison}. Comparing its two
expressions gives \eqref{eq:group_comparison_criterion}, including
the equality and reverse-inequality cases.

The symmetry of the binomial distribution implies
\[
 \Pr(Y=k)=\Pr(Y=\ell-k),\qquad k\in\mathbb Z,
\]
where the probability is taken to be zero outside $\{0,\ldots,\ell\}$.
Replacing $t$ by $n-1-t$ in the two intervals defining $C_t$ and $D_t$, and reflecting $Y$ about $\ell/2$, gives
\[
 C_{n-1-t}=C_t,\qquad D_{n-1-t}=D_t.
\]
This also recovers threshold-reflection symmetry and will be used below.

For (ii), put $R=g_1+g_2$ and $r=g_2-g_1$. Then
$R>r\ge1$ and $R$ and $r$ have the same parity. For
$n=2m+1$ and $g_2\le m$,
\[
 \ell=2m+1-g_1-g_2\ge g_2-g_1+1\ge2.
\]
The intervals defining $C_t$ and $D_t$ each consist of
$R$ and $r$ consecutive integers, respectively, and have a common
midpoint
\[
 t-\frac{R-1}{2}
 =\begin{cases}
    \ell/2, &t=m,\\
    \ell/2+1,&t=m+1.
   \end{cases}
\]
Both lengths have parity opposite to $\ell$.
We claim that, for either of these two midpoints,
\begin{equation}\label{eq:group_binomial_windows}
 \frac{D_t}{C_t}\ge\frac{r}{R}.
\end{equation}
Indeed, write $\pi(k)=\Pr(Y=k)$, extended by zero outside
$0\le k\le\ell$. Since the binomial probabilities are symmetric
and unimodal, the average probability per integer cannot increase
as a centred interval is expanded by pairs of endpoints. This is
immediate for centre $\ell/2$. For centre $\ell/2+1$ and odd
$\ell=2h+1$, the successive outward pairs are
$(h+1,h+2)$, $(h,h+3)$, and so on; each entry is nonincreasing.
For even $\ell=2h$, the successive admissible intervals have odd
length and centre $h+1$. The first added pair satisfies
\[
 \pi(h)+\pi(h+2)\le2\pi(h+1)
\]
for $h\ge1$, as follows from
$\pi(h)/\pi(h+1)=(h+1)/h$ and
$\pi(h+2)/\pi(h+1)=(h-1)/(h+2)$.
Subsequent outward pairs have nonincreasing probabilities in each
position. Hence the average mass of the shorter interval is at
least that of the longer, proving \eqref{eq:group_binomial_windows}.

Using \eqref{eq:group_ECG_comparison}, and noting that its
first expression is positive at these central thresholds, we obtain
\[
 \frac{\E(d^{\mathrm{gr2}})}{\E(d^{\mathrm{gr1}})}
 =\sqrt{\frac{g_1}{g_2}}\,\frac{C_t+D_t}{C_t-D_t}
 \ge\sqrt{\frac{g_1}{g_2}}\,\frac{R+r}{R-r}
 =\sqrt{\frac{g_2}{g_1}}.
\]
This proves (ii) for $t=m,m+1$; the reflection identities above extend it to $t=m-1$.

For (iii), choose $g_1=m-1$, $g_2=m$, $\ell=2$.
At $t=m+2=n-g_1$ the event defining $D_t$ is
$2<Y\le3$, which is impossible because $Y\le2$.
The quantity $C_t$ remains positive, so (i) gives
\[
 \frac{\E(d^{\mathrm{gr1}})}{\E(d^{\mathrm{gr2}})}
 =\sqrt{\frac{m}{m-1}}.
\]
Reflection yields the same value at $t=m-2$, whereas (ii)
excludes reversals at distance zero or one from $m$.

Finally, $D_t=0$ if $t<g_1$, since its defining interval lies
below zero, or if $t\ge n-g_1=g_2+\ell$, since that interval lies
above $\ell$. If $g_1\le t\le n-g_1-1$, the interval contains
at least one integer of $\{0,\ldots,\ell\}$, each of positive
binomial probability, so $D_t>0$. The identity
\eqref{eq:group_extreme_bound} follows from
\eqref{eq:group_ECG_comparison} with $D_t=0$.
This proves (iv).
\end{proof}

\begin{proof}[Proof of Lemma~\ref{le:A11Critical}]
Let $Z_2$ be the mean proposed gain of Group~2 members, hence
$Z_2\sim N^{0,\sigma/\sqrt{g_2}}$ and thus by \eqref{eq:pivot-member},
$\E[Z_2\bm1_{\{Z_2>0\}}]=\sigma/\sqrt{2\pi g_2}$.
Writing $P_+$ and $P_-$ for the acceptance probabilities conditional
on the positive and negative votes of Group~2, respectively, yields
$\E(d^{\mathrm{gr2}})=\sigma(P_+-P_-)/\sqrt{2\pi g_2}$.

If $g_2>h(t)$, Group~2's vote determines acceptance, hence
$P_+=1$ and $P_-=0$.
At $g_2=h(t)$, the remaining votes come from $\ell$
individualists and the non-empty Group~1, giving $\ell+1$
independent, symmetric voting units. If $2t<n-1$, then
$P_+=1$ and $P_-=2^{-(\ell+1)}$; if $2t>n-1$, then
$P_+=1-2^{-(\ell+1)}$ and $P_-=0$.
When $2t=n-1$, both exceptions occur, giving
$P_+=1-2^{-(\ell+1)}$ and $P_-=2^{-(\ell+1)}$.
Substitution proves the formula.
\end{proof}

\begin{proof}[Proof of Proposition~\ref{pr:A11Critical}]
By Lemma~\ref{le:A11Critical}, as long as $g_2\ge h(t)+2$, that is, Group~2 retains unilateral control after a transfer,
its remaining members gain from the reduction of $g_2$, whereas other stationary agents retain zero \ECG.
For the final step $h(t)+1\to h(t)$, Group~2's ECG changes from $\sigma/\sqrt{2\pi(h(t)+1)}$ to $\sigma p_t/\sqrt{2\pi h(t)}$, and it does not decrease if and only if $p_t\ge\sqrt{h(t)/(h(t)+1)}$;
the other nonempty stationary categories have zero \ECG\ before this step and positive \ECG\ afterwards.
If this final step starts at $g_2=h(t)+1=n>1$, then 
$p_t<\sqrt{h(t)/(h(t)+1)}$ and soft consensus does not hold.
Thus soft consensus is equivalent to the stated inequality.
\end{proof}

\begin{proof}[Proof of Lemma~\ref{lem:majority-direction}]
Write $a$ and $b$ for the initial group sizes, with $a>b\ge1$, and put $M=a+b$ and $m=\lfloor n/2\rfloor$.
Let $e(s)$ denote the \ECG\ of a member of a group of size $s$, when the other group contains $M-s$ members, $1\le s<M$.

Let $Z\sim\Bi(\ell,1/2)$ be the number of individualists voting in favour of a proposal. Since the other group votes in favour
with probability $1/2$, the pivotality probability of the group of size $s$ is
\[
 \frac12\Pr(m-s<Z\le m)
 +\frac12\Pr(m-M<Z\le m-M+s),
\]
where the two terms correspond to the other group's opposition and support, respectively.

By binomial symmetry, the second interval reflects to the first when $n$ is odd, and to $[m-s,m-1]$ when $n$ is even.
In the even case, averaging the probabilities of the two intervals is equivalent to adding an independent Bernoulli
variable with parameter $1/2$ to $Z$. Thus, in both cases, the pivotality probability is $\Pr(m-s<Y\le m)$, where
\[
 L=\begin{cases}
 \ell,&n\text{ odd},\\
 \ell+1,&n\text{ even},
 \end{cases}
 \qquad Y\sim\Bi(L,1/2).
\]
Consequently, by \eqref{eq:ECG-pivotality}, 
\eq{eq:majority-group-ECG}{
 e(s)=\frac{\sigma Q_s}{\sqrt{2\pi s}},
 \qquad Q_s=\sum_{j=0}^{s-1}w_j,
 \qquad w_j=\Pr(Y=m-j),
 \quad 0\le j<M.
}
Since $M-1=2m-L$, the sequence $(w_j)_{j=0}^{M-1}$ is symmetric and unimodal: $w_j=w_{M-1-j}$, with values nondecreasing towards the centre.

The receiving group's size after the transfer is $c=b+1\le a$. If $c=a$, then $e(c)=e(a)$ and the transfer is neutral to the mover.

If $c<a$, then $a+c=M+1$. By symmetry and unimodality, every $w_j$ with $c\le j<a$ is at least as large as every $w_j$ with $0\le j<c$. Hence
\[
 Q_a\ge\frac{a}{c}Q_c,
 \qquad e(a)\ge\sqrt{\frac{a}{c}}\,e(c).
\]
If $e(c)>0$, this implies $e(a)>e(c)$.
If $e(c)=0$, the same strict inequality holds because $Q_a$ includes a positive central term of the sequence $(w_j)$.

Thus, a transfer from the larger group is neutral to the mover if $c=a$ and detrimental if $c<a$.
\end{proof}

\begin{proof}[Proof of Proposition~\ref{pr:mafia-transfer-majority}]
Consider a transfer from Group~1 to Group~2. 
If the receiving group is empty, the transfer is strategically equivalent to an exit to individualism in an $I|G$ society
and is therefore inadmissible by Corollary~\ref{co:mafia-no-exit}. Hence we assume that both groups are non-empty.

Put $a=g_1\ge2$, $b=g_2\ge1$, $M=a+b$, and $c=b+1=M-a+1$. We now use the representation \eqref{eq:majority-group-ECG} and the notation introduced in the proof of Lemma~\ref{lem:majority-direction}.

If $a\le c$, then $w_0\le\cdots\le w_{a-1}$. Hence
$Q_a/a\ge Q_{a-1}/(a-1)$. If $Q_a>0$, it follows that
$e(a)>e(a-1)$, so the departing mafia rejects the transfer.
If $Q_a=0$, then $a\le m-L$, whence
$b=n-\ell-a=2m+1-L-a\ge m+1$.
Thus the receiving group already controls every vote and loses from
expanding: $e(b)>e(b+1)$. Being democratic or mafia, it therefore
rejects the transfer.

If $a>c$, then $e(a)>e(c)$, as established in the proof of Lemma~\ref{lem:majority-direction}. Thus the mover loses by joining Group~2.

In all cases the transfer is inadmissible.
\end{proof}

\begin{proof}[Proof of Theorem~\ref{th:majority-acyclic}]
Suppose first that $n=2m+1$ and that a nonempty sequence of beneficial moves returns to its initial state. At each step record the group sizes as the pair $(x,y)$ defined by $x=\max(g_1,g_2),\: y=\min(g_1,g_2)$.

The final pair must be equal to the initial one. By Lemma~\ref{lem:majority-direction}, a beneficial transfer between two nonempty groups changes $(x,y)$ to $(x+1,y-1)$. 
A cycle containing such a transfer must therefore include a decrease in $x$ and an increase in~$y$.
A transfer into an empty group makes the mover a singleton, with the same ECG as if she had become an individualist. 

\noindent\emph{1.~What happens when the groups are equal?}
At $(g_1,g_2)=(s,s)$ an individualist can join either group. Each entry gives $(s+1,s)$, and the reverse exit brings the sizes back to equality. The sign of one ECG difference therefore tells us which direction, if either, is possible at this point on the diagonal. Consider first $2s>m$, so that agreement of the two groups decides the vote. Put $d=m-s$. Apart from the prospective entrant, there are $2d$ individualists. The number $Z$ of their affirmative votes has distribution $\Bi(2d,1/2)$ whenever $d>0$. Write $\pi_d=\Pr(Z=d)$.

Before entry, the individualist is pivotal precisely when the two groups disagree and $Z=d$. This has probability $\pi_d/2$. After entry, her group has $s+1$ votes. If the other group votes against, the enlarged group is pivotal exactly when $Z\ge d$. If the other group votes in favour, the condition becomes $Z\le d$. Each event includes the tie and one half of the remaining probability, giving $(1+\pi_d)/2$.

By \eqref{eq:ECG-pivotality}, the entrant's ratio of \ECG\ after entry to \ECG\ before entry is
\begin{equation}
 R(s,s)=\frac{1+\pi_d}{\pi_d\sqrt{s+1}}=\frac{1+B_{m-s}}{\sqrt{s+1}},
 \qquad B_d=\frac{1}{\pi_d}=\frac{4^d}{\binom{2d}{d}}.
 \label{e:diagonal}
\end{equation}
As $s$ increases, $d$ decreases and an exact tie among the remaining individualists becomes more likely. The ECG contributed by a pivotal vote of the enlarged group also falls as $1/\sqrt{s+1}$. Both effects lower the ratio in~\eqref{e:diagonal}.

The first size on this part of the diagonal at which the individualist strictly prefers to stay out is
\begin{equation}
 s_*=\min\bigl\{s\in\{0,\ldots,m\}\mid 2s>m,\ 1+B_{m-s}<\sqrt{s+1}\bigr\}.
 \label{e:cutoff}
\end{equation}
Take $s_*=m+1$ if this set of integers is empty. For $n=25$, entry at $(10,10)$ has ratio $\sqrt{11}/3>1$, whereas entry at $(11,11)$ has ratio $\sqrt{3}/2<1$. Thus $s_*=11$.

\noindent\emph{2.~Which moves could complete the cycle?}
Consider entry into a group of size $a$ when the other group has size $b$. An exit along the same edge reverses the mover's ECG comparison. We claim that the diagonal cutoff gives the following two comparisons for entry.
\begin{enumerate}
\item[(i)] If $a\ge b$ and $b<s_*$, entry does not lower the mover's ECG.
\item[(ii)] If $a\ge s_*-1$ and $b\ge a+1$, entry does not raise the mover's ECG.
\end{enumerate}
Suppose $y<s_*$. An exit decreasing $x$ would leave sizes $a=x-1\ge b=y$, so it would reverse the entry in (i). Such an exit cannot be beneficial. At a tie an exit decreases $y$ and leaves $x$ fixed. Also, a transfer from a group of size $x$ into an empty group gives the same ECG comparison as the reverse of entry at $(a,b)=(x-1,0)$, so (i) excludes a strict gain there as well. Thus whenever $y<s_*$, the larger size $x$ cannot decrease.

To increase $y$ from $a$ to $a+1$, an individualist must join the smaller group while the other group already has at least $a+1$ members. Entry from equal sizes increases $x$ and leaves $y$ fixed. Consequently (ii) prevents any increase in $y$ when $y\ge s_*$, and also the one step that would take $y$ from $s_*-1$ to~$s_*$. A beneficial sequence can cross this boundary only towards smaller $y$.

We can therefore track $x$ when $y<s_*$ and $-y$ when $y\ge s_*$. The resulting potential is
\begin{equation}
 \Phi(x,y)=\begin{cases}x,&y<s_*,\\ -y,&y\ge s_*.\end{cases}
 \label{potential}
\end{equation}
It is nondecreasing at every beneficial move and increases strictly on crossing from $y\ge s_*$ to $y<s_*$. As our sequence returns to its initial sizes, every step must preserve $\Phi$. The entire sequence therefore has either one fixed $x$ or one fixed $y$.

A beneficial intergroup transfer would change both coordinates. In particular, exchanging the two group sizes gives no gain, since the mover would belong to a group of the same size as before and face the same opposing size. Thus only entries and exits remain, and each changes the varying coordinate by exactly one. At an occurrence of its largest value $K$ on the cycle, the preceding and following values must both be $K-1$. The first move is entry into a group of size $K-1$, the second is exit from size $K$, and the other group has the same size on both occasions. The ECG differences are opposites, even if the movers are different individuals or the group labels have been interchanged. They cannot both gain strictly. This proves the odd case once (i) and (ii) are established.

\noindent\emph{3.~Pivotality before and after entry.}
To prove the two inequalities, let $Z$ now count the affirmative votes of the $L=2m-a-b$ individualists other than the entrant. Write $p_k=\Pr(Z=k)=2^{-L}\binom{L}{k}$, with $p_k=0$ outside $0\le k\le L$. Before entry, the two group votes give four equally likely cases, contributing $0,a,b$, or $a+b$ affirmative votes. The mover is pivotal if the others cast exactly $m$ affirmative votes. After entry, her group of size $a+1$ is pivotal if the votes outside it lie between $m-a$ and $m$, inclusive. If the other group votes in favour, this interval for $Z$ shifts down by $b$. Reflection $k\mapsto L-k$ interchanges the two intervals and their endpoints. Hence
\begin{equation}
 P_{\rm before}=\tfrac14(p_m+p_{m-a}+p_{m-b}+p_{m-a-b})=\tfrac12(p_m+p_{m-a}),
 \qquad
 P_{\rm after}=\sum_{k=m-a}^{m}p_k .
 \label{e:pivotal}
\end{equation}
A group of size zero may be assigned an independent fair vote of weight zero in this calculation. When $P_{\rm before}>0$, the entrant's ECG ratio is $R(a,b)=P_{\rm after}/(P_{\rm before}\sqrt{a+1})$.

\noindent\emph{4.~Comparing unequal groups with the diagonal.}
First suppose $a+b>m$ and $a,b\le m$. Set $c=m-a$ and $d=m-b$, so $L=c+d<m$. In~\eqref{e:pivotal}, $p_m=0$ and the interval contains the entire upper tail from $c$ onwards. Thus
\begin{equation}
 R(a,b)=\frac{2H(c,d)}{\sqrt{a+1}},\qquad
 H(c,d)=\frac{\Pr(Z\ge c)}{\Pr(Z=c)}
       =\sum_{i=0}^{d}\prod_{j=0}^{i-1}\frac{d-j}{c+1+j}.
 \label{e:tail}
\end{equation}
The product is the ratio $p_{c+i}/p_c$, obtained from successive binomial coefficients. For fixed $c$, each term increases weakly with $d$, and new nonnegative terms appear. Thus, at fixed $a$, a larger competing group $b$ makes entry less attractive. Wherever the comparison stays in $a+b>m$, the diagonal $b=a$ gives a lower bound for $R(a,b)$ when $b\le a$, and an upper bound when $b\ge a$.

Consider first (ii). If $s_*=m+1$, its hypotheses are infeasible for an entrant. Otherwise write $d_0=m-s_*$. We shall also use the diagonal formula at $s_*-1$. To see why $2(s_*-1)>m$, note that $B_0=1$ and $B_d/B_{d-1}=2d/(2d-1)$ give $B_d^2\ge 2d+1$ by induction. This also shows that $1+B_{m-s}<\sqrt{s+1}$ is impossible for $2s\le m$, so the restriction $2s>m$ in~\eqref{e:cutoff} may be omitted. Definition~\eqref{e:cutoff} implies
\[
 s_*>B_{d_0}^2+2B_{d_0}\ge 2d_0+3.
\]
In particular, $s_*\ge4$ and $s_*-1>m/2$. For $a\ge s_*$ and $a+1\le b\le m$ we have $R(a,b)\le R(a,a)<1$ by~\eqref{e:diagonal}. The boundary step from $y=s_*-1$ to $y=s_*$ requires a separate comparison. Its most favourable competitor size is $b=s_*$. At $(a,b)=(s_*-1,s_*)$ the variable $Z$ has $2d_0+1$ trials, and the upper tail starting at $d_0+1$ has probability $1/2$. Dividing by the mass at $d_0+1$ in~\eqref{e:tail} gives
\begin{equation}
 R(s_*-1,b)\le R(s_*-1,s_*)
 =\frac{4^{d_0}}{\binom{2d_0+1}{d_0+1}}\,\frac{2}{\sqrt s_*}
 =\frac{B_{d_0}}{\sqrt s_*}\left(1+\frac{1}{2d_0+1}\right)\le1.
 \label{crossing}
\end{equation}
For $d_0=0$ the final inequality is $2\le\sqrt s_*$. For $d_0\ge1$, $B_d/(2d+1)$ decreases with $d$ and is at most $B_1/3=2/3$. The numerator is then at most $B_{d_0}+2/3<\sqrt{s_*+1}-1/3<\sqrt s_*$, since $\sqrt{s_*+1}-\sqrt s_*=1/(\sqrt{s_*+1}+\sqrt s_*)<1/3$ for $s_*\ge4$. This proves (ii) for $b\le m$. If $b>m$, the other group controls every vote, giving the mover zero ECG before and after entry.

For (i), suppose $a\ge b$ and $b<s_*$. If $a>m$, entry into a group that already controls the vote takes the mover from zero ECG to positive ECG. In the range $a,b\le m$ and $a+b>m$, if $a<s_*$ we obtain $R(a,b)\ge R(a,a)\ge1$ directly. For $a\ge s_*$, the comparison with $(a,a)$ no longer suffices. We compare instead with $(s_*-1,s_*-1)$, where entry still gives an ECG ratio of at least one. First increase the competing size to $s_*-1$. It remains to show that increasing the receiving size from $s_*-1$ to $a$ at that fixed competing size cannot lower $R$.

More generally, increasing $a$ to $a+1$ in~\eqref{e:tail} replaces $c$ by $c-1$. For $a\ge b$, $a<m$ and $a+b>m$, we have $d\ge c\ge1$ and $a\ge c$. If $r_i=p_{c+i}/p_c$ denotes the $i$th summand in $H(c,d)$, its new value is $r_i(1+i/c)$ by cancellation in the product. Thus $H(c-1,d)/H(c,d)=1+\bar i/c$, where $\bar i$ is the mean of $i$ with weights $r_i$. Keeping only $i=0,1$ lowers this mean weakly, so
\[
 \bar i\ge\frac{r_1}{1+r_1}=\frac{d}{c+1+d}\ge\frac{c}{2c+1}.
\]
The tail ratio therefore rises by a factor of at least $1+1/(2c+1)>\sqrt{1+1/(a+1)}$. This exceeds the increase in the denominator $\sqrt{a+1}$ of~\eqref{e:tail}. Applying the two comparisons gives $R(a,b)\ge R(a,s_*-1)\ge R(s_*-1,s_*-1)\ge1$, as required.

\noindent\emph{5.~When the groups together have at most $m$ members.}
Only (i) remains in this range. Here $a\ge b$, $a+b\le m$, and $L\ge m\ge a$. By~\eqref{e:pivotal}, it suffices to show that the mass of $[u,v]=[m-a,m]$ and the average mass at its endpoints satisfy
\begin{equation}
 \frac{2\sum_{k=u}^v p_k}{p_u+p_v}\ge\sqrt{a+1}.
 \label{e:interval}
\end{equation}
The interval contains $L/2$, since $a\ge b$. This lets us bound its mass by proceeding inward from both endpoints. Write $h=\lfloor a/2\rfloor$. In a binomial row of length $2h$, let
\[
 v_j^*=\frac{\binom{2h}{h+j}}{\binom{2h}{h}},\qquad 0\le j\le h.
\]
These are the masses at distance $j$ from the centre relative to the central mass. Starting from either endpoint of $[u,v]$, the relative mass after $j$ steps inward is at least $v_j^*$. Indeed, reflect the right endpoint about $L/2$. Both starting indices $k=u$ and $k=L-v$ now satisfy $k\le H_0=\lfloor L/2\rfloor$, and $H_0\ge h$. At the $i$th step, $0\le i<h$, the successive ratios satisfy
\[
 \frac{p_{k+i+1}}{p_{k+i}}
 =\frac{L-k-i}{k+i+1}
 \ge\frac{H_0-i}{H_0+i+1}
 \ge\frac{h-i}{h+i+1}.
\]
The product of the rightmost ratios up to step $j$ is $v_j^*$. Consequently
$p_{u+j}\ge p_u v_j^*$ and $p_{v-j}\ge p_v v_j^*$.

For $a=2h+1$, the first $h+1$ terms from each endpoint cover the interval exactly. Their contribution to the left side of~\eqref{e:interval} is at least $2\sum_{j=0}^h v_j^*=1+B_h$, by symmetry of row $2h$. For $a=2h$, the two sums share their last term. The midpoint alone contributes at least $(p_u+p_v)v_h^*/2$, the average of its two lower bounds. The resulting bound is $1+B_h-v_h^*\ge B_h$. Since $B_h\ge\sqrt{2h+1}$, both bounds imply~\eqref{e:interval}. This proves (i), including entry on the remaining part of the diagonal $2s\le m$. Together with (ii) and the return argument above, it proves acyclicity for $n=2m+1$.

\noindent\emph{6.~Even populations.}
Finally let $n=2m$ and add one individualist who never changes category. The strict voting threshold is $m$ for both population sizes. For an original voting bloc of size $k$, let $S$ be the number of affirmative votes cast by the other original blocs, including individualists. Its distribution is symmetric about $(2m-k)/2$, since reversing all their votes preserves probability. The bloc is pivotal precisely when $S\in[m-k+1,m]$. An affirmative vote by the added individualist shifts the required interval for $S$ to $[m-k,m-1]$. A negative vote preserves the original interval. Reflection $s\mapsto2m-k-s$ interchanges the intervals, so they have the same probability.

Each original bloc therefore has the same pivotality probability with the added individualist, and each of its members has the same ECG. A beneficial cycle for $2m$ would give the same sequence of beneficial moves for $2m+1$, with the added individualist staying in place. The odd case rules this out. 
\end{proof}

% ...





\bibliographystyle{jasss}
\bibliography{all2} 


\end{document}